\documentclass[11pt,a4paper]{article}

\usepackage[T1]{fontenc}
\usepackage{lmodern}
\usepackage{amsmath,amsthm,amssymb,mathtools}
\usepackage{stmaryrd}
\usepackage{mathrsfs}
\usepackage{physics}
\usepackage[left=22mm,right=22mm,top=23mm,bottom=23mm]{geometry}
\usepackage{microtype}
\usepackage{nicefrac}
\newcommand{\nf}[2]{\nicefrac{#1}{#2}}
\usepackage{upgreek}
\usepackage{accents}
\usepackage{xcolor}
\usepackage{hyperref}
\usepackage{enumitem}
\usepackage{fancyhdr}
\usepackage[capitalise,noabbrev,nameinlink]{cleveref}
\Crefname{assumption}{Assumption}{Assumptions}
\Crefname{remark}{Remark}{Remarks}
\Crefname{definition}{Definition}{Definitions}
\Crefname{section}{Section}{Sections}
\Crefname{subsection}{Section}{Sections}
\SetSymbolFont{stmry}{bold}{U}{stmry}{m}{n}

\definecolor{paperlink}{RGB}{0,0,114}
\hypersetup{
    colorlinks=true,
    bookmarksdepth=2,
    linktoc=all,
    linkcolor=paperlink,
    citecolor=paperlink,
    urlcolor=paperlink,
    pdfstartview=Fit
}

\setlist[itemize]{
    leftmargin=2em,
    itemsep=0.25em,
    topsep=0.35em
}
\setlist[enumerate]{
    leftmargin=2.25em,
    itemsep=0.25em,
    topsep=0.35em
}

\theoremstyle{plain}
\newtheorem{lemma}{Lemma}[section]
\newtheorem{theorem}[lemma]{Theorem}
\newtheorem{proposition}[lemma]{Proposition}
\newtheorem{corollary}[lemma]{Corollary}

\theoremstyle{definition}
\newtheorem{definition}[lemma]{Definition}
\newtheorem{assumption}[lemma]{Assumption}

\theoremstyle{remark}

\AddToHook{env/theorem/begin}{\crefalias{lemma}{theorem}}
\AddToHook{env/proposition/begin}{\crefalias{lemma}{proposition}}
\AddToHook{env/corollary/begin}{\crefalias{lemma}{corollary}}
\AddToHook{env/definition/begin}{\crefalias{lemma}{definition}}
\AddToHook{env/assumption/begin}{\crefalias{lemma}{assumption}}
\AddToHook{env/remark/begin}{\crefalias{lemma}{remark}}

\usepackage{aligned-overset}
\newsavebox{\lofull}\newsavebox{\loclap}
\newcommand{\loverset}[2]{%
    \sbox{\lofull}{$\displaystyle{}\overset{#1}{#2}{}$}%
    \sbox{\loclap}{$\displaystyle{}\overset{\mathclap{#1}}{#2}{}$}%
    \kern\dimexpr(\wd\loclap-\wd\lofull)/2\relax{}\overset{#1}{#2}}

\numberwithin{equation}{section}

\newcommand{\R}{\mathbb{R}}
\newcommand{\Z}{\mathbb{Z}}
\newcommand{\N}{\mathbb{N}}
\newcommand{\E}{\mathbb{E}}
\renewcommand{\P}{\ensuremath{\mathbb{P}}}

\newcommand{\cstar}{c_*}
\newcommand{\cgamma}{\upgamma}
\newcommand{\cu}{\square}

\DeclareMathAlphabet{\mathmybb}{U}{bbold}{m}{n}
\newcommand{\indc}{{\mathmybb{1}}}

\newcommand\thickbar[1]{
    \accentset{\rule{.45em}{.6pt}}{#1}
}
\newcommand{\shom}{
    \thickbar{\mathbf{s}}
}

\makeatletter
\newcommand{\negphantom}{
    \v@true\h@true\negph@nt
}
\newcommand{\negph@nt}{
    \ifmmode
    \expandafter\mathpalette
    \expandafter\mathnegph@nt
    \else
    \expandafter\makenegph@nt
    \fi
}
\newcommand{\makenegph@nt}[1]{%
    \setbox\z@\hbox{
        \color@begingroup#1\color@endgroup
    }\finnegph@nt
}
\newcommand{\finnegph@nt}{%
    \setbox\tw@\null
    \ifv@
        \ht\tw@\ht\z@
        \dp\tw@\dp\z@
    \fi
    \ifh@\wd\tw@-\wd\z@\fi
    \box\tw@
}
\newcommand{\mathnegph@nt}[2]{%
    \setbox\z@\hbox{$\m@th #1{#2}$}
    \finnegph@nt
}
\makeatother

\newcommand{\Besov}[3]{
    \mathring{\phantom{B}}
    \negphantom{B}
    \underline{B}^{#1}_{#2,#3}
}

\makeatletter
\def\Xint#1{
    \mathchoice
    {\XXint\displaystyle\textstyle{#1}}
    {\XXint\textstyle\scriptstyle{#1}}
    {\XXint\scriptstyle\scriptscriptstyle{#1}}
    {\XXint\scriptscriptstyle\scriptscriptstyle{#1}}
    \!\int
}
\def\XXint#1#2#3{{
    \setbox0=\hbox{$#1{#2#3}{\int}$}
    \vcenter{\hbox{$#2#3$}}
    \kern-.5\wd0
}}
\def\fint{\Xint-}

\newcommand{\avsum}{\mathop{\mathpalette\avsuminner\relax}\displaylimits}
\newcommand\avsuminner[2]{%
    {\sbox0{$\m@th#1\sum$}%
        \vphantom{\usebox0}%
        \ooalign{%
            \hidewidth
            \smash{\,\rule[.23em]{8.8pt}{1.1pt} \relax}%
            \hidewidth\cr
            $\m@th#1\sum$\cr
        }%
    }%
}
\makeatother

\allowdisplaybreaks[2]
\hypersetup{
    pdftitle={Anomalous scaling of structure functions in self-similar random incompressible flows},
    pdfauthor={Scott Armstrong and Shayan Zahedi}
}
\title{Anomalous scaling of structure functions in self-similar random incompressible flows}
\author{Scott Armstrong%
    \thanks{CNRS \& Laboratoire Jacques-Louis Lions, Sorbonne Universit\'e
    and Courant Institute of Mathematical Sciences, New York University.
    {\footnotesize \href{mailto:scottnarmstrong@gmail.com}{scottnarmstrong@gmail.com}.}}
    \and
    Shayan Zahedi%
    \thanks{D\'epartement de math\'ematiques, CNRS, \'Ecole Polytechnique, Institut Polytechnique
    de Paris, 91120 Palaiseau, France; Laboratoire Jacques-Louis Lions, Sorbonne Universit\'e, 75005 Paris, France.
    {\footnotesize \href{mailto:shayan.zahedi@polytechnique.edu}{shayan.zahedi@polytechnique.edu}.}}
}
\date{\vspace{-4ex}}
\begin{document}
\maketitle
\begin{abstract}
We study the elliptic equation~$-\nabla\cdot(\nu I+\mathbf k)\nabla u=0$ in dimension~$d\geq2$, which describes the steady states of a passive scalar with molecular
diffusivity~$\nu>0$, advected by a random, isotropic, incompressible flow. The stream matrix~$\mathbf k$ of the flow is a sum of independent, self-similar shells with a small Hurst
exponent~$\cgamma>0$. We prove that the solutions are intermittent, and we identify their anomalous exponents to leading order in~$\cgamma$. If the gradient of~$u$ has unit size on the scale~$3^m$,
then the~$p$th moment of its average over a cube of side~$r$ grows like~$(3^m/r)^{\cgamma A_d(p)}$ as~$r$ decreases, where~$A_d(p)=\frac{p(p+d)}{2(d+2)}$, up to a relative error of order~$|\log\cgamma|^{-1}$ in the
exponent. Almost surely, the upper bound also holds for the spatial averages in a single realization. The increments of~$u$ satisfy the same law. The estimates are valid for all~$p$ between~$2$ and nearly~$\cgamma^{-\nicefrac{1}{2}}$, and they are uniform in the number of scales and in~$\nu$, as long as the
molecular diffusivity is weak at the scale~$r$. This is the scaling law of the lognormal theory of Kolmogorov and Obukhov. In that theory the intermittency coefficient~$\mu$ is a free parameter. Here it is computed: to leading
order,~$\mu=\frac{4\cgamma}{d+2}$, a value which is dictated by the balance of energy and the incompressibility of the flow. The proof is a rigorous renormalization group argument, in which the shells are integrated out in blocks of scales, by induction. The main point is that the solution
behaves like a product of nearly independent random matrices, one for each scale, and that the errors of first order in this approximation, which are much larger than the effect we want to detect, cancel.
\end{abstract}
\tableofcontents
\clearpage

\section{Introduction}\label{s.intro}

\subsection{Intermittency and the lognormal hypothesis}\label{ss.in.motivation}

In 1941, Kolmogorov~\cite{K41} predicted that the increments of the velocity of a turbulent fluid across a distance~$r$
have moments of order~$p$ which scale like~$r^{\nicefrac p3}$. The exponent is linear in~$p$ because the theory describes the
statistics at each scale by a single number, the mean rate of energy dissipation. Landau objected that the dissipation fluctuates, in a way that depends on the large scales of the flow, and so its averages cannot be universal (see~\cite[\S34]{LL87} and~\cite[Section~6.4]{Fri95}). Twenty
years later, Kolmogorov~\cite{K62} and Obukhov~\cite{Obu62} revised the theory to take this into account. They assumed that the velocity increments across a distance~$r$ are determined by the dissipation~$\varepsilon_r$, averaged over a ball of radius~$r$---this is the hypothesis of \emph{refined similarity}---that~$\varepsilon_r$ is \emph{lognormal}, and that
\begin{equation}\label{e.in.lognormal}
    \operatorname{var}\bigl[\log\varepsilon_r\bigr]\approx\mu\log\frac Lr\,,
\end{equation}
where~$L$ is the outer scale of the flow and~$\mu>0$ is a universal constant, called the \emph{intermittency coefficient}. The
exponents of the velocity increments are then the quadratic function~$\frac p3-\frac\mu{18}p(p-3)$ of~$p$. The motivation for~\eqref{e.in.lognormal} is a multiplicative cascade, which was made explicit by Yaglom~\cite{Yag66}: the fluctuations at successive scales multiply, and if they are nearly independent then their
logarithms add up like a random walk, with~$\log(L/r)$ playing the role of time.

\smallskip

The departure of the exponents from a linear function of~$p$ is called \emph{anomalous scaling}. It is the
signature of \emph{intermittency}, the concentration of intense fluctuations on small sets. The 1962 theory has been enormously influential, as the first of a long line of models of intermittency~\cite{Man74,PF85,Fri95}, but it rests on hypotheses. The independence of the scales is assumed and not derived from the equations of
motion, and the coefficient~$\mu$ is a free parameter which must be measured. It is moreover clear that the lognormal law cannot give the correct moments of arbitrarily large order, since the logarithm of a product of many random factors is well-approximated by a
Gaussian only in the bulk of its distribution, and not in the tails which determine the high moments~\cite{Man74},~\cite[Section~8.6]{Fri95}.

\smallskip

In this paper, we show that the scaling law of the lognormal theory can be \emph{derived} in a simpler problem, in which a
passive scalar is stirred by a random incompressible flow. We consider the elliptic equation
\begin{equation}\label{e.in.operator}
    -\nabla\cdot\mathbf a\nabla u=0\,,\qquad \mathbf a=\nu I+\mathbf k\,,
\end{equation}
in dimension~$d\geq2$, where~$\nu>0$ is the molecular diffusivity and~$\mathbf k$ is a random field with values in
the skew-symmetric matrices. Since~$\mathbf k$ is skew-symmetric, we have, formally,~$\nabla\cdot\mathbf a\nabla=\nu\Delta+(\nabla\cdot\mathbf k)\cdot\nabla$.
Thus~$\mathbf k$ is the \emph{stream matrix} of the incompressible velocity field~$\nabla\cdot\mathbf k$, up to a sign, and~$u$ is a steady state of the
scalar. The field~$\mathbf k$ is a sum of independent shells~$\mathbf j_k$, indexed
by~$k\in\Z$, where~$\mathbf j_k$ varies on the length scale~$3^k$ and has size~$3^{\cgamma k}$. The Hurst exponent~$\cgamma>0$ is
a small parameter.

\smallskip

Time-independent Gaussian velocity fields of this kind were studied in the physics literature in the 1980s as a model of turbulent diffusion; see~\cite[Section~4.1.2]{BG90}. It was predicted in~\cite{HK88,BG90}, on the basis of heuristic renormalization group arguments, that a particle in this flow is superdiffusive, with a
displacement at time~$t$ of order~$t^{\nicefrac{1}{(2-\cgamma)}}$. This was proved for small~$\cgamma$ by Bou-Rabee,
Kuusi and the first author~\cite{ABK26}. The proof shows that, at each scale~$r$, the operator~$\nabla\cdot\mathbf a\nabla$ is well-approximated by
a Laplacian with an effective diffusivity which grows like~$r^\cgamma$. The relative error in this approximation is of order~$\sqrt\cgamma$, up to
logarithms of~$\cgamma$, and it \emph{does not decay} with the scale: as we zoom out, we see the same picture with new randomness. It was therefore expected in~\cite{ABK26} that the
solutions of~\eqref{e.in.operator} are intermittent, but nothing was proved about their exponents beyond a one-sided bound.

\smallskip

We prove that the solutions are intermittent and we compute their exponents to leading order in~$\cgamma$. Roughly speaking,
if~$u$ has a gradient of unit size on the scale~$3^m$, then the average~$(\nabla u)_r$ of its gradient over a cube
of side~$r\ll3^m$ satisfies
\begin{equation}\label{e.in.brief}
    \E\bigl[|(\nabla u)_r|^p\bigr]\approx\Bigl(\frac{3^m}r\Bigr)^{\cgamma A_d(p)}\,,
    \qquad\text{where}\quad A_d(p)\coloneqq\frac{p(p+d)}{2(d+2)}\,,
\end{equation}
for every real~$p\geq2$ up to nearly~$\cgamma^{-\nicefrac{1}{2}}$. The relative error in the exponent is of order~$|\log\cgamma|^{-1}$, and
the estimate is uniform in the number of scales and in the molecular diffusivity~$\nu$, as long as the latter is weak at the scale~$r$. The same
law holds for the increments of~$u$: their moments of order~$p$ scale like~$r^{\zeta_p}$ with
\begin{equation}\label{e.in.zeta}
    \zeta_p\approx p-\cgamma A_d(p)
    =p\Bigl(1-\frac\cgamma2\Bigr)-\frac{\cgamma\,p(p-2)}{2(d+2)}\,.
\end{equation}
The first term on the right side of~\eqref{e.in.zeta} is the prediction of dimensional analysis, which goes back to Obukhov~\cite{Obu49} and
Corrsin~\cite{Cor51}: a constant flux of the scalar variance through a medium of diffusivity~$r^\cgamma$ requires
increments of size~$r^{1-\nicefrac{\cgamma}{2}}$. The second term is the anomaly.

\smallskip

The law~\eqref{e.in.brief} is the scaling law of Kolmogorov and Obukhov, with an intermittency coefficient
which is computed rather than fitted. Indeed, if we let the squared averages of the gradient play the role of
the dissipation, then~\eqref{e.in.brief} says that their normalized moments of order~$q$ scale
like~$(3^m/r)^{\frac\mu2q(q-1)}$, as they do in~\cite{K62}, with
\begin{equation}\label{e.in.mu}
    \mu=\frac{4\cgamma}{d+2}\,.
\end{equation}
The moments of the dissipation itself have the same exponents, to leading order; this is proved in the companion paper~\cite{AIlag}. The value~\eqref{e.in.mu} is forced, for an isotropic flow, by two constraints, the balance of energy and the incompressibility of the flow, as we explain in \Cref{ss.in.exponent}. We emphasize that~\eqref{e.in.brief} is a
statement about the moments of order~$p\geq2$, and not about the law of the gradient. The convergence in law to lognormal random variables, as~$\cgamma\to0$ and at depths of order~$\cgamma^{-1}$, is proved in the companion papers~\cite{AIlag,AZfield}; here the \emph{depth} is the number of triadic scales between the cube and the cell.
The results of the companion papers, all of which have been formalized in Lean, are summarized in \Cref{ss.in.companions}.

\smallskip

There is nothing intermittent about the flow: its statistics are exactly self-similar, and the moments of its averages
at scale~$r$ have exponents which are linear in~$p$. The intermittency is created by the equation. Nor is
independence of the scales assumed for the solution. The shells are independent, but the solution depends on all of them at once, in a nonlinear way, and the main point of the
proof is to show that it nevertheless behaves like a product of nearly independent factors, one for each scale. Each of
these factors is close to the identity, at a distance of order~$\sqrt\cgamma$, and this is the reason that the quadratic law is valid here for moments of large order, up to nearly~$p\asymp\cgamma^{-\nicefrac{1}{2}}$.

\smallskip

The exponents in~\eqref{e.in.zeta} were predicted in the physics literature. To first order in~$\cgamma$, they coincide with those found by
Bernard, Gaw\c{e}dzki and Kupiainen~\cite{BGK96} in the Kraichnan model, in which the velocity is white in
time. For velocity fields which are frozen in time, like ours, they were obtained by Antonov~\cite{Ant99} from a one-loop renormalization group computation, by the method of Adzhemyan, Antonov and Vasil'ev~\cite{AAV98}. We are not aware of a previous proof
that the structure functions of a scalar in a random flow have anomalous exponents at orders~$p>2$, with upper and lower bounds which match to leading order. We discuss the literature in \Cref{ss.in.literature}.

\subsection{The model and the main results}\label{ss.in.model}

We next give the precise statement of~\eqref{e.in.brief}. We use the notation of~\cite{ABK26}: we let~$\cu_m\coloneqq(-3^m/2,3^m/2)^d$ denote the triadic cube of side~$3^m$, we write~$(f)_U$
for the mean of~$f$ on~$U$, and~$\avsum$ is the arithmetic mean over a finite set. We
fix~$0<\cgamma\leq\nf{1}{4}$ and~$0<\cstar\leq\nf{3}{2}$. The shells~$\mathbf j_k$ are random fields on~$\R^d$ of class~$C^2$, with values
in the skew-symmetric~$d\times d$ matrices, which satisfy the following conditions. The precise formulation can be found in \Cref{a.shells,a.rotation}.
\begin{enumerate}[label=(\roman*),noitemsep]
\item The shells are independent, and~$\mathbf j_k$ has the law of~$3^{\cgamma k}\mathbf j_0(3^{-k}\,\cdot)$.
\item The field~$\mathbf j_0$ is stationary and centred, and its range of dependence is~$\sqrt d$.
\item The~$C^2$ norm of~$\mathbf j_0$ on the unit cube has Gaussian tails.
\item The law of the shells is invariant under the change of sign~$\mathbf j_k\mapsto-\mathbf j_k$ and under signed
permutations of the coordinates.
\item For~$|\xi|=1$, the solution of~$-\Delta w_\xi=\nabla\cdot(\mathbf j_0\xi)$ in~$\R^d$ with a stationary, centred gradient satisfies

$\E[|\nabla w_\xi(0)|^2]=\cstar\log3$.
\item For every~$R\in O(d)$, the field~$R\mathbf j_0(R^t\,\cdot)R^t$ has the law of~$\mathbf j_0$.
\end{enumerate}
The first five conditions are the assumptions of~\cite{ABK26}, with~$C^2$ regularity in place
of~$C^{1,1}$. The constant~$\cstar$ in~(v) measures the strength of the disorder. The rotational invariance in~(vi) is an additional
assumption, which is responsible for the explicit form of the exponent~$A_d(p)$. We emphasize that the shells are not assumed to be Gaussian.

\smallskip

We denote the stream matrix with an infrared cutoff at the scale~$3^m$, and the corresponding coefficient field, by
\[
    \mathbf k_m\coloneqq\sum_{k\leq m}\mathbf j_k\qquad\text{and}\qquad\mathbf a_m\coloneqq\nu I+\mathbf k_m\,.
\]
The sum converges locally uniformly, almost surely. Recall that the \emph{effective diffusivity} of~$\mathbf a_m$, which is also called the homogenized coefficient, is the constant~$\shom_m>0$ such that, on scales much larger than~$3^m$, the solutions
of the equation~$-\nabla\cdot\mathbf a_m\nabla u=0$ are close to those of~$-\shom_m\Delta u=0$. It is deterministic, and it takes into account the molecular diffusivity and the mixing by all of the shells up to the scale~$3^m$. It is a scalar
because the law of the shells is isotropic. It was shown in~\cite{ABK26} that, for small~$\cgamma$,
\begin{equation}\label{e.in.diffusivity}
    \left|1-\frac{\sqrt{\nu^2+\cstar\cgamma^{-1}3^{2\cgamma m}}}{\shom_m}\right|
    \leq C\sqrt\cgamma|\log\cgamma|\,.
\end{equation}
In particular, the ratio of the size~$3^{\cgamma m}$ of the shell~$\mathbf j_m$ to the effective diffusivity~$\shom_m$ is at most of
order~$\sqrt\cgamma$, at every scale and no matter how small~$\nu$ is. In other words, while the P\'eclet number of the flow may be as large as we like, the
\emph{renormalized} P\'eclet number at each scale is small. This is what makes the problem perturbative.

\smallskip

We impose a unit slope on the boundary of a large cube and observe the gradient of the solution on small cells. For~$|e|=1$ and~$R\in O(d)$, let~$u_m^R$ be the solution of
\[
    -\nabla\cdot\mathbf a_m\nabla u_m^R=0\quad\text{in }R\cu_m\,,\qquad u_m^R(x)=e\cdot x\quad\text{on }\partial(R\cu_m)\,.
\]
Let~$\kappa_{d,p}$ denote the mean of~$|\theta_1|^p$ over~$\theta\in S^{d-1}$, with respect to the uniform measure on the sphere. For
$n\in\Z$, $m\geq n+2$, $e'\neq0$ and~$p\geq2$, we define the \emph{structure function} of the cell averages of the gradient by
\begin{equation}\label{e.in.cells}
    \mathscr S_p(m)\coloneqq\frac1{\kappa_{d,p}|e'|^p}\,\E\int_{O(d)}\avsum_{y\in3^n\Z^d\cap\cu_{m-2}}
    \left|e'\cdot\big(\nabla(u_m^R\circ R)\big)_{y+\cu_n}\right|^p\,d\mu_{\rm Haar}(R)\,.
\end{equation}
The dependence of~$\mathscr S_p(m)$ on the scale~$3^n$ of the cells is kept implicit. Similarly, for~$|e'|=1$ and~$0<r\leq3^{m-5}$,
the structure function of the increments is
\begin{equation}\label{e.in.inc.structure}
    \mathscr D_p(m,r)\coloneqq
    \frac1{\kappa_{d,p}r^p}\,\E\int_{O(d)}\fint_{R\cu_{m-2}}
    |u_m^R(x+rRe')-u_m^R(x)|^p\,dx\,d\mu_{\rm Haar}(R)\,.
\end{equation}
Both are normalized to be equal to one if~$\mathbf a_m$ is replaced by a constant matrix. The average over the rotations
removes the preferred directions of the cube. It also removes the dependence on the slope~$e$: if~$u_m[\xi]$ denotes the solution in~$\cu_m$ with boundary values~$\xi\cdot x$ then, by \Cref{l.obs},
\begin{equation}\label{e.in.vector}
    \mathscr S_p(m)=\E\avsum_{y\in3^n\Z^d\cap\cu_{m-2}}|\eta(y)|^p\,,\qquad\text{where}\quad
    \eta(y)\cdot\xi\coloneqq e'\cdot(\nabla u_m[\xi])_{y+\cu_n}\,,\quad|e'|=1\,.
\end{equation}
We call~$\eta(y)$ the \emph{observation vector} of the cell~$y+\cu_n$. The proofs use this form.

\smallskip

We set
\begin{equation}\label{e.in.parameters}
    h\coloneqq\left\lceil\tfrac34|\log_3\cgamma|\right\rceil\qquad\text{and}\qquad
    \varrho_m\coloneqq\frac{\nu^2\cgamma}{\cstar3^{2\cgamma m}}\,.
\end{equation}
The parameter~$\varrho_m$ is the ratio of the two terms under the square root in~\eqref{e.in.diffusivity}. The
condition~$\varrho_{n+2}\leq\lambda/h$ in the following theorem therefore says that, at the scale of the cells, the molecular diffusivity is small compared to the
diffusivity generated by the shells.

\begin{theorem}[Uniform growth of cell moments]\label{t.in.growth}
Let $\mathscr S_p$ be as in \eqref{e.in.cells} and fix $d\geq2$ and $0<\cstar\leq\nf{3}{2}$.
There exists $c=c(d,\cstar)\in(0,1]$ such that for every $\lambda\geq0$ there exist
$\cgamma_0\in(0,\nf{1}{4}]$ and $C\geq1$, depending only on $(d,\cstar,\lambda)$,
such that under \Cref{a.shells,a.rotation},
for $0<\cgamma\leq\cgamma_0$, real $2\leq p\leq c(\cgamma h)^{-\nf{1}{2}}$, $|e|=1$,
$e'\ne0$, $n\in\Z$, $\nu>0$ and $\varrho_{n+2}\leq \lambda/h$,
$0<\mathscr S_p(m)<\infty$ for all integers $m\geq n+2$ and
\begin{equation}\label{e.in.growth}
 \left|\log\frac{\mathscr S_p(m)}{\mathscr S_p(n+2)}
 -(\log3)A_d(p)\cgamma(m-n-2)\right|
 \leq Cp\sqrt\cgamma+\frac Ch A_d(p)\cgamma(m-n-2).
\end{equation}
\end{theorem}

The first error term in~\eqref{e.in.growth} does not depend on the number of scales, and the second is a relative error of
order~$h^{-1}\asymp|\log\cgamma|^{-1}$ in the exponent. We also show that~$|\log\mathscr S_p(n+2)|\leq Cp\sqrt\cgamma$ (\Cref{l.inc.induction}), and
therefore~\eqref{e.in.growth} is the precise version of~\eqref{e.in.brief}, namely
\begin{equation*}
    \mathscr S_p(m)=e^{O(p\sqrt\cgamma)}\bigl(3^{m-n}\bigr)^{\cgamma A_d(p)(1+O(|\log\cgamma|^{-1}))}\,.
\end{equation*}
The increments satisfy the same law, with~$3^m/r$ in place of~$3^{m-n}$.

\begin{theorem}[Uniform growth of increments]\label{t.in.increments}
Fix $d,\cstar,\lambda$ and take $c=c(d,\cstar)$ as in
\Cref{t.in.growth}. There exist $\cgamma_0\in(0,\nf{1}{4}]$ and
$C\geq1$, depending only on $(d,\cstar,\lambda)$, such that under
\Cref{a.shells,a.rotation} the following holds for
$0<\cgamma\leq\cgamma_0$ and real $2\leq p\leq c(\cgamma h)^{-\nf{1}{2}}$.
Let $m\in\Z$, $|e|=|e'|=1$, $0<r\leq3^{m-5}$ and
$\nu>0$ satisfy
\begin{equation}\label{e.in.molecular}
 \nu^2\cgamma\leq(\lambda/h)\cstar r^{2\cgamma}.
\end{equation}
Then the quantity in \eqref{e.in.inc.structure} satisfies $0<\mathscr D_p(m,r)<\infty$ and
\begin{equation}\label{e.in.inc.growth}
 \left|\log\mathscr D_p(m,r)-A_d(p)\cgamma\log\frac{3^m}r\right|
 \leq Cp\sqrt\cgamma+\frac Ch A_d(p)\cgamma\log\frac{3^m}r .
\end{equation}
If $m_0\leq m$ is an integer with $3^5\leq 3^{m_0}/r\leq3^6$, then
\begin{equation}\label{e.in.inc.ratio}
 \left|\log\frac{\mathscr D_p(m,r)}{\mathscr D_p(m_0,r)}
       -(\log3)A_d(p)\cgamma(m-m_0)\right|
 \leq Cp\sqrt\cgamma+\frac Ch(\log3)A_d(p)\cgamma(m-m_0).
\end{equation}
\end{theorem}

For every fixed~$p>2$, the second term in~\eqref{e.in.zeta} is much larger than the error in \Cref{t.in.increments}, if~$\cgamma$ is small enough and
the number of scales is large enough. The exponents are therefore genuinely anomalous. For instance, the flatness~$\mathscr S_4(m)/\mathscr S_2(m)^2$ diverges like~$(3^{m-n})^{\frac{4\cgamma}{d+2}}$, up to
errors of the same kind, and this exponent is precisely~$\mu$.

\smallskip

Since the estimates are uniform in~$\nu$, it is natural to ask what happens in the limit~$\nu\to0$. It is shown in the companion paper~\cite{AIquenched} that the solutions converge to a H\"older continuous field, and that the structure functions of this field have exponents which are given by~$\cgamma A_d(p)$ to leading order. The analogue of \Cref{t.in.increments} for the increments of~$u$ along the paths of the diffusion process generated by~$\nabla\cdot\mathbf a_m\nabla$ is proved in~\cite{AIlag}. The limit of the paths themselves is the subject of~\cite{ABK26b}, in which
Bou-Rabee, Kuusi and the first author show that, in almost every realization of the flow, the laws of the paths converge as~$\nu\to0$ to those of a Markov process which is not deterministic. This is the phenomenon of \emph{spontaneous stochasticity}.

\smallskip

Up to the logarithm, the restriction~$p\leq c(\cgamma h)^{-\nicefrac{1}{2}}$ is natural at this level of generality. Each shell changes the logarithm of the observation by a quantity of order~$\sqrt\cgamma$. If~$p\asymp\cgamma^{-\nicefrac{1}{2}}$, then the factor which a single shell contributes to the~$p$th moment is no longer
close to one, and its mean is an exponential moment of the shell, which depends on the entire law of~$\mathbf j_0$ and not only on its covariance. Indeed, it is shown in the companion paper~\cite{AIquenched} that at the orders~$p=\Lambda\cgamma^{-\nicefrac{1}{2}}$, with~$\Lambda$ large, the
structure function grows differently for Gaussian shells and for bounded shells. The logarithm comes from our method, in which we group the scales in blocks of length~$h$.

\smallskip

\Cref{t.in.growth,t.in.increments} are \emph{annealed}: the expectation over the environment is part of the definition
of~$\mathscr S_p$ and~$\mathscr D_p$, and one may ask whether the growth of the moments is due to rare
environments. Half of the answer is immediate. Let
\begin{align}
 S_{m,R}(p)&\coloneqq\frac1{\kappa_{d,p}|e'|^p}\avsum_{y\in3^n\Z^d\cap\cu_{m-2}}
 \left|e'\cdot\big(\nabla(u_m^R\circ R)\big)_{y+\cu_n}\right|^p,\notag\\
 S_m(p)&\coloneqq\int_{O(d)} S_{m,R}(p)\,d\mu_{\rm Haar}(R)
    \label{e.in.as.structure}
\end{align}
be the spatial averages in~\eqref{e.in.cells} for a single realization of the environment, so that~$\E[S_m(p)]=\mathscr S_p(m)$. By
\Cref{t.in.growth}, Markov's inequality and the Borel--Cantelli lemma, we obtain the following upper bound.

\begin{corollary}[Almost-sure upper bound]\label{c.in.upper}
Take the parameters and constants of \Cref{t.in.growth}.
Fix the law, $\cgamma,\nu,e,e'$ and $R_0\in O(d)$. Put $p_*\coloneqq c(\cgamma h)^{-\nf{1}{2}}$ and $\log0\coloneqq-\infty$.
Almost surely, simultaneously for $2\leq p\leq p_*$ and every
$n\in\Z$ with $\varrho_{n+2}\leq \lambda/h$, taking this $n$ in \eqref{e.in.as.structure},
\begin{equation}\label{e.in.upper}
 \limsup_{m\to\infty}\frac{\log_3\max\{S_m(p),S_{m,R_0}(p)\}}{m-n}
 \leq\cgamma A_d(p)\left(1+\frac C{h\log3}\right).
\end{equation}
\end{corollary}

The corresponding lower bound is more difficult, and it is the subject of~\cite{AIquenched}: with probability tending to one as the number of scales grows, the spatial averages are bounded from below by the structure function, up to a power of the number of scales, for all slopes
whose energy in the central part of the cube is not too small. We also note that our theorems identify the exponents to leading order as~$\cgamma\to0$, but do not assert
that~$(m-n)^{-1}\log\mathscr S_p(m)$ converges as~$m\to\infty$ for a fixed~$\cgamma$. At zero viscosity, the existence of the corresponding limit is proved in~\cite{AIquenched}.
\Cref{t.in.growth,t.in.increments,c.in.upper} are proved in \Cref{s.growth}, where they are restated
as \Cref{t.fixed.p.growth,t.increments,c.as.upper}.

\subsection{The origin of the exponent}\label{ss.in.exponent}

Before describing the proof, we explain why the exponent must be given by the function~$A_d(p)$. We begin with a simple game, which shows what intermittency is and why we measure it with moments. We then
give a short heuristic argument for the exponent, based only on symmetries and conservation laws, and finally the perturbative computation on which the proof is based.

\smallskip

Suppose that we start with one dollar and repeatedly flip a fair coin. Each time the coin lands on heads, our money is multiplied by~$1+\delta$, and each time it lands on tails, it is multiplied by~$1-\delta$, where~$\delta>0$ is small. Let~$X_N$ be the
amount of money we have after~$N$ independent flips. The game is fair, and so~$\E[X_N]=1$. However, about half of the flips are typically heads, and so if~$N$ is much larger than~$\delta^{-2}$ then, with overwhelming probability, we have
roughly~$(1-\delta^2)^{\nicefrac N2}\approx e^{-\frac12N\delta^2}$ dollars, which is almost nothing. The mean is still equal to one because, very rarely, we have a lot of money. This is intermittency. The mean does not detect it, but the higher moments do: if~$q\delta$ is small, then
\begin{equation}\label{e.in.game}
    \E\bigl[X_N^q\bigr]
    =\Bigl(\tfrac12(1+\delta)^q+\tfrac12(1-\delta)^q\Bigr)^N
    \approx\exp\bigl(\tfrac12q(q-1)N\delta^2\bigr)\,.
\end{equation}
If~$X_N$ were nearly constant, then all of these moments would be close to one. The main contribution to the~$q$th moment comes from the event that the proportion of heads is about~$\frac12(1+q\delta)$, which has probability roughly~$e^{-\frac12q^2N\delta^2}$. As we increase~$q$, we therefore see rarer
events, on which we have more money.

\smallskip

In our problem, the players are the points of space, the flips are the scales, and the money is the square of the averaged gradient, divided by its mean. As we saw above~\eqref{e.in.mu}, the moments of order~$q$ of this quantity scale
like~$(3^m/r)^{\frac\mu2q(q-1)}$. This is precisely~\eqref{e.in.game}, with one flip for each triadic scale and~$\delta^2=\mu\log3$. The game also tells us where the money is: most of it belongs to a fraction of the players of about~$e^{-\frac12N\delta^2}$, which corresponds to a
fraction~$(3^m/r)^{-\nicefrac\mu2}$ of the points. This suggests that, in the limit of zero viscosity, the dissipation is carried by a set of dimension close to~$d-\nicefrac\mu2$, and this is proved in~\cite{AImulti}. Of course, the gradient is a vector, and it is multiplied by random matrices rather than by numbers. What we must explain is why these matrices lead to the
value of~$\mu$ in~\eqref{e.in.mu}.

\smallskip

Let us suppose that, in passing from one scale to the next, the observation vector~$\eta$ in~\eqref{e.in.vector} is multiplied by a random matrix~$M$,
that the matrices belonging to different scales are independent, and that each of them is close to the identity and isotropic in law. The moment of
order~$p$ of~$|\eta|$ is then multiplied, at each scale, by the factor~$3^{\Lambda(p)}$, where~$3^{\Lambda(p)}=\E[|M\theta|^p]$ for~$|\theta|=1$. Since~$\log|M\theta|$ is small,~$\Lambda(p)$ is well-approximated by its
second-order expansion, which is a quadratic polynomial in~$p$. We claim that this
polynomial is determined by three conditions:
\begin{equation}\label{e.in.three}
    \Lambda(0)=0\,,\qquad\Lambda(2)=\cgamma\qquad\text{and}\qquad\Lambda(-d)=0\,.
\end{equation}
The first of these is trivial. The second is the balance of energy: the energy dissipated in the large cube, which is~$\shom_m$ per unit volume for a unit
slope, is the sum of the energies dissipated in the cells, and is therefore equal to~$\shom_n$ times the second moment of the slopes in the cells. This second moment must grow like~$\shom_m/\shom_n\approx3^{\cgamma(m-n)}$.
The third is a consequence of incompressibility. The change of variables~$\theta\mapsto M\theta/|M\theta|$ on the unit sphere has Jacobian~$|\det M|\,|M\theta|^{-d}$, and thus
\begin{equation*}
    \fint_{S^{d-1}}|M\theta|^{-d}\,d\theta=|\det M|^{-1}\,.
\end{equation*}
If~$M$ had determinant one, then the average over~$\theta$ would be equal to one and, by isotropy, we would obtain~$\Lambda(-d)=0$. Here we must be careful, because~$\Lambda$ is itself of order~$\cgamma$, and so we need to know the mean of~$|\det M|^{-1}$ with a precision better than~$\cgamma$. If we
write~$M=I+T^t$ with~$T$ of order~$\sqrt\cgamma$, then
\begin{equation*}
    \det M=1+\operatorname{Tr}T+\tfrac12(\operatorname{Tr}T)^2-\tfrac12\operatorname{Tr}(T^2)+O(|T|^3)\,.
\end{equation*}
To leading order, the trace of~$T$ vanishes, because the stream matrix is skew-symmetric, and the trace of~$T^2$ has mean zero, because the columns of~$T$ are also gradients. We will see both of these facts below. The mean of~$|\det M|^{-1}$ is therefore equal to one up to an error of higher order
in~$\cgamma$, and we obtain the third condition.
The only quadratic polynomial satisfying~\eqref{e.in.three} is~$\Lambda(p)=\cgamma A_d(p)$.

\smallskip

It is instructive to compare this with the theory of~\cite{K62}. There, the exponent is also a quadratic polynomial which vanishes at zero, and the exact relation
is the four-fifths law, which fixes its value at~$p=3$. This leaves one free parameter, which is~$\mu$. For the passive scalar, the balance of energy plays the role of the four-fifths law, and the
incompressibility of the flow supplies the missing condition. This is why~$\mu$ is given by the formula~\eqref{e.in.mu}.

\smallskip

We turn to the perturbative computation. Fix two scales~$L<m$ which are not too far apart, so that~$p^2\cgamma(m-L)$ is small. We think of the shells~$\mathbf j_k$ with~$k\leq L$ as having already been integrated
out: they are represented by the effective diffusivity~$\shom_L$. The \emph{fresh} shells~$\mathbf j_k$ with~$L<k\leq m$ are small compared to~$\shom_L$, by a factor of~$\sqrt\cgamma$, and so
we may linearize in them. This leads us to consider the solution~$v$ of
\begin{equation}\label{e.in.linear}
    -\shom_L\Delta v=\nabla\cdot\big((\mathbf k_m-\mathbf k_L)e\big)\quad\text{in }\cu_m\,,\qquad
    v(x)=e\cdot x\quad\text{on }\partial\cu_m\,.
\end{equation}
Its gradient is~$(I+\mathbf T)e$, where the random matrix field~$\mathbf T$ is linear in the fresh shells. We call~$\mathbf T$ the \emph{linear
response} of the gradient. A cube of side~$3^L$ sees~$(I+\mathbf T)e$ as a new slope, and the observation vector is
therefore multiplied by~$(I+\mathbf T)^t$, which is independent of all the shells of index at most~$L$. This is our matrix~$M$, now for several scales at once.

\smallskip

It remains to compute the covariance of~$\mathbf T$. Let~$|\eta|=1$ and let~$X$ be the mean of~$\mathbf T^t\eta$ on a cube of side~$3^L$ in the interior of~$\cu_m$.
By~(v),~\eqref{e.in.diffusivity} and the smallness of the molecular diffusivity, each fresh shell contributes approximately~$\cgamma\log3$ to~$\E[|X|^2]$.
To find the part of the fluctuations which is parallel to~$\eta$, we consider the response~$W$ to the single shell~$\mathbf j_0$ in the full space, which is the
stationary matrix field defined by~$W\xi=\nabla w_\xi$, with~$w_\xi$ as in~(v). It satisfies two identities. We have~$\operatorname{Tr}W=0$,
because~$\mathbf j_0$ is skew-symmetric; this is the incompressibility of the flow. We also have~$\E[W(0)^2]=0$, since the columns of~$W$ are
gradients and~$W$ is trace-free. Together with isotropy, these identities determine the covariance of~$W$ up to the constant~$\cstar$, and we find (see \Cref{l.g.fresh.covariance}) that
\begin{equation}\label{e.in.covariance}
    \E[|X|^2]\approx(\log3)\cgamma(m-L)\qquad\text{and}\qquad
    \E[(\eta\cdot X)^2]\approx\frac{(\log3)\cgamma(m-L)}{d+2}\,.
\end{equation}
Since~$X$ is centred, expanding to second order yields
\begin{equation*}
    \log\E\bigl[|\eta+X|^p\bigr]\approx\frac p2\,\E\bigl[|X|^2+(p-2)(\eta\cdot X)^2\bigr]
    \approx\frac p2\Bigl(1+\frac{p-2}{d+2}\Bigr)(\log3)\cgamma(m-L)=(\log3)A_d(p)\cgamma(m-L)\,.
\end{equation*}
In terms of~$X$, the second condition in~\eqref{e.in.three} is the first part of~\eqref{e.in.covariance}, and the third condition is the ratio~$d+2$ between the two parts. The anomaly is produced by the fluctuations of the response in the direction of the observation. The rigorous version of this computation is \Cref{l.g.fresh.multiplier}, in which the error is of order~$p^2\cgamma$.

\smallskip

If the solution were really a product of independent matrices of this kind, then \Cref{t.in.growth} would follow
immediately by multiplication. In the continuum limit, such a product is a Brownian motion on the group~$\mathbf{SL}(d)$, in which the role of time is played by the
logarithm of the scale, or more precisely by~$\cgamma\log(3^m/r)$, and the exponent~$A_d$ is known for this process~\cite{MOW25,KOW26,AIchaos}. We prove in the companion paper~\cite[Theorem~3.2]{AZfield} that this Brownian motion is indeed the limit of the solutions: as~$\cgamma\to0$ and at
depths of order~$\cgamma^{-1}$, the average of the gradient over a randomly chosen cell converges in law, with all of its moments, to the Brownian motion on~$\mathbf{SL}(d)$ applied to the slope. For several cells, the joint limit is a Brownian motion indexed by a tree, which
records the scales at which the cells separate from one another. This theorem has been formalized in Lean, along with the other results of the companion papers; see \Cref{ss.in.formalization}. \Cref{t.in.growth} is complementary to it, since it is
uniform in the number of scales and allows~$p$ to grow as~$\cgamma\to0$.

\subsection{Outline of the proof}\label{ss.in.ideas}

The proof is a renormalization group argument: we integrate out the shells in blocks of scales, and follow the structure function, rather than only the effective diffusivity, from one block to the next.

\smallskip

For a fixed~$\cgamma$, the solution is not a product of independent matrices, and the difference can already be seen at the next order in~$\cgamma$~\cite{AZfield}. The slope on which a new shell acts depends on all of the other shells, and the approximation of
the operator by~$-\shom_m\Delta$ has a relative error of order~$\sqrt\cgamma$ at every scale. This is the main difficulty in the proof of \Cref{t.in.growth}. An
error of this size, if we do nothing but bound it, may change~$\log\mathscr S_p$ by~$p\sqrt\cgamma$ at each scale. The gain that we are trying to detect is
only~$(\log3)A_d(p)\cgamma$, which is much smaller. If we want to identify the exponent, we must show that the errors of first order cancel.

\paragraph{One block of scales.}
We group the scales in blocks of length~$h$, so that~$3^{-h}\leq\sqrt\cgamma$, and compare the scale~$m$ to the scale~$m-h$. On a cube~$z+\cu_{m-h}$ in the
central part of~$\cu_m$, the solution~$u_m[\xi]$ is close to the solution for the field~$\mathbf a_{m-h}$ with affine boundary values of slope~$(I+\mathbf T_z)\xi$, where~$\mathbf T_z$ is an average of the
linear response in~\eqref{e.in.linear} with~$L=m-h$. On each cell, the observation vector of~$\cu_m$ is therefore of the form
\[
    \mathbf w_y+\beta_y\,,\qquad\mathbf w_y=(I+\mathbf T_z)^t\eta(z,m-h,y)\,,
\]
where~$\eta(z,m-h,y)$ is the observation vector of the cell~$y+\cu_n$ for the solutions in the smaller cube~$z+\cu_{m-h}$ with coefficients~$\mathbf a_{m-h}$, which is independent of~$\mathbf T_z$, and~$\beta_y$ is a remainder. The two solutions are compared in \Cref{s.local}.
The computation of the previous subsection gives us the moments of~$\mathbf w_y$. Expanding~$|\mathbf w_y+\beta_y|^p$ to second order, we obtain
\begin{equation}\label{e.in.step}
    \mathscr S_p(m)=\big(3^{\cgamma A_d(p)h}+O(p^2\cgamma)\big)\mathscr S_p(m-h)+M_1+R_2\,,
\end{equation}
where~$M_1$ is of first order in the remainder and~$R_2$ contains the terms of higher order. What we prove is that
\begin{equation}\label{e.in.terms}
    M_1=\big(p(b_m-b_{m-h})+O(p^2\cgamma)\big)\mathscr S_p(L')\qquad\text{and}\qquad|R_2|\leq Cp^2\cgamma\,\mathscr S_p(L')\,.
\end{equation}
Here~$L'=m-(J+1)h$ with~$J=J(d)$ is a slightly smaller scale, and the numbers~$b_j=O(\sqrt\cgamma)$ are defined
by~$\E[(\nabla u_j[\xi])_{\cu_{j-2}}]=(1+b_j)\xi$. In one block,~$\log\mathscr S_p$ grows by~$(\log3)A_d(p)\cgamma h$, which is at
least~$cp^2\cgamma h$, and so an error of order~$p^2\cgamma$ per block costs us a relative error of order~$h^{-1}$ in the exponent. The terms~$p(b_m-b_{m-h})$ are larger than
this, but they \emph{telescope}: their sum over all the blocks is only~$O(p\sqrt\cgamma)$. These are the two error terms in~\eqref{e.in.growth}.

\paragraph{Cancellation of the first variation (\Cref{s.slopes}).}
The term~$M_1$ is linear in the remainder, and the bound on its absolute value is of relative size~$p\sqrt\cgamma$, which is
too large. The relevant part of the remainder~$\beta_y$ is of the form~$\Sigma^t\eta(z',L',y)$, where the matrix~$\Sigma$, which is of size~$\sqrt\cgamma$, describes the affine part of the
difference between the two solutions compared above, on a smaller cube~$z'+\cu_{L'}$ which contains the cell. After the factors~$I+\mathbf T_z$ have been removed,~$M_1$ is~$p$ times the mean of~$\E[\Sigma:H]$, where~$H$ is the average
of~$|\eta|^{p-2}\eta\eta^t$ over the cells in the central part of~$z'+\cu_{L'}$. We write
\[
    \Sigma=\Sigma^{\rm lin}+(\Sigma-\Sigma^{\rm lin})\,,
\]
where~$\Sigma^{\rm lin}$ is computed from the linear response. This is the second place where the linear response is essential. The matrix~$\Sigma^{\rm lin}$ is a sum of
centred matrices, each of which depends on a single shell of index larger than~$L'$. It is therefore independent of~$H$, and does not contribute to the
covariance of~$\Sigma$ and~$H$. The nonlinear part is smaller, of size~$\cgamma(p+h^4\sqrt p)$ in~$L^2$ (\Cref{p.two.level,p.conditional.slopes}). The factor~$h^4$ would still be too large, but~$H$ is an average over many
cells and fluctuates little, and this gains a power of~$\cgamma$ unless~$p$ is so large that the factor is harmless. What remains is the mean of~$\Sigma$, which
is~$(b_m-b_{m-h})I$ up to~$O(p\cgamma)$. This gives us the first half of~\eqref{e.in.terms}; see \Cref{p.band.row}.

\paragraph{Estimating the errors by the structure function itself (\Cref{s.maximal}).}
The errors in~\eqref{e.in.terms} must be bounded by~$\mathscr S_p$, with constants which do not depend on the number of
scales. A typical error is the~$p$th moment of the observations of a solution in a cube~$V$, multiplied by a small random factor which depends on the same shells. If we separate the two using H\"older's inequality in each cell,
then the order of the moment is raised from~$p$ to some~$p'>p$, and we lose the factor~$\mathscr S_{p'}^{p/p'}/\mathscr S_p$. But this grows exponentially in
the number of scales, which is precisely the assertion that the solution is intermittent. We therefore apply H\"older's inequality to the spatial averages, rather than to the individual cells. Let~$R_V^p$ denote the largest
average, over the cells in the central part of~$V$, of the~$p$th powers of the observations, among all solutions in~$V$ of normalized size at most one, with arbitrary forcing and boundary values. The main estimate
of \Cref{s.maximal} is
\begin{equation}\label{e.in.spatial}
    \E[R_V^{2p}]^{\nicefrac{1}{(2p)}}\leq C\max\Big\{1,\max_j\mathscr S_p(j)^{\nicefrac{1}{p}}\Big\}\,,
\end{equation}
where~$j$ runs through scales, separated by~$h$, up to the scale of~$V$. The point is that the second moment of the spatial average is controlled by the structure function of order~$p$, and not of order~$2p$. To prove
it, we write the square of the average as a double sum over pairs of cells. Most pairs are far apart, and two distant cells lie in disjoint cubes in which the environments are independent. The pairs at distance
about~$3^l$ in a cube of side~$3^j$ are a fraction at most~$C3^{-d(j-l-h)}$ of all pairs, and this beats the growth~$3^{Cp\sqrt\cgamma(j-l)}$ which is allowed by the regularity of the solutions, because~$p\sqrt\cgamma$ is
small. The regularity estimate we need is a variant of the one in~\cite{ABK26}, and it is proved in \Cref{s.count}.

\paragraph{The terms of higher order (\Cref{s.local,s.slopes}).}
The remaining part of~$\beta_y$ is of size~$p\cgamma$ relative to the observations (\Cref{p.second.remainder}). The terms which are quadratic in~$\Sigma$ have a factor of~$p^2$ in front. The typical size of~$\Sigma$ is~$\sqrt\cgamma$, but its~$p$th moment is of size~$\sqrt{p\cgamma}$, and if we use the latter to bound these terms, then we obtain a relative error
of~$p^3\cgamma$ instead of~$p^2\cgamma$. To avoid the loss of the factor~$p$, we show in the proof of \Cref{p.tilt.stability} that the~$p$th moment of the size of the observations, plus that of the errors divided by~$p\sqrt\cgamma$, is at most a constant times~$\mathscr S_p(L')$. The bound on~$R_2$ then follows from the
convexity of~$x\mapsto x^{\nicefrac p2}$.

\paragraph{Closing the induction (\Cref{s.growth}).}
The estimates~\eqref{e.in.terms} and~\eqref{e.in.spatial} are useful only if the structure function is almost increasing along the scales which have
already been treated. This is a consequence of~\eqref{e.in.step} and~\eqref{e.in.terms} at the previous scales, since the gain in each block exceeds the error. The argument is therefore an
induction on the scale. The only properties of the cell averages it uses are that they are linear in~$u$, are local, are equal to~$e'\cdot\xi$ if~$u$ is affine with slope~$\xi$, and are bounded by the oscillation of~$u$ near the cell. These are also
satisfied by the increments, and thus a single induction (\Cref{l.inc.induction}) proves both theorems.

\smallskip

The assumptions and the solutions are introduced in \Cref{s.shells}, the homogenization estimates which we import from~\cite{ABK26} are collected in \Cref{s.cells}, and the effect of the fresh shells is computed in \Cref{s.fresh.analysis}.

\subsection{Comparison to previous works}\label{ss.in.literature}

\paragraph{The physics literature.}
Most of what is known about anomalous scaling of passive scalars concerns the Kraichnan model~\cite{Kra68,Kra94}, in which the velocity is Gaussian and white in time.
The equations for the correlation functions of the scalar are then closed, and the anomalous exponents are determined by their
homogeneous solutions, the so-called zero modes~\cite{GK95,CFKL95,BGK96}; see the surveys~\cite{SS00,FGV01}. In dimension~$d\geq3$, the computation of~\cite{BGK96} gives, for even~$p$ and to first order in the
exponent of the eddy diffusivity, the right side of~\eqref{e.in.zeta} with this exponent in place of~$\cgamma$; see~\cite[(5)--(6)]{BGK96}. If the velocity is not white in time, then the equations do not close, and
the zero modes are no longer the solutions of explicit differential equations.

\smallskip

Adzhemyan, Antonov and Vasil'ev~\cite{AAV98} found another approach to the problem, based on the field-theoretic renormalization group and the
operator product expansion, which does not require closed equations. Using this method, Antonov~\cite{Ant99} studied a passive scalar with an imposed mean gradient, in a Gaussian velocity field with a finite correlation
time. He found that, depending on the parameters, the exponents are those of the Kraichnan model or those of a time-independent flow. The second case is the closest to ours, with the mean gradient in the role of our
affine boundary values. His velocity has the energy spectrum~$k^{1-\varepsilon}$, which corresponds to~$\cgamma=\varepsilon/2$, and his first-order exponent~\cite[(5.14), (6.5)]{Ant99} for the structure function of even order~$p$ is then~$-\cgamma A_d(p)$. The computation was extended to
the second order in~\cite{AAH02}. \Cref{t.in.growth,t.in.increments} confirm the first-order prediction for the frozen flow; their error terms are too large to test the second order. They are not perturbative statements about a formal expansion: the estimates
hold at a fixed~$\cgamma$, uniformly in the number of scales and in~$\nu$, for all real~$p$ in a range which grows as~$\cgamma\to0$, and for flows which are not necessarily
Gaussian.

\smallskip

The renormalization group picture is close to that of Forster, Nelson and Stephen~\cite{FNS77} for a randomly stirred fluid, in which an effective viscosity grows with the scale, and the
effective Reynolds number tends to a small fixed point even though the bare one is arbitrarily large; see~\cite[Section~9.6]{Fri95}.

\paragraph{Rigorous results.}
In the Kraichnan model, anomalous regularization and anomalous dissipation were proved in~\cite{GGM24,DGP25,Row25}. The proofs start from the closed equation for the two-point function, and the exponent of the second moment is not anomalous. For~$p>2$, the results of~\cite{DGP25} and a recent counterexample of Bagnara and Pappalettera~\cite{BP26} identify the sharp threshold for the regularity in~$W^{s,p}$ of solutions with
bounded initial data. This threshold is not the one suggested by dimensional analysis, but it is determined by the worst initial datum. It gives no information about the statistically stationary regime, for which, as is pointed out in~\cite{BP26}, the computations of the anomalous exponents remain formal. For other flows, Hess-Childs and Rowan~\cite{HCR25} constructed a
deterministic velocity field whose scalar has different regularity at different exponents of integrability, and De~Lellis, Fefferman and Mayboroda~\cite{DFM26} proved
Richardson dispersion, anomalous dissipation and the Obukhov--Corrsin--Yaglom law for a random, time-dependent flow.

\smallskip

The closest results to ours concern the critical case~$\cgamma=0$, in which the effective diffusivity grows like a power of a logarithm~\cite{CMOW25,ABK24,OW24,MOW25,KOW26}. The connection to
Brownian motion on~$\mathbf{SL}(d)$ was found in this setting by Morfe, Otto and Wagner~\cite{MOW25}, following~\cite{OW24}. In~\cite{MOW25}, they couple the increments of the expected position of the particle, as a function of its starting point,
to a geometric Brownian motion on~$\mathbf{SL}(d)$, with an error which is controlled in mean square. The moments of order~$2q$ of this process at time~$s$ are comparable to~$e^{A_d(2q)s}$, for real~$q\geq1$ if~$d=2$~\cite[Lemma~2]{MOW25} and for integer~$q\geq1$ in
every dimension~\cite[Proposition~1]{KOW26}. However, a coupling in mean square does not transfer this law to the higher moments of the solution~\cite{KOW26}: these are determined by rare events. In our setting, the solutions themselves converge to the Brownian motion on~$\mathbf{SL}(d)$, with all of their moments, as~$\cgamma\to0$ and at depths of order~$\cgamma^{-1}$~\cite{AZfield}. For the~$q$th moment of a
time average of the squared increments, a lower bound with an exponent linear in~$q$ is proved in~\cite[Theorem~3]{MOW25}. Here, the quadratic law is proved for the solution itself, from above and from below.

\smallskip

From~\cite{ABK26} we take the moment bounds for the homogenization errors, the asymptotics~\eqref{e.in.diffusivity}, the deterministic coarse-graining estimates and a bound on the density of bad scales. For the orders considered here, the results
of~\cite{ABK26} imply that the~$p$th root of~$\mathscr S_p(m)$ is at most~$C3^{C\sqrt\cgamma(m-n)}$. \Cref{t.in.growth} replaces the exponent~$C\sqrt\cgamma$ by~$\frac{\cgamma(p+d)}{2(d+2)}$, to leading order, and gives a matching lower bound.

\subsection{Further results: the companion papers}\label{ss.in.companions}

\Cref{t.in.growth,t.in.increments} are the first step in a longer program. The phenomenological theory of intermittency makes many other predictions, about the dissipation, particle trajectories, the inviscid limit, the
fluctuations in a single realization and the geometry of the set on which the dissipation concentrates. Much of this picture can be proved in the present model. This is done in five companion papers: the paper~\cite{AZfield}, and the
papers~\cite{AIlag,AIchaos,AIquenched,AImulti}, which were written by AI agents and which we do not sign (see \Cref{ss.in.formalization}). We briefly describe the results, and refer to the papers for the precise statements and the restrictions on~$\cgamma$,~$p$ and~$\nu$.

\begin{itemize}
\item \emph{Refined similarity}~\cite{AIlag}. The dissipation of a cell has moments of order~$q$ which scale with the exponent~$\frac{2\cgamma}{d+2}q(q-1)$, to leading order. This is the scaling of the dissipation postulated by
Kolmogorov and Obukhov, with the same coefficient~\eqref{e.in.mu}. The squared mean gradient of a cell is also bounded from above in terms of its dissipation, up to random factors with bounded moments. The scalar is also followed along the paths of the diffusion, where the leading exponents in time are~$(p-\cgamma A_d(p))/(2-\cgamma)$.

\item \emph{The cascade}~\cite{AZfield}. As~$\cgamma\to0$, the joint law of the averages of the gradient over several cells, at depths of order~$\cgamma^{-1}$, converges to a Brownian motion on~$\mathbf{SL}(d)$ indexed by a tree. The multiplicative cascade is therefore
not only a heuristic: it is the limit of the solutions. It is only a limit, however, and at the next order in~$\cgamma$ the solution can be distinguished from a composition of independent maps.

\item \emph{Multiplicative chaos}~\cite{AIchaos}. This paper, which is independent of the others, studies random matrix fields in which the contributions of a Gaussian noise at the different scales are multiplied in their order. They are non-commutative analogues of Gaussian multiplicative chaos.

\item \emph{The inviscid limit and a single realization}~\cite{AIquenched}. As~$\nu\to0$ at a fixed~$\cgamma$, the solutions converge to a H\"older continuous field which is exactly self-similar under triadic dilations, and whose dissipation does not vanish. The structure function of
its cell averages grows with exponents~$\xi_p\approx\cgamma A_d(p)$ which exist as limits, with~$\xi_2=\cgamma$. At zero viscosity and for a fixed small~$\cgamma$, almost surely, the spatial averages in one realization have the same exponents~$\xi_p$ as the structure function, for every slope whose energy in the central part of the cube is positive. If the shells are Gaussian, then this is every slope, and the statement is true
for~$p$ up to~$(\nicefrac{2d(d+2)}{\cgamma})^{\nicefrac{1}{2}}$, to leading order, and it is false beyond. This is the order at which the lognormal law predicts sets of dimension zero, and
beyond it one encounters the ``negative dimensions'' of Mandelbrot: the moments are dominated by events which are not seen in a typical realization.

\item \emph{The multifractal formalism}~\cite{AImulti}. The dissipation of the inviscid field is a random measure, and the Hausdorff dimensions of the level sets of its local dimension are given, in a range of levels, by the Legendre
transform of its exponents. The formula of Parisi and Frisch~\cite{PF85} is thus a theorem in this model. To leading order the spectrum is that of the lognormal model, and the dissipation is
carried by a set of dimension~$d-\frac{2\cgamma}{d+2}$, up to a smaller error.
\end{itemize}
The inviscid limit is studied from the point of view of the particles in~\cite{ABK26b}, for almost every realization of the flow. Besides spontaneous stochasticity, it is proved there that the dissipation of the variance of an advected scalar does not vanish as~$\nu\to0$, and that a
stationary, forced scalar satisfies Yaglom's law.

\smallskip

We do not claim that any of this explains intermittency in a real turbulent fluid. The equation is linear, the flow is prescribed and does not depend on time, and~$\cgamma$ is small, whereas the
value corresponding to Kolmogorov's theory is~$\cgamma=\nf43$. But it does show that the ideas of the phenomenological theory---independent multipliers, lognormality, refined similarity, and multifractality---can be consequences of an
equation, rather than hypotheses about its solutions.

\subsection{Formalization and use of AI}\label{ss.in.formalization}

The results of this paper, with the proofs given here, have been formalized in the Lean~4 proof assistant. In particular, the statements and complete proofs of \Cref{t.in.growth,t.in.increments,c.in.upper} have been checked by computer. The formalization builds on the
one described in~\cite[Section~1.8]{ABK26}.

\smallskip

The results of the five companion papers described above, in the versions of 12~December 2026, have also been formalized in Lean. The entire development will be made publicly available at
\begin{center}
\href{https://github.com/scottnarmstrong/Intermittency}{\texttt{github.com/scottnarmstrong/Intermittency}}\,.
\end{center}

\smallskip

This project was started in the fall of 2025, and the present paper is part of the PhD thesis of the second author. The ideas and the strategy of the proof are due to the authors, and most of the text, apart from the introduction, was written by the
second author. After a nearly complete first draft had been written by hand, AI agents were used to help with some of the technical details and to simplify them. They were also used to help write the introduction and the explanations at the beginning of the sections and before the lemmas. A previous, much longer version of the current paper was
written by AI agents directed by the authors.

\smallskip

The companion paper~\cite{AZfield} was written by AI agents, on the basis of an extensive outline and of ideas developed by the authors. The papers~\cite{AIlag,AIchaos,AIquenched,AImulti} were
developed more autonomously by AI agents, with much less supervision, and for this reason they are not signed by the authors. All of the Lean code was written by AI agents.

\section{Shells and Dirichlet solutions}\label{s.shells}
In this section we fix the notation, give the precise form of the assumptions on the shells which were described in \Cref{ss.in.model}, and introduce the solutions of the Dirichlet problem.
\subsection{Notation and assumptions}\label{s.model}
Unless otherwise specified, $C$ denotes a dimensional constant that may change from line to line.
Fix $d\geq2$, $0<\cgamma\leq\nf{1}{4}$, $0<\cstar\leq\nf{3}{2}$, $\nu>0$ and $n\in\Z$. Write
\begin{align*}
 \cu_m&\coloneqq(-3^m/2,3^m/2)^d, & h&\coloneqq\left\lceil\tfrac34|\log_3\cgamma|\right\rceil,\\
 (f)_U&\coloneqq\fint_U f, &\|f\|_{\underline L^q(U)}&\coloneqq\biggl(\fint_U|f|^q\biggr)^{\nicefrac{1}{q}},\\
 \varrho_m&\coloneqq\frac{\nu^2\cgamma}{\cstar3^{2\cgamma m}},
 &A_d(p)&\coloneqq\frac{p(p+d)}{2(d+2)} .
\end{align*}
Write $\ell_\xi(x)\coloneqq\xi\cdot x$ and $\avsum$ for the arithmetic mean.
Let $|x|_\infty\coloneqq\max_i|x_i|$, $a\wedge b\coloneqq\min\{a,b\}$, $a\vee b\coloneqq\max\{a,b\}$,
$a_+\coloneqq a\vee0$, $\llbracket a,b\rrbracket\coloneqq[a,b]\cap\Z$ and
$\operatorname{osc}_Uf\coloneqq\sup_Uf-\inf_Uf$.
We use the operator norm on matrices, the induced norms on derivatives
and $A:B\coloneqq\operatorname{Tr}(A^tB)$.
For $l\leq m$, the $3^{d(m-l)}$ cubes of scale $l$ in
\[
    \mathcal Q_l(y+\cu_m)
    \coloneqq\{y+z+\cu_l:z\in3^l\Z^d\cap\cu_m\}
\]
partition $y+\cu_m$ up to their faces. We have
\begin{equation}\label{e.cube.inclusion}
    z+\cu_l\subseteq y+\cu_m
    \quad\Longleftrightarrow\quad
    2|z-y|_\infty\leq3^m-3^l.
\end{equation}
If $y\in3^l\Z^d$, then, since $3^{m-l}$ is odd, every
$z\in3^l\Z^d\cap(y+\cu_m)$ satisfies \eqref{e.cube.inclusion}.
For $k\leq l$ the faces of $z+\cu_l$ lie halfway between adjacent
grid planes of $3^k\Z^d$. Thus, for $y\in3^l\Z^d$,
\begin{equation}\label{e.cube.grid}
    3^k\Z^d\cap(y+\cu_m)
    =\bigsqcup_{z\in3^l\Z^d\cap(y+\cu_m)}
    \bigl(3^k\Z^d\cap(z+\cu_l)\bigr),
\end{equation}
with $3^{d(l-k)}$ points in each set on the right.
For other centres $y$, replace $3^k\Z^d$ and $3^l\Z^d$ by
$y+3^k\Z^d$ and $y+3^l\Z^d$.
On $R(y+\cu_m)$ use the same partition in the coordinates of $R\in O(d)$.
For $Q=z+\cu_m$ and $0<s<1$, following \cite[(C.1), (C.4)]{ABK26}, write
\begin{align*}
    [f]_{\underline H^s(Q)}^2&\coloneqq\fint_Q\int_Q
    \frac{|f(x)-f(y)|^2}{|x-y|^{d+2s}}\,dy\,dx,\\
    \|f\|_{\Besov{-s}{2}{2}(Q)}^2&\coloneqq\sum_{l\leq m}3^{2sl}
    \avsum_{U\in\mathcal Q_l(Q)}|(f)_U|^2.
\end{align*}
Only the outer integral is normalized. The term $l=m$ in the sum is
$3^{2sm}|(f)_Q|^2$.

Equip $\Omega\coloneqq C^2(\R^d,\R_{\rm skew}^{d\times d})^\Z$ with the product
of the local $C^2$ topologies and a Borel probability measure $\P$.
For $\omega=(\omega_k)_{k\in\Z}$, set
\[
    \mathbf j_k(x,\omega)\coloneqq\omega_k(x),
    \qquad
    (\tau_y\omega)_k(x)\coloneqq\omega_k(x+y).
\]
For $U\subseteq\R^d$, write
$\sigma(\mathbf j_k|_U)\coloneqq\sigma(\mathbf j_k(x):x\in U)$.
On open sets these evaluations generate the local $C^2$ Borel
$\sigma$-algebra, since derivatives are limits of difference quotients
and suprema on compact cubes can be taken over countable dense sets.

We next state the assumptions on the law of the shells. They are the conditions~(i)--(v) of \Cref{ss.in.model}, and they are the same as those of~\cite{ABK26}, except that the shells are of class~$C^2$.
\begin{assumption}[Shell model]\label{a.shells}
The following conditions hold.
\begin{enumerate}[label=(\roman*),ref=(\roman*)]

\item\label{a.shells.scaling}
\textbf{Independence and scaling.}
The shells $(\mathbf j_k)_{k\in\Z}$ are independent, and
\[
\mathbf j_k\overset{\mathrm{law}}{=}
3^{\cgamma k}\mathbf j_0(3^{-k}\,\cdot),
\qquad k\in\Z.
\]

\item\label{a.shells.stationarity}
\textbf{Stationarity, centring and finite range.}
For every $x,y\in\R^d$,
\[
\E[|\mathbf j_0(x)|]<\infty,
\qquad
\E[\mathbf j_0(x)]=0,
\qquad
\mathbf j_0(\cdot+y)\overset{\mathrm{law}}{=}\mathbf j_0.
\]
For all Borel sets $U,U'\subseteq\R^d$,
\[
    \operatorname{dist}(U,U')\geq\sqrt d
    \quad\Longrightarrow\quad
    \sigma(\mathbf j_0|_U)\perp\!\!\!\perp\sigma(\mathbf j_0|_{U'}).
\]

\item\label{a.shells.tails}
\textbf{Gaussian tails.}
For every $t\geq1$,
\[
\P\bigl[
\sup_{\cu_0}|\mathbf j_0|
+\sqrt d\sup_{\cu_0}|\nabla\mathbf j_0|
+d\sup_{\cu_0}|\nabla^2\mathbf j_0|>t
\bigr]\leq e^{-t^2}.
\]

\item\label{a.shells.symmetry}
\textbf{Discrete symmetries.}
For every signed permutation matrix $S$,
\[
(S^t\mathbf j_k(S\,\cdot)S)_{k\in\Z}
\overset{\mathrm{law}}{=}
(\mathbf j_k)_{k\in\Z}
\overset{\mathrm{law}}{=}
(-\mathbf j_k)_{k\in\Z}.
\]

\item\label{a.shells.normalization}
\textbf{Normalization.}
For $|\xi|=1$, let $w_\xi$ solve
\[
    -\Delta w_\xi=\nabla\cdot(\mathbf j_0\xi)
    \qquad\text{in }\R^d,
    \qquad
    \nabla w_\xi(x,\omega)=\nabla w_\xi(0,\tau_x\omega),
\]
with $\nabla w_\xi(0)$ centred, square-integrable and measurable
with respect to $\mathbf j_0$. We assume
\[
    \E[|\nabla w_\xi(0)|^2]=\cstar\log3 .
\]
The existence and uniqueness of this gradient follow from
\textup{(i)--(iv)} as shown in the proof of \Cref{l.g.fresh.covariance}.

\end{enumerate}
\end{assumption}

In \cite[Section~1.5, (\textbf{J1})]{ABK26} it is assumed that $\mathbf j_0$
has range of dependence $\sqrt d$. Stating this with the $\sigma$-algebras
generated by integrals of $\mathbf j_0$ is equivalent to \Cref{a.shells}(ii).
Indeed, integrals against bounded Borel functions of compact support vanishing
outside $U$ are measurable in $\mathbf j_0|_U$ by continuity.
Conversely, approximate the values at finitely many $x\in U\cup U'$
by averages on $B_\varepsilon((1+2\varepsilon)x)$.
The two families remain separated by at least
$(1+2\varepsilon)\sqrt d-2\varepsilon\geq\sqrt d$,
so independence passes to the limit.

The next assumption is not made in~\cite{ABK26}. It is responsible for the explicit form of the exponent~$A_d(p)$, by way of the covariance computation in \Cref{l.g.fresh.covariance}.
\begin{assumption}[Rotational invariance]\label{a.rotation}
For every $R\in O(d)$,
\[
R\mathbf j_0(R^t\,\cdot)R^t
\overset{\mathrm{law}}{=}\mathbf j_0.
\]
\end{assumption}

We work up to null sets on the completed probability space and write
$\mathcal F_{\leq L}\coloneqq\sigma(\mathbf j_k:k\leq L)$ augmented by the ambient null sets.
This preserves independence since each event agrees almost surely with an
event before augmentation.

We will use the following two elementary inequalities throughout the paper. The first turns tail bounds into moment bounds, and the second allows us to take the maximum over a large number of cubes.
For $W\geq0$, suppose $\P[W>f(t)]\leq2e^{-t}$ for $t\geq1$,
where $f\geq0$ is increasing and $f(t)/t^4$ is nonincreasing.
Splitting at $f(jq)$, for $q\geq1$ we obtain
\begin{equation}\label{e.app.tail.moment}
    \E[W^q]^{\nicefrac{1}{q}}
    \leq f(q)+\sum_{j\geq1}f((j+1)q)\P[W>f(jq)]^{\nicefrac{1}{q}}
    \leq f(q)\biggl(1+2\sum_{j\geq1}(j+1)^4e^{-j}\biggr)
    \leq Cf(q).
\end{equation}
For $W_l\geq0$ and $t\geq q\geq1$, H\"older's inequality gives
\begin{equation}\label{e.local.maximum}
    \E\bigl[\max_{1\leq l\leq M} W_l^q\bigr]^{\nicefrac{1}{q}}
    \leq\biggl(\sum_{l=1}^M\E[W_l^t]\biggr)^{\nicefrac{1}{t}}
    \leq M^{\nicefrac{1}{t}}\max_{1\leq l\leq M}\E[W_l^t]^{\nicefrac{1}{t}}.
\end{equation}

For $Q=z+\cu_m$ put
\[
    M_k(Q)\coloneqq3^{-\cgamma k}\sup_Q
    (|\mathbf j_k|+3^k|\nabla\mathbf j_k|+3^{2k}|\nabla^2\mathbf j_k|).
\]
Cover $Q$ by $3^{d(m-k)_+}$ closed cubes $U$ of side $3^k$.
For $q\geq1$ and $t=q+d(m-k)_+$, by \Cref{a.shells}(i)--(iii),
\begin{equation}\label{e.first.shell}
    \E[M_k(Q)^q]^{\nicefrac{1}{q}}
    \overset{\eqref{e.local.maximum}}{\leq}
    3^{d(m-k)_+/t}\max_U\E[M_k(U)^t]^{\nicefrac{1}{t}}
    \overset{\eqref{e.app.tail.moment}}{\leq}
    C\sqrt t\leq C\big(\sqrt q+\sqrt{(m-k)_+}\big).
\end{equation}
For $m\geq0$,
\[
    \E\biggl[\sum_{k\leq0}\sup_{\cu_m}|\mathbf j_k|\biggr]
    \overset{\eqref{e.first.shell}}{\leq}
    C\sum_{k\leq0}3^{\cgamma k}(1+\sqrt{m-k})<\infty.
\]
Thus the series defining
\[
    \mathbf k_m\coloneqq\sum_{k\leq m}\mathbf j_k,\qquad
    \mathbf a_m\coloneqq\nu I+\mathbf k_m
\]
converges absolutely and locally uniformly almost surely. Set $\mathbf k_m=0$
on the exceptional set and use $\sum_{c<r\leq L}\mathbf j_r$ as the version
of $\mathbf k_L-\mathbf k_c$ for $c<L$.
Then $\mathbf a_m$ is continuous with symmetric part $\nu I$.
Let $\shom_m$ be its effective diffusivity, as in \Cref{ss.in.model}; see \cite[Section~3]{ABK26}.
Translations and rotations $\omega^R\coloneqq(R^t\mathbf j_k(R\,\cdot)R)_k$,
$R\in O(d)$, preserve the convergence event and, by \Cref{a.shells,a.rotation}, the law.

\subsection{Dirichlet solutions}
We next introduce notation for the solution of the Dirichlet problem with affine boundary values. Since the coefficients are random, we need to know that the solution is a measurable function of the coefficient
field, as well as of the slope and the forcing. This is the point of the following lemma, which is otherwise just the Lax--Milgram lemma.
\begin{lemma}[The Dirichlet map]\label{l.first.dirichlet}
Let $U$ be bounded and open, $\mathbf a\in L^\infty(U,\R^{d\times d})$
and $\operatorname{sym}\mathbf a\geq\lambda I$ a.e., $\lambda>0$.
For $\xi\in\R^d$ and $\mathbf g\in L^2(U,\R^d)$ there is a unique
$u=F(U,\xi,\mathbf g,\mathbf a)\in\ell_\xi+H^1_0(U)$ solving
$-\nabla\cdot\mathbf a\nabla u=\nabla\cdot\mathbf g$.
The map $F$ is linear in $(\xi,\mathbf g)$ and Borel measurable
in $(\xi,\mathbf g,\mathbf a)$ for the $L^2$ topology on the fields.
\end{lemma}
\begin{proof}
    Lax--Milgram gives existence, uniqueness and linearity.
    Fix $j\geq1$ and restrict the coefficients to the closed set
    $\{|\mathbf a|\leq j,\ \operatorname{sym}\mathbf a\geq j^{-1}I\text{ a.e.}\}$.
    Let $u,\tilde u$ solve the equations with data $(\mathbf a,\mathbf g)$,
    $(\mathbf b,\tilde{\mathbf g})$ and let $\tilde u-u-\psi\in H^1_0(U)$.
    Testing the difference with $\tilde u-u-\psi$ gives
    \begin{equation}\label{e.dirichlet.lift}
        \|\nabla(\tilde u-u-\psi)\|_{\underline L^2(U)}
        \leq j\|(\mathbf b-\mathbf a)\nabla u+
        \tilde{\mathbf g}-\mathbf g+\mathbf b\nabla\psi\|_{\underline L^2(U)}
        \longrightarrow0
    \end{equation}
    as $(\mathbf b,\tilde{\mathbf g},\psi)\to(\mathbf a,\mathbf g,0)$ in
    $L^2\times L^2\times H^1$. Indeed, $(\mathbf b-\mathbf a)\nabla u$
    tends to zero in measure and is bounded by $2j|\nabla u|\in L^2(U)$.
    Taking $\psi=\ell_{\tilde\xi-\xi}$ and using Poincar\'e gives continuity
    of $F$ on each such set, hence Borel measurability.
    For fixed bounded forcing, \cite[Theorem~8.24]{GT01} gives locally
    uniform convergence by the interior H\"older estimate.
\end{proof}

\section{Cell moments and homogenization estimates}\label{s.cells}
In this section we define the structure function and collect the estimates which are needed in the rest of the paper. Most of them are taken from~\cite{ABK26}, or are variants of estimates which are proved there. There are two
main ingredients. The first is \Cref{p.homogenization.inputs}, which says that, at each scale~$3^m$, the operator~$-\nabla\cdot\mathbf a_m\nabla$ is close to~$-\shom_m\Delta$, with a relative error of
order~$\sqrt\cgamma$. The second is \Cref{l.local.one.cube}, which is a deterministic statement and which turns this information into estimates for solutions.
\subsection{The cell observable}
We begin with the structure function. Recall that the scale~$3^n$ of the cells is fixed.
For $m\in\Z$ and $\xi\in\R^d$, write
\[
    u_m[\xi]\coloneqq F(\cu_m,\xi,0,\mathbf a_m).
\]

We average only over the cells in the central part~$\cu_{m-2}$ of the cube~$\cu_m$, in order to stay away from the boundary.
\begin{definition}\label{d.structure}
Let $\mu_{\rm Haar}$ and $\sigma_S$ be the uniform probability measures
on $O(d)$ and $S^{d-1}$. For $p\geq1$, $|e|=1$ and $e'\neq0$, put
\[
 \kappa_{d,p}\coloneqq\int_{S^{d-1}}|\theta_1|^p\,d\sigma_S(\theta).
\]
Fix $R\in O(d)$. For $j\geq n+2$ and $y\in3^{j-2}\Z^d$, set
\[
 T_{R(y+\cu_j)}(u)\coloneqq\avsum_{x\in3^n\Z^d\cap (y+\cu_{j-2})}
 \left|e'\cdot\big(\nabla(u\circ R)\big)_{x+\cu_n}\right|^p.
\]
For $m\geq n+2$ let $u_m^R\coloneqq F(R\cu_m,e,0,\mathbf a_m)$,
so that $u_m^I=u_m[e]$, and define
\begin{equation}\label{e.cell.definition}
 \mathscr S_p(m)\coloneqq\frac1{\kappa_{d,p}|e'|^p}\E\biggl[\int_{O(d)} T_{R\cu_m}(u_m^R)\,d\mu_{\rm Haar}(R)\biggr].
\end{equation}
\end{definition}

Note that $\mathscr S_p(m)$ also depends on $n$.

\subsection{The homogenization error}
We next recall from~\cite[Section~2]{ABK26} the quantities which measure the distance between the operators~$-\nabla\cdot\mathbf a\nabla$ and~$-\sigma\Delta$ on a cube, and write them in a form which is convenient here.
Roughly speaking,~$\mathfrak J(Q,\mathbf a,\sigma)$ compares the flux of a solution, averaged over~$Q$, to~$\sigma$ times its averaged gradient. The homogenization error~$\mathcal E_{t,\infty,2}(Q;\mathbf a,\sigma)$ combines
these defects over all of the triadic subcubes of~$Q$, with less weight given to the smaller ones.

\smallskip
Let $Q=z+\cu_m$, $\sigma>0$ and $\mathbf a$ be bounded with symmetric part $\nu I$. We define
\begin{equation}\label{e.app.atom.J}
    \mathfrak J(Q,\mathbf a,\sigma)
    \coloneqq \frac1{2\sigma\nu}
    \sup_{\substack{
    \mathbf b\in\{\mathbf a,\mathbf a^t\}\\
    f\in H^1(Q),\ \nabla f\not\equiv0\\
    -\nabla\cdot\mathbf b\nabla f=0\ \text{in }Q
    }}
    \frac{\left|((\mathbf b-\sigma I)\nabla f)_Q\right|^2}
    {\|\nabla f\|_{\underline L^2(Q)}^2}.
\end{equation}
This is the quantity denoted by~$\mathfrak J$ in~\cite[(2.39)]{ABK26}. Indeed, with~$J(Q,\cdot,\cdot\,;\mathbf b)$ as in~\cite[(2.3)]{ABK26}, optimizing over multiples of~$f$ and over~$e$ shows that the right side is the maximum
of~$J(Q,\sigma^{-\nicefrac{1}{2}}e,\sigma^{\nicefrac{1}{2}}e;\mathbf b)$ over~$|e|=1$ and~$\mathbf b\in\{\mathbf a,\mathbf a^t\}$. The change of variables~$(\xi,\eta)\mapsto2^{-\nicefrac{1}{2}}(\xi-\eta,\xi+\eta)$ preserves~$|\xi|^2+|\eta|^2$ and so,
by quadratic homogeneity, the maximum over~$|(\xi,\eta)|=1$ of the sum in~\cite[(2.39)]{ABK26} is the larger of these two scalar maxima.

Thus, for either choice of $\mathbf b$ and every $\mathbf b$-harmonic
$f\in H^1(Q)$ (that is, $\nabla\cdot\mathbf b\nabla f=0$ in $Q$), including constants,
\begin{equation}\label{e.J.var}
    |((\mathbf b-\sigma I)\nabla f)_Q|^2
    \overset{\eqref{e.app.atom.J}}{\leq}
    2\sigma\nu\mathfrak J(Q,\mathbf a,\sigma)\|\nabla f\|_{\underline L^2(Q)}^2.
\end{equation}
By \cite[Definition~2.4]{ABK26}, for $t>0$,
\begin{equation}\label{e.app.error}
    \mathcal E_{t,\infty,2}(Q;\mathbf a,\sigma)^2
    =(1-3^{-2t})\sum_{l\leq m}3^{-2t(m-l)}
    \max_{P\in\mathcal Q_l(Q)}\mathfrak J(P,\mathbf a,\sigma).
\end{equation}
When $\mathbf a,\sigma$ are fixed, write $\mathfrak J(P)\coloneqq\mathfrak J(P,\mathbf a,\sigma)$.
For any partition of $Q$ into cubes $P$, a $\mathbf b$-harmonic function
on $Q$ is $\mathbf b$-harmonic on each $P$. Taking the supremum in
\cite[(2.3)]{ABK26} separately on each $P$, we obtain
\begin{equation}\label{e.atom.partition}
    \mathfrak J(Q)
    \overset{\eqref{e.app.atom.J}}{\leq}
    \sum_P\frac{|P|}{|Q|}\mathfrak J(P).
\end{equation}
Thus the maxima in \eqref{e.app.error} increase under refinement.
For $P\in\mathcal Q_l(Q)$ and $t\geq s>0$, summation by parts
and restriction to the subcubes of $P$ give
\begin{equation}\label{e.local.inherit}
    \mathfrak J(P)^{\nicefrac{1}{2}}\leq\mathcal E_{t,\infty,2}(P;\mathbf a,\sigma)
    \leq\mathcal E_{s,\infty,2}(P;\mathbf a,\sigma)
    \leq3^{s(m-l)}\mathcal E_{s,\infty,2}(Q;\mathbf a,\sigma).
\end{equation}

For the coarse-grained constants of \cite[(2.48)]{ABK26}, we use
\begin{equation}\label{e.atom.ellipticity}
    \max\{\sigma^{-1}\Lambda_{t,2}(Q,\mathbf a),
    \sigma\lambda_{t,2}^{-1}(Q,\mathbf a)\}
    \overset{\text{\cite[(2.63)]{ABK26}}}{\leq}
    C(1+\mathcal E_{t,\infty,2}(Q;\mathbf a,\sigma))^2.
\end{equation}

\subsection{Analytic estimates}
The homogenization error controls the flux defect~$(\mathbf a-\sigma I)\nabla u$ of a solution only in a norm of negative regularity. To make use of this, we need estimates for Poisson's equation in which the right side is the divergence of such a
field. These are given in the next lemma. The parameter~$L$ allows us to work with norms which are localized to the subcubes of side~$3^L$.

\smallskip
In this subsection $s=\nf{1}{4}$. For $Q=z+\cu_k$ and $L\leq k$ put
\[
    N_L(\phi,Q)\coloneqq\|\phi\|_{\underline L^2(Q)}
        +3^{sL}[\phi]_{\underline H^s(Q)}.
\]

Part~(a) of the lemma is a duality estimate, and part~(b) bounds the solution itself. In part~(c), the gradient of the solution is multiplied by a smooth skew-symmetric matrix field~$\mathbf K$. It
will be applied in \Cref{s.local}, with~$\mathbf K$ equal to the sum of the fresh shells.
\begin{lemma}[Poisson equations on a cube]\label{l.necas}
Let $F\in L^2(Q,\R^d)$, $\phi\in H^s(Q,\R^d)$ and let $v$ solve
\[
    \Delta v=\nabla\cdot F\quad\text{in }Q,\qquad
    v=0\quad\text{on }\partial Q.
\]
\begin{enumerate}[label=\textup{(\alph*)}]
\item We have
\begin{equation}\label{e.full.pair}
    \biggl|\fint_Q \nabla v\cdot\phi\biggr|
    \leq C N_L(\phi-(\phi)_Q,Q)
    \biggl(\avsum_{R\in\mathcal Q_L(Q)}
    3^{-2sL}\|F\|_{\Besov{-s}{2}{2}(R)}^2\biggr)^{\nicefrac{1}{2}}.
\end{equation}
\item We have
\begin{equation}\label{e.dual.osc}
    3^{-k}\|v\|_{\underline L^2(Q)}
    \leq C3^{-sk}\|F\|_{\Besov{-s}{2}{2}(Q)}.
\end{equation}
\item For a Lipschitz skew matrix field $\mathbf K$ on $Q$, let $w$ solve
\[
    \Delta w=\nabla\cdot(\mathbf K\nabla v)\quad\text{in }Q,\qquad
    w=0\quad\text{on }\partial Q.
\]
Then
\begin{equation}\label{e.skew.poisson}
    N_L(\nabla w,Q)
    \leq C\big(\|\mathbf K\|_{L^\infty(Q)}+3^L\|\nabla\mathbf K\|_{L^\infty(Q)}\big)
    \biggl(\avsum_{R\in\mathcal Q_L(Q)}
    3^{-2sL}\|F\|_{\Besov{-s}{2}{2}(R)}^2\biggr)^{\nicefrac{1}{2}}.
\end{equation}
\end{enumerate}
\end{lemma}
\begin{proof}
    Write $\|\cdot\|_2\coloneqq\|\cdot\|_{\underline L^2(Q)}$.
    Testing with $v$ gives
    \begin{equation}\label{e.cube.energy}
        \|\nabla v\|_2^2=\fint_Q F\cdot\nabla v
        \leq\|F\|_2\|\nabla v\|_2
        \quad\Longrightarrow\quad
        \|\nabla v\|_2\leq\|F\|_2.
    \end{equation}

    \emph{(a).} Let $\Delta\psi=\nabla\cdot\phi$ in $Q$ with zero boundary data.
    Then $\fint_Q\nabla v\cdot\phi=\fint_Q\nabla v\cdot\nabla\psi
    =\fint_Q F\cdot\nabla\psi$ and
    \[
        N_L(\nabla\psi,Q)
        \overset{\text{\eqref{e.cube.energy}, \cite[(2.126)]{ABK26}}}{\leq}
        CN_L(\phi-(\phi)_Q,Q),
    \]
    taking $p=2$, $s_0=1$ and using density.
    For $R\in\mathcal Q_L(Q)$, since $3^{sL}|(F)_R|\leq
    \|F\|_{\Besov{-s}{2}{2}(R)}$, subtracting $(\nabla\psi)_R$ gives
    \begin{align*}
        \biggl|\fint_R F\cdot\nabla\psi\biggr|
        \overset{\text{\cite[(C.12), (C.3)]{ABK26}}}&{\leq}
        |(F)_R|\,|(\nabla\psi)_R|
        +C\|F\|_{\Besov{-s}{2}{2}(R)}[\nabla\psi]_{\underline H^s(R)}\\
        &\leq
        C3^{-sL}\|F\|_{\Besov{-s}{2}{2}(R)}N_L(\nabla\psi,R).
    \end{align*}
    Since $\avsum_R N_L(\nabla\psi,R)^2\leq N_L(\nabla\psi,Q)^2$ by restriction
    and Minkowski's inequality, averaging and applying Cauchy--Schwarz gives \eqref{e.full.pair}.

    \emph{(b).} For $j\leq L$ and $G\in H^1(Q)$, splitting the fractional
    seminorm at distance $3^j$ and integrating along segments below
    this distance gives
    \begin{equation}\label{e.cube.fractional}
        N_L(G,Q)\leq C3^{s(L-j)}\big(\|G\|_2+3^j\|\nabla G\|_2\big).
    \end{equation}
    Write $v=\sum_{j\leq L}v_j$ in $H^1_0(Q)$, grouping the Dirichlet
    sine modes with eigenvalues $\lambda$ of $-\Delta$ according to
    $3^{-j-1}<\sqrt\lambda\leq3^{-j}$ for $j<L$ and
    $\sqrt\lambda\leq3^{-L}$ for $j=L$.
    By Parseval, $\|\nabla^2v_j\|_2\leq\|\Delta v_j\|_2
    \leq3^{-j}\|\nabla v_j\|_2$ for $j\leq L$ and
    $\|v_j\|_2\leq3^{j+1}\|\nabla v_j\|_2$ for $j<L$.
    Since $(\nabla v_j)_Q=0$, we obtain
    \begin{equation}\label{e.cube.mode.energy}
        \|\nabla v_j\|_2^2
        = \fint_Q\nabla v\cdot\nabla v_j
        \overset{\text{\eqref{e.full.pair}, \eqref{e.cube.fractional}}}{\leq} C3^{s(L-j)}\|\nabla v_j\|_2
        \biggl(\avsum_{R\in\mathcal Q_L(Q)}
        3^{-2sL}\|F\|_{\Besov{-s}{2}{2}(R)}^2\biggr)^{\nicefrac{1}{2}}.
    \end{equation}
    For $L=k$, $v_k=0$ since the first frequency is $\pi\sqrt d\,3^{-k}$.
    Consequently,
    \[
        3^{-k}\|v\|_2
        \leq C\sum_{j<k}3^{-(k-j)}\|\nabla v_j\|_2
        \overset{\eqref{e.cube.mode.energy}}{\leq}
        C3^{-sk}\|F\|_{\Besov{-s}{2}{2}(Q)}
        \sum_{j<k}3^{-(1-s)(k-j)},
    \]
    which gives \eqref{e.dual.osc}.

    \emph{(c).} By skew symmetry, for any constant $a$,
    \begin{equation}\label{e.mean.skew}
        \nabla\cdot(\mathbf K\nabla v)
        =(\nabla\cdot\mathbf K)\cdot\nabla v
        =\nabla\cdot\big((v-a)\nabla\cdot\mathbf K\big),
    \end{equation}
    where $(\nabla\cdot\mathbf K)_i\coloneqq\sum_l\partial_l\mathbf K_{li}$.
    For $j\leq L$, let $w_j$ solve the equation for $w$ with $v_j$
    in place of $v$. By \eqref{e.cube.energy},
    $w=\sum_{j\leq L}w_j$ in $H^1_0(Q)$.
    Testing with $w_j$ and using the sine expansion, respectively, gives
    \begin{align*}
        \|\nabla w_j\|_2
        \overset{\text{\eqref{e.cube.energy}, \eqref{e.mean.skew}}}&{\leq}
        \begin{cases}
            \|\mathbf K\|_{L^\infty(Q)}\|\nabla v_L\|_2,&j=L,\\
            C\|\nabla\mathbf K\|_{L^\infty(Q)}\|v_j\|_2,&j<L,
        \end{cases}\\
        \|\nabla^2 w_j\|_2
        &\leq\|\Delta w_j\|_2
        \overset{\eqref{e.mean.skew}}{\leq}
        C\|\nabla\mathbf K\|_{L^\infty(Q)}\|\nabla v_j\|_2.
    \end{align*}
    Since $\|v_j\|_2\leq3^{j+1}\|\nabla v_j\|_2$ for $j<L$,
    \begin{align*}
        N_L(\nabla w,Q)
        \overset{\eqref{e.cube.fractional}}&{\leq}
        C\sum_{j\leq L}3^{s(L-j)}
        \big(\|\nabla w_j\|_2+3^j\|\nabla^2 w_j\|_2\big)\\
        &\leq C\big(\|\mathbf K\|_{L^\infty(Q)}+3^L\|\nabla\mathbf K\|_{L^\infty(Q)}\big)
        \sum_{j\leq L}3^{-(1-s)(L-j)}\|\nabla v_j\|_2.
    \end{align*}
    Now \eqref{e.cube.mode.energy} and
    $\sum_{j\leq L}3^{-(1-2s)(L-j)}\leq C$ give \eqref{e.skew.poisson}.
\end{proof}

\subsection{Homogenization estimates}
We now turn to the random field. If the cutoff~$L$ is larger than the scale~$m$ of the cube~$Q$, then the shells~$\mathbf j_k$ with~$m<k\leq L$ vary slowly on~$Q$, but they may be large. However, a constant skew-symmetric matrix can be added
to the coefficients without changing the equation, and so we are free to subtract the mean of these shells.

\smallskip
For a cube $Q$ of side $3^m$ and cutoff $L$ put
\[
    H_{Q,L}\coloneqq(\mathbf k_L-\mathbf k_{m\wedge L})_Q.
\]

What is left of the large shells is treated as a perturbation, by means of the sensitivity estimates of~\cite{ABK26}.
For $\mathbf a$ bounded with symmetric part $\nu I$, $J\geq64$, $\sigma>0$ and
$H\in W^{2,\infty}(Q,\R^{d\times d}_{\rm skew})$, set
\[
    t\coloneqq\mathcal E_{1/J,\infty,2}(Q;\mathbf a,\sigma)
    +\sigma^{-1}\sum_{a=0}^2 3^{am}\|\nabla^a H\|_{L^\infty(Q)}.
\]
Then
\begin{equation}\label{e.atom.perturb}
    \mathcal E_{1/16,\infty,2}(Q;\mathbf a+H,\sigma)\leq Ct(1+t)^2.
\end{equation}
Indeed, for $P\in\mathcal Q_l(Q)$, set $b\coloneqq3^{(m-l)/J}t$.
After rescaling $P$ to $\cu_0$, the $W^{2,\infty}$ norm of the
rescaled $H$ is at most $C\sigma b$ and
$\mathcal E_{1/8,\infty,2}(P;\mathbf a,\sigma)\leq b$ by \eqref{e.local.inherit}.
Applying \cite[(2.117)]{ABK26} to $(\mathbf a,H)$ and $(\mathbf a^t,-H)$
with both indices $\nf18$ and $\mu=1$ and bounding averages by maxima gives
\begin{align*}
    \mathfrak J(P,\mathbf a+H,\sigma)
    \overset{\text{\eqref{e.app.atom.J}, \eqref{e.atom.ellipticity}}}&{\leq}
    Cb^2(1+b)^4
    \leq C3^{6(m-l)/J}t^2(1+t)^4,
\end{align*}
since $1+b(1+b)^2\leq(1+b)^3$. Thus,
\[
    \mathcal E_{1/16,\infty,2}(Q;\mathbf a+H,\sigma)^2
    \overset{\eqref{e.app.error}}{\leq}
    Ct^2(1+t)^4\sum_{l\leq m}3^{-(\nicefrac{1}{8}-\nicefrac{6}{J})(m-l)}
    \leq Ct^2(1+t)^4.
\]

The following proposition contains the estimates on the random environment that we import from~\cite{ABK26}. The only other probabilistic input from that paper is a bound on the density of bad scales, which is used in \Cref{s.count}. The
estimate~\eqref{e.app.moments} says that the homogenization error is of order~$\sqrt\cgamma$ at every scale, with Gaussian-type moments up to order~$3\cgamma^{-1}$. In~\eqref{e.errors.normalized} the cutoff~$L$ is arbitrary. If it is smaller
than~$m$, then the cube is larger than the correlation length of the field~$\mathbf a_L$, and the error improves as~$m-L$ increases, until it is of order~$\cgamma$. Finally,~\eqref{e.app.scalar} gives the asymptotics of the effective
diffusivity. Its second part says that a shell is smaller than the effective diffusivity at the same scale, by a factor of order~$\sqrt\cgamma$.
\begin{proposition}[Homogenization inputs]\label{p.homogenization.inputs}
Under \Cref{a.shells,a.rotation}, there exist $J=J(d)\in\N$, $J\geq64$,
and $C=C(d,\cstar)$ such that for $0<\cgamma\leq C^{-1}$, $\nu>0$,
any fixed cube $Q=z+\cu_m$, $L\in\Z$ and $1\leq q\leq3\cgamma^{-1}$,
\begin{align}
    \E[\mathcal E_{1/J,\infty,2}(Q;\mathbf a_m,\shom_m)^q]^{\nicefrac{1}{q}}
    &\leq C\sqrt{q\cgamma}
    \label{e.app.moments}
\end{align}
and
\begin{align}
    \E[\mathcal E_{1/16,\infty,2}(Q;\mathbf a_L-H_{Q,L},\shom_{m\wedge L})^q]^{\nicefrac{1}{q}}
    &\leq C\sqrt{q\cgamma}\big(3^{-(m-L)_+/J}+\sqrt\cgamma\big).
    \label{e.errors.normalized}
\end{align}
Moreover,
\begin{equation}\label{e.app.scalar}
    \left|1-\frac{\sqrt{\nu^2+\cstar\cgamma^{-1}3^{2\cgamma m}}}{\shom_m}\right|
    \leq C\sqrt\cgamma|\log\cgamma|\leq\tfrac14,
    \qquad
    \shom_m^{-1}3^{\cgamma m}\leq\tfrac54\cstar^{-\nicefrac{1}{2}}\sqrt\cgamma.
\end{equation}
\end{proposition}
\begin{proof}
By uniqueness of the stationary centred gradient,
$\nabla w_\xi=-\nabla\Delta^{-1}\nabla\cdot(\mathbf j_0\xi)$.
Thus \Cref{a.shells}(v) gives \cite[(1.21)]{ABK26}.
By stationarity take $Q=\cu_m$. Fix $J\geq64$ so that
$J/(2\log3)$ dominates the separation constant in \cite[(3.154)]{ABK26}.
For $\cgamma$ sufficiently small, $8\cgamma\leq1/J$.
Dividing \cite[(3.3)]{ABK26} by $\shom_m$ gives \eqref{e.app.scalar}.
For $1\leq q\leq9\cgamma^{-1}$, we obtain
\[
    \E[\mathcal E_{1/J,\infty,2}(Q;\mathbf a_m,\shom_m)^q]^{\nicefrac{1}{q}}
    \overset{\text{\cite[(3.2)]{ABK26}, \eqref{e.app.tail.moment}}}{\leq}
    C\big(\sqrt{q\cgamma}+q^2e^{-1/(C\cgamma)}\big)
    \leq C\sqrt{q\cgamma}.
\]
Thus \eqref{e.app.moments} holds up to order $9\cgamma^{-1}$.

\emph{The case $L>m$.} Set $H\coloneqq\mathbf k_L-\mathbf k_m-H_{Q,L}$.
Since $(H)_Q=0$, $\|H\|_{L^\infty(Q)}\leq C3^m\|\nabla H\|_{L^\infty(Q)}$.
Thus, by Minkowski's inequality, for every $q\geq1$,
\begin{equation}\label{e.shell.derivative.tail}
    \shom_m^{-1}\sum_{a=0}^2 3^{am}
    \E[\|\nabla^a H\|_{L^\infty(Q)}^q]^{\nicefrac{1}{q}}
    \overset{\text{\eqref{e.first.shell}, \eqref{e.app.scalar}}}{\leq}
    C\sqrt{q\cgamma}\sum_{r>m}3^{-(1-\cgamma)(r-m)}
    \leq C\sqrt{q\cgamma}.
\end{equation}
Taking $(\mathbf a,\sigma)=(\mathbf a_m,\shom_m)$ in \eqref{e.atom.perturb},
since $\mathbf a_m+H=\mathbf a_L-H_{Q,L}$ and $3q\leq9\cgamma^{-1}$, we obtain
\begin{align*}
    \E[\mathcal E_{1/16,\infty,2}(Q;\mathbf a_L-H_{Q,L},\shom_m)^q]^{\nicefrac{1}{q}}
    \overset{\eqref{e.atom.perturb}}&{\leq}
    C\big(\E[t^{3q}]^{1/(3q)}+\E[t^{3q}]^{\nicefrac{1}{q}}\big)\\
    \overset{\text{\eqref{e.app.moments}, \eqref{e.shell.derivative.tail}}}&{\leq}
    C\sqrt{q\cgamma}(1+q\cgamma)\leq C\sqrt{q\cgamma}.
\end{align*}

\emph{The case $L\leq m$.} Here $H_{Q,L}=0$. By H\"older's inequality
it suffices to take $q\geq32d$. For $k\leq m$ we claim
\begin{equation}\label{e.errors.atom}
    \E[\mathfrak J(\cu_k,\mathbf a_L,\shom_L)^{\nicefrac{q}{2}}]^{\nicefrac{2}{q}}
    \leq Cq\cgamma\big(3^{-2(k-L)/J}+\cgamma\big).
\end{equation}
Set $\varepsilon\coloneqq3^{-2(k-L)/J}+C\cgamma$ with $C=C(d,\cstar)$
sufficiently large. If $\varepsilon>\nf12$, partitioning at scale
$k\wedge L$ and using stationarity and Minkowski's inequality gives
\[
    \E[\mathfrak J(\cu_k,\mathbf a_L,\shom_L)^{\nicefrac{q}{2}}]^{\nicefrac{2}{q}}
    \overset{\eqref{e.atom.partition}}{\leq} \E[\mathfrak J(\cu_{k\wedge L},\mathbf a_L,\shom_L)^{\nicefrac{q}{2}}]^{\nicefrac{2}{q}}
    \overset{\text{\eqref{e.local.inherit}, \eqref{e.app.moments}}}{\leq} Cq\cgamma\,3^{2(L-k)_+/J}
    \leq Cq\cgamma\varepsilon.
\]
Otherwise $k-L\geq J/(2\log3)|\log\varepsilon|$.
By \cite[(3.2)]{ABK26}, \cite[(3.5)]{ABK26} holds at every scale with
$E=C(d)\cstar^{-1}\geq\max\{1,15\cstar^{-1}\}$ sufficiently large.
Since $\cgamma\leq E^{-10}$
and $\varepsilon\geq C(d)E^2\cgamma$, \cite[(3.153)]{ABK26} holds.
Applying \cite[(3.154)]{ABK26} also to the transpose by \Cref{a.shells}(iv),
we obtain
\[
    \E[\mathfrak J(\cu_k,\mathbf a_L,\shom_L)^{\nicefrac{q}{2}}]^{\nicefrac{2}{q}}
    \overset{\text{\eqref{e.app.atom.J}, \eqref{e.app.tail.moment}}}{\leq}
    C\varepsilon\big(q\cgamma+q^4e^{-1/(C\cgamma)}\big)
    \leq Cq\cgamma\varepsilon.
\]
Since $\#\mathcal Q_k(Q)=3^{d(m-k)}$, by stationarity and Minkowski's inequality,
\begin{align*}
    \E[\mathcal E_{1/16,\infty,2}(Q;\mathbf a_L,\shom_L)^q]^{\nicefrac{2}{q}}
    \overset{\text{\eqref{e.app.error}, \eqref{e.local.maximum}, \eqref{e.errors.atom}}}&{\leq}
    Cq\cgamma\sum_{k\leq m}3^{-(\nicefrac{1}{8}-2d/q)(m-k)}
    \big(3^{-2(k-L)/J}+\cgamma\big)\\
    &\leq Cq\cgamma\big(3^{-2(m-L)/J}+\cgamma\big),
\end{align*}
since $1/8-2d/q-2/J\geq1/32$.
\end{proof}

From now on fix $J$ as in \Cref{p.homogenization.inputs}.
We record some consequences of~\eqref{e.app.scalar}, which say that the effective diffusivity changes slowly with the scale.
Under the same assumptions, for $l\leq l'$,
\begin{equation}\label{e.diffusivity}
    \shom_l^{-1}3^{\cgamma l}\overset{\eqref{e.app.scalar}}{\leq}2\cstar^{-\nicefrac{1}{2}}\sqrt\cgamma,
    \qquad
    \tfrac12\shom_l\overset{\eqref{e.app.scalar}}{\leq}\shom_{l'}
    \leq2\cdot3^{\cgamma(l'-l)}\shom_l .
\end{equation}
For $0\leq l'-l\leq3Jh$, the ratio of the square roots in
\eqref{e.app.scalar} lies between $1$ and $3^{\cgamma(l'-l)}$. Thus,
\begin{equation}\label{e.diffusivity.change}
    \left|\frac{\shom_{l'}}{\shom_l}-1\right|
    \overset{\eqref{e.app.scalar}}{\leq}
    C\left(\sqrt\cgamma|\log\cgamma|+3^{\cgamma(l'-l)}-1\right)
    \leq C\sqrt\cgamma h.
\end{equation}

\subsection{Normalization and measurability}
When we compare two solutions, their difference solves an equation with a forcing term, and its boundary values are not affine. We must therefore consider solutions with general forcing and boundary values. We measure the size of such
a solution by its oscillation, scaled so that an affine function with unit slope has size of order one, plus a scaled H\"older seminorm of the forcing.

\smallskip
For a cube $U$ of side $3^i$, let $\ell(F,U)$ be the best affine approximation of $F$ in $L^2(U)$.
For the excess, oscillation and normalization write
\begin{align*}
    E(F,U)&\coloneqq3^{-i}\|F-\ell(F,U)\|_{\underline L^2(U)},&
    M(U,F)&\coloneqq3^{-i}\|F-(F)_U\|_{\underline L^2(U)},\\
    \delta_i(U,\mathbf g)&\coloneqq\shom_i^{-1}3^{\nicefrac{i}{2}}[\mathbf g]_{C^{0,\nicefrac{1}{2}}(U)},&
    \mathcal N_U(u,\mathbf g)&\coloneqq M(U,u)+\delta_i(U,\mathbf g).
\end{align*}
We set $\delta_i\coloneqq\infty$ in the absence of a H\"older representative.
A pair $(u,\mathbf g)\in H^1(U)\times L^2(U,\R^d)$ is normalized for
$\mathbf a$ if
\[
    -\nabla\cdot\mathbf a\nabla u=\nabla\cdot\mathbf g\quad\text{in }U,\qquad
    \mathcal N_U(u,\mathbf g)\leq1.
\]
By homogeneity, dividing a solution pair by $\mathcal N_U(u,\mathbf g)$
normalizes it whenever $0<\mathcal N_U(u,\mathbf g)<\infty$.
If $\mathcal N_U(u,\mathbf g)=0$, both entries are constant and we take the zero pair.
For random pairs we require $H^1\times L^2$ measurability and the conditions
above almost surely. Normalization preserves measurability since the sublevel
sets of $\delta_i$ are closed in $L^2$ by almost everywhere convergence
along a subsequence and continuous extension.
For finite $\delta_i$ the forcing is bounded, so we use the interior continuous
representative of $u$ given by \cite[Theorem~8.24]{GT01}.
Its point values are measurable as limits of local averages.

For a cube $Q$ of side $3^k$ contained in a cube $W$ of side $3^j$,
restriction of the H\"older seminorm gives
\begin{equation}\label{e.budget.descent}
    \delta_k(Q,\mathbf g)\leq
    3^{-(j-k)/2}\frac{\shom_j}{\shom_k}\delta_j(W,\mathbf g)
    \overset{\eqref{e.diffusivity}}{\leq}
    2\cdot3^{-(\nicefrac{1}{2}-\cgamma)(j-k)}\delta_j(W,\mathbf g).
\end{equation}
Moreover, since
$\int_Q|x-y|^{\nicefrac{1}{2}-d}\,dy\leq C3^{\nicefrac{k}{2}}$ for $x\in Q$,
\begin{equation}\label{e.budget.fractional}
    N_k(\mathbf g-(\mathbf g)_Q,Q)
    \leq C3^{\nicefrac{k}{2}}[\mathbf g]_{C^{0,\nicefrac{1}{2}}(Q)}
    =C\shom_k\delta_k(Q,\mathbf g).
\end{equation}

The next lemma records two properties of the solutions which are used many times below. They depend only on the restriction of the shells to the cube in which we solve, and hence those in distant cubes are independent if the shells above a given
scale have been removed; and they transform in the obvious way under Euclidean motions.
\begin{lemma}[Restriction and rotation]\label{l.meas}
\begin{enumerate}[label=\textup{(\alph*)}]
\item For Borel sets $U,U'\subseteq\R^d$ with
$\operatorname{dist}(U,U')\geq\sqrt d\,3^l$, we have
\[
    \sigma(\mathbf j_k|_U:k\leq l)
    \perp\!\!\!\perp
    \sigma(\mathbf j_k|_{U'}:k\leq l).
\]
\item Let $Q=z+\cu_j$, $L\in\Z$ and $\mathbf b\in\{\mathbf a_L,\mathbf a_L-H_{Q,L}\}$.
For $\xi\in\R^d$, $\sigma,s>0$ and every cube $U\subseteq Q$, the solution
$F(Q,\xi,0,\mathbf b)\in H^1(Q)$, $\mathfrak J(U,\mathbf b,\sigma)$ and
$\mathcal E_{s,\infty,2}(U;\mathbf b,\sigma)$ are Borel measurable in $\omega$ and,
up to null sets, measurable with respect to $\sigma(\mathbf j_k|_Q:k\leq L)$.
Evaluated at the pulled-back shells $R^t(\mathbf j_k\circ T)R$ with $T(x)\coloneqq R(x+y)$,
they are jointly Borel measurable in $(\omega,y,R)\in\Omega\times\R^d\times O(d)$.
\item For $T(x)=R(x+y)$ and $\mathbf b=R^t(\mathbf a\circ T)R$,
\begin{equation}\label{e.coordinate.change}
    F(R(y+\cu_j),\xi,0,\mathbf a)\circ T
    =F(\cu_j,R^t\xi,0,\mathbf b)+\xi\cdot Ry .
\end{equation}
The pulled-back shells have the original law.
\end{enumerate}
\end{lemma}
\begin{proof}
\emph{(a).} For each $k\leq l$ the two restrictions are independent by
\Cref{a.shells}(i)--(ii), since
$\operatorname{dist}(3^{-k}U,3^{-k}U')\geq\sqrt d\,3^{l-k}\geq\sqrt d$.
The pairs are independent across $k$, which proves the assertion.

\emph{(b).} Pullback is continuous on each shell in the local $C^2$ topology,
jointly in $(y,R)$. The sums and their averages are therefore jointly measurable
in $L^2$ on the fixed cube.
For $f\in H^1(Q)$, the function
\[
    f+F(Q,0,\mathbf b\nabla f,\mathbf b)
\]
is $\mathbf b$-harmonic with boundary data $f$.
By \eqref{e.dirichlet.lift} it depends continuously on $f$ and, on each
coefficient set in \Cref{l.first.dirichlet}, on $\mathbf b$.
Since every $\mathbf b$-harmonic function is obtained by taking its own
boundary data, the supremum in \eqref{e.app.atom.J} may be taken over the
images of a countable dense subset of $H^1(Q)$, assigning value zero to
constants. Now apply \Cref{l.first.dirichlet} and \eqref{e.app.error}.

\emph{(c).} Changing variables by $T$ in the weak equation gives
\eqref{e.coordinate.change} by uniqueness, since
$\ell_\xi\circ T=\ell_{R^t\xi}+\xi\cdot Ry$.
Apply \Cref{a.shells,a.rotation} to the shells.
\end{proof}

\subsection{Cell averages and increments}
We next define the observation vectors, which were introduced in~\eqref{e.in.vector} for the cell averages, and their analogues for the increments. The rest of the argument is the same for both.

\smallskip
For $m\ge n+2$, $z\in3^{m-2}\Z^d$ and $y\in3^n\Z^d\cap(z+\cu_{m-2})$,
let $u_\xi\coloneqq F(z+\cu_m,\xi,0,\mathbf a_m)$, so that $u_\xi=u_m[\xi]$ for $z=0$. Set
\begin{align}
    \eta_{n,e'}(z,m,y)
    &\coloneqq
    \sum_{i=1}^d\big(e'\cdot(\nabla u_{e_i})_{y+\cu_n}\big)e_i,\notag\\
    \eta_{n,e'}^{r,\upsilon}(z,m,y)
    &\coloneqq
    \sum_{i=1}^d
    \frac{u_{e_i}(y_\upsilon+re')-u_{e_i}(y_\upsilon)}{r}\,e_i,
    \label{e.inc.vector}
\end{align}
where for increments $|e'|=1$, $3^{n-2}<r\le3^{n-1}$,
$\upsilon\in\cu_0$ and $y_\upsilon\coloneqq y+3^n\upsilon$.
By linearity of $F$ in the slope, for every $\xi\in\R^d$,
\[
    \eta_{n,e'}(z,m,y)\cdot\xi=e'\cdot(\nabla u_\xi)_{y+\cu_n},
    \qquad
    \eta_{n,e'}^{r,\upsilon}(z,m,y)\cdot\xi
    =\frac{u_\xi(y_\upsilon+re')-u_\xi(y_\upsilon)}r.
\]

The following lemma contains the properties of the observations that we need. The identity~\eqref{e.cell.identity} says that the average over the rotations in the definition of~$\mathscr S_p(m)$ may be replaced by the Euclidean norm of the
observation vector. This is where the slope~$e$ disappears from the problem. The other two estimates say that both observations are bounded by the oscillation of the function near the cell.
\begin{lemma}[Observations]\label{l.obs}
Both vectors are measurable in the shells through $m$ restricted to $z+\cu_m$,
jointly with the offset $\upsilon$ for increments. We have
\begin{equation}\label{e.cell.identity}
 \E\biggl[\avsum_{y\in3^n\Z^d\cap(z+\cu_{m-2})}|\eta_{n,e'}(z,m,y)|^p\biggr]
 =|e'|^p\mathscr S_p(m).
\end{equation}

For $|e'|=1$, set $K_y\coloneqq y+[-\tfrac56\cdot3^n,\tfrac56\cdot3^n]^d$.
Then $K_y\subseteq z+\cu_{m-1}$ and, for $u\in H^1(z+\cu_m)\cap C(z+\cu_m)$,
\begin{equation}\label{e.max.general.observation}
 \max\left\{|e'\cdot(\nabla u)_{y+\cu_n}|,
 \frac{|u(y_\upsilon+re')-u(y_\upsilon)|}{r}\right\}
 \le C3^{-n}\operatorname{osc}_{K_y}u .
\end{equation}
If $u$ is jointly measurable and $q\ge1$,
\begin{equation}\label{e.obs.control}
    \max\left\{
    \E[|e'\cdot(\nabla u)_{y+\cu_n}|^q]^{\nicefrac{1}{q}},
    \frac{\E[|u(y_\upsilon+re')-u(y_\upsilon)|^q]^{\nicefrac{1}{q}}}{r}
    \right\}
    \leq C3^{-n}\sup_{x\in K_y}\E[|u(x)|^q]^{\nicefrac{1}{q}}.
\end{equation}
\end{lemma}
\begin{proof}
By \Cref{l.meas}(b), both observations are measurable, also jointly
with the evaluation points since $u_\xi$ is continuous in the interior.
For $\xi,\xi'\in\R^d$, uniformity of $R\xi'$ on the sphere of radius $|\xi'|$ gives
\begin{equation}\label{e.first.haar}
 \int_{O(d)}|R\xi'\cdot\xi|^p\,d\mu_{\rm Haar}(R)
 =\kappa_{d,p}|\xi'|^p|\xi|^p,\qquad 0<\kappa_{d,p}\leq1 .
\end{equation}
By \Cref{l.meas}(c), pulling back by $R$ replaces $e$ by $R^te$ and
preserves the law of the coefficients. Translation by $z$ preserves
$3^n\Z^d$, so by stationarity and Tonelli's theorem,
\begin{align*}
    |e'|^p\mathscr S_p(m)
    \overset{\text{\eqref{e.cell.definition}, \eqref{e.inc.vector}}}&{=}
    \frac1{\kappa_{d,p}}\E\biggl[\avsum_{y\in3^n\Z^d\cap(z+\cu_{m-2})}
    \int_{O(d)}|\eta_{n,e'}(z,m,y)\cdot R^te|^p\,d\mu_{\rm Haar}(R)\biggr]\\
    \overset{\eqref{e.first.haar}}&{=}
    \E\biggl[\avsum_{y\in3^n\Z^d\cap(z+\cu_{m-2})}|\eta_{n,e'}(z,m,y)|^p\biggr].
\end{align*}
For $x\in K_y$, by \eqref{e.cube.inclusion},
$|x-z|_\infty\leq\tfrac56\cdot3^n+\tfrac12(3^{m-2}-3^n)<\tfrac12\cdot3^{m-1}$.
Since $\partial(y+\cu_n)\cup\{y_\upsilon,y_\upsilon+re'\}\subseteq K_y$
and $r>3^{n-2}$, the divergence theorem and the triangle inequality
give, for every constant $a$,
\begin{align*}
    &\max\left\{|e'\cdot(\nabla u)_{y+\cu_n}|,
    \frac{|u(y_\upsilon+re')-u(y_\upsilon)|}r\right\}\\
    &\quad\leq C3^{-n}\biggl(
    \fint_{\partial(y+\cu_n)}|u-a|\,dS+
    |u(y_\upsilon+re')-a|+|u(y_\upsilon)-a|\biggr).
\end{align*}
Taking $a=u(y)$ gives \eqref{e.max.general.observation}.
Taking $a=0$ and applying Minkowski's inequality gives \eqref{e.obs.control}.
\end{proof}

\subsection{Comparison on a cube}
We next compare a solution to a solution of the homogenized equation in the same cube. We first recall some elementary properties of the best affine approximation.

\smallskip
Let $U$ have centre $x_0$ and side $3^i$. For $F\in L^2(U)$ and every
affine $\phi$, minimality gives
\begin{equation}\label{e.local.affine.optimality}
    0=\left.\frac{d}{dt}\right|_{t=0}
    \|F-\ell(F,U)-t\phi\|_{\underline L^2(U)}^2
    =-2\fint_U(F-\ell(F,U))\phi.
\end{equation}
Since $\fint_U(x-x_0)(x-x_0)^t\,dx=\tfrac1{12}3^{2i}I$, testing with
$1$ and the components of $x-x_0$ gives
\[
    \ell(F,U)(x_0)=(F)_U,\qquad
    \nabla\ell(F,U)=12\cdot3^{-2i}\fint_U(x-x_0)F(x)\,dx.
\]
Thus $\ell(F,U)$ is unique and linear in $F$. Taking
$\phi=\ell(F,U)-(F)_U$, we obtain
\begin{equation}\label{e.local.pythagoras}
    M(U,F)^2
    \overset{\eqref{e.local.affine.optimality}}{=}
    E(F,U)^2+M(U,\ell(F,U))^2
    =E(F,U)^2+\tfrac1{12}|\nabla\ell(F,U)|^2.
\end{equation}
For a cube $U'\subseteq U$ of side $3^{i'}$, we have
$\|F-\phi\|_{\underline L^2(U')}\leq
3^{d(i-i')/2}\|F-\phi\|_{\underline L^2(U)}$.
Minimizing over affine functions or constants and applying
Cauchy--Schwarz to the difference of the means gives
\begin{align}
    E(F,U')&\leq3^{(1+\nicefrac{d}{2})(i-i')}E(F,U),\notag\\
    M(U',F)&\leq3^{(1+\nicefrac{d}{2})(i-i')}M(U,F),\notag\\
    |(F)_{U'}-(F)_U|&\leq3^{d(i-i')/2}3^iM(U,F).
    \label{e.local.volume}
\end{align}

The harmonic replacement of $u\in H^1(Q)$ in $Q$ is the harmonic function
in $u+H^1_0(Q)$.

All of the comparison arguments in the paper are based on the following deterministic lemma. Part~(a) is a coarse-grained Caccioppoli inequality. Part~(b) says that an~$\mathbf a$-harmonic function is close to the harmonic function with the same boundary values,
with an error which is proportional to the homogenization error. In part~(c) we compare two equations with different forcing terms. What is important there is that the forcing~$\mathbf g$ is multiplied by~$B_c(Q)$, which is small, and that its regularity
is measured on the scale~$3^c$ in the quantity~$N_c$. If~$\mathbf g$ varies on the scale~$3^c$, then we do not lose a power of the ratio~$3^{n-c}$.
\begin{lemma}[Comparison on one cube]\label{l.local.one.cube}

Let $Q=y+\cu_n$, $\sigma_0>0$ and let $\mathbf a$ be bounded with symmetric part $\nu I$.
\begin{enumerate}[label=\textup{(\alph*)}]
\item \emph{Caccioppoli.} If $w\in H^1(Q)$,
$\mathbf g\in H^{\nf{1}{4}}(Q,\R^d)$ and
$-\nabla\cdot\mathbf a\nabla w=\nabla\cdot\mathbf g$ in $Q$, then
\begin{equation}\label{e.local.caccioppoli.forced}
    \sqrt{\frac{\nu}{\sigma_0}}\|\nabla w\|_{\underline L^2(y+\cu_{n-2})}
    \leq C(1+\mathcal E_{1/16,\infty,2}(Q;\mathbf a,\sigma_0))^4
    \left(M(Q,w)+\frac{3^{\nicefrac{n}{4}}}{\sigma_0}[\mathbf g]_{\underline H^{\nicefrac{1}{4}}(Q)}\right).
\end{equation}
\item \emph{Harmonic comparison.} For $\mathbf a$-harmonic $u$ on $Q$ and its harmonic replacement $v$,
\begin{equation}\label{e.app.harmonic.comparison}
    3^{-n}\|u-v\|_{\underline L^2(Q)}
    \leq C\mathcal E_{1/16,\infty,2}(Q;\mathbf a,\sigma_0)
    \sqrt{\frac{\nu}{\sigma_0}}\|\nabla u\|_{\underline L^2(Q)}.
\end{equation}
For $u=F(Q,\xi,0,\mathbf a)$,
\begin{equation}\label{e.local.cell.energy}
    \sqrt{\frac{\nu}{\sigma_0}}\|\nabla u\|_{\underline L^2(Q)}
    \leq\big(1+\sqrt{2\mathfrak J(Q,\mathbf a,\sigma_0)}\big)|\xi|.
\end{equation}
\item \emph{Comparison on a partition.}
Let $u,v\in H^1(Q)$ with $u-v\in H^1_0(Q)$ solve
\[
    -\nabla\cdot\mathbf a\nabla u=\nabla\cdot\mathbf g,
    \qquad
    -\sigma_0\Delta v=\nabla\cdot\tilde{\mathbf g}
    \qquad\text{in }Q,
\]
where $\mathbf g\in H^{\nf14}(Q,\R^d)$ and $\tilde{\mathbf g}\in L^2(Q,\R^d)$.
For $c\leq n$, set
\[
    B_c(Q)\coloneqq
    \max_{R\in\mathcal Q_c(Q)}
    \mathcal E_{1/16,\infty,2}(R;\mathbf a,\sigma_0).
\]
Then
\begin{align}
 3^{-n}\|u-v\|_{\underline L^2(Q)}
 &\leq C\mathcal E_{1/16,\infty,2}(Q;\mathbf a,\sigma_0)
 \sqrt{\frac{\nu}{\sigma_0}}\|\nabla u\|_{\underline L^2(Q)}\notag\\
 &\quad+C\sigma_0^{-1}\left(
 B_c(Q)(1+B_c(Q))N_c(\mathbf g-(\mathbf g)_Q,Q)
 +\|\mathbf g-\tilde{\mathbf g}\|_{\underline L^2(Q)}\right).
    \label{e.one.partition}
\end{align}
\end{enumerate}
\end{lemma}
\begin{proof}
    \emph{(a).} By rescaling $Q$ to $\cu_0$ and subtracting
    $(w)_Q$ and $(\mathbf g)_Q$, respectively, we may assume
    that $Q=\cu_0$ and $(w)_Q=(\mathbf g)_Q=0$.

    By \cite[(2.58)]{ABK26}, we obtain
    \begin{equation}\label{e.local.caccioppoli.ellipticity}
        \max\left\{
            \sigma_0^{-1}\Lambda_{1/8,1}(Q,\mathbf a),
            \sigma_0\lambda_{1/8,1}^{-1}(Q,\mathbf a)
        \right\}
        \overset{\eqref{e.atom.ellipticity}}{\leq}
        C\big(1+\mathcal E_{1/16,\infty,2}
        (Q;\mathbf a,\sigma_0)\big)^2.
    \end{equation}

        Since $\partial\cu_0\cap\cu_{-1}=\emptyset$,
    we apply \cite[Lemma~2.12, (2.91)]{ABK26}
    at $x=0$ with $s=t=\nf18$ and boundary datum $0$.
    By fractional Poincar\'e, since $(\mathbf g)_Q=0$,
    we obtain
    \begin{multline}
        \sqrt{\frac{\nu}{\sigma_0}}
        \|\nabla w\|_{\underline L^2(\cu_{-2})}
        \\\leq
        C\left(\frac{\Lambda_{1/8,1}(Q,\mathbf a)}
        {\sigma_0}\right)^{7/12}
        \left(\frac{\sigma_0}
        {\lambda_{1/8,1}(Q,\mathbf a)}\right)^{1/12}\left(
            M(Q,w)
            +\lambda_{1/8,1}^{-1}(Q,\mathbf a)
            [\mathbf g]_{\underline H^{\nicefrac{1}{4}}(Q)}
        \right)\\
        \overset{\eqref{e.local.caccioppoli.ellipticity}}{\leq}
        C\big(1+\mathcal E_{1/16,\infty,2}
        (Q;\mathbf a,\sigma_0)\big)^{10/3}
        \left(
            M(Q,w)
            +\sigma_0^{-1}
            [\mathbf g]_{\underline H^{\nicefrac{1}{4}}(Q)}
        \right).
    \end{multline}
    Rescaling back to
    $Q=y+\cu_n$ yields \eqref{e.local.caccioppoli.forced}.

    \emph{(b).} Since $\mathbf b$ and $\sigma_0^{-1}\mathbf b$
    have the same harmonic functions, for every subcube $U$ of $Q$,
    \[
        \mathfrak J(U,\sigma_0^{-1}\mathbf a,1)
        \overset{\eqref{e.app.atom.J}}{=} \frac{\sigma_0}{2\nu}\sup_{\mathbf b,f}
        \frac{\sigma_0^{-2}|((\mathbf b-\sigma_0 I)\nabla f)_U|^2}
        {\|\nabla f\|_{\underline L^2(U)}^2}
        \overset{\eqref{e.app.atom.J}}{=} \mathfrak J(U,\mathbf a,\sigma_0),
    \]
    where the supremum is as in \eqref{e.app.atom.J} on $U$.
    Thus, by \eqref{e.app.error}, dividing the coefficients and forcing
    terms by $\sigma_0$, we may assume $\sigma_0=1$ in \emph{(b)} and \emph{(c)}.

    Since $\mathcal Q_l(Q)$ partitions $Q$ into cubes of equal volume,
    $\avsum_{U\in\mathcal Q_l(Q)}\|\nabla f\|_{\underline L^2(U)}^2
    =\|\nabla f\|_{\underline L^2(Q)}^2$.
    Thus, for $\mathbf b\in\{\mathbf a,\mathbf a^t\}$
    and $\mathbf b$-harmonic $f\in H^1(Q)$, we obtain
    \begin{align}
        3^{-\nicefrac{n}{2}}
        \|(\mathbf b-I)\nabla f\|_{\Besov{-1/4}{2}{2}(Q)}^2
        \overset{\eqref{e.J.var}}&{\leq}
        2\nu\sum_{l\leq n}3^{-(n-l)/2}
        \max_{U\in\mathcal Q_l(Q)}
        \mathfrak J(U,\mathbf a,1)
        \|\nabla f\|_{\underline L^2(Q)}^2
        \notag\\
        \overset{\eqref{e.app.error}}&{\leq}
        C\mathcal E_{1/16,\infty,2}(Q;\mathbf a,1)^2
        \nu\|\nabla f\|_{\underline L^2(Q)}^2.
        \label{e.one.besov.flux}
    \end{align}

        Let $f_0$ be the harmonic replacement of $f$ in $Q$.
    Since $f-f_0\in H^1_0(Q)$ and
    \[
        \Delta(f-f_0)
        =\Delta f
        =-\nabla\cdot\big((\mathbf b-I)\nabla f\big),
    \]
    we obtain
    \[
        3^{-n}\|f-f_0\|_{\underline L^2(Q)}
        \overset{\eqref{e.dual.osc}}{\leq} C3^{-\nicefrac{n}{4}}
        \|(\mathbf b-I)\nabla f\|_{\Besov{-1/4}{2}{2}(Q)}
        \overset{\eqref{e.one.besov.flux}}{\leq} C\mathcal E_{1/16,\infty,2}(Q;\mathbf a,1)
        \sqrt\nu\|\nabla f\|_{\underline L^2(Q)}.
    \]
    Taking $\mathbf b=\mathbf a$ and $f=u$
    proves \eqref{e.app.harmonic.comparison}.

        For $\mathbf b\in\{\mathbf a,\mathbf a^t\}$ and
    $u=F(Q,\xi,0,\mathbf b)$, since
    $u-\ell_\xi\in H^1_0(Q)$ and $(\nabla u)_Q=\xi$,
    testing the equation with $u-\ell_\xi$, we obtain
    \begin{align*}
        \nu\|\nabla u\|_{\underline L^2(Q)}^2
        =\fint_Q\nabla u\cdot\mathbf b\nabla u
        =|\xi|^2+\xi\cdot((\mathbf b-I)\nabla u)_Q
        \overset{\eqref{e.J.var}}{\leq}
        |\xi|^2+\sqrt{2\nu\mathfrak J(Q,\mathbf a,1)}
        |\xi|\,\|\nabla u\|_{\underline L^2(Q)}.
    \end{align*}
    Since $s^2\leq a^2+bs$ implies $s\leq a+b$
    for $a,b,s\geq0$, taking
    $s=\sqrt\nu\|\nabla u\|_{\underline L^2(Q)}$,
    $a=|\xi|$ and $b=\sqrt{2\mathfrak J(Q,\mathbf a,1)}|\xi|$
    yields \eqref{e.local.cell.energy}.
    This proves \emph{(b)}.

        \emph{(c).} Subtracting $(\mathbf g)_Q$ from both
    $\mathbf g$ and $\tilde{\mathbf g}$, we may assume
    $(\mathbf g)_Q=0$.
    For $\mathbf b,f,f_0$ as in \emph{(b)}, we obtain
    \begin{align}
        \biggl|\fint_Q\mathbf g\cdot\nabla(f-f_0)\biggr|
        \overset{\eqref{e.full.pair}}&{\leq}
        CN_c(\mathbf g,Q)
        \biggl(
            \avsum_{R\in\mathcal Q_c(Q)}
            3^{-\nicefrac{c}{2}}
            \|(\mathbf b-I)\nabla f\|_{\Besov{-1/4}{2}{2}(R)}^2
        \biggr)^{\nicefrac{1}{2}}
        \notag\\
        \overset{\eqref{e.one.besov.flux}}&{\leq}
        CB_c(Q)N_c(\mathbf g,Q)\sqrt\nu
        \|\nabla f\|_{\underline L^2(Q)}.
        \label{e.one.forcing.pair}
    \end{align}

        Let $w,w^*$ be respectively $\mathbf a$- and
    $\mathbf a^t$-harmonic in $Q$ with
    $w-u,w^*-u\in H^1_0(Q)$.
    Testing the equations for $w$ and $w^*$ with
    $w-w^*$, we obtain $\|\nabla w\|_{\underline L^2(Q)}=\|\nabla w^*\|_{\underline L^2(Q)}$.

        Since $\mathbf a+\mathbf a^t=2\nu I$ and
    $w,w^*$ have the same harmonic replacement $w_0$,
    we obtain
    \begin{align*}
        2\nu\fint_Q\nabla w\cdot\nabla(w-u)
        &= \fint_Q\nabla w\cdot\mathbf a\nabla(w-u)
        = \fint_Q\nabla(w-w^*)\cdot\mathbf a\nabla(w-u)
        = \fint_Q\mathbf g\cdot\nabla(w-w^*)\\
        &\leq \biggl|\fint_Q\mathbf g\cdot\nabla(w-w_0)\biggr|
        +\biggl|\fint_Q\mathbf g\cdot\nabla(w^*-w_0)\biggr|\\
        \overset{\eqref{e.one.forcing.pair}}&{\leq} CB_c(Q)N_c(\mathbf g,Q)\sqrt\nu
        \left(
        \|\nabla w\|_{\underline L^2(Q)}
        +\|\nabla w^*\|_{\underline L^2(Q)}
        \right)\\
        &\leq CB_c(Q)N_c(\mathbf g,Q)\sqrt\nu
        \|\nabla w\|_{\underline L^2(Q)}.
    \end{align*}

        Consequently, by Cauchy--Schwarz,
    \begin{align*}
        \nu\|\nabla w\|_{\underline L^2(Q)}^2
        &=\nu\fint_Q\nabla w\cdot\nabla u
        +\nu\fint_Q\nabla w\cdot\nabla(w-u)\\
        &\leq
        \nu\|\nabla w\|_{\underline L^2(Q)}
        \|\nabla u\|_{\underline L^2(Q)}
        +CB_c(Q)N_c(\mathbf g,Q)\sqrt\nu
        \|\nabla w\|_{\underline L^2(Q)}.
    \end{align*}
    Thus,
    \begin{equation}\label{e.one.harmonic.energy}
        \sqrt\nu\|\nabla w\|_{\underline L^2(Q)}
        \leq\sqrt\nu\|\nabla u\|_{\underline L^2(Q)}
        +CB_c(Q)N_c(\mathbf g,Q).
    \end{equation}

    For $|e|=1$, let $f\coloneqq F(Q,e,0,\mathbf a^t)$,
    whose harmonic replacement is $\ell_e$.
    Since $(\nabla(u-w))_Q=0$, testing the equations
    for $f$ and $u-w$ with $u-w$ and $f-\ell_e$,
    respectively, we obtain
    \begin{align}
        e\cdot((\mathbf a-I)\nabla(u-w))_Q
        = \fint_Q e\cdot\mathbf a\nabla(u-w)
        &= -\fint_Q\nabla(f-\ell_e)\cdot
        \mathbf a\nabla(u-w)\notag\\
        &= \fint_Q\mathbf g\cdot\nabla(f-\ell_e).
        \label{e.one.flux.identity}
    \end{align}

        Since
    \begin{equation}\label{e.one.partition.J}
        \mathfrak J(Q)
        \overset{\eqref{e.atom.partition}}{\leq}
        \avsum_{R\in\mathcal Q_c(Q)}\mathfrak J(R)
        \overset{\eqref{e.local.inherit}}{\leq}
        B_c(Q)^2,
    \end{equation}
    we obtain
    \begin{align}
        e\cdot((\mathbf a-I)\nabla u)_Q
        \overset{\eqref{e.one.flux.identity}}&{=}
        e\cdot((\mathbf a-I)\nabla w)_Q
        +\fint_Q\mathbf g\cdot\nabla(f-\ell_e)
        \notag\\
        \overset{\text{\eqref{e.J.var}, \eqref{e.one.forcing.pair}}}&{\leq}
        \sqrt{2\nu\mathfrak J(Q)}
        \|\nabla w\|_{\underline L^2(Q)}
        +CB_c(Q)N_c(\mathbf g,Q)\sqrt\nu
        \|\nabla f\|_{\underline L^2(Q)}
        \notag\\
        \overset{\text{\eqref{e.one.harmonic.energy}, \eqref{e.local.cell.energy}, \eqref{e.one.partition.J}}}&{\leq}
        \sqrt{2\nu\mathfrak J(Q)}
        \|\nabla u\|_{\underline L^2(Q)}
        +CB_c(Q)(1+B_c(Q))N_c(\mathbf g,Q).
        \label{e.one.local.flux}
    \end{align}

    For every $l\leq n$ and $U\in\mathcal Q_l(Q)$,
    we have
    \begin{equation}\label{e.one.local.B}
        B_{c\wedge l}(U)
        \overset{\eqref{e.local.inherit}}{\leq}
        3^{(c-l)_+/16}B_c(Q).
    \end{equation}
    Applying \eqref{e.one.local.flux} on $U$ with
    $c$ replaced by $c\wedge l$ and taking the supremum
    over $|e|=1$, we obtain
    \begin{align}
        & |((\mathbf a-I)\nabla u)_U|\notag\\
        &\quad\loverset{\text{\eqref{e.one.local.flux}, \eqref{e.one.local.B}}}{\leq} \sqrt{2\nu\mathfrak J(U)}
        \|\nabla u\|_{\underline L^2(U)} +
        C3^{(c-l)_+/8}B_c(Q)(1+B_c(Q))
        N_{c\wedge l}(\mathbf g-(\mathbf g)_U,U).
        \label{e.one.subcube.flux}
    \end{align}

        Moreover, by Minkowski's inequality,
    \begin{align}
        \biggl(
            \avsum_{U\in\mathcal Q_l(Q)}
            N_{c\wedge l}(\mathbf g-(\mathbf g)_U,U)^2
        \biggr)^{\nicefrac{1}{2}}\leq N_c(\mathbf g,Q).
        \label{e.one.forcing.restriction}
    \end{align}

        Consequently, we obtain
    \begin{align}
        & \avsum_{U\in\mathcal Q_l(Q)}
        |((\mathbf a-I)\nabla u)_U|^2\notag\\
        &\quad\loverset{\text{\eqref{e.one.subcube.flux}, \eqref{e.one.forcing.restriction}}}{\leq} C\nu\max_{U\in\mathcal Q_l(Q)}\mathfrak J(U)
        \|\nabla u\|_{\underline L^2(Q)}^2 +C3^{(c-l)_+/4}B_c(Q)^2(1+B_c(Q))^2
        N_c(\mathbf g,Q)^2.
        \label{e.one.average.flux}
    \end{align}

        Since $c\leq n$,
    \begin{align}
        &3^{-\nicefrac{n}{2}}
        \|(\mathbf a-I)\nabla u\|_{\Besov{-1/4}{2}{2}(Q)}^2
        \notag\\        &\quad\loverset{\text{\eqref{e.one.average.flux}, \eqref{e.app.error}}}{\leq}
        C\mathcal E_{1/16,\infty,2}(Q;\mathbf a,1)^2
        \nu\|\nabla u\|_{\underline L^2(Q)}^2
        +CB_c(Q)^2(1+B_c(Q))^2N_c(\mathbf g,Q)^2.
        \label{e.one.forced.besov}
    \end{align}

    Since $u-v\in H^1_0(Q)$ and
    \[
        -\Delta(u-v)
        =\nabla\cdot\big(
            (\mathbf a-I)\nabla u
            +\mathbf g-\tilde{\mathbf g}
        \big),
    \]
    we obtain
    \begin{align*}
        & 3^{-n}\|u-v\|_{\underline L^2(Q)}\\
        &\quad\loverset{\eqref{e.dual.osc}}{\leq} C3^{-\nicefrac{n}{4}}
        \|(\mathbf a-I)\nabla u\|_{\Besov{-1/4}{2}{2}(Q)}
        +C3^{-\nicefrac{n}{4}}
        \|\mathbf g-\tilde{\mathbf g}\|_{\Besov{-1/4}{2}{2}(Q)}\\
        &\quad\loverset{\text{\eqref{e.one.forced.besov}}}{\leq} C\mathcal E_{1/16,\infty,2}(Q;\mathbf a,1)
        \sqrt\nu\|\nabla u\|_{\underline L^2(Q)} +
        CB_c(Q)(1+B_c(Q))N_c(\mathbf g,Q)
        +C\|\mathbf g-\tilde{\mathbf g}\|_{\underline L^2(Q)}.
    \end{align*}
    This proves \eqref{e.one.partition}.
\end{proof}

\subsection{Affine approximation on nested cubes}

We use the following form of the excess decay argument in \cite[Section~4.3]{ABK26}.
Let $D_j$, $a\leq j\leq b$, be nested cubes of side $3^j$ with
$\operatorname{dist}(D_{j-1},\partial D_j)\geq3^{j-2}$ for $a<j\leq b$.
For $u\in L^2(D_b)$ and harmonic $v_j\in L^2(D_j)$, $a<j\leq b$, put
$r_j\coloneqq3^{-j}\|u-v_j\|_{\underline L^2(D_j)}$. Then
\begin{align}
    M(D_a,u)&\leq C M(D_b,u)+C\sum_{j=a+1}^b r_j,\notag\\
    E(u,D_a)&\leq C3^{-(b-a)}E(u,D_b)
    +C\sum_{j=a+1}^b3^{-(j-a)}r_j.
    \label{e.local.split.chain}
\end{align}
For $a=b$ this is immediate. For $a<b$, set $v_{b+1}\coloneqq\ell(u,D_b)$ on $D_b$. Then
\[
    u=\ell(u,D_b)+(u-v_{a+1})+\sum_{j=a+1}^b(v_j-v_{j+1})
    \qquad\text{on }D_a.
\]
Inserting $u$ and comparing volumes, we obtain
\begin{align*}
    3^{-a}\|u-v_{a+1}\|_{\underline L^2(D_a)}
    &\leq 3^{1+\nicefrac{d}{2}}r_{a+1},\\
    3^{-j}\|v_j-v_{j+1}\|_{\underline L^2(D_j)}
    &\leq r_j+
    \begin{cases}
        3^{1+\nicefrac{d}{2}}r_{j+1},&a<j<b,\\
        E(u,D_b),&j=b.
    \end{cases}
\end{align*}
Since $w=v_j-v_{j+1}$ is harmonic in $D_j$ and
$\operatorname{dist}(D_a,\partial D_j)\geq3^{j-2}$,
Taylor's formula at the centre of $D_a$ and the interior estimates give
\[
    M(D_a,w)+3^{j-a}E(w,D_a)
    \leq C\big(\|\nabla w\|_{L^\infty(D_a)}
    +3^j\|\nabla^2 w\|_{L^\infty(D_a)}\big)
    \leq C3^{-j}\|w\|_{\underline L^2(D_j)}.
\]
Summing with weights $1$ for $M$ and $3^{-(j-a)}$ for $E$ gives
\eqref{e.local.split.chain}, since $E(\ell(u,D_b),D_a)=0$ and
$M(D_a,\ell(u,D_b))=M(D_b,\ell(u,D_b))\leq M(D_b,u)$ by \eqref{e.local.pythagoras}.

The next lemma is obtained by using this estimate with the harmonic replacements of a solution at each scale. The first estimate says that, as we zoom in, the solution becomes closer to an affine function, up to an error which is
proportional to the homogenization error~$\varepsilon_j$ at each scale. The second says that the size of the solution grows by a factor of at most~$1+C\varepsilon_j$ at each scale. Since~$\varepsilon_j$ is typically of
order~$\sqrt\cgamma$, this is a growth of at most~$3^{C\sqrt\cgamma(b-i)}$ over~$b-i$ scales. It is much larger than the growth in \Cref{t.in.growth}, but it is valid for every solution.
\begin{lemma}[Affine excess on concentric cubes]\label{l.iteration}
Let $U_j\coloneqq x+\cu_j$ for $j\leq b$.
Assume \eqref{e.app.scalar} and let
$-\nabla\cdot\mathbf a_L\nabla u=\nabla\cdot\mathbf g$ on $U_b$,
where $L\geq b$ and $\mathcal N_{U_b}(u,\mathbf g)<\infty$.
Put
\[
    M_j\coloneqq M(U_j,u),\qquad E_j\coloneqq E(u,U_j),\qquad
    \varepsilon_j\coloneqq1\wedge\mathcal E_{1/16,\infty,2}(U_j;\mathbf a_L-H_{U_j,L},\shom_j).
\]
For every $i\leq b$,
\begin{align}
    E_i&\leq C3^{-(b-i)}E_b+C3^{-(b-i)/4}\delta_b(U_b,\mathbf g)
    +C\sum_{j=i+1}^b3^{-(j-i)}\varepsilon_jM_j
    \label{e.local.fit.weighted}
\end{align}
and
\begin{align}
    M_i&\leq C\mathcal N_{U_b}(u,\mathbf g)
    \exp\biggl(C\sum_{j=i+1}^b\varepsilon_j\biggr).\label{e.common.iteration}
\end{align}
\end{lemma}
\begin{proof}
        Fix $j\leq b$. Let $v_{j-2}\coloneqq(u)_{U_j}$
    if $\varepsilon_j=1$ and let $v_{j-2}$ be the
    harmonic replacement of $u$ on $U_{j-2}$ if $\varepsilon_j<1$.

    If $\varepsilon_j=1$, by volume comparison,
    \begin{align*}
        r_{j-2}
        =3^{-(j-2)}
        \|u-(u)_{U_j}\|_{\underline L^2(U_{j-2})}
        \leq C3^{-j}
        \|u-(u)_{U_j}\|_{\underline L^2(U_j)}
        =C\varepsilon_jM_j.
    \end{align*}

        Suppose now that $\varepsilon_j<1$.
    Since $H_{U_j,L}$ is constant and skew-symmetric,
    \[
        -\nabla\cdot
        (\mathbf a_L-H_{U_j,L})\nabla u
        =\nabla\cdot\mathbf g
        \qquad\text{in }U_j.
    \]
    Since $\nabla\cdot(\mathbf g)_{U_{j-2}}=0$, we apply \Cref{l.local.one.cube}(c) on $U_{j-2}$
    with $c=j-2$, $\sigma_0=\shom_j$, $v=v_{j-2}$
    and $\tilde{\mathbf g}=(\mathbf g)_{U_{j-2}}$.
    Since $U_{j-2}\in\mathcal Q_{j-2}(U_j)$,
    \begin{align*}
        B
        =\mathcal E_{1/16,\infty,2}
        (U_{j-2};\mathbf a_L-H_{U_j,L},\shom_j)
        \overset{\eqref{e.local.inherit}}{\leq}
         C\varepsilon_j.
    \end{align*}

    Moreover,
    \begin{align*}
        \|\mathbf g-(\mathbf g)_{U_{j-2}}\|_{\underline L^2(U_{j-2})}
        \leq N_{j-2}(\mathbf g-(\mathbf g)_{U_{j-2}},U_{j-2})
        \overset{\eqref{e.budget.fractional}}{\leq}
        C\shom_j\delta_j(U_j,\mathbf g).
    \end{align*}
    Consequently, since $\varepsilon_j<1$,
    \begin{align*}
        r_{j-2}
        \overset{\eqref{e.one.partition}}&{\leq}
        CB\sqrt{\frac{\nu}{\shom_j}}
        \|\nabla u\|_{\underline L^2(U_{j-2})}+C\shom_j^{-1}(1+B)^2
        N_{j-2}(\mathbf g-(\mathbf g)_{U_{j-2}},U_{j-2})\\
        &\leq
        C\varepsilon_j\sqrt{\frac{\nu}{\shom_j}}
        \|\nabla u\|_{\underline L^2(U_{j-2})}
        +C\delta_j(U_j,\mathbf g).
    \end{align*}

        Moreover, since $\varepsilon_j<1$,
    \begin{align*}
        \sqrt{\frac{\nu}{\shom_j}}
        \|\nabla u\|_{\underline L^2(U_{j-2})}
        \overset{\eqref{e.local.caccioppoli.forced}}{\leq}
        C(1+\varepsilon_j)^4
        \left(
            M_j+\frac{3^{\nicefrac{j}{4}}}{\shom_j}
            [\mathbf g]_{\underline H^{\nicefrac{1}{4}}(U_j)}
        \right)\overset{\eqref{e.budget.fractional}}{\leq}
        C\big(M_j+\delta_j(U_j,\mathbf g)\big).
    \end{align*}
    Consequently, in both cases,
    \begin{align}
        r_{j-2}
        \leq C\varepsilon_jM_j+C\delta_j(U_j,\mathbf g)
        \overset{\eqref{e.budget.descent}}{\leq}
        C\varepsilon_jM_j
        +C3^{-(b-j)/4}\delta_b(U_b,\mathbf g).
        \label{e.local.regularity.harmonic}
    \end{align}

        For $i\leq b-2$, applying \eqref{e.local.split.chain}
    to the cubes $U_i,\ldots,U_{b-2}$, we obtain
    \begin{align*}
        E_i
        \overset{\eqref{e.local.split.chain}}&{\leq}
        C3^{-(b-2-i)}E_{b-2}
        +C\sum_{j=i+3}^b3^{-(j-2-i)}r_{j-2}\\
        \overset{\text{\eqref{e.local.volume}, \eqref{e.local.regularity.harmonic}}}&{\leq}
        C3^{-(b-i)}E_b
        +C\sum_{j=i+1}^b3^{-(j-i)}
        \left(
            \varepsilon_jM_j
            +3^{-(b-j)/4}\delta_b(U_b,\mathbf g)
        \right).
    \end{align*}

        Since
    \begin{align*}
        \sum_{j=i+1}^b3^{-(j-i)}3^{-(b-j)/4}
        \leq C3^{-(b-i)/4},
    \end{align*}
    we obtain \eqref{e.local.fit.weighted}.
    For $i\in\{b-1,b\}$, the assertion follows
    directly from \eqref{e.local.volume}.

        Similarly, for $i\leq b-2$,
    \begin{align*}
        M_i
        \overset{\eqref{e.local.split.chain}}{\leq} CM_{b-2}+C\sum_{j=i+3}^b r_{j-2}
        \overset{\text{\eqref{e.local.volume}, \eqref{e.local.regularity.harmonic}}}&{\leq} CM_b+C\delta_b(U_b,\mathbf g)
        \sum_{j=i+1}^b3^{-(b-j)/4}+C\sum_{j=i+1}^b\varepsilon_jM_j\\
        &\leq C\mathcal N_{U_b}(u,\mathbf g)
        +C\sum_{j=i+1}^b\varepsilon_jM_j.
    \end{align*}
    For $i\in\{b-1,b\}$, the last inequality
    follows directly from \eqref{e.local.volume}.

    Fix $C_1\geq1$ such that, for every $i\leq b$,
    $M_i\leq C_1\mathcal N_{U_b}(u,\mathbf g)+C_1\sum_{j=i+1}^b\varepsilon_jM_j$.
    We prove by downward induction that
    $M_i\leq C_1\mathcal N_{U_b}(u,\mathbf g)\prod_{l=i+1}^b(1+C_1\varepsilon_l)$
    for every $i\leq b$.
    For $i=b$ this follows by definition of $\mathcal N_{U_b}(u,\mathbf g)$.
    Assuming the estimate holds for every $j\in\llbracket i+1,b\rrbracket$,
    we obtain
    \begin{align*}
        M_i
        \leq C_1\mathcal N_{U_b}(u,\mathbf g)
        \biggl(
        1+C_1\sum_{j=i+1}^b\varepsilon_j
        \prod_{l=j+1}^b(1+C_1\varepsilon_l)
        \biggr)
        &= C_1\mathcal N_{U_b}(u,\mathbf g)
        \prod_{j=i+1}^b(1+C_1\varepsilon_j)\\
        &\leq C_1\mathcal N_{U_b}(u,\mathbf g)
        \exp\biggl(C_1\sum_{j=i+1}^b\varepsilon_j\biggr).
    \end{align*}
    This proves \eqref{e.common.iteration}.
\end{proof}

\section{The fresh shells and their moment growth}\label{s.fresh.analysis}
In this section we compute the effect of the fresh shells on the moments of the observation vector. This is the rigorous version of the perturbative computation in \Cref{ss.in.exponent}, and it is where the exponent~$A_d(p)$ comes
from. The main result is \Cref{l.g.fresh.multiplier}. We consider only the linear response~\eqref{e.in.linear}, which is an explicit linear function of the shells. The comparison with the solution itself is the subject of \Cref{s.local}.

\smallskip
Throughout the remainder of the paper assume \Cref{a.shells,a.rotation}.
Unless specified otherwise
$C=C(d,\cstar)$ and $\cgamma$ is sufficiently small.
In the notation below, the field~$V_Q^{(k)}$ is the response of the gradient to the single shell~$\mathbf j_k$, with unit diffusivity, and~$\mathbf T_{Q,g}$ is the response to the fresh shells~$\mathbf j_k$, $L<k\leq m$, with
the effective diffusivity~$\shom_L$.
For $Q=z+\cu_m$, an integer $g\geq0$ and $L=m-g$ put
\[
    V_Q^{(k)}e\coloneqq\nabla F(Q,0,\mathbf j_ke,I),\qquad
    v_{Q,g,e}\coloneqq F(Q,e,(\mathbf k_m-\mathbf k_L)e,\shom_L I).
\]
Since $\Delta\ell_e=0$, by \Cref{l.first.dirichlet},
\begin{equation}\label{e.g.fresh.T.shells}
    \mathbf T_{Q,g}e\coloneqq\nabla v_{Q,g,e}-e
    =\shom_L^{-1}\sum_{k=L+1}^m V^{(k)}_Q e .
\end{equation}

We begin with an elementary lemma on sums of independent, symmetric random variables with Gaussian-type moments. The first estimate is a version of Hoeffding's inequality. The second says that the logarithm of an exponential moment of the
sum is determined by the variance, up to an error of fourth order. It is for this reason that we obtain an exponent which is quadratic in~$p$, even though the shells are not assumed to be Gaussian.
\begin{lemma}[Independent sums]\label{l.shell.sums}
Let $(X_i)$ be a finite family of independent real random variables with
$X_i\overset{\mathrm{law}}{=}-X_i$ and $\E[|X_i|^q]^{\nicefrac{1}{q}}\leq b_i\sqrt q$
for every $q\geq1$. Then
\begin{align}
    \E\biggl[\biggl|\sum_i X_i\biggr|^q\biggr]^{\nicefrac{1}{q}}
    &\leq C\sqrt q\biggl(\sum_i b_i^2\biggr)^{\nicefrac{1}{2}},\notag\\
    \biggl|\log\E[e^{\sum_i X_i}]-\tfrac12\sum_i\E[X_i^2]\biggr|
    &\leq C\sum_i b_i^4 .
    \label{e.g.fresh.hoeffding}
\end{align}
The first bound also holds for matrices by applying it entrywise.
\end{lemma}
\begin{proof}
    Fix $i$. Using symmetry, the power series expansion of $\cosh$ and $(2j)!\geq j!\,j^j$ for every $j\in\N$, we have
    \begin{equation}\label{e.shell.exponential}
        \E[e^{X_i}]
        =\E[\cosh X_i]\leq e^{2b_i^2}-2b_i^2+\frac12\E[X_i^2].
    \end{equation}

        Since $\cosh x\geq1+x^2/2$ and
    $\log(1+x)\geq x-x^2/2$ for $x\geq0$,
    we obtain
    \begin{align*}
        \log\E[e^{X_i}]-\frac12\E[X_i^2]
        \geq\log\left(1+\frac12\E[X_i^2]\right)
        -\frac12\E[X_i^2]
        \geq-\frac18\E[X_i^2]^2
        \geq-\frac12b_i^4.
    \end{align*}
    Conversely, using $\log(1-x)\leq-x$ for $x<1$,
    \begin{align*}
        \log\E[e^{X_i}]-\frac12\E[X_i^2]
        \overset{\eqref{e.shell.exponential}}&{\leq}
        2b_i^2-\frac12\E[X_i^2]
        +\log\left(
            1-e^{-2b_i^2}
            \left(2b_i^2-\frac12\E[X_i^2]\right)
        \right)\\
        &\leq\left(2b_i^2-\frac12\E[X_i^2]\right)
        (1-e^{-2b_i^2})\leq4b_i^4.
    \end{align*}

    Consequently, by independence,
    \begin{align*}
        \biggl|\log\E[e^{\sum_iX_i}]
        -\frac12\sum_i\E[X_i^2]\biggr|
        \leq4\sum_i b_i^4.
    \end{align*}
    This proves the second estimate in
    \eqref{e.g.fresh.hoeffding}.

        For the first estimate in \eqref{e.g.fresh.hoeffding},
    by homogeneity, we may assume that $\sum_i b_i^2=1$.
    Applying \eqref{e.shell.exponential} to $\sqrt q\,X_i$,
    we obtain
    \begin{align*}
        \E[e^{\sqrt q\,X_i}]
        \overset{\eqref{e.shell.exponential}}&{\leq}
        e^{2qb_i^2}-2qb_i^2+\frac q2\E[X_i^2]
        \leq e^{2qb_i^2}.
    \end{align*}
    Consequently, by independence,
    \begin{equation}\label{e.shell.sum.exponential}
        \E[e^{\sqrt q\sum_iX_i}]
        =\prod_i\E[e^{\sqrt q\,X_i}]
        \leq e^{2q\sum_i b_i^2}
        =e^{2q}.
    \end{equation}

        Since $\max_{t\geq0}t^qe^{-\sqrt q\,t}
    =(\sqrt q/e)^q$ and
    $\sum_iX_i\overset{\mathrm{law}}{=}-\sum_iX_i$,
    we obtain
    \begin{align*}
        \E\biggl[\biggl|\sum_iX_i\biggr|^q\biggr]^{\nicefrac{1}{q}}
        \leq\frac{\sqrt q}{e}
        \E\biggl[e^{\sqrt q|\sum_iX_i|}\biggr]^{\nicefrac{1}{q}}
        \leq\frac{\sqrt q}{e}
        \biggl(2\E[e^{\sqrt q\sum_iX_i}]\biggr)^{\nicefrac{1}{q}}
        \overset{\eqref{e.shell.sum.exponential}}{\leq}
        C\sqrt q.
    \end{align*}
    This proves \eqref{e.g.fresh.hoeffding}.
\end{proof}

We next estimate the response to a single shell. The shell~$\mathbf j_k$ has size~$3^{\cgamma k}$ and varies on the scale~$3^k$, and the following lemma says that the same is true of its response in the interior of the cube. This is not obvious, since
the response is a nonlocal function of the shell, given by a kernel which decays only like the power~$-d$ of the distance. The contributions of distant cubes are therefore not summable in absolute value, but they are independent and centred, and so
there are cancellations between them. Part~(c) says that, if~$k$ is
much smaller than~$m$, then the response hardly depends on the domain in which we solve the equation.
\begin{lemma}[One shell]\label{l.app.shell}
Let $Q=z+\cu_m$, $k\leq m$ and $x,y\in Q$ at distance at least
$3^m/4$ from $\partial Q$. For $q\geq1$ and $C=C(d)$, we have
\begin{enumerate}[label=\textup{(\alph*)}]
\item $V_Q^{(k)}$ is centred and depends only on $\mathbf j_k$.
For every $e\in\R^d$ and $\psi\in H^1_0(Q)$,
\begin{align}
    \int_Q\nabla\psi\cdot V_Q^{(k)}e
    &=-\int_Q\nabla\psi\cdot\mathbf j_ke
    \label{e.fr.weak}
\end{align}
and
\begin{align}
    3^{-\cgamma k}V_Q^{(k)}(3^k\,\cdot)
    \overset{\mathrm{law}}&{=}V_{3^{-k}Q}^{(0)}.
    \label{e.fr.scaling}
\end{align}
\item We have
\begin{align}
    \E[|V_Q^{(k)}(x)|^q]^{\nicefrac{1}{q}}
    &\leq C\sqrt q\,3^{\cgamma k}
    \label{e.g.fresh.one.shell}
\end{align}
and
\begin{align}
    \E[|V_Q^{(k)}(x)-V_Q^{(k)}(y)|^q]^{\nicefrac{1}{q}}
    &\leq C\sqrt q\,3^{\cgamma k}3^{-k}|x-y| .
    \label{e.g.fresh.one.shell.increment}
\end{align}
\item For $Q\subseteq\cu_M$,
\begin{equation}\label{e.g.fm.nested}
    \E[|V_{\cu_M}^{(k)}(x)-V_Q^{(k)}(x)|^q]^{\nicefrac{1}{q}}
    \leq C\sqrt q\,3^{\cgamma k}3^{-d(m-k)/2}.
\end{equation}
\end{enumerate}
\end{lemma}
\begin{proof}
    \emph{(a).}
    For every $e\in\R^d$ and $\psi\in H^1_0(Q)$, we have
    \begin{align*}
        \int_Q\nabla\psi\cdot V_Q^{(k)}e
        =\int_Q\nabla\psi\cdot\nabla F(Q,0,\mathbf j_ke,I)
        \overset{\text{\Cref{l.first.dirichlet}}}{=}
        -\int_Q\nabla\psi\cdot\mathbf j_ke.
    \end{align*}
    By linearity in \Cref{l.first.dirichlet} and \Cref{a.shells}(i)--(ii),
    $V_Q^{(k)}$ is centred and depends only on $\mathbf j_k$.

    Rescaling \eqref{e.fr.weak} by $3^k$
    (simultaneously on both cubes in \emph{(c)}),
    we obtain by uniqueness in \Cref{l.first.dirichlet}
    \begin{align*}
        3^{-\cgamma k}V_Q^{(k)}(3^k\,\cdot)
        &=\left(
            \nabla F\left(
                3^{-k}Q,0,
                3^{-\cgamma k}\mathbf j_k(3^k\,\cdot)e_i,I
            \right)
        \right)_{i=1}^d\\
        \overset{\text{\Cref{a.shells}(i)}}&{\underset{\mathrm{law}}{=}}
        \left(
            \nabla F(3^{-k}Q,0,\mathbf j_0e_i,I)
        \right)_{i=1}^d
        =V_{3^{-k}Q}^{(0)}.
    \end{align*}

        \emph{(b).} By \eqref{e.fr.scaling}, it suffices to
    consider $k=0$.

    For $H\in L^2(Q,\R^d)$, let $v\in H^1_0(Q)$ solve
    \[
        \Delta v=\nabla\cdot H
        \qquad\text{in }Q.
    \]
    For $|e|=1$, testing with $F(Q,0,\mathbf j_0e,I)$,
    we obtain
    \begin{align}
        \int_Q H\cdot V_Q^{(0)}e
        &=\int_Q\nabla v\cdot V_Q^{(0)}e
        \overset{\eqref{e.fr.weak}}{=}
        -\int_Q\nabla v\cdot\mathbf j_0e.
        \label{e.fr.test}
    \end{align}

    Set $N\coloneqq1+\lceil\sqrt d\rceil$. We have
    \[
        \mathcal Q_0(Q)
        =\bigsqcup_{a\in\llbracket0,N-1\rrbracket^d}
        \mathcal Q_0^a(Q),
        \qquad
        \mathcal Q_0^a(Q)\coloneqq
        \{z+b+\cu_0:b\in(a+N\Z^d)\cap\cu_m\}.
    \]
    For distinct $U=z+b+\cu_0$ and $U'=z+b'+\cu_0$
    in $\mathcal Q_0^a(Q)$, since $b-b'\in N\Z^d\setminus\{0\}$,
    \[
        \operatorname{dist}(U,U')
        \geq|b-b'|_\infty-1
        \geq N-1\geq\sqrt d.
    \]
    Since $v$ is deterministic,
    $\sigma\big(\int_U\nabla v\cdot\mathbf j_0e\big)
    \subseteq\sigma(\mathbf j_0|_U)$.
    Thus, applying \Cref{a.shells}(ii) to each $U\in\mathcal Q_0^a(Q)$
    and $\bigcup_{U'\in\mathcal Q_0^a(Q)\setminus\{U\}}U'$,
    we obtain that the integrals
    $\big(\int_U\nabla v\cdot\mathbf j_0e\big)_{U\in\mathcal Q_0^a(Q)}$
    are mutually independent. Furthermore,
    \[
        \int_U\nabla v\cdot\mathbf j_0e
        \overset{\text{\Cref{a.shells}(iv)}}{\underset{\mathrm{law}}{=}}
        \int_U\nabla v\cdot(-\mathbf j_0)e
        =-\int_U\nabla v\cdot\mathbf j_0e.
    \]
    Moreover, since $|U|=1$, by Cauchy--Schwarz,
    \begin{align*}
        \E\biggl[
            \biggl|\int_U\nabla v\cdot\mathbf j_0e\biggr|^q
        \biggr]^{\nicefrac{1}{q}}
        \leq
        \|\nabla v\|_{L^2(U)}
        \E[M_0(U)^q]^{\nicefrac{1}{q}}
        \overset{\eqref{e.first.shell}}{\leq}
        C\sqrt q\,\|\nabla v\|_{L^2(U)}.
    \end{align*}

        Consequently, applying \Cref{l.shell.sums}
    for every $a\in\llbracket0,N-1\rrbracket^d$,
    we obtain
    \begin{equation}\label{e.fr.group}
        \E\biggl[
        \biggl|
        \sum_{U\in\mathcal Q_0^a(Q)}
        \int_U\nabla v\cdot\mathbf j_0e
        \biggr|^q
        \biggr]^{\nicefrac{1}{q}}
        \overset{\eqref{e.g.fresh.hoeffding}}{\leq} C\sqrt q
        \biggl(
        \sum_{U\in\mathcal Q_0^a(Q)}
        \|\nabla v\|_{L^2(U)}^2
        \biggr)^{\nicefrac{1}{2}}
        \leq C\sqrt q\,\|\nabla v\|_{L^2(Q)}.
    \end{equation}

        Consequently, since $N^d\leq C(d)$, by Minkowski's
    inequality, we obtain
    \begin{align}
        \E\biggl[
            \biggl|\int_Q H\cdot V_Q^{(0)}e\biggr|^q
        \biggr]^{\nicefrac{1}{q}}
        \overset{\eqref{e.fr.test}}&{=}
        \E\biggl[
            \biggl|
                \sum_{a\in\llbracket0,N-1\rrbracket^d}
                \sum_{U\in\mathcal Q_0^a(Q)}
                \int_U\nabla v\cdot\mathbf j_0e
            \biggr|^q
        \biggr]^{\nicefrac{1}{q}}
        \notag\\
        &\leq
        \sum_{a\in\llbracket0,N-1\rrbracket^d}
        \E\biggl[
            \biggl|
                \sum_{U\in\mathcal Q_0^a(Q)}
                \int_U\nabla v\cdot\mathbf j_0e
            \biggr|^q
        \biggr]^{\nicefrac{1}{q}}
        \notag\\
        \overset{\eqref{e.fr.group}}&{\leq}
        C\sqrt q\,\|\nabla v\|_{L^2(Q)}
        \overset{\eqref{e.cube.energy}}{\leq}
        C\sqrt q\,\|H\|_{L^2(Q)}.
        \label{e.fr.integral}
    \end{align}

        Let $\varphi\in C_c^\infty(B_{1/8})$ be radial
    with $\int_{\R^d}\varphi=1$ and set
    \[
        \psi(x)\coloneqq
        \int_{|x|}^\infty t\varphi(te_1)\,dt.
    \]
    Since $\varphi$ is radial, we have
    \[
        \nabla\psi(x)
        =-|x|\varphi(|x|e_1)\frac{x}{|x|}
        =-x\varphi(x)
    \]
    for $x\neq0$, and hence also at $x=0$ by continuity.
    Writing $f_r(x)\coloneqq r^{-d}f(x/r)$, we obtain
    \begin{align}
        \partial_r\varphi_r(x)
        =-\frac dr\varphi_r(x)
        -\frac1r x\cdot\nabla\varphi_r(x)
        =-\frac1r\nabla\cdot(x\varphi_r(x))
        =r\Delta\psi_r(x).
        \label{e.fr.mollifier}
    \end{align}

        Moreover, for every $e\in\R^d$, we have
    in the sense of distributions,
    \begin{equation}\label{e.fr.laplacian}
        \Delta V_Q^{(0)}e
        =\nabla\Delta F(Q,0,\mathbf j_0e,I)
        \overset{\eqref{e.fr.weak}}{=}
        -\nabla(\nabla\cdot(\mathbf j_0e)).
    \end{equation}
    Since $B_{1/8}(x)\subseteq Q$, using
    \eqref{e.fr.mollifier} and \eqref{e.fr.laplacian}
    and integrating by parts twice, we obtain
    for every $r\in(0,1]$,
    \begin{equation}\label{e.fr.convolution}
        \partial_r(\varphi_r*V_Q^{(0)})(x)
        =-r\big(\psi_r*\nabla(\nabla\cdot\mathbf j_0)\big)(x).
    \end{equation}

        Consequently, for $a\in\{0,1\}$ and
    $\varepsilon\in(0,1)$, we obtain
    \begin{align*}
        (\nabla^a\varphi_\varepsilon*V_Q^{(0)})(x)
        \overset{\eqref{e.fr.convolution}}{=}
        (\nabla^a\varphi*V_Q^{(0)})(x)
        +\int_\varepsilon^1
        r\big(\nabla^a\psi_r*
        \nabla(\nabla\cdot\mathbf j_0)\big)(x)\,dr.
    \end{align*}

      Letting $\varepsilon\downarrow0$, we obtain
    \begin{equation}\label{e.fr.representation}
        \nabla^a V_Q^{(0)}(x)
        =(\nabla^a\varphi*V_Q^{(0)})(x)
        +\int_0^1
        r\big(\nabla^a\psi_r*
        \nabla(\nabla\cdot\mathbf j_0)\big)(x)\,dr.
    \end{equation}
    In particular, the right-hand side is continuous
    by dominated convergence.

        Since $B_{r/8}(x)\subseteq x+\cu_0$, we have
    \begin{equation}\label{e.fr.kernel}
        r\left|
        \big(\nabla^a\psi_r*
        \nabla(\nabla\cdot\mathbf j_0)\big)(x)
        \right|
        \leq Cr\|\nabla^a\psi_r\|_{L^1(\R^d)}
        M_0(x+\cu_0)
        \leq Cr^{1-a}M_0(x+\cu_0).
    \end{equation}
    Consequently, by Minkowski's inequality,
    \begin{align}
        \E[|\nabla^a V_Q^{(0)}(x)|^q]^{\nicefrac{1}{q}}
        \overset{\text{\eqref{e.fr.representation}, \eqref{e.fr.kernel}}}&{\leq}
        \E[|(\nabla^a\varphi*V_Q^{(0)})(x)|^q]^{\nicefrac{1}{q}}
    +C\E[M_0(x+\cu_0)^q]^{\nicefrac{1}{q}}
        \int_0^1r^{1-a}\,dr
        \notag\\
        \overset{\text{\eqref{e.fr.integral}, \eqref{e.first.shell}}}&{\leq}
        C\sqrt q\,\|\nabla^a\varphi\|_{L^2(\R^d)}
        +C\sqrt q
        \leq C\sqrt q.
        \label{e.fr.pointwise}
    \end{align}

        Consequently, for $a\in\{0,1\}$, we obtain
    \begin{align}
        \E[|\nabla^a V_Q^{(k)}(x)|^q]^{\nicefrac{1}{q}}
        \overset{\eqref{e.fr.scaling}}{=}
        3^{\cgamma k-ak}
        \E[|\nabla^a V_{3^{-k}Q}^{(0)}(3^{-k}x)|^q]^{\nicefrac{1}{q}}
        \overset{\eqref{e.fr.pointwise}}{\leq}
        C\sqrt q\,3^{\cgamma k-ak}.
        \label{e.fr.scaled.pointwise}
    \end{align}
    Taking $a=0$ proves \eqref{e.g.fresh.one.shell}.
    Moreover, by the fundamental theorem of calculus
    and Minkowski's inequality,
    \[
        \E[|V_Q^{(k)}(x)-V_Q^{(k)}(y)|^q]^{\nicefrac{1}{q}}
        \leq |x-y|\int_0^1
        \E[|\nabla V_Q^{(k)}(y+t(x-y))|^q]^{\nicefrac{1}{q}}\,dt
        \overset{\eqref{e.fr.scaled.pointwise}}{\leq} C\sqrt q\,3^{\cgamma k}3^{-k}|x-y|.
    \]
    This proves \eqref{e.g.fresh.one.shell.increment}.

        \emph{(c).} By \eqref{e.fr.scaling}, it suffices to
    consider $k=0$. Since $Q\subseteq\cu_M$, we have $\Delta(V_{\cu_M}^{(0)}-V_Q^{(0)})=0$ in $Q$ by \eqref{e.fr.laplacian}.
    Set $B\coloneqq B_{3^m/8}(x)\subseteq Q$.
    By the mean value property of harmonic functions
    and Minkowski's inequality, we obtain
    \[
        \E[|V_{\cu_M}^{(0)}(x)-V_Q^{(0)}(x)|^q]^{\nicefrac{1}{q}}
        \leq \E\biggl[\biggl|\fint_B V_{\cu_M}^{(0)}\biggr|^q\biggr]^{\nicefrac{1}{q}}
        +\E\biggl[\biggl|\fint_B V_Q^{(0)}\biggr|^q\biggr]^{\nicefrac{1}{q}}
        \overset{\eqref{e.fr.integral}}{\leq} C\sqrt q\,|B|^{-\nicefrac{1}{2}}
        \leq C\sqrt q\,3^{-dm/2}.
    \]
    This proves \eqref{e.g.fm.nested}.
\end{proof}

Summing over the fresh shells, we obtain moment bounds for~$\mathbf T_{Q,g}$.
For $Q=z+\cu_m$, $L=m-g$ and $\mathbf T\coloneqq\mathbf T_{Q,g}$,
let $x,y$ and $U$ with $|U|>0$ lie in $Q$ at distance at least
$3^m/4$ from $\partial Q$, with $|x-y|\leq\sqrt d\,3^L$.
By \Cref{a.shells}(i),(iv) and linearity in \Cref{l.first.dirichlet}, the summands in
\eqref{e.g.fresh.T.shells} are independent and symmetric. Thus, by Minkowski's inequality, for $q\geq1$,
\begin{align}
    \E[|(\mathbf T)_U|^q]^{\nicefrac{1}{q}}
    \overset{\text{\eqref{e.g.fresh.hoeffding}, \eqref{e.g.fresh.one.shell}}}&{\leq}
    C\sqrt q\,\shom_L^{-1}\biggl(\sum_{k=L+1}^m3^{2\cgamma k}\biggr)^{\nicefrac{1}{2}}
    \overset{\eqref{e.app.scalar}}{\leq} C\sqrt{q\cgamma g}\,3^{\cgamma g}
    \label{e.g.fresh.moments}
\end{align}
and
\begin{align}
    \E[|\mathbf T(x)-\mathbf T(y)|^q]^{\nicefrac{1}{q}}
    \overset{\text{\eqref{e.g.fresh.one.shell.increment}, \eqref{e.app.scalar}}}&{\leq}
    C\sqrt{q\cgamma}\sum_{j=1}^g3^{-(1-\cgamma)j}
    \leq C\sqrt{q\cgamma}.
    \label{e.g.fresh.increment.T}
\end{align}

The next lemma is the most important step in the computation of the exponent. It says that the fluctuations of~$(V_{\cu_m}^{(k)})_U^t\eta$ in the direction of~$\eta$ carry a fraction~$\frac1{d+2}$ of the variance, up to a small error. As explained
in \Cref{ss.in.exponent}, the reason is that the response~$W$ in the full space satisfies~$\operatorname{Tr}W=0$ and~$\E[W(0)^2]=0$. The first of these identities expresses the skew symmetry of the shells, and the second follows from the first, because the
columns of~$W$ are gradients. Together with isotropy, they determine the covariance up to a constant, which is fixed by~$\cstar$.
\begin{lemma}[One-shell covariance]\label{l.g.fresh.covariance}
Fix $k\leq m$, a unit vector $\eta$ and a set $U\subseteq\cu_m$
of positive volume at distance at least $3^m/4$ from $\partial\cu_m$.
Then
\begin{align}
    & \left|3^{-2\cgamma k}
    \E[|(V_{\cu_m}^{(k)})_U^t\eta|^2]-\cstar\log3\right| +\left|(d+2)3^{-2\cgamma k}
    \E[(\eta\cdot(V_{\cu_m}^{(k)})_U^t\eta)^2]-\cstar\log3\right|\notag\\
    &\quad\leq C\big(3^{-k}\operatorname{diam}U+3^{(k-m)d/2}\big).
    \label{e.g.fm.contractions}
\end{align}
\end{lemma}
\begin{proof}
    By a change of variables, we obtain
    \begin{align*}
        3^{-\cgamma k}(V_{\cu_m}^{(k)})_U
        =\fint_{3^{-k}U}
        3^{-\cgamma k}V_{\cu_m}^{(k)}(3^kx)\,dx
        \overset{\eqref{e.fr.scaling}}{\underset{\mathrm{law}}{=}}
        (V_{\cu_{m-k}}^{(0)})_{3^{-k}U}.
    \end{align*}
    Since $\operatorname{diam}(3^{-k}U)
    =3^{-k}\operatorname{diam}U$, it suffices to
    consider $k=0$.

    For $M\geq m\geq0$ and $|x|_\infty\leq3^m/4$, we have
    \[
        \E[|V_{\cu_M}^{(0)}(x)-V_{\cu_m}^{(0)}(x)|^2]^{\nicefrac{1}{2}}
        \overset{\eqref{e.g.fm.nested}}{\leq} C3^{-dm/2}.
    \]
    For every compact $K\subseteq\R^d$ and sufficiently large $m$,
    $V_{\cu_{m+1}}^{(0)}-V_{\cu_m}^{(0)}$ is harmonic on $K+B_1(0)$,
    since the right-hand sides cancel. By the mean value property,
    \[
        \E\bigl[\sup_{x\in K}
        |V_{\cu_{m+1}}^{(0)}(x)-V_{\cu_m}^{(0)}(x)|\bigr]
        \leq C\int_{K+B_1(0)}
        \E[|V_{\cu_{m+1}}^{(0)}(y)-V_{\cu_m}^{(0)}(y)|]\,dy
        \overset{\eqref{e.g.fm.nested}}{\leq} C|K+B_1(0)|3^{-dm/2}.
    \]
    Taking $K=\overline{\cu_j}$, $j\geq0$, and summing over $m$,
    we obtain almost sure locally uniform convergence to a continuous
    matrix field $W$. By Fatou's lemma and \eqref{e.g.fm.nested},
    for every compact $K\subseteq\R^d$,
    \[
        \lim_{M\to\infty}\sup_{x\in K}
        \E[|V_{\cu_M}^{(0)}(x)-W(x)|^2]^{\nicefrac{1}{2}}=0.
    \]
    For $z\in\R^d$ with $|x-z|_\infty\leq3^m/4$ and $m\geq0$,
    we have $z+\cu_m\subseteq\cu_M$ for sufficiently large $M$.
    Thus, by the triangle inequality,
    \begin{align}
        \E[|W(x)-V_{z+\cu_m}^{(0)}(x)|^2]^{\nicefrac{1}{2}}
        &\leq \E[|W(x)-V_{\cu_M}^{(0)}(x)|^2]^{\nicefrac{1}{2}}
        +\E[|V_{\cu_M}^{(0)}(x)-V_{z+\cu_m}^{(0)}(x)|^2]^{\nicefrac{1}{2}}\notag\\
        \overset{\eqref{e.g.fm.nested}}&{\leq} \E[|W(x)-V_{\cu_M}^{(0)}(x)|^2]^{\nicefrac{1}{2}}
        +C3^{-dm/2} \xrightarrow[M\to\infty]{} C3^{-dm/2}.
        \label{e.fr.limit}
    \end{align}

        By \Cref{l.app.shell}(a), $W$ is centred and
    depends only on $\mathbf j_0$.
    Moreover, by translation of the Dirichlet problem, $V_{x+\cu_m}^{(0)}(x,\omega)
        =V_{\cu_m}^{(0)}(0,\tau_x\omega)$.
    Since the bound in \eqref{e.fr.limit} with $z=x$ is summable
    in $m$, for every fixed $x$, almost surely,
    \begin{align*}
        W(x,\omega)
        \overset{\eqref{e.fr.limit}}{=}
        \lim_{m\to\infty}V_{x+\cu_m}^{(0)}(x,\omega)=\lim_{m\to\infty}V_{\cu_m}^{(0)}(0,\tau_x\omega)=W(0,\tau_x\omega).
    \end{align*}

        Moreover, for every $x,y\in\R^d$,
    \begin{align*}
        \E[|W(x)-W(y)|^2]^{\nicefrac{1}{2}}
        =\lim_{M\to\infty}
        \E[|V_{\cu_M}^{(0)}(x)-V_{\cu_M}^{(0)}(y)|^2]^{\nicefrac{1}{2}}
        \overset{\eqref{e.g.fresh.one.shell.increment}}{\leq}
        C|x-y|.
    \end{align*}

    Since $V_{\cu_M}^{(0)}e_l
    =\nabla F(\cu_M,0,\mathbf j_0e_l,I)$,
    we have
    \[
        \partial_i(V_{\cu_M}^{(0)})_{jl}
        =\partial_j(V_{\cu_M}^{(0)})_{il},
        \qquad
        \nabla\cdot(V_{\cu_M}^{(0)}+\mathbf j_0)=0.
    \]
    Fix $\varphi\in C_c^\infty(\R^d)$ and set
    $K\coloneqq\operatorname{supp}\varphi$.
    For sufficiently large $M$, $K\subseteq\cu_M$ and,
    by Minkowski's inequality,
    \begin{align*}
        \E\biggl[\biggl|\int_K
            (V_{\cu_M}^{(0)}-W)\partial_i\varphi\,dx
        \biggr|^2\biggr]^{\nicefrac{1}{2}}
        &\leq\int_K
        \E[|V_{\cu_M}^{(0)}(x)-W(x)|^2]^{\nicefrac{1}{2}}
        |\partial_i\varphi(x)|\,dx\\
        &\leq\|\partial_i\varphi\|_{L^1(K)}
        \sup_{x\in K}\E[|V_{\cu_M}^{(0)}(x)-W(x)|^2]^{\nicefrac{1}{2}}
        \xrightarrow[M\to\infty]{}0.
    \end{align*}
    By the almost sure locally uniform convergence, we obtain, in the sense of distributions,
    \[
        \partial_i W_{jl}=\partial_j W_{il},
        \qquad
        \nabla\cdot(W+\mathbf j_0)=0.
    \]

    Consequently, for every $\xi\in\R^d$, $\partial_i(W\xi)_j=\partial_j(W\xi)_i$.
    Thus, by the Poincar\'e lemma, there exists
    $w_\xi\in H^1_{\rm loc}(\R^d)$ such that
    $\nabla w_\xi=W\xi$. Moreover,
    \begin{equation}\label{e.fr.poisson}
        -\Delta w_\xi
        =-\nabla\cdot(W\xi)
        =\nabla\cdot(\mathbf j_0\xi)
        \qquad\text{in }\R^d.
    \end{equation}

    Let $f,g$ be centred, square-integrable functions
    of $\mathbf j_0$ and set
    $f_m\coloneqq\E[f\mid\sigma(\mathbf j_0|_{\cu_m})]$
    and $g_m\coloneqq\E[g\mid\sigma(\mathbf j_0|_{\cu_m})]$.
    For $|x|_\infty\geq3^m+\sqrt d$, we have
    $\operatorname{dist}(\cu_m,x+\cu_m)\geq\sqrt d$.
    Thus,
    \[
        \E[f_m(g_m\circ\tau_x)]
        \overset{\text{\Cref{a.shells}(ii)}}{=}
        \E[f_m]\E[g_m]=0.
    \]
    Consequently, by the triangle inequality, stationarity and Cauchy--Schwarz,
    \[
        \limsup_{|x|\to\infty}
        |\E[f(g\circ\tau_x)]|
        \leq \E[|f-f_m|^2]^{\nicefrac{1}{2}}\E[|g|^2]^{\nicefrac{1}{2}}+
        \E[|f_m|^2]^{\nicefrac{1}{2}}\E[|g-g_m|^2]^{\nicefrac{1}{2}} \xrightarrow[m\to\infty]{}0,
    \]
    by the martingale convergence theorem, since
    $\sigma(\mathbf j_0|_{\cu_m}:m\geq0)=\sigma(\mathbf j_0)$.
    Hence,
    \begin{equation}\label{e.fr.decorrelation}
        \E[f(g\circ\tau_x)]
        \xrightarrow[|x|\to\infty]{}0.
    \end{equation}

    If $x\mapsto f\circ\tau_x$ has a harmonic version,
    the mean value property and Fubini's theorem give
    \begin{align*}
        \E[f^2]
        =\E\biggl[f\fint_{B_R(0)}f\circ\tau_x\,dx\biggr]
        =\fint_{B_1(0)}\E[f(f\circ\tau_{Rx})]\,dx
        \overset{\eqref{e.fr.decorrelation}}{\longrightarrow}0
        \qquad\text{as }R\to\infty,
    \end{align*}
    by dominated convergence, since
    $|\E[f(f\circ\tau_{Rx})]|\leq\E[f^2]$.
    Consequently, $f=0$ almost surely.

    Let $\widetilde w_\xi$ be another solution of
    \eqref{e.fr.poisson} with centred, square-integrable gradient
    measurable with respect to $\mathbf j_0$ and stationary in the sense
    that $\nabla\widetilde w_\xi(x,\omega)
    =\nabla\widetilde w_\xi(0,\tau_x\omega)$. Since
    \[
        \Delta\partial_i(w_\xi-\widetilde w_\xi)
        =\partial_i\Delta(w_\xi-\widetilde w_\xi)=0,
    \]
    applying the preceding observation with
    $f=\partial_i(w_\xi-\widetilde w_\xi)(0)$ yields, by stationarity,
    for every $i\in\llbracket1,d\rrbracket$ and $x\in\R^d$,
    \begin{align*}
        \P[\partial_i(w_\xi-\widetilde w_\xi)(x)=0]
        =\P[f\circ\tau_x=0]
        =\P[f=0]=1.
    \end{align*}
    Since $\mathbb Q^d$ is countable, the union bound gives
    $\P[\forall x\in\mathbb Q^d,\ \nabla(w_\xi-\widetilde w_\xi)(x)=0]=1$.
    Since $w_\xi-\widetilde w_\xi$ is harmonic and hence smooth,
    by density of $\mathbb Q^d$ in $\R^d$ we obtain
    $\P[\forall x\in\R^d,\ \nabla w_\xi(x)=\nabla\widetilde w_\xi(x)]=1$.
    Consequently, for every $|\xi|=1$,
    \[
        \E[|W(0)\xi|^2]
        =\E[|\nabla w_\xi(0)|^2]
        \overset{\text{\Cref{a.shells}(v)}}{=}
        \cstar\log3.
    \]

    Moreover, since $We_i=\nabla w_{e_i}$,
    by skew symmetry of $\mathbf j_0$,
    \begin{align*}
        \Delta\operatorname{Tr}W
        =\sum_{i=1}^d\partial_i\Delta w_{e_i}
        \overset{\eqref{e.fr.poisson}}{=}
        -\sum_{i,j=1}^d
        \partial_i\partial_j(\mathbf j_0)_{ji}
        =0.
    \end{align*}
    Applying the preceding observation with
    $f=\operatorname{Tr}W(0)$ yields
    $\operatorname{Tr}W=0$ almost surely.
    Consequently, $\nabla\cdot W^t=\nabla\operatorname{Tr}W=0$.

    Thus, using $\partial_lW_{aj}=\partial_aW_{lj}$ and stationarity,
    we obtain, in the sense of distributions,
    \begin{align*}
        \partial_l\E[(W(0)W(x))_{ij}]
        =\sum_{a=1}^d
        \partial_a\E[W_{ia}(0)W_{lj}(x)]
        =
        \sum_{a=1}^d
        \partial_a\E[W_{ia}(-x)W_{lj}(0)]
        =0.
    \end{align*}
    Consequently, $x\mapsto\E[W(0)W(x)]$ is constant
    and hence
    \[
        \E[W(0)^2]
        =\E[W(0)W(x)]
        \overset{\eqref{e.fr.decorrelation}}{\longrightarrow}0
        \qquad\text{as }|x|\to\infty.
    \]
    Thus $\E[W(0)^2]=0$.

    For every $R\in O(d)$ and $\xi\in\R^d$, we have
    \begin{align*}
        -\Delta(w_{R\xi}\circ R)(x,\omega)
        \overset{\eqref{e.fr.poisson}}{=}
        \nabla\cdot\big(R^t\mathbf j_0(Rx,\omega)R\xi\big)
        =\nabla\cdot\big(\mathbf j_0(x,\omega^R)\xi\big)
    \end{align*}
    and $\nabla(w_{R\xi}\circ R)(x)
        =R^tW(Rx)R\xi$.
    Since $(\tau_{Rx}\omega)^R=\tau_x(\omega^R)$, uniqueness of the
    stationary centred gradient gives
    \begin{equation}\label{e.fr.rotation}
        R^tW(0,\omega)R
        =W(0,\omega^R)
        \overset{\text{\Cref{a.rotation}}}{\underset{\mathrm{law}}{=}}
        W(0,\omega).
    \end{equation}
    Thus, for every $y\in\R^d$, choosing $R\in O(d)$
    such that $y=|y|R\eta$, we obtain
    \begin{equation}\label{e.fr.quartic}
        \E[(y\cdot W(0)y)^2]
        =|y|^4\E[(\eta\cdot R^tW(0)R\eta)^2]
        \overset{\eqref{e.fr.rotation}}{=}|y|^4\E[(\eta\cdot W(0)\eta)^2].
    \end{equation}

    Since $\Delta_y|y|^4=4(d+2)|y|^2$, $\operatorname{Tr}W=0$ and $\E[W(0)^2]=0$,
    applying $\Delta_y$ to \eqref{e.fr.quartic} and evaluating
    at $y=\eta$, we obtain
    \begin{align*}
        (d+2)\E[(\eta\cdot W(0)\eta)^2]
        =\frac12\E[|(W(0)+W(0)^t)\eta|^2]
        =\frac12\E[|W(0)\eta|^2+|W(0)^t\eta|^2].
    \end{align*}

    Moreover, using $We_i=\nabla w_{e_i}$, we obtain
    \begin{align*}
        \E[|W(0)^t\eta|^2]
        \overset{\eqref{e.fr.rotation}}{=}
        \frac1d\sum_{i,j=1}^d\E[|W_{ij}(0)|^2]
        =\frac1d\sum_{j=1}^d\E[|\nabla w_{e_j}(0)|^2]
        \overset{\text{\Cref{a.shells}(v)}}{=}
        \cstar\log3.
    \end{align*}
    By \Cref{a.shells}(v), $\E[|W(0)\eta|^2]=\cstar\log3$ as well.
    Consequently,
    \begin{equation}\label{e.fr.isotropy}
        (d+2)\E[(\eta\cdot W(0)\eta)^2]
        =\E[|W(0)^t\eta|^2]
        =\cstar\log3.
    \end{equation}

    Finally, fixing $x\in U$, by Minkowski's inequality,
    \begin{align}
        \E[|(V_{\cu_m}^{(0)})_U-W(x)|^2]^{\nicefrac{1}{2}}
        &\leq \fint_U\E[|V_{\cu_m}^{(0)}(y)
        -V_{\cu_m}^{(0)}(x)|^2]^{\nicefrac{1}{2}}\,dy
        +
        \E[|V_{\cu_m}^{(0)}(x)-W(x)|^2]^{\nicefrac{1}{2}}\notag\\
        \overset{\text{\eqref{e.g.fresh.one.shell.increment}, \eqref{e.fr.limit}}}&{\leq} C\fint_U|y-x|\,dy+C3^{-dm/2}
        \leq C\big(\operatorname{diam}U+3^{-dm/2}\big).
        \label{e.fr.covariance.comparison}
    \end{align}

    Since $W(x)\overset{\mathrm{law}}{=}W(0)$ and $|\eta|=1$,
    by Cauchy--Schwarz,
    \begin{align*}
        &\left|\E[|(V_{\cu_m}^{(0)})_U^t\eta|^2]-\cstar\log3\right|
        +\left|(d+2)\E[(\eta\cdot(V_{\cu_m}^{(0)})_U^t\eta)^2]
        -\cstar\log3\right|\\
        &\quad\loverset{\eqref{e.fr.isotropy}}{\leq}
        C\E\left[
            \big(|(V_{\cu_m}^{(0)})_U^t\eta|+|W(x)^t\eta|\big)
            |(V_{\cu_m}^{(0)})_U-W(x)|
        \right]\\
        &\quad\leq
        C\left(
            \E[|(V_{\cu_m}^{(0)})_U^t\eta|^2]^{\nicefrac{1}{2}}
            +\E[|W(x)^t\eta|^2]^{\nicefrac{1}{2}}
        \right)
        \E[|(V_{\cu_m}^{(0)})_U-W(x)|^2]^{\nicefrac{1}{2}}\\
        &\quad\loverset{\text{\eqref{e.g.fresh.one.shell}, \eqref{e.fr.isotropy}, \eqref{e.fr.covariance.comparison}}}{\leq}
        C\big(\operatorname{diam}U+3^{-dm/2}\big).
    \end{align*}
    This proves \eqref{e.g.fm.contractions}.
\end{proof}

In order to use this information for moments of large order, we need to keep track of the dependence on~$p$ in our estimates. The following elementary lemma will be used for this purpose. It says that a random variable with Gaussian-type moments
and of size~$p^{-1}$ changes the moments of order~$p$ by at most a constant factor, and that the difference of two such moments is bounded by~$p$ times a distance in~$L^2$.
\begin{lemma}[Comparison of real moments]\label{l.real.taylor}
Let $p\geq2$ and $\E[|Z|^q]^{\nicefrac{1}{q}}\leq K\sqrt q/p$
for $q\in\llbracket1,\lceil3p\rceil\rrbracket$. Then
\begin{equation}\label{e.slopes.binomial}
    \E[(1+|Z|)^{3p}]\leq C(K).
\end{equation}
If $\max\{|G|,|H|\}\leq1+|Z|$, in particular if
$Z=|G-\xi|+|H-\xi|$ with $|\xi|=1$, then
\begin{equation}\label{e.taylor.remainder}
    \E\left[\big||G|^p-|H|^p\big|\right]
    \leq C(K)p\E[|G-H|^2]^{\nicefrac{1}{2}}.
\end{equation}
\end{lemma}
\begin{proof}
     Since $\lceil3p\rceil\leq4p$ and
    $j!\geq(j/e)^j$, for every
    $j\in\llbracket1,\lceil3p\rceil\rrbracket$,
    \[
        \binom{\lceil3p\rceil}{j}
        \leq\frac{(4p)^j}{j!}
        \leq\left(\frac{4ep}{j}\right)^j.
    \]
    Consequently,
    by the binomial theorem,
    \begin{align*}
        \E[(1+|Z|)^{3p}]
        \leq1+\sum_{j=1}^{\lceil3p\rceil}
        \binom{\lceil3p\rceil}{j}\E[|Z|^j]
        \leq1+\sum_{j\geq1}
        \left(\frac{4eK}{\sqrt j}\right)^j
        \leq C(K).
    \end{align*}
    This proves \eqref{e.slopes.binomial}.

      Since $\max\{|G|,|H|\}\leq1+|Z|$, by the
    mean value theorem and Cauchy--Schwarz,
    \begin{align*}
        \E\left[\big||G|^p-|H|^p\big|\right]
        \leq p\E\left[|G-H|(1+|Z|)^{p-1}\right]
        &\leq p\E[|G-H|^2]^{\nicefrac{1}{2}}
        \E[(1+|Z|)^{2p-2}]^{\nicefrac{1}{2}}\\
        \overset{\eqref{e.slopes.binomial}}&{\leq} C(K)p\E[|G-H|^2]^{\nicefrac{1}{2}}.
    \end{align*}
    This proves \eqref{e.taylor.remainder}.
\end{proof}

We now combine the previous estimates. The following proposition says that~$g$ fresh shells multiply the~$p$th moment of the observation vector by~$3^{A_d(p)\cgamma g}$, up to a relative error of order~$p^2\cgamma$. The error does not depend
on~$g$, whereas~$A_d(p)\cgamma g$ is at least~$cp^2\cgamma g$. This is the reason for grouping the scales into blocks: the longer the block, the smaller the relative error in the exponent. The condition~$p^2\cgamma g\leq1$ limits the length
of the block. It ensures that the moments change by at most a constant factor, so that a second-order expansion is accurate. The condition on~$\varrho_L$ says that the molecular diffusivity is negligible.
\begin{proposition}[Interior averages of the fresh shells]\label{l.g.fresh.multiplier}
Fix $\lambda\geq0$. Let $1\leq g=m-L\leq3Jh$, $p\geq2$,
$p^2\cgamma g\leq1$ and $\varrho_L\leq\lambda/h$. Let $U\subseteq\cu_m$ be deterministic with
$|U|>0$, $\operatorname{diam}U\leq\sqrt d\,3^L$ and
$\operatorname{dist}(U,\partial\cu_m)\geq3^m/4$.
For any $\mathcal F_{\leq L}$-measurable vector $\eta$, with $\mathbf T\coloneqq\mathbf T_{\cu_m,g}$,
\begin{equation}\label{e.g.fm.child}
 \left|\E\big[|(I+(\mathbf T)_U)^t\eta|^p\mid\mathcal F_{\leq L}\big]
 -3^{A_d(p)\cgamma g}|\eta|^p\right|
 \leq C(1+\lambda)p^2\cgamma|\eta|^p.
\end{equation}
\end{proposition}
\begin{proof}
    We first prove \eqref{e.g.fm.child} for a deterministic
    unit vector $\eta$ and then extend it to arbitrary
    $\mathcal F_{\leq L}$-measurable vectors $\eta$.
    For $L<k\leq m$, set
    \[
        X_k\coloneqq\shom_L^{-1}(V_{\cu_m}^{(k)})_U^t\eta,
        \qquad
        X\coloneqq\sum_{k=L+1}^m X_k
        \overset{\eqref{e.g.fresh.T.shells}}{=}
        (\mathbf T)_U^t\eta.
    \]
    By \Cref{a.shells}(i),(iv), \Cref{l.app.shell}(a)
    and the linearity in \Cref{l.first.dirichlet}, the $X_k$
    are independent and $X_k\overset{\mathrm{law}}{=}-X_k$.

    Since $|\eta|=1$ and
    $\cgamma(k-L)\leq\cgamma g\leq p^{-2}\leq\nf14$,
    by H\"older's inequality and Tonelli's theorem,
    for every $q\geq1$,
    \[
        \E[|X_k|^q]^{\nicefrac{1}{q}}
        \leq \shom_L^{-1}
        \biggl(\fint_U\E[|V_{\cu_m}^{(k)}(x)|^q]\,dx\biggr)^{\nicefrac{1}{q}}
        \overset{\eqref{e.g.fresh.one.shell}}{\leq} C\sqrt q\,\shom_L^{-1}3^{\cgamma k}
        \overset{\eqref{e.app.scalar}}{\leq} C\sqrt{q\cgamma}\,3^{\cgamma(k-L)}
        \leq C\sqrt{q\cgamma}
    \]
    and
    \begin{align}
        \E[|X|^q]^{\nicefrac{1}{q}}
        \overset{\eqref{e.g.fresh.moments}}&{\leq}
        C\sqrt{q\cgamma g}\,3^{\cgamma g}
        \leq C\sqrt{q\cgamma g}.
        \label{e.fr.moments}
    \end{align}

        Since $p^2\cgamma g\leq1$ and
    $j!\geq(j/e)^j$, we obtain
    \begin{equation}\label{e.fr.exponential}
        \E[e^{2p|X|}]
        = 1+\sum_{j=1}^\infty
        \frac{(2p)^j}{j!}\E[|X|^j]
        \overset{\eqref{e.fr.moments}}{\leq} 1+\sum_{j=1}^\infty
        \frac{(Cp\sqrt{j\cgamma g})^j}{j!}
        \leq 1+\sum_{j=1}^\infty
        \left(\frac{C}{\sqrt j}\right)^j
        \leq C.
    \end{equation}

    Moreover, since $\eta\cdot X=\sum_{k=L+1}^m\eta\cdot X_k$
    and the $\eta\cdot X_k$ are independent and symmetric,
    \begin{align}
        \left|\log\E[e^{p\eta\cdot X}]-\frac{p^2}{2}\E[(\eta\cdot X)^2]\right|
        \overset{\text{\eqref{e.g.fresh.hoeffding}, \eqref{e.fr.moments}}}&{\leq}
        Cp^4\sum_{k=L+1}^m\cgamma^2
        =Cp^4\cgamma^2g.
        \label{e.fr.logmoment}
    \end{align}

    Since $|\eta|=1$, by the fundamental theorem of calculus,
    we obtain
    \begin{align}
        |\eta+X|^p-e^{p\eta\cdot X}
        &= \int_0^1\frac{d}{dt}
        \left(e^{p(1-t)\eta\cdot X}|\eta+tX|^p\right)\,dt\notag\\
        &= p\int_0^1 t e^{p(1-t)\eta\cdot X}|\eta+tX|^{p-2}
        \left(|X|^2-2(\eta\cdot X)^2-t(\eta\cdot X)|X|^2\right)\,dt.
        \label{e.fr.moment.identity}
    \end{align}
    Here $|\eta+tX|^{p-2}=1$ for $p=2$.

        For every $t\in[0,1]$, since $|\eta|=1$,
    \[
        1-pt|X|
        \leq(1-t|X|)_+^p
        \leq|\eta+tX|^{p-2}
        \leq(1+t|X|)^{p-2}
        \leq e^{pt|X|},
    \]
    where we used the convexity of $s\mapsto(1-s)_+^p$
    in the first inequality.
    Thus, since $|\eta\cdot X|\leq|X|$ and
    $|e^s-1|\leq|s|e^{|s|}$,
    \begin{equation}\label{e.fr.factor}
        \left|e^{p(1-t)\eta\cdot X}|\eta+tX|^{p-2}-1\right|
        \leq e^{p(1-t)\eta\cdot X}
        \left||\eta+tX|^{p-2}-1\right|
        +\left|e^{p(1-t)\eta\cdot X}-1\right|
        \leq p|X|e^{p|X|}.
    \end{equation}
    Consequently,
    \begin{align}
        & \left|\E[|\eta+X|^p]-\E[e^{p\eta\cdot X}]
        -\frac p2\E[|X|^2-2(\eta\cdot X)^2]\right|\notag\\
        &\quad\loverset{\eqref{e.fr.moment.identity}}{\leq} p\int_0^1t\,\E\left[
        \left|e^{p(1-t)\eta\cdot X}|\eta+tX|^{p-2}-1\right|
        |X|^2
        \right]\,dt\notag\\
        &\qquad\quad +
        p\int_0^1t^2\,\E\left[
        e^{p(1-t)\eta\cdot X}|\eta+tX|^{p-2}|\eta\cdot X||X|^2
        \right]\,dt\notag\\
        &\quad\loverset{\eqref{e.fr.factor}}{\leq} Cp^2\E[|X|^3e^{p|X|}]
        \leq Cp^2\E[|X|^6]^{\nicefrac{1}{2}}
        \E[e^{2p|X|}]^{\nicefrac{1}{2}}
        \overset{\text{\eqref{e.fr.moments}, \eqref{e.fr.exponential}}}{\leq} Cp^2(\cgamma g)^{\nicefrac{3}{2}}.
        \label{e.fr.moment.error}
    \end{align}

        Since $\E[X]=0$ and $|\eta|=1$, by Jensen's
    inequality, $\E[|\eta+X|^p]\geq1$ and
    $\E[e^{p\eta\cdot X}]\geq1$. Moreover,
    \begin{align}
        \max\{\E[|\eta+X|^p],\E[e^{p\eta\cdot X}]\}
        \leq \E[e^{p|X|}]
        \leq 1+p\E[|X|e^{p|X|}]
        &\leq 1+p\E[|X|^2]^{\nicefrac{1}{2}}
        \E[e^{2p|X|}]^{\nicefrac{1}{2}}\notag\\
        \overset{\text{\eqref{e.fr.moments}, \eqref{e.fr.exponential}}}&{\leq} 1+Cp\sqrt{\cgamma g}.
        \label{e.fr.moment.upper}
    \end{align}
    Furthermore, since $p\sqrt{\cgamma g}\leq1$,
    \begin{equation}\label{e.fr.moment.difference}
        \left|\E[|\eta+X|^p]-\E[e^{p\eta\cdot X}]\right|
        \overset{\eqref{e.fr.moment.error}}{\leq} \frac p2\E[|X|^2]+Cp^2(\cgamma g)^{\nicefrac{3}{2}}
        \overset{\eqref{e.fr.moments}}{\leq} Cp\cgamma g.
    \end{equation}

        Since $|s^{-1}-1|\leq s-1$ for $s\geq1$,
    by the mean value theorem applied to
    $s\mapsto\log s-s$, we obtain
    \begin{align}
        & \left|
        \log\E[|\eta+X|^p]-\log\E[e^{p\eta\cdot X}]
        -\big(\E[|\eta+X|^p]-\E[e^{p\eta\cdot X}]\big)
        \right|\notag\\
        &\quad\loverset{\eqref{e.fr.moment.upper}}{\leq} Cp\sqrt{\cgamma g}
        \left|\E[|\eta+X|^p]-\E[e^{p\eta\cdot X}]\right|
        \overset{\eqref{e.fr.moment.difference}}{\leq} Cp^2(\cgamma g)^{\nicefrac{3}{2}}.
        \label{e.fr.log.difference}
    \end{align}
    Consequently, by the triangle inequality and since
    $p^2\cgamma g\leq1$ and $\cgamma g^3\leq C\cgamma h^3\leq1$,
    we obtain
    \begin{align}
        \left|\log\E[|\eta+X|^p]
        -\frac p2\E[|X|^2+(p-2)(\eta\cdot X)^2]\right|
        \overset{\text{\eqref{e.fr.log.difference}, \eqref{e.fr.moment.error}, \eqref{e.fr.logmoment}}}&{\leq}
        Cp^2(\cgamma g)^{\nicefrac{3}{2}}+Cp^4\cgamma^2g
        \notag\\
        &\leq Cp^2\cgamma.
        \label{e.fr.log.quadratic}
    \end{align}

        For every $L<k\leq m$, by the definition of $\varrho_L$,
    \begin{align}
        \left|\frac{\cstar3^{2\cgamma k}}
        {\cgamma\shom_L^2}-1\right|
        &= \left|
        \frac{3^{2\cgamma(k-L)}}{1+\varrho_L}
        \frac{\nu^2+\cstar\cgamma^{-1}3^{2\cgamma L}}
        {\shom_L^2}-1
        \right|\notag\\
        &\leq \frac{3^{2\cgamma(k-L)}}{1+\varrho_L}
        \left|\frac{\nu^2+\cstar\cgamma^{-1}3^{2\cgamma L}}
        {\shom_L^2}-1\right|
        +\left|\frac{3^{2\cgamma(k-L)}}{1+\varrho_L}-1\right|\notag\\
        \overset{\eqref{e.app.scalar}}&{\leq} C\left(
        \sqrt\cgamma|\log\cgamma|
        +\cgamma g+\varrho_L
        \right)
        \leq \frac{C(1+\lambda)}h,
        \label{e.fr.scalar.estimate}
    \end{align}
    since $g\leq3Jh$ and $\varrho_L\leq\lambda/h$.
    Since $X_k=\shom_L^{-1}(V_{\cu_m}^{(k)})_U^t\eta$,
    by the triangle inequality,
    \begin{align}
        & \left|\E[|X_k|^2]-\cgamma\log3\right|
        +\left|(d+2)\E[(\eta\cdot X_k)^2]-\cgamma\log3\right|\notag\\
        &\quad\leq \left|\E[|X_k|^2]-\frac{\cstar3^{2\cgamma k}}{\shom_L^2}\log3\right|
        +\left|(d+2)\E[(\eta\cdot X_k)^2]
        -\frac{\cstar3^{2\cgamma k}}{\shom_L^2}\log3\right| +2\cgamma\log3
        \left|\frac{\cstar3^{2\cgamma k}}{\cgamma\shom_L^2}-1\right|\notag\\
        &\quad\loverset{\eqref{e.g.fm.contractions}}{\leq} C\frac{3^{2\cgamma k}}{\shom_L^2}
        \big(3^{-k}\operatorname{diam}U+3^{(k-m)d/2}\big)
        +2\cgamma\log3
        \left|\frac{\cstar3^{2\cgamma k}}{\cgamma\shom_L^2}-1\right|\notag\\
        &\quad\loverset{\text{\eqref{e.app.scalar}, \eqref{e.fr.scalar.estimate}}}{\leq} C\cgamma\left(
        3^{L-k}+3^{(k-m)d/2}
        +\frac{1+\lambda}{h}
        \right),
        \label{e.fr.shell.variance}
    \end{align}
    since $\operatorname{diam}U\leq\sqrt d\,3^L$ and
    $3^{2\cgamma(k-L)}\leq3^{2\cgamma g}\leq C$.

        Since the $X_k$ are independent and centred,
    \[
        \E[|X|^2+(p-2)(\eta\cdot X)^2]
        =\sum_{k=L+1}^m
        \E[|X_k|^2+(p-2)(\eta\cdot X_k)^2].
    \]
    Consequently, since
    $\tfrac p2\bigl(1+\tfrac{p-2}{d+2}\bigr)=A_d(p)$,
    by the triangle inequality,
    \begin{align}
        & \left|\log\E[|\eta+X|^p]
        -(\log3)A_d(p)\cgamma g\right|\notag\\
        &\quad\loverset{\eqref{e.fr.log.quadratic}}{\leq} Cp^2\cgamma
        +\frac p2\sum_{k=L+1}^m
        \bigg(
        \left|\E[|X_k|^2]-\cgamma\log3\right| +
        \frac{p-2}{d+2}
        \left|(d+2)\E[(\eta\cdot X_k)^2]
        -\cgamma\log3\right|
        \bigg)\notag\\
        &\quad\loverset{\eqref{e.fr.shell.variance}}{\leq} Cp^2\cgamma\biggl(
        1+\sum_{k=L+1}^m
        \left(
        3^{L-k}+3^{(k-m)d/2}
        +\frac{1+\lambda}{h}
        \right)
        \biggr)
        \leq C(1+\lambda)p^2\cgamma,
        \label{e.fr.log.multiplier}
    \end{align}
    since $g=m-L\leq3Jh$.

        Since $p^2\cgamma g\leq1$ and $A_d(p)\leq Cp^2$, we have
    $\max\{\E[|\eta+X|^p],3^{A_d(p)\cgamma g}\}\leq C$ by \eqref{e.fr.moment.upper}.
    Thus, by the mean value theorem,
    \begin{align*}
        \left|\E[|(I+(\mathbf T)_U)^t\eta|^p]
        -3^{A_d(p)\cgamma g}\right|
        \leq C\left|
        \log\E[|\eta+X|^p]
        -(\log3)A_d(p)\cgamma g\right|
        \overset{\eqref{e.fr.log.multiplier}}{\leq}
        C(1+\lambda)p^2\cgamma.
    \end{align*}
    Consequently, by homogeneity, for every
    deterministic $v\in\R^d$,
    \begin{equation}\label{e.fr.deterministic}
        \left|\E[|(I+(\mathbf T)_U)^tv|^p]
        -3^{A_d(p)\cgamma g}|v|^p\right|
        \leq C(1+\lambda)p^2\cgamma|v|^p.
    \end{equation}
    Finally, by \Cref{a.shells}(i) and
    \eqref{e.g.fresh.T.shells},
    $(\mathbf T)_U$ is independent of $\mathcal F_{\leq L}$.
    Thus, for every $\mathcal F_{\leq L}$-measurable
    vector $\eta$,
    \begin{align*}
        \left|\E\left[
            |(I+(\mathbf T)_U)^t\eta|^p
            \mid\mathcal F_{\leq L}
        \right]-3^{A_d(p)\cgamma g}|\eta|^p\right|
        &=
        \left.
        \left|\E[|(I+(\mathbf T)_U)^tv|^p]
        -3^{A_d(p)\cgamma g}|v|^p\right|
        \right|_{v=\eta}\\
        \overset{\eqref{e.fr.deterministic}}&{\leq}
        C(1+\lambda)p^2\cgamma|\eta|^p.
    \end{align*}
    This proves \eqref{e.g.fm.child}.
\end{proof}

\section{Local regularity}\label{s.count}
In this section we prove a regularity estimate for solutions with arbitrary boundary values and forcing. It is a variant of the anomalous regularization estimate of~\cite{ABK26}, and it says that the normalized oscillation
of a solution grows by at most a factor of~$3^{C\sqrt\cgamma(K-i)}$ when we zoom in from the scale~$3^K$ to the scale~$3^i$. The exponent~$C\sqrt\cgamma$ is much larger than the true growth rate of the moments, but the estimate is valid
simultaneously for all solutions, all points and all cutoffs. The random constant~$D_W$ depends only on the environment, and it has bounded moments up to an order~$c\cgamma^{-\nicefrac{1}{2}}$, which is larger than the orders~$p$ that we consider.

\smallskip

The proof is an application of \Cref{l.iteration}. We must bound the sum of the homogenization errors~$\varepsilon_j$ over the scales, uniformly over the centres of the cubes, and for this we use the estimate of~\cite{ABK26} on the density of bad scales.
\begin{proposition}[Localized regularity]\label{p.localized.regularity}
Fix $z\in\R^d$ and $K\in\Z$ and set $W\coloneqq z+\cu_{K+1}$.
There exists a random variable $D_W\geq1$ with
\begin{equation}\label{e.local.regularity.moment}
 \E[D_W^{1/(C\sqrt\cgamma)}]\le2 .
\end{equation}
Simultaneously for $L\ge K$ and every normalized pair $(u,\mathbf g)$
on $W$ for $\mathbf a_L$, if $x,y\in z+\cu_K$ and $i\le K$, then
\begin{align}
 M(x+\cu_i,u)&\le C3^{C\sqrt\cgamma(K-i)}D_W
    \label{e.local.regularity.oscillation}
\end{align}
and
\begin{align}
    3^{-\nicefrac{i}{2}}|u(x)-u(y)|&\leq C|x-y|_\infty^{\nicefrac{1}{2}}
 3^{C\sqrt\cgamma(K-i)}D_W
 \qquad(|x-y|_\infty\leq3^i).\label{e.local.regularity.point}
\end{align}
\end{proposition}
\begin{proof}
     For $i\leq K-2$, set
    \[
        A_i\coloneqq
        \max_{w\in z+(3^i\Z^d\cap\cu_K)}
        \sum_{j=i+1}^K
        \bigl(
            1\wedge
            \sup_{L\geq j}
            \mathcal E_{1/16,\infty,2}
            (w+\cu_j;\mathbf a_L-H_{w+\cu_j,L},\shom_j)
        \bigr).
    \]
    Fix a constant $a=a(d,\cstar)$ sufficiently large and set
    \[
        D_W\coloneqq
        \exp\bigl(
            a\sup_{i\leq K-2}(A_i-a(K-i)\sqrt\cgamma)_+
        \bigr).
    \]
    By \Cref{l.meas}(b), $D_W$ is measurable.
    For $t\geq0$, set
    $\theta\coloneqq
    \tfrac12a\sqrt\cgamma\bigl(1+t/(K-i)\bigr)$.

        By stationarity, we may assume $z=0$.
    If $\theta\leq\nf12$, since $\theta\geq C\sqrt\cgamma$,
    we apply \cite[Proposition~4.8]{ABK26}
    with $s=\nf1{16}$, $m=K$, $n=i+1$ and $\delta=\theta$.
    Let $Z_K(s,\theta)$ be the random variable given there.
    For $w\in3^i\Z^d\cap\cu_K$, write
    $\mathcal G_j\coloneqq\mathcal G(j,w;s,s\sqrt\theta)$ for the good events of
    \cite[Definition~4.1]{ABK26}.
    Since $1\wedge X\leq X\indc_{\mathcal G_j}+\indc_{\mathcal G_j^c}$
    for every $X\geq0$, on $\{Z_K(s,\theta)\leq K-i-1\}$ we obtain
    \begin{align*}
        A_i
        &\leq
        \max_w\sum_{j=i+1}^K
        \sup_{L\geq j}
        \mathcal E_{1/16,\infty,2}
        (w+\cu_j;\mathbf a_L-H_{w+\cu_j,L},\shom_j)
        \indc_{\mathcal G_j}
        +\max_w\sum_{j=i+1}^K\indc_{\mathcal G_j^c}\\
        \overset{\text{\cite[(4.34)--(4.35)]{ABK26}}}&{\leq}
        (K-i)\theta+(K-i)\theta
        =a\sqrt\cgamma(K-i+t).
    \end{align*}
    For $\theta>\nf12$, we simply use
    $A_i\leq K-i\leq2(K-i)\theta$.

        Consequently, for $\theta\leq\nf12$, since
    $K-i-1\geq\tfrac12(K-i)$, we obtain
    \begin{align}
        \P[A_i>a\sqrt\cgamma(K-i+t)]
        \leq \P[Z_K(s,\theta)\geq K-i]
        \overset{\text{\cite[(4.33)]{ABK26}}}&{\leq} C\exp\left(
        -\frac{(K-i-1)\theta^2}{C\cgamma}
        \right)\notag\\
        &\leq C\exp\left(
        -\frac{a^2(K-i+t)^2}{C(K-i)}
        \right).
        \label{e.local.regularity.grid}
    \end{align}
    For $\theta>\nf12$, the left-hand side vanishes.

        Consequently, by the definition of $D_W$ and
    the union bound,
    \begin{align}
        \P[D_W>e^{a^2\sqrt\cgamma t}]
        &= \P\biggl[
        \bigcup_{i\leq K-2}
        \left\{A_i>a\sqrt\cgamma(K-i+t)\right\}
        \biggr]\notag\\
        &\leq \sum_{i\leq K-2}
        \P[A_i>a\sqrt\cgamma(K-i+t)]
        \overset{\eqref{e.local.regularity.grid}}{\leq} C\sum_{i\leq K-2}
        \exp\left(-\frac{a^2(K-i+t)^2}{C(K-i)}\right)\notag\\
        &\leq Ce^{-2a^2t/C}
        \sum_{i\leq K-2}e^{-a^2(K-i)/C}
        \leq e^{-2t},
        \label{e.local.regularity.tail}
    \end{align}
    for sufficiently large $a$.

        Since $D_W\geq1$, by the layer cake formula
    and the change of variables $\rho=e^t$, we obtain
    \begin{align*}
        \E[D_W^{1/(a^2\sqrt\cgamma)}]
        = 1+\int_1^\infty
        \P[D_W^{1/(a^2\sqrt\cgamma)}>\rho]\,d\rho
        = 1+\int_0^\infty
        e^t\P[D_W>e^{a^2\sqrt\cgamma t}]\,dt
        \overset{\eqref{e.local.regularity.tail}}&{\leq} 1+\int_0^\infty e^{-t}\,dt\\
        &= 2.
    \end{align*}
    This proves \eqref{e.local.regularity.moment}.

        Let $(u,\mathbf g)$ be a normalized pair on $W$
    for $\mathbf a_L$, $L\geq K$.
    For $i\leq K-2$ and $x\in\cu_K$, choose
    $w\in3^i\Z^d\cap\cu_K$ such that
    $|x-w|_\infty\leq3^i/2$.
    Since
    $x+\cu_i\subseteq w+\cu_{i+1}
    \subseteq w+\cu_K\subseteq W$,
    we obtain
    \begin{align*}
        M(x+\cu_i,u)
        \overset{\eqref{e.local.volume}}&{\leq} CM(w+\cu_{i+1},u)
        \overset{\eqref{e.common.iteration}}{\leq} C\mathcal N_{w+\cu_K}(u,\mathbf g)e^{aA_i}
        \overset{\text{\eqref{e.local.volume}, \eqref{e.budget.descent}}}{\leq} C\mathcal N_W(u,\mathbf g)e^{aA_i}\\
        &\leq Ce^{a^2(K-i)\sqrt\cgamma}D_W
        \leq C3^{C\sqrt\cgamma(K-i)}D_W.
    \end{align*}
    For $i\in\{K-1,K\}$, \eqref{e.local.volume}
    suffices. This proves \eqref{e.local.regularity.oscillation}.

        Let $x,y\in\cu_K$ with $0<|x-y|_\infty\leq3^i$
    and choose $r\leq i$ such that $3^{r-1}<|x-y|_\infty\leq3^r$.
    Set $w\coloneqq\tfrac12(x+y)$.
    For every $v\in\{x,y\}$, since
    $|v-w|_\infty\leq3^r/2$, we have
    \[
        \frac{v+w}{2}+\cu_{r-1}
        \overset{\eqref{e.cube.inclusion}}{\subseteq}
        (v+\cu_r)\cap(w+\cu_r).
    \]
    Consequently,
    \begin{align}
        |(u)_{v+\cu_r}-(u)_{w+\cu_r}|
        &\leq
        |(u)_{v+\cu_r}-(u)_{\frac{v+w}{2}+\cu_{r-1}}|+
        |(u)_{\frac{v+w}{2}+\cu_{r-1}}-(u)_{w+\cu_r}|\notag\\
        \overset{\eqref{e.local.volume}}&{\leq}
        C3^r\big(M(v+\cu_r,u)+M(w+\cu_r,u)\big).
        \label{e.local.regularity.means}
    \end{align}

    Since $u$ is continuous in $W$, telescoping
    the averages at $x$ and $y$, we obtain
    \begin{align*}
        |u(x)-u(y)|
        &\leq \sum_{v\in\{x,y\}}
        \sum_{j\leq r}
        |(u)_{v+\cu_{j-1}}-(u)_{v+\cu_j}|+
        \sum_{v\in\{x,y\}}
        |(u)_{v+\cu_r}-(u)_{w+\cu_r}|\\
        \overset{\text{\eqref{e.local.volume}, \eqref{e.local.regularity.means}}}&{\leq} C\sum_{j\leq r}3^j
        \sum_{v\in\{x,w,y\}}M(v+\cu_j,u)
        \overset{\eqref{e.local.regularity.oscillation}}{\leq} CD_W\sum_{j\leq r}
        3^j3^{C\sqrt\cgamma(K-j)}\\
        &\leq CD_W3^{C\sqrt\cgamma(K-i)}
        3^{\nicefrac{i}{2}}|x-y|_\infty^{\nicefrac{1}{2}},
    \end{align*}
    since $C\sqrt\cgamma\leq\nf12$, $j\leq r\leq i$ and
    $3^{r-1}<|x-y|_\infty$.
    This proves \eqref{e.local.regularity.point}.
\end{proof}

Since $D_W$ depends on all the shells, it is in general not $\mathcal F_{\leq K}$-measurable.
Below we use only its moments.

\section{Spatial moments on nested cubes}\label{s.maximal}
In this section we prove the estimate~\eqref{e.in.spatial}, which will allow us to bound the errors in the induction by the structure function itself. We recall the difficulty. The errors are products of the observations with small random
factors, which depend on the same shells. If we separate the two by H\"older's inequality in each cell, then we need moments of the observations of an order larger than~$p$, and these are much larger than~$\mathscr S_p$, precisely because the solution
is intermittent. Instead, we first average over the cells and then apply H\"older's inequality to the spatial averages. The main result is \Cref{p.maximal.function}, which says that, up to a factor of~$C^p$, the second moment of the spatial average of the~$p$th powers is
bounded by the square of the structure function at the same order~$p$, even after we take the supremum over all normalized solutions.

\smallskip
Throughout this section take
\begin{equation}\label{e.order.gaps}
 2\le p\le(\cgamma h)^{-\nicefrac{1}{2}},\qquad
 p\sqrt\cgamma\le h^{-\nicefrac{1}{2}},\qquad
 \sqrt{p\cgamma}\le(\cgamma/h)^{\nicefrac{1}{4}}.
\end{equation}
In auxiliary moment bounds $q$ may range from $1$ to any fixed multiple of $p$,
adjusting $C$ and the upper bound on $\cgamma$ accordingly. In particular,
\begin{equation}\label{e.order.small}
 \E[D_W^q]^{\nicefrac{1}{q}}\overset{\eqref{e.local.regularity.moment}}{\le}2,\qquad
 3^{-h}\leq\sqrt\cgamma,\qquad h^4\sqrt{p\cgamma}\to0 .
\end{equation}

Until the end of the proof of \Cref{l.inc.induction}, fix either observation in \eqref{e.inc.vector}
with $|e'|=1$ and write $\eta(z,m,y)$ for the chosen vector.
Use $R=I$ in $T_{y+\cu_j}$ of \Cref{d.structure}, replacing
$e'\cdot(\nabla u)_{x+\cu_n}$ by $r^{-1}(u(x_\upsilon+re')-u(x_\upsilon))$
for increments. In both cases write
\begin{equation}\label{e.obs.moment}
 \mathscr S_p(m)\coloneqq\E\biggl[\avsum_{y\in3^n\Z^d\cap(z+\cu_{m-2})}|\eta(z,m,y)|^p\biggr] .
\end{equation}
For cells this agrees with \eqref{e.cell.definition} by \eqref{e.cell.identity}.

For $g_0\in\llbracket n+2,n+h+1\rrbracket$ set
\begin{equation}\label{e.max.ladder}
    g_b\coloneqq g_0+bh,\qquad b\geq0.
\end{equation}
We say that the following condition holds through $k$ if, for $0\leq a\leq b\leq k$,
\begin{equation}\label{e.max.history}
    \tfrac12\leq\mathscr S_p(n+2),\qquad
    \max\{\mathscr S_p(n+2),\mathscr S_p(g_a)\}
    \leq2\mathscr S_p(g_b)<\infty.
\end{equation}

For any $y+\cu_j$ put $F_\xi\coloneqq F(y+\cu_j,\xi,0,\mathbf a_j)$.
For $j\geq n+2$ and $y\in3^{j-2}\Z^d$, average over
$x\in3^n\Z^d\cap(y+\cu_{j-2})$.
Since $|\eta(y,j,x)|\leq\sum_{l=1}^d|\eta(y,j,x)\cdot e_l|$,
by \eqref{e.inc.vector}, Cauchy--Schwarz and Minkowski's inequality,
we obtain
\begin{equation}\label{e.max.elementary.means}
    T_{y+\cu_j}(F_\xi)^{\nicefrac{1}{p}}
    =\biggl(\avsum_x|\eta(y,j,x)\cdot\xi|^p\biggr)^{\nicefrac{1}{p}}
    \leq|\xi|\biggl(\avsum_x|\eta(y,j,x)|^p\biggr)^{\nicefrac{1}{p}}
    \leq|\xi|\sum_{l=1}^d T_{y+\cu_j}(F_{e_l})^{\nicefrac{1}{p}}.
\end{equation}

We first consider the solutions with affine boundary values. The following lemma says that their size is controlled by the slope, and that they are nearly affine in the whole cube if the homogenization error is small.
\begin{lemma}[Affine data]\label{l.max.elementary}
For every $y+\cu_j$ and $\xi\in\R^d$,
\begin{equation}\label{e.max.affine.defect}
    \mathcal N_{y+\cu_j}(F_\xi,0)\leq\sqrt d\,|\xi|,\qquad
    M(y+\cu_j,F_\xi-\ell_\xi)\leq C|\xi|(1\wedge\mathcal E_{1/16,\infty,2}(y+\cu_j;\mathbf a_j,\shom_j)).
\end{equation}
\end{lemma}
\begin{proof}
     By the maximum principle,
    \[
        \inf_{y+\cu_j}\ell_\xi
        \leq F_\xi
        \leq\sup_{y+\cu_j}\ell_\xi.
    \]
    The average $(F_\xi)_{y+\cu_j}$ is in the same interval. Consequently,
    \begin{align*}
        \max\left\{
            \mathcal N_{y+\cu_j}(F_\xi,0),
            M(y+\cu_j,F_\xi-\ell_\xi)
        \right\}
        \leq3^{-j}\operatorname{osc}_{y+\cu_j}\ell_\xi
        \leq\sqrt d\,|\xi|.
    \end{align*}

        Since $F_\xi-\ell_\xi\in H^1_0(y+\cu_j)$ and
    $\Delta\ell_\xi=0$, the harmonic replacement of
    $F_\xi$ is $\ell_\xi$. Thus, for
    $\mathcal E_{1/16,\infty,2}(y+\cu_j;\mathbf a_j,\shom_j)\leq1$,
    \begin{align*}
        M(y+\cu_j,F_\xi-\ell_\xi)
        \leq 3^{-j}\|F_\xi-\ell_\xi\|_{\underline L^2(y+\cu_j)}
        \overset{\eqref{e.app.harmonic.comparison}}&{\leq} C\mathcal E_{1/16,\infty,2}(y+\cu_j;\mathbf a_j,\shom_j)
        \sqrt{\frac{\nu}{\shom_j}}
        \|\nabla F_\xi\|_{\underline L^2(y+\cu_j)}\\
        \overset{\text{\eqref{e.local.cell.energy}, \eqref{e.local.inherit}}}&{\leq} C|\xi|\mathcal E_{1/16,\infty,2}(y+\cu_j;\mathbf a_j,\shom_j).
    \end{align*}
    This proves \eqref{e.max.affine.defect}.
\end{proof}

We next consider the restriction of a general solution on a cube~$W$ to a smaller cube~$V$, and compare it to solutions on~$V$ for the field~$\mathbf a_i$, in which the shells above the scale of~$V$ have been removed. By skew symmetry, the removed shells can be
written as a forcing term.
Let $W=y+\cu_j$, $V=z+\cu_i$ with $z\in y+\cu_{j-2}$
and $j-i\geq h$. Thus $V\subseteq y+\cu_{j-1}$.
For a solution pair $(u,\mathbf g)$ on $W$ for $\mathbf a_j$ and
any $\mathbf a_i$-harmonic $v$ on $V$, we have in $V$
\begin{align}
    -\nabla\cdot\mathbf a_i\nabla(u-v)
    &=\nabla\cdot\big(\mathbf g+(\mathbf k_j-\mathbf k_i)\nabla u\big)
    \overset{\eqref{e.mean.skew}}{=}\nabla\cdot\mathbf g'
    \label{e.local.tl.equations}
\end{align}
where
\begin{align}
    \mathbf g'&\coloneqq\mathbf g+
    [\nabla\cdot(\mathbf k_j-\mathbf k_i)](u-(u)_V).
    \label{e.max.forcing}
\end{align}

The following lemma says that, on the smaller cube, every normalized solution is close to a solution with affine boundary values, with slope given by the best affine approximation. The error is of order~$\sqrt{q\cgamma}$ if the two scales are sufficiently
separated. The point is that the solutions with affine boundary values form a finite-dimensional space, and that the moments of their observations are given by the structure function.
\begin{lemma}[Restriction and affine approximation]\label{l.max.recursion}
For each $q$ between $1$ and a fixed multiple of $p$ there exists a random variable $D_{W,V}\geq1$ with
\begin{equation}\label{e.max.restriction}
    \E[D_{W,V}^q]^{\nicefrac{1}{q}}\leq C3^{C\sqrt\cgamma(j-i)}
\end{equation}
such that, simultaneously for every normalized pair
$(u,\mathbf g)$ on $W$ for $\mathbf a_j$, with
$v=F(V,\nabla\ell(u,V),0,\mathbf a_i)$,
\begin{align}
    \delta_i(V,\mathbf g'-\mathbf g)
    &\leq\sqrt{q\cgamma}\,D_{W,V},\label{e.max.drift}\\
    |\nabla\ell(u,V)|&\leq D_{W,V},\label{e.max.affine.approximation}\\
    \mathcal N_V(u-v,\mathbf g')
    &\leq\big(3^{-(j-i)/4}+\sqrt{q\cgamma}\big)D_{W,V}.
    \label{e.max.child.budget}
\end{align}
\end{lemma}
\begin{proof}
    Since $z\in y+\cu_{j-2}$ and
    $V\subseteq y+\cu_{j-1}$, applying
    \Cref{p.localized.regularity} with $K=j-1$,
    we obtain
    \begin{align}
        & |\nabla\ell(u,V)|
        +\max_{i\leq l<j}M(z+\cu_l,u)
        +3^{-\nicefrac{i}{2}}[u]_{C^{0,\nicefrac{1}{2}}(V)}\notag\\
        &\quad\loverset{\eqref{e.local.pythagoras}}{\leq} (1+\sqrt{12})\max_{i\leq l<j}M(z+\cu_l,u)
        +3^{-\nicefrac{i}{2}}[u]_{C^{0,\nicefrac{1}{2}}(V)}
        \overset{\text{\eqref{e.local.regularity.oscillation}, \eqref{e.local.regularity.point}}}{\leq} C3^{C\sqrt\cgamma(j-i)}D_W.
        \label{e.max.child.slope}
    \end{align}

        Set
    \begin{align*}
        X&\coloneqq
        \shom_i^{-1}\sum_{a=1}^2
        3^{ai}\|\nabla^a(\mathbf k_j-\mathbf k_i)\|_{L^\infty(V)}
        +\mathcal E_{1/16,\infty,2}(V;\mathbf a_i,\shom_i)\\
        &\quad+\sum_{l=i+1}^{j-1}3^{-(l-i)}
        \mathcal E_{1/16,\infty,2}(z+\cu_l;\mathbf a_j-H_{z+\cu_l,j},\shom_l).
    \end{align*}
    Since
    $\|u-(u)_V\|_{L^\infty(V)}
    \leq C3^{\nicefrac{i}{2}}[u]_{C^{0,\nicefrac{1}{2}}(V)}$,
    by the product rule, we obtain
    \begin{align}
        \delta_i(V,\mathbf g'-\mathbf g)
        \overset{\eqref{e.max.forcing}}{\leq} C3^{-\nicefrac{i}{2}}[u]_{C^{0,\nicefrac{1}{2}}(V)}
        \shom_i^{-1}\sum_{a=1}^2
        3^{ai}\|\nabla^a(\mathbf k_j-\mathbf k_i)\|_{L^\infty(V)}
        &\leq C3^{-\nicefrac{i}{2}}[u]_{C^{0,\nicefrac{1}{2}}(V)}X\notag\\
        \overset{\eqref{e.local.regularity.point}}&{\leq} C3^{C\sqrt\cgamma(j-i)}D_WX.
        \label{e.max.child.drift}
    \end{align}

        Since $z+\cu_{j-1}\subseteq W$ and
    $\delta_j(W,\mathbf g)\leq1$, applying
    \Cref{l.iteration} on $z+\cu_{j-1}$, we obtain
    \begin{align}
        E(u,V)
        \overset{\eqref{e.local.fit.weighted}}&{\leq}
        C3^{-(j-1-i)}E(u,z+\cu_{j-1})
        +C3^{-(j-1-i)/4}\delta_{j-1}(z+\cu_{j-1},\mathbf g)
        \notag\\
        &\quad+
        C\sum_{l=i+1}^{j-1}3^{-(l-i)}
        \mathcal E_{1/16,\infty,2}(z+\cu_l;\mathbf a_j-H_{z+\cu_l,j},\shom_l)M(z+\cu_l,u)
        \notag\\
        \overset{\text{\eqref{e.local.pythagoras}, \eqref{e.budget.descent}}}&{\leq}
        C\left(3^{-(j-i)}
        +X\right)\max_{i\leq l<j}M(z+\cu_l,u)
        +C3^{-(j-i)/4}
        \notag\\
        \overset{\eqref{e.local.regularity.oscillation}}&{\leq}
        C3^{C\sqrt\cgamma(j-i)}D_W
        \left(3^{-(j-i)/4}+X\right).
        \label{e.max.child.excess}
    \end{align}

    Since $(u-\ell(u,V))_V=0$ by \eqref{e.local.affine.optimality} and
    $\mathcal E_{1/16,\infty,2}(V;\mathbf a_i,\shom_i)\leq X$, we obtain
    \begin{align*}
        \mathcal N_V(u-v,\mathbf g')
        &\leq E(u,V)+M(V,v-\ell(u,V))
        +\delta_i(V,\mathbf g)
        +\delta_i(V,\mathbf g'-\mathbf g)\\
        \overset{\text{\eqref{e.max.affine.defect}, \eqref{e.budget.descent}}}&{\leq}
        E(u,V)+C|\nabla\ell(u,V)|X
        +2\cdot3^{-(j-i)/4}
        +\delta_i(V,\mathbf g'-\mathbf g)\\
        \overset{\text{\eqref{e.max.child.slope}, \eqref{e.max.child.drift}, \eqref{e.max.child.excess}}}&{\leq}
        C3^{C\sqrt\cgamma(j-i)}D_W
        \left(3^{-(j-i)/4}+X\right).
    \end{align*}

        Consequently, taking
    \[
        D_{W,V}\coloneqq
        C3^{C\sqrt\cgamma(j-i)}D_W
        \left(1+\frac{X}{\sqrt{q\cgamma}}\right)
    \]
    yields \eqref{e.max.drift}--\eqref{e.max.child.budget}.
    By \Cref{l.meas}(b), $X$ and hence $D_{W,V}$ are measurable.

    Moreover, by Minkowski's inequality,
    \begin{align}
        \E[X^{2q}]^{1/(2q)}
        \overset{\text{\eqref{e.shell.derivative.tail}, \eqref{e.errors.normalized}}}&{\leq}
        C\sqrt{q\cgamma}
        \biggl(1+\sum_{l=i+1}^{j-1}3^{-(l-i)}\biggr)
        \leq C\sqrt{q\cgamma}.
        \label{e.max.child.X}
    \end{align}
    Thus, by H\"older's inequality,
    \[
        \E[D_{W,V}^q]^{\nicefrac{1}{q}}
        \leq C3^{C\sqrt\cgamma(j-i)}
        \E[D_W^{2q}]^{1/(2q)}
        \left(1+\frac{\E[X^{2q}]^{1/(2q)}}{\sqrt{q\cgamma}}\right)
        \overset{\text{\eqref{e.order.small}, \eqref{e.max.child.X}}}{\leq} C3^{C\sqrt\cgamma(j-i)}.
    \]
    This proves \eqref{e.max.restriction}.
\end{proof}

We now introduce the random variable in~\eqref{e.in.spatial}, which is the largest spatial average of the observations among all of the normalized solutions on a cube.
For $W=y+\cu_j$ as in \Cref{d.structure}, take the supremum for each realization,
\begin{equation}\label{e.max.sup}
 R_W\coloneqq\sup\big\{T_W(u)^{\nicefrac{1}{p}}:(u,\mathbf g)
 \text{ normalized on }W\text{ for }\mathbf a_j\big\}.
\end{equation}
For fixed boundary data and bounded forcing, \eqref{e.dirichlet.lift} gives
convergence of both observations. For a normalized pair, dividing
$(u_{\mathbf b},\mathbf g)$ by $1\vee\mathcal N_W(u_{\mathbf b},\mathbf g)\to1$
preserves convergence. Thus $R_W$ is lower semicontinuous on each closed
set in \Cref{l.first.dirichlet}, hence measurable in the shells through $j$
restricted to $W$.
Since $K_x\subseteq y+\cu_{j-1}$ by \Cref{l.obs} and
$\sup_{w,w'\in K_x}|w-w'|_\infty\leq3^{n+1}$, taking $i=n+1$ gives
\begin{align}
    R_W&\leq\sup_{(u,\mathbf g)}\max_{x\in3^n\Z^d\cap(y+\cu_{j-2})}
    T_{x+\cu_{n+2}}(u)^{\nicefrac{1}{p}}\notag\\
    \overset{\eqref{e.max.general.observation}}&{\leq}
    C3^{-n}\sup_{(u,\mathbf g)}\max_{x\in3^n\Z^d\cap(y+\cu_{j-2})}
    \operatorname{osc}_{K_x}u
    \overset{\eqref{e.local.regularity.point}}{\leq}
    C3^{C\sqrt\cgamma(j-n)}D_W,
    \label{e.max.base.point}
\end{align}
where both suprema are as in \eqref{e.max.sup}.

The estimate~\eqref{e.max.base.point} is a crude bound, since it grows with the number of scales. We use it only for cells which are close to each other. The following proposition is the main result of this section. To prove it, we write the square
of the spatial average as a double sum over pairs of cells. If two cells are far apart, then they lie in disjoint cubes in which the environments are independent, and on each of these cubes we may replace the solution by one with affine
boundary values, by \Cref{l.max.recursion}. The pairs of cells which are close to each other are treated using~\eqref{e.max.base.point}, and there are few of them.

\smallskip

The second estimate~\eqref{e.weighted.spatial} is the form in which the proposition will be applied. It allows us to separate the observations from any random factor~$X$, whether or not it is independent of them, and to keep the
structure function of order~$p$ on the right side.
\begin{proposition}[Second moment of the spatial average]\label{p.maximal.function}
For the scales in \eqref{e.max.ladder},
\begin{equation}\label{e.max.spatial}
 \max_{0\le a\le k}\E[R_{\cu_{g_a}}^{2p}]^{1/(2p)}
 \le C\max\bigl\{1,\max_{0\le a\le k}\mathscr S_p(g_a)^{\nicefrac{1}{p}}\bigr\}.
\end{equation}
Under \eqref{e.max.history} through $k$, for $y\in3^{g_k-2}\Z^d$ and every nonnegative random variable $X$,
\begin{equation}\label{e.weighted.spatial}
    \E[(X R_{y+\cu_{g_k}})^p]^{\nicefrac{1}{p}}
    \leq \E[X^{2p}]^{1/(2p)}\E[R_{y+\cu_{g_k}}^{2p}]^{1/(2p)}
    \leq C\E[X^{2p}]^{1/(2p)}\mathscr S_p(g_k)^{\nicefrac{1}{p}}.
\end{equation}
\end{proposition}
\begin{proof}
    Set
    \begin{align*}
        A&\coloneqq\max\bigl\{1,
        \max_{0\leq a\leq k}
        \E[R_{\cu_{g_a}}^{2p}]^{1/(2p)}\bigr\},\\
        B&\coloneqq\max\bigl\{1,
        \max_{0\leq a\leq k}
        \mathscr S_p(g_a)^{\nicefrac{1}{p}}\bigr\}.
    \end{align*}
    Since for every $0\leq a\leq k$,
    \begin{align*}
        \E[R_{\cu_{g_a}}^{2p}]^{1/(2p)}
        \overset{\eqref{e.max.base.point}}{\leq}
        C3^{C\sqrt\cgamma(g_a-n)}
        \E[D_{\cu_{g_a}}^{2p}]^{1/(2p)}
        \overset{\eqref{e.order.small}}{\leq}
        C3^{C\sqrt\cgamma(g_a-n)}<\infty,
    \end{align*}
    we have $A<\infty$.
    We may assume $A>1$ and fix $b\in\llbracket0,k\rrbracket$
    such that $A=\E[R_{\cu_{g_b}}^{2p}]^{1/(2p)}$.

    For $0\leq a<b$ and
    $z\in3^{g_a-2}\Z^d\cap\cu_{g_b-2}$,
    by stationarity,
    $\E[R_{z+\cu_{g_a}}^{2p}]^{1/(2p)}
    =\E[R_{\cu_{g_a}}^{2p}]^{1/(2p)}\leq A$.
    Since $g_b-g_a=(b-a)h\geq h$ by \eqref{e.max.ladder},
    we apply \Cref{l.max.recursion} with $q=8p$.
    Moreover, for sufficiently small $\cgamma$,
    \begin{equation}\label{e.max.scale.gap}
        3^{-(g_b-g_a)/4}+\sqrt{8p\cgamma}
        \overset{\eqref{e.order.gaps}}{\leq}
        3^{-\nicefrac{h}{4}}\big(1+C\cgamma^{1/16}h^{-\nicefrac{1}{4}}\big)
        \leq 2\cdot3^{-\nicefrac{h}{4}}.
    \end{equation}

        For every normalized pair $(u,\mathbf g)$
    on $\cu_{g_b}$ for $\mathbf a_{g_b}$, let $v\coloneqq F\big(z+\cu_{g_a},
        \nabla\ell(u,z+\cu_{g_a}),0,\mathbf a_{g_a}\big)$.
    By Minkowski's inequality,
    \begin{align}
        T_{z+\cu_{g_a}}(u)^{\nicefrac{1}{p}}
        &\leq
        T_{z+\cu_{g_a}}(v)^{\nicefrac{1}{p}}
        +T_{z+\cu_{g_a}}(u-v)^{\nicefrac{1}{p}}
        \notag\\
        \overset{\text{\eqref{e.max.elementary.means}, \eqref{e.max.sup}}}&{\leq}
        |\nabla\ell(u,z+\cu_{g_a})|
        \biggl(
            \avsum_{x\in3^n\Z^d\cap(z+\cu_{g_a-2})}
            |\eta(z,g_a,x)|^p
        \biggr)^{\nicefrac{1}{p}}
+\mathcal N_{z+\cu_{g_a}}(u-v,\mathbf g')
        R_{z+\cu_{g_a}}
        \notag\\
        \overset{\text{\eqref{e.max.affine.approximation}, \eqref{e.max.child.budget}, \eqref{e.max.scale.gap}}}&{\leq}
        D_{\cu_{g_b},z+\cu_{g_a}}
        \biggl(
            \biggl(
                \avsum_{x\in3^n\Z^d\cap(z+\cu_{g_a-2})}
                |\eta(z,g_a,x)|^p
            \biggr)^{\nicefrac{1}{p}}
            +2\cdot3^{-\nicefrac{h}{4}}R_{z+\cu_{g_a}}
        \biggr)
        \notag\\
        &\eqqcolon
        D_{\cu_{g_b},z+\cu_{g_a}}Z_{z+\cu_{g_a}}.
        \label{e.max.child.factor}
    \end{align}

        Taking $\xi=e_1,\ldots,e_d$ in
    \Cref{l.max.elementary}, we obtain
    \begin{align*}
        Z_{z+\cu_{g_a}}
        \overset{\eqref{e.max.elementary.means}}{\leq}
        \sum_{l=1}^d
        T_{z+\cu_{g_a}}\big(
            F(z+\cu_{g_a},e_l,0,\mathbf a_{g_a})
        \big)^{\nicefrac{1}{p}}
        +2\cdot3^{-\nicefrac{h}{4}}R_{z+\cu_{g_a}}
        \overset{\text{\eqref{e.max.affine.defect}, \eqref{e.max.sup}}}{\leq}
        CR_{z+\cu_{g_a}}.
    \end{align*}
    Consequently, by H\"older's and Minkowski's inequalities,
    \begin{align}
        \E[Z_{z+\cu_{g_a}}^{4p/3}]^{3/(2p)}
        \leq \E[Z_{z+\cu_{g_a}}^{2p}]^{1/(2p)}
        \E[Z_{z+\cu_{g_a}}^p]^{\nicefrac{1}{p}}
        \overset{\text{\eqref{e.obs.moment}, \eqref{e.max.child.factor}}}&{\leq} CA\left(
        \mathscr S_p(g_a)^{\nicefrac{1}{p}}
        +2\cdot3^{-\nicefrac{h}{4}}A
        \right)\notag\\
        &\leq CA\left(B+3^{-\nicefrac{h}{4}}A\right).
        \label{e.max.child.moment}
    \end{align}

    In the double sum defining $T_{\cu_{g_b}}(u)^2$, we split
    the pairs $x,x'\in3^n\Z^d\cap\cu_{g_b-2}$ according to whether
    \[
        |x-x'|_\infty>(2+\sqrt d)3^{g_0}
        \qquad\text{or}\qquad
        |x-x'|_\infty\leq(2+\sqrt d)3^{g_0}.
    \]
    In the first case, since
    $|x-x'|_\infty<3^{g_b-2}<(2+\sqrt d)3^{g_b}$
    and $(g_a)_{a=0}^b$ is strictly increasing by \eqref{e.max.ladder},
    there exists a unique $a\in\llbracket0,b-1\rrbracket$ such that
    \begin{equation}\label{e.max.pair.distance}
        (2+\sqrt d)3^{g_a}<|x-x'|_\infty
        \leq(2+\sqrt d)3^{g_{a+1}}.
    \end{equation}
    By \eqref{e.cube.grid}, there exist unique
    $z,z'\in3^{g_a-2}\Z^d\cap\cu_{g_b-2}$ such that
    $x\in z+\cu_{g_a-2}$ and $x'\in z'+\cu_{g_a-2}$.
    Consequently, by the triangle inequality,
    \begin{align*}
        |z-z'|_\infty
        &\geq |x-x'|_\infty-3^{g_a-2}
        \overset{\eqref{e.max.pair.distance}}{\geq}
        (1+\sqrt d)3^{g_a},\\
        |z-z'|_\infty
        &\leq |x-x'|_\infty+3^{g_a-2}
        \overset{\eqref{e.max.pair.distance}}{\leq}
        (3+\sqrt d)3^{g_{a+1}}.
    \end{align*}
    Thus,
    \[
        \operatorname{dist}
        (z+\cu_{g_a},z'+\cu_{g_a})
        \geq |z-z'|_\infty-3^{g_a}
        \geq\sqrt d\,3^{g_a}.
    \]
    Hence, by \Cref{l.meas}(a) and \Cref{l.obs},
    $Z_{z+\cu_{g_a}}$ and $Z_{z'+\cu_{g_a}}$
    are independent.

        Consequently, by independence and stationarity,
    \begin{align*}
        \E\left[
        (Z_{z+\cu_{g_a}}Z_{z'+\cu_{g_a}})^{4p/3}
        \right]^{3/(4p)}
        = \E[Z_{z+\cu_{g_a}}^{4p/3}]^{3/(4p)}
        \E[Z_{z'+\cu_{g_a}}^{4p/3}]^{3/(4p)}
        &= \E[Z_{z+\cu_{g_a}}^{4p/3}]^{3/(2p)}\\
        \overset{\eqref{e.max.child.moment}}&{\leq} CA\left(B+3^{-\nicefrac{h}{4}}A\right).
    \end{align*}
    Thus, by H\"older's inequality,
    \begin{align}
        &\E\left[
            \left(
                D_{\cu_{g_b},z+\cu_{g_a}}
                D_{\cu_{g_b},z'+\cu_{g_a}}
                Z_{z+\cu_{g_a}}Z_{z'+\cu_{g_a}}
            \right)^p
        \right]^{\nicefrac{1}{p}}
        \notag\\
        &\quad\leq
        \E[D_{\cu_{g_b},z+\cu_{g_a}}^{8p}]^{1/(8p)}
        \E[D_{\cu_{g_b},z'+\cu_{g_a}}^{8p}]^{1/(8p)}
        \E\left[
            (Z_{z+\cu_{g_a}}Z_{z'+\cu_{g_a}})^{4p/3}
        \right]^{3/(4p)}
        \notag\\
        &\quad\loverset{\text{\eqref{e.max.restriction}, \eqref{e.max.child.moment}}}{\leq}
        C3^{C\sqrt\cgamma(g_b-g_a)}
        A\left(B+3^{-\nicefrac{h}{4}}A\right).
        \label{e.max.separated.moment}
    \end{align}

        Moreover, for every $z\in3^{g_a-2}\Z^d\cap\cu_{g_b-2}$,
    we have
    \[
        \#\left\{
        z'\in3^{g_a-2}\Z^d\cap\cu_{g_b-2}:
        |z-z'|_\infty\leq(3+\sqrt d)3^{g_{a+1}}
        \right\}
        \leq \left(
        1+\frac{2(3+\sqrt d)3^{g_{a+1}}}{3^{g_a-2}}
        \right)^d
        \overset{\eqref{e.max.ladder}}{\leq} C3^{dh}.
    \]
    Since $\#(3^{g_a-2}\Z^d\cap\cu_{g_b-2})
    =3^{d(g_b-g_a)}$, there are at most
    $C3^{d(g_b-g_a)}3^{dh}$ such pairs $(z,z')$.

    In the second case, for every
    $x\in3^n\Z^d\cap\cu_{g_b-2}$, we have
    \begin{equation}\label{e.max.nearby.pairs}
        \frac{
        \#\left\{
        x'\in3^n\Z^d\cap\cu_{g_b-2}:
        |x-x'|_\infty\leq(2+\sqrt d)3^{g_0}
        \right\}
        }{\#(3^n\Z^d\cap\cu_{g_b-2})}
        \leq \frac{C3^{d(g_0-n)}}{3^{d(g_b-2-n)}}
        \overset{\eqref{e.max.ladder}}{\leq} C3^{-dbh}.
    \end{equation}

    Since $3^n\Z^d\cap(x+\cu_n)=\{x\}$ for $x\in3^n\Z^d\cap\cu_{g_b-2}$,
    $T_{x+\cu_{n+2}}(u)$ is the summand at $x$ in $T_{\cu_{g_b}}(u)$.
    Thus, we obtain
    \begin{align*}
        T_{\cu_{g_b}}(u)^2
        &=\avsum_{x,x'\in3^n\Z^d\cap\cu_{g_b-2}}
        \indc_{\{|x-x'|_\infty>(2+\sqrt d)3^{g_0}\}}
        T_{x+\cu_{n+2}}(u)T_{x'+\cu_{n+2}}(u)\\
        &\quad+\avsum_{x,x'\in3^n\Z^d\cap\cu_{g_b-2}}
        \indc_{\{|x-x'|_\infty\leq(2+\sqrt d)3^{g_0}\}}
        T_{x+\cu_{n+2}}(u)T_{x'+\cu_{n+2}}(u)\\
        \overset{\text{\eqref{e.cube.grid}, \eqref{e.max.nearby.pairs}, \eqref{e.max.base.point}}}&{\leq}
        \sum_{a=0}^{b-1}3^{-2d(g_b-g_a)}
        \sum_{\substack{
            z,z'\in3^{g_a-2}\Z^d\cap\cu_{g_b-2}\\
            (1+\sqrt d)3^{g_a}\leq|z-z'|_\infty\leq(3+\sqrt d)3^{g_{a+1}}
        }}
        T_{z+\cu_{g_a}}(u)T_{z'+\cu_{g_a}}(u)\\
        &\quad+C^p3^{-dbh+Cp\sqrt\cgamma(g_b-n)}
        D_{\cu_{g_b}}^{2p}.
    \end{align*}
    Consequently, taking the supremum over all
    normalized pairs $(u,\mathbf g)$ on $\cu_{g_b}$,
    \begin{align}
        &R_{\cu_{g_b}}^{2p}\notag\\
        &\quad\loverset{\text{\eqref{e.max.sup}, \eqref{e.max.child.factor}}}{\leq}
        \sum_{a=0}^{b-1}3^{-2d(g_b-g_a)}
        \sum_{\substack{
            z,z'\in3^{g_a-2}\Z^d\cap\cu_{g_b-2}\\
            (1+\sqrt d)3^{g_a}\leq|z-z'|_\infty\leq(3+\sqrt d)3^{g_{a+1}}
        }}
        \left(
            D_{\cu_{g_b},z+\cu_{g_a}}
            D_{\cu_{g_b},z'+\cu_{g_a}}
            Z_{z+\cu_{g_a}}Z_{z'+\cu_{g_a}}
        \right)^p
        \notag\\
        &\quad+
        C^p3^{-dbh+Cp\sqrt\cgamma(g_b-n)}
        D_{\cu_{g_b}}^{2p}.
        \label{e.max.pair.sum}
    \end{align}

        Taking expectations in \eqref{e.max.pair.sum}
    and recalling that there are at most
    $C3^{d(g_b-g_a)}3^{dh}$ such pairs $(z,z')$,
    we obtain
    \begin{align*}
        A^{2p}
        &= \E[R_{\cu_{g_b}}^{2p}]\\
        \overset{\text{\eqref{e.max.separated.moment}, \eqref{e.order.small}}}&{\leq} C^pA^p\left(B+3^{-\nicefrac{h}{4}}A\right)^p
        \sum_{a=0}^{b-1}
        3^{-2d(g_b-g_a)}
        3^{d(g_b-g_a)}3^{dh}
        3^{Cp\sqrt\cgamma(g_b-g_a)} +
        C^p3^{-dbh+Cp\sqrt\cgamma(g_b-n)}\\
        \overset{\eqref{e.max.ladder}}&{\leq} C^pA^p\left(B+3^{-\nicefrac{h}{4}}A\right)^p
        \sum_{a=0}^{b-1}
        3^{-d(b-a-1)h+Cp\sqrt\cgamma(b-a)h} +
        C^p3^{-dbh+Cp\sqrt\cgamma(b+1)h},
    \end{align*}
    since $g_b-g_a=(b-a)h$ and
    $g_b-n\leq(b+1)h+1\leq2(b+1)h$.

        Since $A,B\geq1$, changing variables
    $l=b-a-1$ and including the last term
    as the summand corresponding to $l=b$, we obtain
    \begin{align*}
        A^2
        \leq CA\left(B+3^{-\nicefrac{h}{4}}A\right)
        \biggl(
        \sum_{l=0}^b
        3^{-dlh+Cp\sqrt\cgamma(l+1)h}
        \biggr)^{\nicefrac{1}{p}}
        \overset{\eqref{e.order.gaps}}&{\leq} C3^{C\sqrt\cgamma h}A
        \left(B+3^{-\nicefrac{h}{4}}A\right)
        \biggl(
        \sum_{l=0}^\infty3^{-dlh/2}
        \biggr)^{\nicefrac{1}{p}}\\
        &\leq CAB+\frac12A^2,
    \end{align*}
    since $Cp\sqrt\cgamma\leq Ch^{-\nicefrac{1}{2}}\leq d/2$,
    $\sqrt\cgamma h\to0$ and $h\to\infty$.
    Absorbing the last term yields $A\leq CB$,
    proving \eqref{e.max.spatial}.

     Moreover, by definition of $B$,
    \begin{equation}\label{e.max.spatial.history}
        B^p
        \overset{\eqref{e.max.history}}{\leq}
        \max\{1,2\mathscr S_p(g_k)\}
        \overset{\eqref{e.max.history}}{\leq}
        4\mathscr S_p(g_k).
    \end{equation}
    Consequently, by Cauchy--Schwarz and stationarity,
    \begin{align*}
        \E[(XR_{y+\cu_{g_k}})^p]^{\nicefrac{1}{p}}
        \leq \E[X^{2p}]^{1/(2p)}
        \E[R_{y+\cu_{g_k}}^{2p}]^{1/(2p)}
        \overset{\eqref{e.max.spatial}}&{\leq} CB\E[X^{2p}]^{1/(2p)}\\
        \overset{\eqref{e.max.spatial.history}}&{\leq} C\E[X^{2p}]^{1/(2p)}\mathscr S_p(g_k)^{\nicefrac{1}{p}}.
    \end{align*}
    This proves \eqref{e.weighted.spatial}.
\end{proof}
\section{Local comparison and propagation of affine defects}\label{s.local}
In this section we compare the solution in a large cube to the solutions in smaller cubes, and we justify the linearization in the fresh shells which was used in \Cref{s.fresh.analysis}. The basic estimate is \Cref{l.local.shell}, which says that the solution is
well-approximated by the linear response. In \Cref{ss.local.two.level} we apply it on two successive levels, and in \Cref{ss.fresh.defect} we use it to compute the structure function on the first scales, which is the base case of the induction.

\smallskip

With $C_0=C_0(d,\cstar)\ge\max\{256,3J\}$ sufficiently large, assume
\begin{equation}\label{e.local.range}
 0<\cgamma\leq C_0^{-1},\qquad p\geq2,\qquad p^2\cgamma h\leq C_0^{-1}.
\end{equation}
Thus \eqref{e.order.gaps} holds and $3Jh\cgamma\leq\nf{1}{2}$. As in \Cref{s.maximal}, $q$ may range
from $1$ to any fixed multiple of $p$ in auxiliary estimates.
For $0\le k'-k\le 3Jh$,
\begin{equation}\label{e.local.sigma}
 \tfrac12\shom_k\le\shom_{k'}\overset{\eqref{e.diffusivity}}{\le}4\shom_k,\qquad
 (\shom_k^{-1}+\shom_{k'}^{-1})3^{\cgamma k'}
 \overset{\eqref{e.diffusivity}}{\le}8\cstar^{-\nicefrac{1}{2}}\sqrt\cgamma .
\end{equation}

For $w\in H^1(x+\cu_i)$ let $\mathcal H_{x+\cu_i}w$ solve
\[
    \Delta \mathcal H_{x+\cu_i}w=0\quad\text{in }x+\cu_i,\qquad
    \mathcal H_{x+\cu_i}w=w\quad\text{on }\partial(x+\cu_i).
\]
Thus $w-\mathcal H_{x+\cu_i}w\in H^1_0(x+\cu_i)$. In \eqref{e.local.split.chain}
we take $v_i=\mathcal H_{x+\cu_i}w$ on $x+\cu_i$ and write
\[
    r(x+\cu_i,w)\coloneqq
    3^{-i}\|w-\mathcal H_{x+\cu_i}w\|_{\underline L^2(x+\cu_i)}.
\]

We begin with some preliminary estimates, which bound the energy of a solution on a subcube and its distance to harmonic and to affine functions.
Let $x\in z_0+\cu_{m_0-2}$ and $S=x+\cu_j$.
For $3\leq m_0-j\leq\cgamma^{-\nicefrac{1}{2}}$ and a solution pair $(U,\mathbf g)$
on $z_0+\cu_{m_0}$ for $\mathbf a_{m_0}$, subtract $H_{x+\cu_{j+2},m_0}$.
Since $\sqrt\cgamma(m_0-j)\leq1$,
\begin{align*}
    &\sqrt{\frac{\nu}{\shom_j}}\|\nabla U\|_{\underline L^2(S)}\\
    &\quad\loverset{\text{\eqref{e.local.caccioppoli.forced}, \eqref{e.budget.fractional}, \eqref{e.diffusivity}}}{\leq}
    C(1+\mathcal E_{1/16,\infty,2}(x+\cu_{j+2};\mathbf a_{m_0}-H_{x+\cu_{j+2},m_0},\shom_{j+2}))^4\mathcal N_{x+\cu_{j+2}}(U,\mathbf g)\\
    &\quad\loverset{\text{\eqref{e.local.regularity.oscillation}, \eqref{e.budget.descent}}}{\leq}
    C(1+\mathcal E_{1/16,\infty,2}(x+\cu_{j+2};\mathbf a_{m_0}-H_{x+\cu_{j+2},m_0},\shom_{j+2}))^4D_{z_0+\cu_{m_0}}\mathcal N_{z_0+\cu_{m_0}}(U,\mathbf g).
\end{align*}
Thus, by H\"older's inequality at orders $8q,8q,2q$,
\begin{equation}\label{e.local.forced.energy}
    \sqrt{\frac{\nu}{\shom_j}}
    \E[\|\nabla U\|_{\underline L^2(S)}^{4q/3}]^{3/(4q)}
    \overset{\text{\eqref{e.errors.normalized}, \eqref{e.order.small}}}{\leq}
    C\E[\mathcal N_{z_0+\cu_{m_0}}(U,\mathbf g)^{2q}]^{1/(2q)}.
\end{equation}

By H\"older's inequality, \eqref{e.local.forced.energy} also holds with $q$ in place of $4q/3$ on the left.
For $U=F(z_0+\cu_{m_0},\eta,0,\mathbf a_{m_0})$ with possibly random $\eta$,
the right side is at most $C\E[|\eta|^{2q}]^{1/(2q)}$ by \Cref{l.max.elementary}.
This bound extends to $j=m_0-2,m_0-1$ and $S=z_0+\cu_{m_0}$
by volume comparison, \eqref{e.local.cell.energy}, \eqref{e.diffusivity}
and \eqref{e.errors.normalized}.
Subtracting $H_{S,m_0}$ and applying H\"older's inequality at orders $4q$ and $4q/3$, we obtain
\begin{align}
    &\sqrt{\frac{\nu}{\shom_j}}\E[\|\nabla U\|_{\underline L^2(S)}^q]^{\nicefrac{1}{q}}
    +\frac{\E[r(S,U)^q]^{\nicefrac{1}{q}}}{\sqrt{q\cgamma}}\notag\\
    &\quad\loverset{\text{\eqref{e.app.harmonic.comparison}, \eqref{e.errors.normalized}}}{\leq}
    C\sqrt{\frac{\nu}{\shom_j}}\E[\|\nabla U\|_{\underline L^2(S)}^{4q/3}]^{3/(4q)}
    \overset{\eqref{e.local.forced.energy}}{\leq}
    C\E[|\eta|^{2q}]^{1/(2q)}.\label{e.local.energy.osc}
\end{align}
Since $\mathcal H_{z_0+\cu_{m_0}}U=\ell_\eta$,
$M(z_0+\cu_{m_0},U-\ell_\eta)\leq r(z_0+\cu_{m_0},U)$.
Thus, using $r(S,U-\ell_\eta)=r(S,U)$ and summing over the scales,
\begin{equation}\label{e.local.osc.defect}
    \E[M(S,U-\ell_\eta)^q]^{\nicefrac{1}{q}}
    \overset{\text{\eqref{e.local.split.chain}, \eqref{e.local.energy.osc}}}{\leq}
    C(1+m_0-j)\sqrt{q\cgamma}\,\E[|\eta|^{2q}]^{1/(2q)}.
\end{equation}

Let $1\leq m_0-L\leq3Jh\leq\cgamma^{-\nicefrac{1}{2}}$ and $1\leq q\leq t$
with $t$ at most a fixed multiple of $p$.
Let $\zeta\geq0$ be $\mathcal F_{\leq L}$-measurable
with $\E[\zeta]=1$ and $\E[\zeta^2]\leq C_\zeta^t$ for a given $C_\zeta\geq1$.
In this section the constants may also depend on $C_\zeta$ and on the constant
in the bound assumed for $\eta-\xi$ in \Cref{l.local.shell}.

In the following lemma, the solution~$U$ is compared to the linear response~$v_{z_0+\cu_{m_0},m_0-L,\xi}$, in which the shells up to~$L$ have been replaced by the effective diffusivity~$\shom_L$. It says that the difference~$w$ is close to a harmonic function in every cube of scale~$i>L$.
There are two sources of error. The first term on the right side of~\eqref{e.local.fresh.comparison} is the homogenization error of the field~$\mathbf a_L$ on a cube of side~$3^i$, which becomes smaller as~$i-L$ grows. The second is the product of the size of the fresh shells and another small quantity, each of order~$\sqrt\cgamma$ up to powers of~$h$. We also allow a weight~$\zeta$ which depends only on the shells up to~$L$. In \Cref{s.slopes}, it will be the~$p$th power of the observations. The last assertion is an improvement for the difference of two comparisons: the first term is then
multiplied by the energy of the difference~$U_1-U_2$, which is small in our application.
\begin{lemma}[Local comparison with the fresh shells]\label{l.local.shell}
Let $L<i\leq m_0$, $x\in z_0+\cu_{m_0-2}$ and
$x+\cu_i\subseteq z_0+\cu_{m_0}$.
For $U=F(z_0+\cu_{m_0},\eta,0,\mathbf a_{m_0})$, $|\xi|=1$ and
$\E[|\eta-\xi|^{32t}]^{1/(32t)}\leq C\sqrt{t\cgamma h}$, put
$w\coloneqq U-v_{z_0+\cu_{m_0},m_0-L,\xi}-\ell_{\eta-\xi}$. Then
\begin{equation}\label{e.local.fresh.comparison}
    \E[\zeta r(x+\cu_i,w)^q]^{\nicefrac{1}{q}}
    \leq C\sqrt{t\cgamma}\big(3^{-(i-L)/J}+\sqrt\cgamma\big)
    \sqrt{\frac{\nu}{\shom_L}}\E[\|\nabla U\|_{\underline L^2(x+\cu_i)}^{4t}]^{1/(4t)}
    +Ch^3\cgamma\sqrt{tq}.
\end{equation}
Let $(w_1,U_1)$ and $(w_2,U_2)$ be two such pairs with the same cube $x+\cu_i$,
cutoff $L$ and vector $\xi$, but possibly different $z_0$, $m_0$ and $\eta$. Then the
same estimate holds with $(w,U)$ replaced by $(w_1-w_2,U_1-U_2)$.
\end{lemma}
\begin{proof}
 Set
    \begin{equation}\label{e.local.fresh.K}
        \mathbf K\coloneqq\mathbf k_{m_0}-\mathbf k_L,
        \qquad
        K_{z_0+\cu_{m_0},L}\coloneqq
        \shom_L^{-1}\sum_{a=0}^2
        3^{aL}\|\nabla^a\mathbf K\|_{L^\infty(z_0+\cu_{m_0})}.
    \end{equation}
    Since for $L<k\leq m_0$ the cube $z_0+\cu_{m_0}$
    can be covered by $3^{d(m_0-k)}$
    closed cubes of side length $3^k$,
    by Minkowski's inequality, for every $b\geq1$,
    \begin{align}
        \E[K_{z_0+\cu_{m_0},L}^b]^{\nicefrac{1}{b}}
        &\leq C\shom_L^{-1}
        \sum_{k=L+1}^{m_0}
        3^{\cgamma k}\E[M_k(z_0+\cu_{m_0})^b]^{\nicefrac{1}{b}}\notag\\
        \overset{\text{\eqref{e.first.shell}, \eqref{e.local.sigma}}}&{\leq} C\sqrt\cgamma
        \sum_{k=L+1}^{m_0}(\sqrt b+\sqrt{m_0-k})
        \leq Ch^{\nicefrac{3}{2}}\sqrt{b\cgamma},
        \label{e.local.fresh.size}
    \end{align}
    since $m_0-L\leq3Jh$.

        Take $Q=x+\cu_{i+1}$ if $i\leq m_0-2$
    and $Q=z_0+\cu_{m_0}$ otherwise. Set
    \begin{align*}
        X_Q&\coloneqq1+\sqrt{\frac{\nu}{\shom_L}}
        \|\nabla U\|_{\underline L^2(Q)},\\
        Z&\coloneqq K_{z_0+\cu_{m_0},L}
        +\max_{R\in\mathcal Q_L(Q)\cup\mathcal Q_L(x+\cu_i)}
        \mathcal E_{1/J,\infty,2}(R;\mathbf a_L,\shom_L)+|\eta-\xi|+M(Q,U-\ell_\eta)+r(Q,U).
    \end{align*}
    Since $m_0-L\leq3Jh$, we have $\#\big(\mathcal Q_L(Q)\cup\mathcal Q_L(x+\cu_i)\big)
        \leq2\cdot3^{d(m_0-L)}
        \leq2\cdot3^{3dJh}$.
    Consequently, applying \eqref{e.local.maximum}
    at order $16t\vee\log(2\cdot3^{3dJh})\leq\cgamma^{-1}$,
    we obtain
    \begin{align}
        \E\bigl[
            \max_{R\in\mathcal Q_L(Q)\cup\mathcal Q_L(x+\cu_i)}
            \mathcal E_{1/J,\infty,2}(R;\mathbf a_L,\shom_L)^{16t}
        \bigr]^{1/(16t)}
        \overset{\text{\eqref{e.local.maximum}, \eqref{e.app.moments}}}&{\leq}
        C\sqrt{\big(16t\vee\log(2\cdot3^{3dJh})\big)\cgamma}
        \notag\\
        &\leq C\sqrt{(t+h)\cgamma}.
        \label{e.local.fresh.maximum}
    \end{align}

        Since $|\xi|=1$, we have
    \begin{align*}
        \E[|\eta|^{32t}]^{1/(32t)}
        \leq1+\E[|\eta-\xi|^{32t}]^{1/(32t)}
        \leq1+C\sqrt{t\cgamma h}
        \overset{\eqref{e.local.range}}{\leq}C.
    \end{align*}
    Consequently, by Minkowski's inequality,
    \begin{align}
        \E[X_Q^{16t}]^{1/(16t)}
        \overset{\text{\eqref{e.local.energy.osc}, \eqref{e.local.sigma}}}&{\leq}C,\notag\\
        \E[Z^{16t}]^{1/(16t)}
        \overset{\text{\eqref{e.local.fresh.size}, \eqref{e.local.fresh.maximum}, \eqref{e.local.energy.osc}, \eqref{e.local.osc.defect}}}&{\leq}
        Ch^{\nicefrac{3}{2}}\sqrt{t\cgamma}
        +C\sqrt{(t+h)\cgamma}
        +Ch\sqrt{t\cgamma}
        \leq Ch^{\nicefrac{3}{2}}\sqrt{t\cgamma}.
        \label{e.local.fresh.error}
    \end{align}

    Since $-\nabla\cdot\mathbf a_{m_0}\nabla U=0$ in $Q$
    and $\mathcal H_QU=U$ on $\partial Q$, we have $U-\mathcal H_QU\in H^1_0(Q)$ and
    \[
        \Delta(U-\mathcal H_QU)=\Delta U
        =\nabla\cdot\big((I-\shom_L^{-1}\mathbf a_{m_0})\nabla U\big).
    \]
    Let $\varphi$ solve
    \[
        \Delta\varphi=\nabla\cdot\big(\mathbf K\nabla(U-\mathcal H_QU)\big)
        \quad\text{in }Q,\qquad
        \varphi=0\quad\text{on }\partial Q.
    \]
    Put
    \begin{equation}\label{e.local.fresh.fields}
        \mathbf g\coloneqq\mathbf K\nabla \mathcal H_QU+\nabla\varphi,
        \qquad
        \mathbf g-\mathbf K\xi=\mathbf K(\nabla \mathcal H_QU-\xi)+\nabla\varphi.
    \end{equation}
    Consequently, in $Q$,
    \[
        \nabla\cdot\mathbf g
        = \nabla\cdot(\mathbf K\nabla \mathcal H_QU)+\Delta\varphi
        = \nabla\cdot(\mathbf K\nabla \mathcal H_QU)
        +\nabla\cdot\big(\mathbf K\nabla(U-\mathcal H_QU)\big)
        = \nabla\cdot(\mathbf K\nabla U).
    \]

        Since $\mathbf a_{m_0}=\mathbf a_L+\mathbf K$
    and $\Delta\ell_{\eta-\xi}=0$, by the definitions
    of $U$ and $w$, we obtain in $x+\cu_i$,
    \begin{align}
        -\nabla\cdot\mathbf a_L\nabla U
        &=\nabla\cdot(\mathbf K\nabla U)
        =\nabla\cdot\mathbf g,\notag\\
        -\shom_L\Delta(U-w)
        &=-\shom_L\Delta
        v_{z_0+\cu_{m_0},m_0-L,\xi}
        =\nabla\cdot(\mathbf K\xi).
        \label{e.local.fresh.equations}
    \end{align}

        If $Q=z_0+\cu_{m_0}$, then $\mathcal H_QU=\ell_\eta$.
    Otherwise, since $Q=x+\cu_{i+1}$ and $L<i$,
    applying the interior gradient estimates to the
    harmonic function $\mathcal H_QU-\ell_\eta$, we obtain
    in either case,
    \begin{align}
        & \|\nabla \mathcal H_QU-\xi\|_{L^\infty(x+\cu_i)}
        +3^L\|\nabla^2 \mathcal H_QU\|_{L^\infty(x+\cu_i)}\notag\\
        &\quad\leq |\eta-\xi|
        +\|\nabla(\mathcal H_QU-\ell_\eta)\|_{L^\infty(x+\cu_i)} +3^L\|\nabla^2(\mathcal H_QU-\ell_\eta)\|_{L^\infty(x+\cu_i)}\notag\\
        &\quad\leq |\eta-\xi|+CM(Q,\mathcal H_QU-\ell_\eta)
        \leq |\eta-\xi|
        +C\big(M(Q,U-\ell_\eta)+r(Q,U)\big)
        \leq CZ.
        \label{e.local.fresh.harmonic}
    \end{align}

    For every $R\in\mathcal Q_L(Q)$, by the definition of $Z$,
    we obtain
    \begin{equation}\label{e.local.fresh.perturbation}
        \mathcal E_{1/16,\infty,2}(R;\mathbf a_{m_0},\shom_L)
        =\mathcal E_{1/16,\infty,2}(R;\mathbf a_L+\mathbf K,\shom_L)
        \overset{\eqref{e.atom.perturb}}{\leq}
        CZ(1+Z)^2.
    \end{equation}

    For $f\in W^{1,\infty}(x+\cu_i)$, splitting the fractional
    seminorm at distance $3^L$, we obtain
    \begin{align}
        [f]_{\underline H^{\nicefrac{1}{4}}(x+\cu_i)}^2
        &\leq C\|\nabla f\|_{L^\infty(x+\cu_i)}^2
        \int_0^{3^L}r^{\nicefrac{1}{2}}\,dr
        +C\|f\|_{L^\infty(x+\cu_i)}^2
        \int_{3^L}^\infty r^{-\nicefrac{3}{2}}\,dr\notag\\
        &\leq C3^{3L/2}\|\nabla f\|_{L^\infty(x+\cu_i)}^2
        +C3^{-\nicefrac{L}{2}}\|f\|_{L^\infty(x+\cu_i)}^2.
        \label{e.local.fresh.seminorm}
    \end{align}
    Consequently,
    \begin{equation}\label{e.local.fresh.fractional}
        N_L(f,x+\cu_i)
        \overset{\eqref{e.local.fresh.seminorm}}{\leq}
        C\big(\|f\|_{L^\infty(x+\cu_i)}
        +3^L\|\nabla f\|_{L^\infty(x+\cu_i)}\big).
    \end{equation}

    Applying the product rule, we obtain
    \begin{align}
        &\shom_L^{-1}
        N_L(\mathbf K(\nabla \mathcal H_QU-\xi),x+\cu_i)\notag\\
        &\quad\loverset{\text{\eqref{e.local.fresh.fractional}, \eqref{e.local.fresh.K}}}{\leq}
        CK_{z_0+\cu_{m_0},L}
        \left(
        \|\nabla \mathcal H_QU-\xi\|_{L^\infty(x+\cu_i)}
        +3^L\|\nabla^2 \mathcal H_QU\|_{L^\infty(x+\cu_i)}
        \right)\notag\\
        &\quad\loverset{\eqref{e.local.fresh.harmonic}}{\leq}
        CK_{z_0+\cu_{m_0},L}Z.
        \label{e.local.fresh.product}
    \end{align}
    Since $x+\cu_i\subseteq Q$ and $|Q|\leq3^d|x+\cu_i|$, we obtain
    \begin{equation}\label{e.local.fresh.b.split}
        \shom_L^{-1}N_L(\mathbf g-\mathbf K\xi,x+\cu_i)
        \overset{\text{\eqref{e.local.fresh.fields}, \eqref{e.local.fresh.product}}}{\leq}
        CK_{z_0+\cu_{m_0},L}Z
        +C\shom_L^{-1}N_L(\nabla\varphi,Q).
    \end{equation}

        We apply \Cref{l.necas}(c) with
    $v=U-\mathcal H_QU$, $w=\varphi$ and
    $F=(I-\shom_L^{-1}\mathbf a_{m_0})\nabla U$.
    By the rescaling in the proof of \Cref{l.local.one.cube}(b),
    \eqref{e.one.besov.flux} applies on each $R\in\mathcal Q_L(Q)$ to
    $\shom_L^{-1}\mathbf a_{m_0}$, whose symmetric part is $\nu\shom_L^{-1}I$.
    We obtain
    \begin{align}
        \shom_L^{-1}N_L(\nabla\varphi,Q)
        \overset{\text{\eqref{e.skew.poisson}, \eqref{e.local.fresh.K}}}&{\leq}
        CK_{z_0+\cu_{m_0},L}
        \biggl(
            \avsum_{R\in\mathcal Q_L(Q)}
            3^{-\nicefrac{L}{2}}\|F\|_{\Besov{-1/4}{2}{2}(R)}^2
        \biggr)^{\nicefrac{1}{2}}\notag\\
        \overset{\text{\eqref{e.one.besov.flux}, \eqref{e.local.fresh.perturbation}}}&{\leq}
        CK_{z_0+\cu_{m_0},L}Z(1+Z)^2
        \sqrt{\frac{\nu}{\shom_L}}
        \|\nabla U\|_{\underline L^2(Q)}\notag\\
        &\leq
        CK_{z_0+\cu_{m_0},L}Z(1+Z)^2X_Q.
        \label{e.local.fresh.poisson}
    \end{align}

        Consequently, since $X_Q\geq1$ and $Z\geq0$,
    \begin{align}
        \shom_L^{-1}N_L(\mathbf g-\mathbf K\xi,x+\cu_i)
        \overset{\text{\eqref{e.local.fresh.b.split}, \eqref{e.local.fresh.poisson}}}&{\leq}
        CK_{z_0+\cu_{m_0},L}Z
        \big(1+(1+Z)^2X_Q\big)
        \notag\\
        &\leq CK_{z_0+\cu_{m_0},L}Z(1+Z)^2X_Q.
        \label{e.local.fresh.b}
    \end{align}
    Moreover, since $|\xi|=1$,
    \begin{align}
        \shom_L^{-1}N_L(\mathbf g,x+\cu_i)
        \overset{\eqref{e.local.fresh.fields}}&{\leq}
        \shom_L^{-1}N_L(\mathbf K\xi,x+\cu_i)
        +\shom_L^{-1}N_L(\mathbf g-\mathbf K\xi,x+\cu_i)
        \notag\\
        \overset{\text{\eqref{e.local.fresh.fractional}, \eqref{e.local.fresh.K}}}&{\leq}
        CK_{z_0+\cu_{m_0},L}
        +\shom_L^{-1}N_L(\mathbf g-\mathbf K\xi,x+\cu_i).
        \label{e.local.fresh.g}
    \end{align}

    We apply \Cref{l.local.one.cube}(c) on $x+\cu_i$
    with $\mathbf a=\mathbf a_L$, $\sigma_0=\shom_L$, $c=L$,
    $u=U$, $v=U-w+\mathcal H_{x+\cu_i}w$ and $\tilde{\mathbf g}=\mathbf K\xi$.
    Indeed, $U-v=w-\mathcal H_{x+\cu_i}w\in H^1_0(x+\cu_i)$ and
    $-\shom_L\Delta v=\nabla\cdot(\mathbf K\xi)$ by \eqref{e.local.fresh.equations}.
    Since
    \[
        B=\max_{R\in\mathcal Q_L(x+\cu_i)}
        \mathcal E_{1/16,\infty,2}(R;\mathbf a_L,\shom_L)
        \overset{\eqref{e.local.inherit}}{\leq}Z,
    \]
    we obtain
    \begin{align}
        &\shom_L^{-1}\left(
        B(1+B)N_L(\mathbf g,x+\cu_i)
        +\|\mathbf g-\mathbf K\xi\|_{\underline L^2(x+\cu_i)}
        \right)\notag\\
        &\quad\loverset{\eqref{e.local.fresh.g}}{\leq}
        CK_{z_0+\cu_{m_0},L}Z(1+Z)
        +C(1+Z)^2\shom_L^{-1}N_L(\mathbf g-\mathbf K\xi,x+\cu_i)\notag\\
        &\quad\loverset{\eqref{e.local.fresh.b}}{\leq}
        CK_{z_0+\cu_{m_0},L}Z(1+Z)^4X_Q.
        \label{e.local.fresh.forcing}
    \end{align}

    Since $L<i$, we have $H_{x+\cu_i,L}=0$ and $i\wedge L=L$.
    Using also $N_L(\mathbf g-(\mathbf g)_{x+\cu_i},x+\cu_i)
    \leq N_L(\mathbf g,x+\cu_i)$, we obtain
    \begin{align}
        & r(x+\cu_i,w)\notag\\
        &\quad\loverset{\eqref{e.one.partition}}{\leq} C\mathcal E_{1/16,\infty,2}(x+\cu_i;\mathbf a_L,\shom_L)
        \sqrt{\frac{\nu}{\shom_L}}
        \|\nabla U\|_{\underline L^2(x+\cu_i)}\notag\\
        &\qquad\quad +C\shom_L^{-1}\left(
        B(1+B)N_L(\mathbf g,x+\cu_i)
        +\|\mathbf g-\mathbf K\xi\|_{\underline L^2(x+\cu_i)}
        \right)\notag\\
        &\quad\loverset{\eqref{e.local.fresh.forcing}}{\leq} C\mathcal E_{1/16,\infty,2}(x+\cu_i;\mathbf a_L,\shom_L)
        \sqrt{\frac{\nu}{\shom_L}}
        \|\nabla U\|_{\underline L^2(x+\cu_i)} +CK_{z_0+\cu_{m_0},L}Z(1+Z)^4X_Q.
        \label{e.local.fresh.defect}
    \end{align}

        For two solutions, subtracting
    \eqref{e.local.fresh.equations} before applying
    \eqref{e.one.partition}, we obtain
    \eqref{e.local.fresh.defect} with $w$ and $U$
    replaced by $w_1-w_2$ and $U_1-U_2$, respectively,
    and the last term summed over both solutions.

    Since $\E[\zeta]=1$, $\E[\zeta^2]\leq C_\zeta^t$
    and $q\leq t$, for every $a\geq1$ and $Y\geq0$,
    by H\"older's inequality, we obtain
    \begin{align}
        \E[\zeta Y^{aq}]^{1/(aq)}
        \leq\E[\zeta Y^{at}]^{1/(at)}
        \leq\E[\zeta^2]^{1/(2at)}
        \E[Y^{2at}]^{1/(2at)}
        \leq C\E[Y^{2at}]^{1/(2at)}.
        \label{e.local.fresh.weight}
    \end{align}

        For the first term in \eqref{e.local.fresh.defect},
    by H\"older's inequality under $\zeta\,d\P$,
    we obtain
    \begin{align}
        &\E\left[
            \zeta\mathcal E_{1/16,\infty,2}(x+\cu_i;\mathbf a_L,\shom_L)^q
            \|\nabla U\|_{\underline L^2(x+\cu_i)}^q
        \right]^{\nicefrac{1}{q}}\notag\\
        &\quad\leq
        \E[\zeta\mathcal E_{1/16,\infty,2}(x+\cu_i;\mathbf a_L,\shom_L)^{2q}]^{1/(2q)}
        \E\left[
            \zeta\|\nabla U\|_{\underline L^2(x+\cu_i)}^{2q}
        \right]^{1/(2q)}
        \notag\\
        &\quad\loverset{\eqref{e.local.fresh.weight}}{\leq}
        C\E[\mathcal E_{1/16,\infty,2}(x+\cu_i;\mathbf a_L,\shom_L)^{4t}]^{1/(4t)}
        \E\left[
            \|\nabla U\|_{\underline L^2(x+\cu_i)}^{4t}
        \right]^{1/(4t)}
        \notag\\
        &\quad\loverset{\eqref{e.errors.normalized}}{\leq}
        C\sqrt{t\cgamma}
        \big(3^{-(i-L)/J}+\sqrt\cgamma\big)
        \E\left[
            \|\nabla U\|_{\underline L^2(x+\cu_i)}^{4t}
        \right]^{1/(4t)}.
        \label{e.local.fresh.first}
    \end{align}

        Since $K_{z_0+\cu_{m_0},L}$ depends only on
    $(\mathbf j_k)_{L<k\leq m_0}$ and $\zeta$ is
    $\mathcal F_{\leq L}$-measurable,
    by \Cref{a.shells}(i), $\E[\zeta K_{z_0+\cu_{m_0},L}^{4q}]
        =\E[K_{z_0+\cu_{m_0},L}^{4q}]$.
    Consequently, by H\"older's inequality under
    $\zeta\,d\P$ with exponents $4,8,2,8$,
    \begin{align}
        &\E\left[
            \zeta(K_{z_0+\cu_{m_0},L}Z(1+Z)^4X_Q)^q
        \right]^{\nicefrac{1}{q}}
        \notag\\
        &\quad\leq
        \E[K_{z_0+\cu_{m_0},L}^{4q}]^{1/(4q)}
        \E[\zeta Z^{8q}]^{1/(8q)}
        \E[\zeta(1+Z)^{8q}]^{1/(2q)}
        \E[\zeta X_Q^{8q}]^{1/(8q)}
        \notag\\
        &\quad\loverset{\eqref{e.local.fresh.weight}}{\leq}
        C\E[K_{z_0+\cu_{m_0},L}^{4q}]^{1/(4q)}
        \E[Z^{16t}]^{1/(16t)}
        \E[(1+Z)^{16t}]^{1/(4t)}
        \E[X_Q^{16t}]^{1/(16t)}
        \notag\\
        &\quad\loverset{\text{\eqref{e.local.fresh.size}, \eqref{e.local.fresh.error}, \eqref{e.order.small}}}{\leq}
        Ch^{\nicefrac{3}{2}}\sqrt{q\cgamma}\,
        h^{\nicefrac{3}{2}}\sqrt{t\cgamma}
        =Ch^3\cgamma\sqrt{tq}.
        \label{e.local.fresh.second}
    \end{align}
    Applying Minkowski's inequality to
    \eqref{e.local.fresh.defect} and using
    \eqref{e.local.fresh.first} and
    \eqref{e.local.fresh.second}, we obtain
    \eqref{e.local.fresh.comparison}.
\end{proof}

Since $\mathcal H_{z_0+\cu_{m_0}}w=0$, for $L\leq j<m_0$ or $S=z_0+\cu_{m_0}$, summing as in
\eqref{e.local.osc.defect} and using \eqref{e.local.sigma} gives
\begin{align}
    \E[\zeta M(S,w)^q]^{\nicefrac{1}{q}}
    \overset{\text{\eqref{e.local.split.chain}, \eqref{e.local.fresh.comparison}, \eqref{e.local.energy.osc}}}&{\leq}
    C\sqrt{t\cgamma}\sum_{i=(j+1)\wedge m_0}^{m_0}
    \big(3^{-(i-L)/J}+\sqrt\cgamma\big)
    +Ch^4\cgamma\sqrt{tq}\notag\\
    &\leq C\sqrt{t\cgamma}\,3^{-(j-L)/J}+Ch^4\cgamma\sqrt{tq}.
    \label{e.local.fresh.sum}
\end{align}
In particular, for two comparisons on a common $S$ with $j-L\geq Jh$,
\begin{equation}\label{e.local.two.sum}
    \E[\zeta M(S,w_1-w_2)^q]^{\nicefrac{1}{q}}
    \overset{\text{\eqref{e.local.fresh.sum}, \eqref{e.order.small}}}{\leq}
    Ch^4\cgamma\sqrt{tq}.
\end{equation}
For $y\in x+\cu_{j-2}$ and $L<i\leq j-3$, if $(U_1-U_2,\mathbf g)$
is a solution pair on $S$ for $\mathbf a_j$ with
$\E[\mathcal N_S(U_1-U_2,\mathbf g)^{8t}]^{1/(8t)}\leq C\sqrt{t\cgamma}$, then
\begin{equation}\label{e.local.difference.energy}
    \sqrt{\frac{\nu}{\shom_L}}
    \E[\|\nabla(U_1-U_2)\|_{\underline L^2(y+\cu_i)}^{4t}]^{1/(4t)}
    \overset{\text{\eqref{e.local.sigma}, \eqref{e.local.forced.energy}}}{\leq}
    C\sqrt{t\cgamma}.
\end{equation}

The simplest consequence is the following lemma. It says that, on a cube of side~$3^L$ in the central part of~$\cu_m$, the solution~$u_m[e]$ is affine up to an error of order~$\sqrt\cgamma$, and that its slope is that of the linear response.
\begin{lemma}[Local response and the coarse slope]\label{l.local.response}
Let $L=m-g\geq n+2$, $0\leq g\leq3Jh$, $z\in3^{L-2}\Z^d\cap\cu_{m-2}$
and $v\coloneqq v_{\cu_m,g,e}$ with $|e|=1$. Then
\begin{equation}\label{e.local.response}
 \E[M(z+\cu_L,u_m[e]-\ell_{(\nabla v)_{z+\cu_{L-2}}})^q]^{\nicefrac{1}{q}}
 \leq C\sqrt{q\cgamma}.
\end{equation}
\end{lemma}
\begin{proof}
    For $g\geq1$, take $z_0=0$, $m_0=m$, $S=z+\cu_L$,
    $\zeta=1$, $t=q$ and $\eta=\xi=e$ in \eqref{e.local.fresh.sum}.
    For $g=0$, we have $z=0$ and $v=\ell_e$. Thus,
    \begin{align}
        \E[M(z+\cu_L,u_m[e]-v)^q]^{\nicefrac{1}{q}}
        \overset{\text{\eqref{e.local.osc.defect}, \eqref{e.local.fresh.sum}}}{\leq}
        C\sqrt{q\cgamma}+Ch^4q\cgamma
        \overset{\eqref{e.order.small}}{\leq}
        C\sqrt{q\cgamma}.
        \label{e.local.response.fresh}
    \end{align}

        For $g\geq1$, since $z\in\cu_{m-2}$ and $L\leq m-1$,
    we have
    \[
        \operatorname{dist}(z+\cu_L,\partial\cu_m)
        \geq\frac12(3^m-3^{m-2}-3^L)
        \geq\frac14 3^m.
    \]
    Consequently, by Minkowski's inequality,
    \begin{align}
        \E\left[
            \|\nabla v-(\nabla v)_{z+\cu_{L-2}}\|_
            {\underline L^2(z+\cu_L)}^q
        \right]^{\nicefrac{1}{q}}
        &\leq
        \sup_{x,x'\in z+\cu_L}
        \E[|\nabla v(x)-\nabla v(x')|^{q\vee2}]^{1/(q\vee2)}
        \notag\\
        \overset{\text{\eqref{e.g.fresh.T.shells}, \eqref{e.g.fresh.increment.T}}}&{\leq}
        C\sqrt{q\cgamma}.
        \label{e.local.response.gradient}
    \end{align}
    For $g=0$, \eqref{e.local.response.gradient}
    holds trivially since $\nabla v=e$.

        Consequently, by Minkowski's and Poincar\'e's inequalities,
    \begin{align*}
        & \E[M(z+\cu_L,u_m[e]-\ell_{(\nabla v)_{z+\cu_{L-2}}})^q]^{\nicefrac{1}{q}}\\
        &\quad\leq \E[M(z+\cu_L,u_m[e]-v)^q]^{\nicefrac{1}{q}}+
        C\E\left[
        \|\nabla v-(\nabla v)_{z+\cu_{L-2}}\|_
        {\underline L^2(z+\cu_L)}^q
        \right]^{\nicefrac{1}{q}}
        \overset{\text{\eqref{e.local.response.fresh}, \eqref{e.local.response.gradient}}}{\leq} C\sqrt{q\cgamma}.
    \end{align*}
    This proves \eqref{e.local.response}.
\end{proof}

\subsection{Comparison on two levels}\label{ss.local.two.level}
We next consider three nested cubes, of scales~$c<L_1<M$. On the middle cube, we replace the solution~$u_M[\xi]$ by the solution~$v$ for the field~$\mathbf a_{L_1}$ with affine boundary values, with the slope~$\mathbf P^{\rm fr}\xi$ given by the linear response to
the shells above~$L_1$. The difference~$w_{\rm pc}$ is of order~$\sqrt\cgamma$, and we need to know its affine part on the smallest cube. This is the matrix~$\Sigma$ of \Cref{ss.in.ideas}. The matrix~$\Sigma^{\rm lin}$ is defined in the same way, with the
solutions replaced by the linear responses.

\smallskip

Let $M,L_1,c\in\Z$ satisfy
\[
    c\geq n+2,\qquad M-L_1\geq h,\qquad L_1-c\geq Jh,\qquad M-c\leq3Jh.
\]
In coordinates centred at $\cu_M$, take the nested cubes
\[
 z'+\cu_c\subseteq z+\cu_{L_1}\subseteq\cu_M,\qquad
 z\in3^{L_1-2}\Z^d\cap\cu_{M-2},\quad
 z'-z\in3^{c-2}\Z^d\cap\cu_{L_1-2}.
\]
For $\xi\in\R^d$ put
\begin{gather*}
\begin{aligned}
 \mathbf P^{\rm fr}\xi&\coloneqq(\nabla v_{\cu_M,M-L_1,\xi})_{z+\cu_{L_1-2}},&
 \Xi&\coloneqq v_{\cu_M,M-c,\xi}-v_{z+\cu_{L_1},L_1-c,\xi}-\ell_{\mathbf P^{\rm fr}\xi-\xi},\\
 v&\coloneqq F(z+\cu_{L_1},\mathbf P^{\rm fr}\xi,0,\mathbf a_{L_1}),&
 w_{\rm pc}&\coloneqq u_M[\xi]-v,\\
 \Sigma\xi&\coloneqq\nabla\ell(w_{\rm pc},z'+\cu_c),&
 \Sigma^{\rm lin}\xi&\coloneqq\nabla\ell(\Xi,z'+\cu_c),
\end{aligned}\\
 \mathbf g_{\rm b}\coloneqq[\nabla\cdot(\mathbf k_M-\mathbf k_{L_1})]
 \big(u_M[\xi]-(u_M[\xi])_{z+\cu_{L_1}}\big).
\end{gather*}
All depend linearly on $\xi$. Since $M-L_1\leq3Jh$ and
$\E[|\mathbf P^{\rm fr}\xi|^{2q}]^{1/(2q)}\leq C|\xi|$ by \eqref{e.g.fresh.moments},
\begin{align}
    \E[\mathcal N_{z+\cu_{L_1}}(w_{\rm pc},\mathbf g_{\rm b})^q]^{\nicefrac{1}{q}}
    \overset{\text{\eqref{e.max.affine.defect}, \eqref{e.max.drift}, \eqref{e.max.restriction}}}&{\leq}
    \E[M(z+\cu_{L_1},u_M[\xi]-\ell_{\mathbf P^{\rm fr}\xi})^q]^{\nicefrac{1}{q}}\notag\\
    &\quad+C|\xi|\left(\E[\mathcal E_{1/16,\infty,2}(z+\cu_{L_1};\mathbf a_{L_1},\shom_{L_1})^{2q}]^{1/(2q)}
    +\sqrt{q\cgamma}\right)\notag\\
    \overset{\text{\eqref{e.local.response}, \eqref{e.errors.normalized}}}&{\leq}
    C|\xi|\sqrt{q\cgamma}.\label{e.local.drift}
\end{align}

The next proposition says that~$\Sigma$ is equal to~$\Sigma^{\rm lin}$, up to an error of second order. This is important, because both matrices are typically of order~$\sqrt\cgamma$, which is too large for us, but~$\Sigma^{\rm lin}$ is a linear function of the
shells above~$c$. It is therefore centred and independent of the solutions for the field~$\mathbf a_c$ in the smallest cube. In the proof, we compare both~$u_M[\xi]$ and~$v$ to their linear responses, using \Cref{l.local.shell}, and subtract. The homogenization errors of the two comparisons
nearly cancel, since the two solutions are close to each other.
\begin{proposition}[Comparison on two levels]\label{p.two.level}
For $L=c$, let $\zeta\geq0$ be $\mathcal F_{\leq L}$-measurable
with $\E[\zeta]=1$ and $\E[\zeta^2]\leq C_\zeta^{4p}$. For $1\leq q\leq4p$,
\begin{equation}\label{e.local.direct.coefficients}
    \E[\zeta|\Sigma-\Sigma^{\rm lin}|^q]^{\nicefrac{1}{q}}
    \leq C\cgamma(p+h^4\sqrt{pq}).
\end{equation}
\end{proposition}
\begin{proof}
    Fix $|\xi|=1$ and set
    \[
        w_u\coloneqq u_M[\xi]-v_{\cu_M,M-c,\xi},
        \qquad
        w_v\coloneqq v-v_{z+\cu_{L_1},L_1-c,\xi}
        -\ell_{\mathbf P^{\rm fr}\xi-\xi}.
    \]
    Since $w_u-w_v=w_{\rm pc}-\Xi$, we have
    \begin{align*}
        (\Sigma-\Sigma^{\rm lin})\xi
        =\nabla\ell(w_{\rm pc},z'+\cu_c)
        -\nabla\ell(\Xi,z'+\cu_c)
        \overset{\eqref{e.local.affine.optimality}}{=}
        \nabla\ell(w_u-w_v,z'+\cu_c).
    \end{align*}

        Since
    \[
        \E[|\mathbf P^{\rm fr}\xi-\xi|^{128p}]^{1/(128p)}
        \overset{\eqref{e.g.fresh.moments}}{\leq}
        C\sqrt{p\cgamma h},
    \]
    both $w_u$ and $w_v$ satisfy the assumptions of
    \Cref{l.local.shell} with $L=c$ and upper moment order $4p$.
    Consequently, setting $S\coloneqq z+\cu_{L_1}$,
    by Minkowski's inequality,
    \begin{align*}
        \E[\zeta M(S,w_u-w_v)^q]^{\nicefrac{1}{q}}
        \leq \E[\zeta M(S,w_u)^q]^{\nicefrac{1}{q}}
        +\E[\zeta M(S,w_v)^q]^{\nicefrac{1}{q}}
        \overset{\eqref{e.local.fresh.sum}}&{\leq} C\sqrt{p\cgamma}\,3^{-(L_1-c)/J}
        +Ch^4\cgamma\sqrt{pq}\\
        \overset{\eqref{e.order.small}}&{\leq} Ch^4\cgamma\sqrt{pq},
    \end{align*}
    since $L_1-c\geq Jh$.

        Since $w_{\rm pc}=u_M[\xi]-v$, we have
    \begin{align*}
        -\nabla\cdot\mathbf a_{L_1}\nabla w_{\rm pc}
        =\nabla\cdot\big(
            (\mathbf k_M-\mathbf k_{L_1})
            \nabla u_M[\xi]
        \big)
        \overset{\eqref{e.mean.skew}}{=}
        \nabla\cdot\mathbf g_{\rm b}
        \qquad\text{in }S.
    \end{align*}
    Since $z'\in z+\cu_{L_1-2}$ and
    $3\leq L_1-i\leq3Jh\leq\cgamma^{-\nicefrac{1}{2}}$
    for every $i\in\llbracket c+1,L_1-3\rrbracket$, we obtain
    \begin{align*}
        \sqrt{\frac{\nu}{\shom_c}}
        \E[\|\nabla w_{\rm pc}\|_{\underline L^2(z'+\cu_i)}^{16p}]^{1/(16p)}
        \overset{\text{\eqref{e.local.sigma}, \eqref{e.local.forced.energy}}}{\leq}
        C\E[\mathcal N_S(w_{\rm pc},\mathbf g_{\rm b})^{32p}]^{1/(32p)}
        \overset{\eqref{e.local.drift}}{\leq}
        C\sqrt{p\cgamma}.
    \end{align*}

    Since $z'+\cu_{L_1-3}\subseteq S$, we obtain
    \begin{align*}
        |(\Sigma-\Sigma^{\rm lin})\xi|
        &= |\nabla\ell(w_u-w_v,z'+\cu_c)|
        \overset{\eqref{e.local.pythagoras}}{\leq} \sqrt{12}M(z'+\cu_c,w_u-w_v)\\
        \overset{\eqref{e.local.split.chain}}&{\leq} CM(z'+\cu_{L_1-3},w_u-w_v)
        +C\sum_{i=c+1}^{L_1-3}r(z'+\cu_i,w_u-w_v)\\
        \overset{\eqref{e.local.volume}}&{\leq} CM(S,w_u-w_v)
        +C\sum_{i=c+1}^{L_1-3}r(z'+\cu_i,w_u-w_v).
    \end{align*}

        Since $z'\in z+\cu_{L_1-2}\subseteq\cu_{M-2}$,
    applying \Cref{l.local.shell} to the difference
    $w_u-w_v$, for every
    $i\in\llbracket c+1,L_1-3\rrbracket$, we obtain
    \begin{align*}
        \E[\zeta r(z'+\cu_i,w_u-w_v)^q]^{\nicefrac{1}{q}}
        \overset{\eqref{e.local.fresh.comparison}}&{\leq} C\sqrt{p\cgamma}
        \left(3^{-(i-c)/J}+\sqrt\cgamma\right)
        \sqrt{\frac{\nu}{\shom_c}}
        \E[\|\nabla w_{\rm pc}\|_{\underline L^2(z'+\cu_i)}^{16p}]^{1/(16p)}
        +Ch^3\cgamma\sqrt{pq}\\
        \overset{\eqref{e.local.difference.energy}}&{\leq} Cp\cgamma\left(3^{-(i-c)/J}+\sqrt\cgamma\right)
        +Ch^3\cgamma\sqrt{pq}.
    \end{align*}

        Consequently, by Minkowski's inequality,
    \begin{align*}
        \E[\zeta|(\Sigma-\Sigma^{\rm lin})\xi|^q]^{\nicefrac{1}{q}}
        &\leq C\E[\zeta M(S,w_u-w_v)^q]^{\nicefrac{1}{q}}
        +C\sum_{i=c+1}^{L_1-3}
        \E[\zeta r(z'+\cu_i,w_u-w_v)^q]^{\nicefrac{1}{q}}\\
        \overset{\text{\eqref{e.local.two.sum}, \eqref{e.local.fresh.comparison}, \eqref{e.local.difference.energy}}}&{\leq} Ch^4\cgamma\sqrt{pq}
        +C\sum_{i=c+1}^{L_1-3}
        \left(
        p\cgamma\left(3^{-(i-c)/J}+\sqrt\cgamma\right)
        +h^3\cgamma\sqrt{pq}
        \right)\\
        &\leq Ch^4\cgamma\sqrt{pq}
        +Cp\cgamma(1+h\sqrt\cgamma)
        \leq C\cgamma(p+h^4\sqrt{pq}),
    \end{align*}
    since $L_1-c\leq3Jh$ and $h\sqrt\cgamma\leq1$.
    Taking $\xi=e_i$ and summing over
    $i\in\llbracket1,d\rrbracket$
    proves \eqref{e.local.direct.coefficients}.
\end{proof}

\subsection{Cell averages and increments on the first scales}\label{ss.fresh.defect}
We conclude this section with the structure function at scales which are not much larger than the cells. Here there are at most~$3Jh$ fresh shells, and we can compare the solution directly to the linear response. The next lemma says that the observation vector is
equal to~$(I+\mathbf T_y)^te'$, up to an error of order~$\sqrt\cgamma$. The growth of the moments is then given by \Cref{l.g.fresh.multiplier}. The error in~\eqref{e.g.startup.short.clock} is of order~$p\sqrt\cgamma$, which is much larger than the
error that we can afford in each step of the induction. But this error is made only once.

\begin{lemma}[The first scales]\label{l.g.startup}
Let $m=n+2+g$, $0\le g\le 3Jh$,
$y\in3^n\Z^d\cap\cu_{m-2}$,
and $\mathbf T_y\coloneqq(\mathbf T_{\cu_m,g})_{y+\cu_n}$.
In the range \eqref{e.local.range}, for $1\le q\le 4p$,
\begin{equation}\label{e.obs.direct}
 \E[|\eta(0,m,y)-(I+\mathbf T_y)^te'|^q]^{\nicefrac{1}{q}}\le C\sqrt{q\cgamma}.
\end{equation}
Moreover,
\begin{equation}\label{e.inc.base.lower}
 \mathscr S_p(n+2)\ge\tfrac12,
\end{equation}
and for every $\lambda\geq0$ with $\varrho_{n+2}\leq\lambda/h$,
\begin{equation}\label{e.g.startup.short.clock}
 \left|\log\mathscr S_p(m)-(\log3)A_d(p)\cgamma g\right|\le Cp\sqrt\cgamma .
\end{equation}
Here and in the growth estimates the error constant and the upper bound
on $\cgamma$ may also depend on $\lambda$.
\end{lemma}
\begin{proof}
    \emph{The affine approximation.}
    Fix $|\xi|=1$ and set
    \[
        A\coloneqq\ell_{(I+\mathbf T_y)\xi}
        +(u_m[\xi]-\ell_{(I+\mathbf T_y)\xi})_{y+\cu_{n+2}}.
    \]
    Since $m-g=n+2$, applying \Cref{l.local.response}
    with $L=n+2$ and $z=y$, we obtain
    \begin{equation}\label{e.obs.affine}
        \E[M(y+\cu_{n+2},u_m[\xi]-A)^q]^{\nicefrac{1}{q}}
        \overset{\eqref{e.local.response}}{\leq}
        C\sqrt{q\cgamma}.
    \end{equation}

    For every $x\in K_y$, by \eqref{e.cube.inclusion}, we have
    $|x|_\infty\leq |x-y|_\infty+|y|_\infty
    \leq\tfrac56\cdot3^n+\tfrac12(3^{m-2}-3^n)<3^{m-2}$,
    so that $x\in\cu_{m-1}$.
    Since $d^{-\nicefrac{1}{2}}u_m[\xi]$ is normalized on $\cu_m$
    by \Cref{l.max.elementary}, applying
    \Cref{p.localized.regularity} with $z=0$ and $K=m-1$,
    for every $i\leq n$, we obtain
    \begin{align}
        \E[M(x+\cu_i,u_m[\xi])^{2q}]^{1/(2q)}
        \overset{\eqref{e.local.regularity.oscillation}}&{\leq}
        C3^{C\sqrt\cgamma(m-1-i)}
        \E[D_{\cu_m}^{2q}]^{1/(2q)}
        \notag\\
        \overset{\eqref{e.order.small}}&{\leq}
        C3^{C\sqrt\cgamma(m-1-i)}
        \leq C3^{(n-i)/2},
        \label{e.obs.oscillation}
    \end{align}
    since $m-n\leq3Jh+2$ and $\cgamma$
    is sufficiently small.

        Since $x+\cu_n\subseteq y+\cu_{n+2}$ and
    $(u_m[\xi]-A)_{y+\cu_{n+2}}=0$, we obtain
    \begin{align*}
        |(u_m[\xi]-A)_{x+\cu_n}|
        \overset{\eqref{e.local.volume}}&{\leq}
        C3^nM(y+\cu_{n+2},u_m[\xi]-A),\\
        E(u_m[\xi],x+\cu_n)
        \overset{\eqref{e.local.volume}}&{\leq}
        CE(u_m[\xi],y+\cu_{n+2})\leq CM(y+\cu_{n+2},u_m[\xi]-A).
    \end{align*}
    For every affine function $f$ and every $i\in\Z$, we have
    $(f)_{x+\cu_{i-1}}=(f)_{x+\cu_i}=f(x)$.
    Applying this first to $A$ and then to $\ell(u_m[\xi],x+\cu_i)$,
    we obtain by continuity and telescoping
    \begin{align}
        |(u_m[\xi]-A)(x)|
        &\leq |(u_m[\xi]-A)_{x+\cu_n}|
        +\sum_{i\leq n}
        \left|
            (u_m[\xi])_{x+\cu_{i-1}}
            -(u_m[\xi])_{x+\cu_i}
        \right|\notag\\
        \overset{\eqref{e.local.volume}}&{\leq}
        C3^nM(y+\cu_{n+2},u_m[\xi]-A)
        +C\sum_{i\leq n}3^iE(u_m[\xi],x+\cu_i).
        \label{e.obs.telescoping}
    \end{align}

         Since $\mathbf g=0$, applying \Cref{l.iteration}
    with $b=n$ and $L=m$, we obtain
    \begin{align}
        &\sum_{i\leq n}3^iE(u_m[\xi],x+\cu_i)\notag\\
        &\quad\loverset{\eqref{e.local.fit.weighted}}{\leq}
        CE(u_m[\xi],x+\cu_n)
        \sum_{i\leq n}3^i3^{-(n-i)}\notag\\
        &\qquad+
        C\sum_{i\leq n}3^i
        \sum_{j=i+1}^n3^{-(j-i)}
        \mathcal E_{1/16,\infty,2}(x+\cu_j;\mathbf a_m-H_{x+\cu_j,m},\shom_j)M(x+\cu_j,u_m[\xi])\notag\\
        &\quad\leq
        C3^nM(y+\cu_{n+2},u_m[\xi]-A)\notag\\
        &\qquad+
        C\sum_{j\leq n}3^j
        \mathcal E_{1/16,\infty,2}(x+\cu_j;\mathbf a_m-H_{x+\cu_j,m},\shom_j)M(x+\cu_j,u_m[\xi]),
        \label{e.obs.excess.sum}
    \end{align}
    since $\sum_{i\leq j}3^i3^{-(j-i)}
    =3^j\sum_{k\geq0}3^{-2k}\leq C3^j$.

        Since $2q\leq8p\leq\cgamma^{-1}$ by \eqref{e.local.range}, Minkowski's and H\"older's
    inequalities give
    \begin{align}
        & \E[|(u_m[\xi]-A)(x)|^q]^{\nicefrac{1}{q}}\notag\\
        &\qquad\loverset{\text{\eqref{e.obs.telescoping}, \eqref{e.obs.excess.sum}}}{\leq} C3^n\E[M(y+\cu_{n+2},u_m[\xi]-A)^q]^{\nicefrac{1}{q}}\notag\\
        &\qquad\qquad +
        C\sum_{j\leq n}3^j
        \E[\mathcal E_{1/16,\infty,2}(x+\cu_j;\mathbf a_m-H_{x+\cu_j,m},\shom_j)^{2q}]^{1/(2q)}
        \E[M(x+\cu_j,u_m[\xi])^{2q}]^{1/(2q)}\notag\\
        &\qquad\loverset{\text{\eqref{e.obs.affine}, \eqref{e.errors.normalized}, \eqref{e.obs.oscillation}}}{\leq} C\sqrt{q\cgamma}
        \biggl(3^n+\sum_{j\leq n}3^j3^{(n-j)/2}\biggr)
        \leq C3^n\sqrt{q\cgamma}.
        \label{e.obs.pointwise}
    \end{align}

        Since $\nabla A=(I+\mathbf T_y)\xi$, we have
    \[
        e'\cdot(\nabla A)_{y+\cu_n}
        =\frac{A(y_\upsilon+re')-A(y_\upsilon)}{r}
        =\xi\cdot(I+\mathbf T_y)^te'.
    \]
    Consequently, applying \eqref{e.obs.control}
    to $u_m[\xi]-A$, we obtain
    \begin{align*}
        & \E\left[
        \left|\xi\cdot
        \big(\eta(0,m,y)-(I+\mathbf T_y)^te'\big)
        \right|^q
        \right]^{\nicefrac{1}{q}}\\
        &\quad\loverset{\eqref{e.inc.vector}}{\leq} \max\left\{
        \E[|e'\cdot(\nabla(u_m[\xi]-A))_{y+\cu_n}|^q]^{\nicefrac{1}{q}},
        \frac{\E[|(u_m[\xi]-A)(y_\upsilon+re')
        -(u_m[\xi]-A)(y_\upsilon)|^q]^{\nicefrac{1}{q}}}{r}
        \right\}\\
        &\quad\loverset{\eqref{e.obs.control}}{\leq} C3^{-n}\sup_{x\in K_y}
        \E[|(u_m[\xi]-A)(x)|^q]^{\nicefrac{1}{q}}
        \overset{\eqref{e.obs.pointwise}}{\leq} C\sqrt{q\cgamma}.
    \end{align*}
    Taking $\xi=e_i$ and summing over
    $i\in\llbracket1,d\rrbracket$
    proves \eqref{e.obs.direct}.

        \emph{The moments.}
    Since $y+\cu_n\subseteq\cu_{m-2}$,
    for every $1\leq q\leq4p$, we obtain
    \begin{align*}
        \E\left[
        \left(
        |\eta(0,m,y)-e'|+|\mathbf T_y^te'|
        \right)^q
        \right]^{\nicefrac{1}{q}}
        &\leq \E[|\eta(0,m,y)-(I+\mathbf T_y)^te'|^q]^{\nicefrac{1}{q}}
        +2\E[|\mathbf T_y|^q]^{\nicefrac{1}{q}}\\
        \overset{\text{\eqref{e.obs.direct}, \eqref{e.g.fresh.moments}}}&{\leq} C\sqrt{q\cgamma}+C\sqrt{q\cgamma g}\,3^{\cgamma g}
        \overset{\eqref{e.local.range}}{\leq} C\sqrt{q\cgamma h}
        \leq C\frac{\sqrt q}{p},
    \end{align*}
    since $g\leq3Jh$ and $J=J(d)$.
    Consequently, applying \Cref{l.real.taylor}
    with $\xi=e'$ and $Z=|\eta(0,m,y)-e'|+|\mathbf T_y^te'|$,
    we obtain
    \begin{equation}\label{e.obs.moment.comparison}
        \E\bigl[\left|
        |\eta(0,m,y)|^p-|(I+\mathbf T_y)^te'|^p
        \right|\bigr]
        \overset{\eqref{e.taylor.remainder}}{\leq} Cp\E[|\eta(0,m,y)-(I+\mathbf T_y)^te'|^2]^{\nicefrac{1}{2}}
        \overset{\eqref{e.obs.direct}}{\leq} Cp\sqrt\cgamma.
    \end{equation}

        For $g=0$, we have $m=n+2$,
    $3^n\Z^d\cap\cu_n=\{0\}$ and
    $\mathbf T_0=0$ by \eqref{e.g.fresh.T.shells}.
    Consequently, since $|e'|=1$,
    \begin{align}
        |\mathscr S_p(n+2)-1|
        \overset{\eqref{e.obs.moment}}{=}
        \left|\E[|\eta(0,n+2,0)|^p]-1\right|
\overset{\eqref{e.obs.moment.comparison}}{\leq}
        Cp\sqrt\cgamma
        \overset{\eqref{e.local.range}}{\leq}
        \frac12,
        \label{e.obs.base.comparison}
    \end{align}
    for sufficiently small $\cgamma$.
    This proves \eqref{e.inc.base.lower}.

        Suppose now that $g\geq1$ and
    $\varrho_{n+2}\leq\lambda/h$.
    Since $y+\cu_n\subseteq\cu_{m-2}$ and
    $p^2\cgamma g\leq3Jp^2\cgamma h\leq1$ by \eqref{e.local.range},
    applying \Cref{l.g.fresh.multiplier} with
    $L=n+2$, $U=y+\cu_n$ and $\eta=e'$, we obtain
    \begin{align}
        \left|\mathscr S_p(m)-3^{A_d(p)\cgamma g}\right|
        \overset{\text{\eqref{e.obs.moment}, \eqref{e.obs.moment.comparison}}}&{\leq}
        Cp\sqrt\cgamma+
        \avsum_{y\in3^n\Z^d\cap\cu_{m-2}}
        \left|\E[|(I+\mathbf T_y)^te'|^p]
        -3^{A_d(p)\cgamma g}\right|
        \notag\\
        \overset{\eqref{e.g.fm.child}}&{\leq}
        Cp\sqrt\cgamma+Cp^2\cgamma
        \overset{\eqref{e.local.range}}{\leq}
        Cp\sqrt\cgamma.
        \label{e.obs.multiplier}
    \end{align}

        Consequently, for every $0\leq g\leq3Jh$,
    \begin{align*}
        \mathscr S_p(m)
        \overset{\text{\eqref{e.obs.base.comparison}, \eqref{e.obs.multiplier}}}&{\geq}
        3^{A_d(p)\cgamma g}-Cp\sqrt\cgamma
        \overset{\eqref{e.local.range}}{\geq}
        1-\frac{C}{\sqrt h}\geq\frac12,
    \end{align*}
    for sufficiently small $\cgamma$.
    Thus, by the mean value theorem,
    \begin{align*}
        \left|\log\mathscr S_p(m)
        -(\log3)A_d(p)\cgamma g\right|
        &\leq2\left|\mathscr S_p(m)-3^{A_d(p)\cgamma g}\right|
        \overset{\text{\eqref{e.obs.base.comparison}, \eqref{e.obs.multiplier}}}{\leq}
        Cp\sqrt\cgamma.
    \end{align*}
    This proves \eqref{e.g.startup.short.clock}.
\end{proof}

\section{The slope and the Taylor remainder}\label{s.slopes}
In this section we prove the estimates for one step of the induction. In \Cref{ss.mean.expansion} we expand the structure function~$\mathscr S_p(m)$ as in~\eqref{e.in.step}, into a main term, a term~$M_1$ of first order in the error, and a remainder~$R_2$. In
\Cref{ss.slopes.remainder,ss.slopes.conditional} we estimate the two parts of the error, and in \Cref{ss.slopes.tilt} we deduce the bound on~$R_2$. The cancellation in the term~$M_1$, which is the main point of the proof, is the subject of \Cref{s.mean}.

\subsection{The expansion on three scales}\label{ss.mean.expansion}
We compare the observations at the scale~$m$ to those at the scale~$m-h$, and we express the error in terms of the observations at the smaller scale~$L'$. In order to bound the Taylor remainder, we will need to repeat this comparison at all of the smaller
scales. For this reason we consider a sequence of scales which begins with~$m$ and~$m-h$ and ends with~$n+2$.

\smallskip

Assume \eqref{e.local.range}. For $k\ge3J$ in \eqref{e.max.ladder} put
\[
 m\coloneqq g_k,\qquad m-h=g_{k-1},\qquad L'\coloneqq m-(J+1)h.
\]
Starting with $m,m-h$, subtract $Jh$ as long as the resulting scale
is at least $n+2+Jh$, then append $n+2$. Write $(M,L_1)$ and $(M,L_1,c)$
for consecutive pairs and triples. Since $k\geq3J$, the first triple
is $(m,m-h,L')$ and the last gap belongs to $\llbracket Jh,2Jh-1\rrbracket$.
Thus every triple satisfies
\begin{equation}\label{e.slopes.scales}
    M-L_1\geq h,\qquad L_1-c\geq Jh,\qquad M-c\leq3Jh.
\end{equation}

Use \Cref{ss.local.two.level} with
$z\in3^{L_1-2}\Z^d\cap\cu_{M-2}$ and, when $c$ is present,
$z'\in3^{c-2}\Z^d\cap(z+\cu_{L_1-2})$.
Average $y$ over $3^n\Z^d\cap(z+\cu_{L_1-2})$ or, for fixed $z'$,
over $3^n\Z^d\cap(z'+\cu_{c-2})$. By \eqref{e.cube.grid} and \eqref{e.obs.moment},
\begin{equation}\label{e.slopes.normalization}
 \E\biggl[\avsum_y|\eta(z,L_1,y)|^p\biggr]=\mathscr S_p(L_1),\qquad
 \E\biggl[\avsum_{z',y}|\eta(z',c,y)|^p\biggr]=\mathscr S_p(c).
\end{equation}
Since $c\leq L'$ and all scales except possibly $n+2$ lie in
\eqref{e.max.ladder}, under \eqref{e.max.history} through $k-1$,
\begin{equation}\label{e.slopes.history}
    \tfrac14\leq\tfrac12\mathscr S_p(n+2)
    \leq\mathscr S_p(c)\leq2\mathscr S_p(L').
\end{equation}

The following vector is the error we make if we replace the solution in a cube of side~$3^M$ by the solution in a cube of side~$3^L$, with the slope given by the linear response.
For every consecutive pair $(M,L)$, $x\in3^{M-2}\Z^d$,
$z\in3^{L-2}\Z^d\cap(x+\cu_{M-2})$ and
$y\in3^n\Z^d\cap(z+\cu_{L-2})$, set
\[
    \rho_{M,L}(x,z,y)\coloneqq
    \eta(x,M,y)
    -\big(I+(\mathbf T_{x+\cu_M,M-L})_{z+\cu_{L-2}}\big)^t
    \eta(z,L,y).
\]
In particular, with $\mathbf P^{\rm fr}\coloneqq I+(\mathbf T_{\cu_M,M-L_1})_{z+\cu_{L_1-2}}$,
\begin{align*}
    \rho_{M,L_1}(0,z,y)
    &=\eta(0,M,y)-(\mathbf P^{\rm fr})^t\eta(z,L_1,y),\\
    \rho_{L_1,c}(z,z',y)
    &=\eta(z,L_1,y)
    -\big(I+(\mathbf T_{z+\cu_{L_1},L_1-c})_{z'+\cu_{c-2}}\big)^t
    \eta(z',c,y).
\end{align*}
The observations annihilate constants.
The matrices $\mathbf P^{\rm fr}$ and $I+(\mathbf T_{z+\cu_{L_1},L_1-c})_{z'+\cu_{c-2}}$ use only shells in
$\llbracket L_1+1,M\rrbracket$ and $\llbracket c+1,L_1\rrbracket$, respectively.

We split this error into two parts. The first comes from the best affine approximation of~$w_{\rm pc}$ on the smallest cube, which has slope~$\Sigma\xi$. The second is the observation of the function~$r[\xi]$ which is left after we subtract from~$w_{\rm pc}[\xi]$ the
solution with these affine boundary values.
Set
\begin{align}
 r[\xi]&\coloneqq w_{\rm pc}[\xi]-F(z'+\cu_c,\Sigma\xi,0,\mathbf a_c),\notag\\
 \mathbf g'[\xi]&\coloneqq\mathbf g_{\rm b}[\xi]+[\nabla\cdot(\mathbf k_{L_1}-\mathbf k_c)]
        \big(w_{\rm pc}[\xi]-(w_{\rm pc}[\xi])_{z'+\cu_c}\big).
    \label{e.slopes.two.level}
\end{align}
By \eqref{e.local.tl.equations} and \eqref{e.mean.skew},
\begin{equation}\label{e.mean.differences}
 -\nabla\cdot\mathbf a_c\nabla r=\nabla\cdot\mathbf g'.
\end{equation}
Define $\rho_y^d$ by replacing $u_{e_i}$ with $r[e_i]$ in the
chosen observation in \eqref{e.inc.vector}.
By linearity,
\begin{equation}\label{e.slopes.identities}
 \rho_{M,L_1}(0,z,y)=\Sigma^t\eta(z',c,y)+\rho_y^d.
\end{equation}
At $M=m$ set
\begin{align}
    \mathbf T_z&\coloneqq(\mathbf T_{\cu_m,h})_{z+\cu_{m-h-2}},\qquad
    \widetilde\rho\coloneqq(I+\mathbf T_z)^t\rho_{m-h,L'}(z,z',y),\notag\\
    \mathbf P&\coloneqq\big(I+(\mathbf T_{z+\cu_{m-h},Jh})_{z'+\cu_{L'-2}}\big)(I+\mathbf T_z).
    \label{e.slopes.top}
\end{align}
Write $v_z\coloneqq v$, so that
\[
 v_z[\xi]=F(z+\cu_{m-h},(I+\mathbf T_z)\xi,0,\mathbf a_{m-h}),\qquad
 \Sigma\xi=\nabla\ell(u_m[\xi]-v_z[\xi],z'+\cu_{L'}).
\]
With the convention $0^0=1$, set
\[
 \begin{aligned}
 a_y&\coloneqq\mathbf P^t\eta(z',L',y),\qquad \beta_y\coloneqq\rho_{m,m-h}(0,z,y)=\Sigma^t\eta(z',L',y)+\rho_y^d,\\
 \mathbf w_y&\coloneqq(I+\mathbf T_z)^t\eta(z,m-h,y)=a_y+\widetilde\rho.
 \end{aligned}
\]
By \eqref{e.cube.grid}, \eqref{e.slopes.top} and \eqref{e.slopes.identities},
\[
 \E\biggl[\avsum_y|\eta(z',L',y)|^p\biggr]=\mathscr S_p(L'),\qquad
 \mathscr S_p(m)=\E\biggl[\avsum_{z,z',y}|\mathbf w_y+\beta_y|^p\biggr] .
\]
Put
\[
 \mathcal M\coloneqq\E\biggl[\avsum_{z,z',y}|\mathbf w_y|^p\biggr],\qquad
 M_1\coloneqq p\E\biggl[\avsum_{z,z',y}|a_y|^{p-2}a_y\cdot\Sigma^t\eta(z',L',y)\biggr].
\]

The first of these is the main term, to which we will apply \Cref{l.g.fresh.multiplier}. The second is the term of first order. Note that only the affine part of the error appears in~$M_1$, and that~$\mathbf w_y$ has been replaced by~$a_y$. The
corrections are of second order, and they are included in~$R_2$.

\smallskip
Suppress $y$ and put $Y\coloneqq|\widetilde\rho|+|\beta|$. Since
$|\mathbf w+t\beta-a|\le Y$ for $0\le t\le1$ and
$\|D_v(|v|^{p-2}v)\|\leq(p-1)|v|^{p-2}$, integrating along this segment gives
\begin{align}
 \mathscr S_p(m)&=\mathcal M+M_1+R_2
    \label{e.mean.expansion}
\end{align}
and
\begin{align}
    |R_2|&\le p\E\biggl[\avsum_{z,z',y}|a|^{p-1}|\rho^d|\biggr]
       +p^2\E\biggl[\avsum_{z,z',y}(|a|+Y)^{p-2}Y^2\biggr] .\label{e.slopes.vector}
\end{align}
All terms are integrable by the maximum principle, \eqref{e.max.general.observation}
and \eqref{e.g.fresh.moments}.

\subsection{Observing the second remainder}\label{ss.slopes.remainder}
We first estimate the part~$\rho_y^d$ of the error.
Under \eqref{e.max.history} through $k-1$, \eqref{e.weighted.spatial} applies
at $z'+\cu_c$. For $c=n+2$ use \eqref{e.max.ladder} with $g_0=n+2$
and \eqref{e.inc.base.lower}.
The bounds \eqref{e.max.base.point} and \eqref{e.obs.direct} hold for every $n\in\Z$
and for both observations. We also use them for the cell average with a value of $n$
other than the fixed one. In that case $\eta$, $T_V$ and $R_V$ refer to this observation.

The function~$r$ is obtained by subtracting a solution with affine boundary values twice, on two successive levels. Each time we gain a factor of order~$\sqrt{p\cgamma}$, and so~$r$ is of order~$p\cgamma$. The first estimate in the next proposition
concerns the mean gradient on a single cube, and it will be used in \Cref{s.mean} to compute the mean of~$\Sigma$. The second is the estimate for the observations, and it relies on \Cref{p.maximal.function}.
\begin{proposition}[The second remainder]\label{p.second.remainder}
For every triple and $|e|=|e'|=1$,
\begin{equation}\label{e.slopes.single.cell}
 \E\bigl[\left|e'\cdot(\nabla r[e])_{z'+\cu_{c-2}}\right|\bigr]\le Cp\cgamma .
\end{equation}
Under \eqref{e.max.history} through $k-1$,
\begin{equation}\label{e.slopes.weighted.remainder}
 \E\biggl[\avsum_{y\in 3^n\Z^d\cap(z'+\cu_{c-2})}|\rho_y^d|^p\biggr]
 \le(Cp\cgamma)^p\mathscr S_p(c).
\end{equation}
\end{proposition}
\begin{proof}
    Take $W=z+\cu_{L_1}$ and $V=z'+\cu_c$.
    Since $Jh\leq L_1-c\leq3Jh$, applying
    \Cref{l.max.recursion} with $q=4p$ to
    \eqref{e.local.tl.equations} and rescaling,
    for every $|\xi|=1$, we obtain
    \begin{align*}
        \mathcal N_V(r[\xi],\mathbf g'[\xi])
        \overset{\text{\eqref{e.slopes.two.level}, \eqref{e.max.child.budget}}}&{\leq}
        \left(3^{-(L_1-c)/4}+\sqrt{4p\cgamma}\right)
        D_{W,V}
        \mathcal N_W(w_{\rm pc}[\xi],\mathbf g_{\rm b}[\xi])\\
        &\leq
        \left(3^{-Jh/4}+2\sqrt{p\cgamma}\right)
        D_{W,V}
        \mathcal N_W(w_{\rm pc}[\xi],\mathbf g_{\rm b}[\xi]).
    \end{align*}

        Consequently, by H\"older's inequality,
    \begin{align}
        \E[\mathcal N_V(r[\xi],\mathbf g'[\xi])^{2p}]^{1/(2p)}
        &\leq \left(3^{-Jh/4}+2\sqrt{p\cgamma}\right)
        \E[D_{W,V}^{4p}]^{1/(4p)}
        \E[\mathcal N_W(w_{\rm pc}[\xi],\mathbf g_{\rm b}[\xi])^{4p}]^{1/(4p)}\notag\\
        \overset{\text{\eqref{e.max.restriction}, \eqref{e.local.drift}}}&{\leq} C\left(3^{-Jh/4}+\sqrt{p\cgamma}\right)
        3^{C\sqrt\cgamma(L_1-c)}\sqrt{p\cgamma}
        \overset{\eqref{e.order.small}}{\leq} Cp\cgamma,
        \label{e.slopes.remainder.moment}
    \end{align}
    since $L_1-c\leq3Jh$, $\sqrt\cgamma h\to0$ and $J\geq64$.

    Consequently, by \eqref{e.mean.differences} and H\"older's inequality,
    \begin{align}
        \E[T_V(r[\xi])]^{\nicefrac{1}{p}}
        \overset{\eqref{e.max.sup}}&{\leq} \E\left[
        R_V^p\mathcal N_V(r[\xi],\mathbf g'[\xi])^p
        \right]^{\nicefrac{1}{p}}\notag\\
        &\leq \E[R_V^{2p}]^{1/(2p)}
        \E[\mathcal N_V(r[\xi],\mathbf g'[\xi])^{2p}]^{1/(2p)}
        \overset{\eqref{e.slopes.remainder.moment}}{\leq} Cp\cgamma\E[R_V^{2p}]^{1/(2p)}\notag\\
        \overset{\text{\eqref{e.max.base.point}, \eqref{e.order.small}, \eqref{e.weighted.spatial}}}&{\leq} Cp\cgamma
        \begin{cases}
        1,&\text{for the cell average with }n=c-2,\\
        \mathscr S_p(c)^{\nicefrac{1}{p}},&\text{under \eqref{e.max.history} through }k-1.
        \end{cases}
        \label{e.slopes.remainder.observation}
    \end{align}
    For $n=c-2$, since $3^{c-2}\Z^d\cap(z'+\cu_{c-2})=\{z'\}$,
    we obtain
    \begin{align*}
        \E\bigl[\left|e'\cdot(\nabla r[e])_{z'+\cu_{c-2}}\right|\bigr]
        &\leq
        \E\left[
            \left|e'\cdot(\nabla r[e])_{z'+\cu_{c-2}}\right|^p
        \right]^{\nicefrac{1}{p}}
        =\E[T_V(r[e])]^{\nicefrac{1}{p}}
        \overset{\eqref{e.slopes.remainder.observation}}{\leq}
        Cp\cgamma.
    \end{align*}
    This proves \eqref{e.slopes.single.cell}.

    Returning to the original observation and assuming
    \eqref{e.max.history} through $k-1$, by Minkowski's inequality,
    \begin{align*}
        \E\biggl[\avsum_{y\in3^n\Z^d\cap(z'+\cu_{c-2})}
            |\rho_y^d|^p\biggr]^{\nicefrac{1}{p}}
        \overset{\eqref{e.inc.vector}}{\leq}
        \sum_{i=1}^d\E[T_V(r[e_i])]^{\nicefrac{1}{p}} \overset{\eqref{e.slopes.remainder.observation}}{\leq}
        Cp\cgamma\mathscr S_p(c)^{\nicefrac{1}{p}}.
    \end{align*}
    Raising both sides to the power $p$ proves
    \eqref{e.slopes.weighted.remainder}.
\end{proof}

\subsection{The slope under the observation weight}\label{ss.slopes.conditional}
We turn to the matrix~$\Sigma$. In the expansion, it is multiplied by the~$p$th powers of the observations in the cube~$z'+\cu_c$. We must therefore estimate its moments with respect to the probability measure whose density is the normalized
spatial average~$Z_{z',c}$ of these powers, and not only with respect to~$\P$.

\smallskip

Under \eqref{e.max.history} through $k-1$, put
\begin{equation}\label{e.slopes.tilt}
    Z_{z',c}\coloneqq\frac{1}{\mathscr S_p(c)}
    \avsum_{y\in3^n\Z^d\cap(z'+\cu_{c-2})}|\eta(z',c,y)|^p,
    \qquad
    \E[Z_{z',c}]\overset{\eqref{e.obs.moment}}{=}1.
\end{equation}
The denominator is positive by \eqref{e.slopes.history} and \eqref{e.inc.base.lower}.
By \Cref{l.obs}, $Z_{z',c}$ is $\mathcal F_{\leq c}$-measurable
and hence independent of the shells above $c$.
By \eqref{e.max.elementary.means} and \Cref{l.max.elementary}
applied to the coordinate vectors, we obtain
\begin{equation}\label{e.mean.insert}
    \E[Z_{z',c}^2]
    \overset{\eqref{e.max.sup}}{\leq}
    \frac{C^p}{\mathscr S_p(c)^2}\E[R_{z'+\cu_c}^{2p}]
    \overset{\text{\eqref{e.max.spatial}, \eqref{e.max.history}}}{\leq} C^p .
\end{equation}

The following proposition contains what we need to know about~$\Sigma$. It is of order~$\sqrt\cgamma$, also under the weighted measure. Its linear part is a sum of centred matrices, each of which depends on a single shell above the scale~$c$. The weight is
independent of these shells, and thus the change of measure has no effect on~$\Sigma^{\rm lin}$. The nonlinear part is estimated by \Cref{p.two.level}, with the weight in the role of~$\zeta$.
\begin{proposition}[The linear part of the slope]\label{p.conditional.slopes}
There are centred matrices $S_r$, each depending only on $\mathbf j_r$, such that for every $q\geq1$,
\begin{equation}\label{e.slopes.lin}
 \Sigma^{\rm lin}=\sum_{c<r\le M} S_r,\qquad
 \sum_{c<r\le M}\E[|S_r|^q]^{\nicefrac{1}{q}}\leq C\sqrt{q\cgamma}.
\end{equation}
Under \eqref{e.max.history} through $k-1$, for $1\leq q\leq4p$,
\begin{align}
    \E[(1+Z_{z',c})|\Sigma|^q]^{\nicefrac{1}{q}}&\leq C\sqrt{q\cgamma},\notag\\
    \E[(1+Z_{z',c})|\Sigma-\Sigma^{\rm lin}|^2]^{\nicefrac{1}{2}}
    &\leq C\cgamma(p+h^4\sqrt p)\leq C\sqrt{\cgamma/h}.
    \label{e.slopes.cm}
\end{align}
\end{proposition}

\begin{proof}
    \emph{The contribution of one shell.}
    For every $f\in H^1(z'+\cu_c)$ and
    $l\in\llbracket1,d\rrbracket$, taking $\phi(x)=x_l-z'_l$
    in \eqref{e.local.affine.optimality} and integrating by parts
    in $x_l$, we obtain
    \begin{align}
        \partial_l\ell(f,z'+\cu_c)
        &=12\cdot3^{-2c}
        \fint_{z'+\cu_c}(x_l-z'_l)\ell(f,z'+\cu_c)(x)\,dx
        \notag\\
        \overset{\eqref{e.local.affine.optimality}}&{=}
        12\cdot3^{-2c}
        \fint_{z'+\cu_c}(x_l-z'_l)f(x)\,dx
        \notag\\
        &=\fint_{z'+\cu_c}
        6\left(\frac14-3^{-2c}(x_l-z'_l)^2\right)
        \partial_l f(x)\,dx.
        \label{e.slopes.matrix.differences}
    \end{align}

        For every matrix field $V$, write
    \[
        [V]_{li}\coloneqq
        \fint_{z'+\cu_c}
        6\left(\frac14-3^{-2c}(x_l-z'_l)^2\right)
        V_{li}(x)\,dx.
    \]
    By the definition of $\Xi$ in \Cref{ss.local.two.level},
    we obtain
    \[
        \Sigma^{\rm lin}\xi
        = \nabla\ell(\Xi,z'+\cu_c)
        \overset{\eqref{e.slopes.matrix.differences}}{=} \left(
        [\mathbf T_{\cu_M,M-c}
        -\mathbf T_{z+\cu_{L_1},L_1-c}]
        -(\mathbf T_{\cu_M,M-L_1})_{z+\cu_{L_1-2}}
        \right)\xi
        \overset{\eqref{e.g.fresh.T.shells}}{=} \sum_{r=c+1}^M S_r\xi,
    \]
    where
    \[
        S_r\coloneqq
        \begin{cases}
            \shom_c^{-1}
            [V_{\cu_M}^{(r)}-V_{z+\cu_{L_1}}^{(r)}],
            &c<r\leq L_1,\\
            \shom_c^{-1}[V_{\cu_M}^{(r)}]
            -\shom_{L_1}^{-1}
            (V_{\cu_M}^{(r)})_{z+\cu_{L_1-2}},
            &L_1<r\leq M.
        \end{cases}
    \]
    By \Cref{l.app.shell}(a), each $S_r$ is centred
    and depends only on $\mathbf j_r$.

        Suppose first that $c<r\leq L_1$.
    Since $z'\in z+\cu_{L_1-2}$, we have
    $\operatorname{dist}(z'+\cu_c,\partial(z+\cu_{L_1}))
    \geq3^{L_1}/4$.
    Consequently, by Minkowski's inequality,
    \begin{align*}
        \E[|S_r|^q]^{\nicefrac{1}{q}}
        \leq C\shom_c^{-1}
        \fint_{z'+\cu_c}
        \E\left[
        |V_{\cu_M}^{(r)}(x)
        -V_{z+\cu_{L_1}}^{(r)}(x)|^q
        \right]^{\nicefrac{1}{q}}\,dx
        \overset{\eqref{e.g.fm.nested}}&{\leq} C\shom_c^{-1}\sqrt q\,3^{\cgamma r}
        \left(\frac{3^r}{3^{L_1}}\right)^{\nicefrac{d}{2}}\\
        \overset{\eqref{e.local.sigma}}&{\leq} C\sqrt{q\cgamma}\,3^{-d(L_1-r)/2}.
    \end{align*}

        Suppose now that $L_1<r\leq M$. Since
    \[
        \shom_{L_1}S_r
        =[V_{\cu_M}^{(r)}]
        -(V_{\cu_M}^{(r)})_{z+\cu_{L_1-2}}
        +\left(\frac{\shom_{L_1}}{\shom_c}-1\right)
        [V_{\cu_M}^{(r)}]
    \]
    and $\operatorname{dist}(z+\cu_{L_1},\partial\cu_M)
    \geq3^M/4$, by Minkowski's inequality,
    \begin{align*}
        \E[|S_r|^q]^{\nicefrac{1}{q}}
        &\leq C\shom_{L_1}^{-1}
        \fint_{z'+\cu_c}\fint_{z+\cu_{L_1-2}}
        \E\left[
        |V_{\cu_M}^{(r)}(x)
        -V_{\cu_M}^{(r)}(x')|^q
        \right]^{\nicefrac{1}{q}}\,dx'\,dx\\
        &\qquad +C\shom_{L_1}^{-1}
        \left|\frac{\shom_{L_1}}{\shom_c}-1\right|
        \fint_{z'+\cu_c}
        \E[|V_{\cu_M}^{(r)}(x)|^q]^{\nicefrac{1}{q}}\,dx\\
        \overset{\text{\eqref{e.g.fresh.one.shell.increment}, \eqref{e.g.fresh.one.shell}, \eqref{e.diffusivity.change}}}&{\leq} C\shom_{L_1}^{-1}\sqrt q\,3^{\cgamma r}
        \left(3^{L_1-r}+\sqrt\cgamma h\right)
        \overset{\eqref{e.local.sigma}}{\leq} C\sqrt{q\cgamma}
        \left(3^{L_1-r}+\sqrt\cgamma h\right).
    \end{align*}

        Consequently, summing over $r$, we obtain
    \begin{align*}
        \sum_{r=c+1}^M\E[|S_r|^q]^{\nicefrac{1}{q}}
        &\leq C\sqrt{q\cgamma}
        \biggl(
        \sum_{r=c+1}^{L_1}3^{-d(L_1-r)/2}
        +\sum_{r=L_1+1}^M
        \left(3^{L_1-r}+\sqrt\cgamma h\right)
        \biggr)\\
        &\leq C\sqrt{q\cgamma}
        \left(1+(M-L_1)\sqrt\cgamma h\right)
        \overset{\eqref{e.slopes.scales}}{\leq} C\sqrt{q\cgamma}
        \left(1+\sqrt\cgamma h^2\right)
        \leq C\sqrt{q\cgamma},
    \end{align*}
    since $\sqrt\cgamma h^2\longrightarrow0$ as $\cgamma\to0$.
    This proves \eqref{e.slopes.lin}.

        \emph{The error.}
    Assume \eqref{e.max.history} through $k-1$ and set
    \[
        d\widehat\P\coloneqq
        \frac12(1+Z_{z',c})\,d\P.
    \]
    By \eqref{e.slopes.tilt}, $\widehat\P$ is a probability
    measure with $\mathcal F_{\leq c}$-measurable density. Write $\widehat\E$ for its expectation.
    Moreover,
    \begin{align*}
        \E\left[\left(\frac{d\widehat\P}{d\P}\right)^2\right]
        =\frac14\left(1+2\E[Z_{z',c}]+\E[Z_{z',c}^2]\right)
        \overset{\text{\eqref{e.slopes.tilt}, \eqref{e.mean.insert}}}{\leq}C^p\leq C^{4p}.
    \end{align*}
    Consequently, applying \Cref{p.two.level} with $L=c$,
    $\zeta=d\widehat\P/d\P$ and $C_\zeta=C(d,\cstar)$,
    we obtain for every $1\leq q\leq4p$,
    \begin{equation}\label{e.slopes.weighted.error}
        \E[(1+Z_{z',c})|\Sigma-\Sigma^{\rm lin}|^q]^{\nicefrac{1}{q}}
        =2^{\nicefrac{1}{q}}
        \widehat\E[|\Sigma-\Sigma^{\rm lin}|^q]^{\nicefrac{1}{q}}
        \overset{\eqref{e.local.direct.coefficients}}{\leq}
        C\cgamma(p+h^4\sqrt{pq})\leq C\sqrt{\frac{q\cgamma}{h}}.
    \end{equation}
Taking $q=2$ proves the second estimate
    in \eqref{e.slopes.cm}.

    Moreover, by \Cref{a.shells}(i), \Cref{l.obs}
    and \eqref{e.slopes.lin}, $\Sigma^{\rm lin}$ is
    independent of $Z_{z',c}$. Thus, by Minkowski's inequality,
    \begin{align*}
        \E[(1+Z_{z',c})|\Sigma|^q]^{\nicefrac{1}{q}}
        &\leq \E[(1+Z_{z',c})|\Sigma^{\rm lin}|^q]^{\nicefrac{1}{q}}
        +\E[(1+Z_{z',c})|\Sigma-\Sigma^{\rm lin}|^q]^{\nicefrac{1}{q}}\\
        \overset{\text{\eqref{e.slopes.tilt}, \eqref{e.slopes.weighted.error}}}&{\leq} 2^{\nicefrac{1}{q}}\E[|\Sigma^{\rm lin}|^q]^{\nicefrac{1}{q}}
        +C\sqrt{\frac{q\cgamma}{h}}
        \overset{\eqref{e.slopes.lin}}{\leq} C\sqrt{q\cgamma}.
    \end{align*}
    This proves \eqref{e.slopes.cm}.
\end{proof}

\subsection{The Taylor remainder}\label{ss.slopes.tilt}
We next bound the remainder~$R_2$. The difficulty is to obtain the factor~$p^2$ in the following proposition. The terms of second order have a factor of~$p^2$ in front, and they contain the square of the error, multiplied by the observations to the
power~$p-2$. If we use the moments of order~$p$ of the error, which is of size~$\sqrt{p\cgamma}$ relative to the observations, then we obtain~$p^3\cgamma$. To avoid this loss, we show that the~$p$th moment of~$|a_y|+Y/(2p\sqrt\cgamma)$ is at most a constant
times~$\mathscr S_p(L')$. The bound for the second-order terms then follows from the convexity of~$x\mapsto x^{\nicefrac p2}$. The moment bound is itself proved by an iteration over the smaller scales, since the errors at each scale are
expressed in terms of the observations and the errors at the next one.

\begin{proposition}[Taylor remainder]\label{p.tilt.stability}
Under \eqref{e.local.range} and \eqref{e.max.history} through $k-1$,
for $k\geq3J$,
\begin{equation}\label{e.slopes.rows}
 |R_2|\le Cp^2\cgamma\mathscr S_p(L').
\end{equation}
\end{proposition}

\begin{proof}

    For every triple $(M,L_1,c)$, write
    $T\coloneqq(\mathbf T_{z+\cu_{L_1},L_1-c})_{z'+\cu_{c-2}}$. For $1\leq q\leq4p$,
    by independence of the two shell ranges,
    \begin{align}
        &\E\big[|(\mathbf T_{z+\cu_{L_1},L_1-c})_{z'+\cu_{c-2}}|^q\big]^{\nicefrac{1}{q}}
        +\E[|\mathbf P^{\rm fr}-I|^q]^{\nicefrac{1}{q}}\notag\\
        &\quad+\E\left[\left|
            \big(I+(\mathbf T_{z+\cu_{L_1},L_1-c})_{z'+\cu_{c-2}}\big)
            \mathbf P^{\rm fr}-I
        \right|^q\right]^{\nicefrac{1}{q}}\notag\\
        &\quad\loverset{\text{\eqref{e.g.fresh.moments}, \eqref{e.slopes.scales}}}{\leq}
        C\sqrt{q\cgamma h}
        \overset{\eqref{e.local.range}}{\leq}
        C\frac{\sqrt q}{p}.
        \label{e.slopes.matrix.norm}
    \end{align}
    Indeed, by Minkowski's inequality and \Cref{a.shells}(i), we obtain
    \begin{align*}
        \E[|(I+T)\mathbf P^{\rm fr}-I|^q]^{\nicefrac{1}{q}}
        &\leq
        \E[|T|^q]^{\nicefrac{1}{q}}
        +\E[|\mathbf P^{\rm fr}-I|^q]^{\nicefrac{1}{q}}+
        \E[|T|^q]^{\nicefrac{1}{q}}
        \E[|\mathbf P^{\rm fr}-I|^q]^{\nicefrac{1}{q}}\\
        \overset{\text{\eqref{e.g.fresh.moments}, \eqref{e.slopes.scales}}}&{\leq}
        C\sqrt{q\cgamma h}+Cq\cgamma h\overset{\eqref{e.local.range}}{\leq}
        C\sqrt{q\cgamma h}.
    \end{align*}

        For every triple $(M,L_1,c)$, set
    \begin{align*}
        A&\coloneqq(1+|\mathbf P^{\rm fr}-I|)
        (1+2|T|)+\frac{2|\Sigma|}{p\sqrt\cgamma},\\
        B&\coloneqq A|\eta(z',c,y)|+\frac{2|\rho_y^d|}{p\sqrt\cgamma}.
    \end{align*}
    Since $\mathbf P^{\rm fr}$ and $T$ are independent
    and jointly independent of $Z_{z',c}$, for $1\leq q\leq4p$,
    \begin{align*}
        \E[Z_{z',c}|A-1|^q]^{\nicefrac{1}{q}}
        \overset{\text{\eqref{e.slopes.matrix.norm}, \eqref{e.slopes.cm}, \eqref{e.slopes.tilt}}}&{\leq}
        C\sqrt{q\cgamma h}+\frac{C\sqrt{q\cgamma}}{p\sqrt\cgamma}\overset{\eqref{e.local.range}}{\leq}
        C\frac{\sqrt q}{p}.
    \end{align*}

 For sufficiently small $\cgamma$, we have $p\sqrt\cgamma\leq\nf18$ by \eqref{e.local.range}.
We use $(v+w)^p\le e v^p+(2pw)^p$ for $v,w\ge0$,
according as $w\le v/p$ or $w>v/p$.
    Applying \eqref{e.slopes.binomial} to $A-1$
    under the probability measure $Z_{z',c}\,d\P$, we obtain
    \begin{align}
        \E\biggl[\avsum_{y\in3^n\Z^d\cap(z'+\cu_{c-2})} B^p\biggr]
        \overset{\eqref{e.slopes.tilt}}&{\leq} e\mathscr S_p(c)\E[Z_{z',c}A^p]
        +\left(\frac{4}{\sqrt\cgamma}\right)^p
        \E\biggl[\avsum_{y\in3^n\Z^d\cap(z'+\cu_{c-2})}|\rho_y^d|^p\biggr]\notag\\
        \overset{\text{\eqref{e.slopes.binomial}, \eqref{e.slopes.weighted.remainder}}}&{\leq} \big(C+(Cp\sqrt\cgamma)^p\big)\mathscr S_p(c)
        \overset{\text{\eqref{e.order.gaps}, \eqref{e.slopes.history}}}{\leq} C\mathscr S_p(L').
        \label{e.slopes.convex}
    \end{align}

    Over all consecutive pairs $(M,L_1)$
    from \Cref{ss.mean.expansion} with $M<m$, set
    \[
        D_{\max}\coloneqq
        \max_{\substack{
            (M,L_1),\,M<m\\
            z\in3^{L_1-2}\Z^d\cap\cu_{M-2}
        }}
        \E\biggl[\avsum_{y\in3^n\Z^d\cap(z+\cu_{L_1-2})}
        \left(
            |\eta(z,L_1,y)|
            +\frac{|\rho_{M,L_1}(0,z,y)|}{p\sqrt\cgamma}
        \right)^p\biggr]<\infty,
    \]
    by the maximum principle and \eqref{e.g.fresh.moments}.

    For the last pair, $L_1=n+2$ and $y=z$.
    Since
    \[
        \rho_{M,n+2}(0,z,z)=\eta(0,M,z)-(\mathbf P^{\rm fr})^te'
        +(\mathbf P^{\rm fr})^t(e'-\eta(z,n+2,z)),
    \]
    by independence of $\mathbf P^{\rm fr}$ and
    $\eta(z,n+2,z)$, for $1\leq q\leq4p$,
    \begin{align}
        \E[|\rho_{M,n+2}(0,z,z)|^q]^{\nicefrac{1}{q}}
        \overset{\eqref{e.obs.direct}}&{\leq}
        C\sqrt{q\cgamma}
        \left(1+\E[|\mathbf P^{\rm fr}|^q]^{\nicefrac{1}{q}}\right)
        \overset{\eqref{e.g.fresh.moments}}{\leq}
        C\sqrt{q\cgamma}.
        \label{e.slopes.last.rho}
    \end{align}

    Consequently, for $1\leq q\leq4p$,
    \begin{align}
        \E\left[\left(
            |\eta(z,n+2,z)-e'|
            +\frac{|\rho_{M,n+2}(0,z,z)|}{p\sqrt\cgamma}
        \right)^q\right]^{\nicefrac{1}{q}}
        \overset{\text{\eqref{e.obs.direct}, \eqref{e.slopes.last.rho}}}&{\leq}
        C\sqrt{q\cgamma}
        +\frac{C\sqrt{q\cgamma}}{p\sqrt\cgamma}
        \overset{\eqref{e.local.range}}{\leq}
        C\frac{\sqrt q}{p}.
        \label{e.slopes.last.moments}
    \end{align}
    Since $|e'|=1$, we obtain
    \begin{align*}
        \E\left[\left(
        |\eta(z,n+2,z)|
        +\frac{|\rho_{M,n+2}(0,z,z)|}{p\sqrt\cgamma}
        \right)^p\right]
        &\leq \E\left[\left(
        1+|\eta(z,n+2,z)-e'|
        +\frac{|\rho_{M,n+2}(0,z,z)|}{p\sqrt\cgamma}
        \right)^p\right]\\
        \overset{\text{\eqref{e.slopes.last.moments}, \eqref{e.slopes.binomial}}}&{\leq} C
        \overset{\eqref{e.slopes.history}}{\leq} C\mathscr S_p(L').
    \end{align*}

    For every other pair $(M,L_1)$ with $M<m$, let $c$
    be the next scale in \Cref{ss.mean.expansion}.
    Since $\eta(z,L_1,y)=(I+T)^t\eta(z',c,y)+\rho_{L_1,c}(z,z',y)$
    and $p\sqrt\cgamma\leq\nf{1}{2}$, we obtain
    \begin{align*}
        2\left(
        |\eta(z,L_1,y)|+\frac{|\rho_{M,L_1}(0,z,y)|}{p\sqrt\cgamma}
        \right)
        \overset{\eqref{e.slopes.identities}}&{\leq} \left(
        2+2|T|+\frac{2|\Sigma|}{p\sqrt\cgamma}
        \right)|\eta(z',c,y)|
        +2|\rho_{L_1,c}(z,z',y)|+\frac{2|\rho_y^d|}{p\sqrt\cgamma}\\
        &\leq B+|\eta(z',c,y)|+\frac{|\rho_{L_1,c}(z,z',y)|}{p\sqrt\cgamma}.
    \end{align*}

    For every $z'\in3^{c-2}\Z^d\cap(z+\cu_{L_1-2})$,
    we have $z'-z\in3^{c-2}\Z^d\cap\cu_{L_1-2}$.
    Since $(L_1,c)$ is the next pair, by \Cref{a.shells}(i)--(ii)
    and the definition of $D_{\max}$, we obtain
    \begin{align*}
        &\E\biggl[\avsum_{y\in3^n\Z^d\cap(z'+\cu_{c-2})}
        \left(
            |\eta(z',c,y)|+\frac{|\rho_{L_1,c}(z,z',y)|}{p\sqrt\cgamma}
        \right)^p\biggr]\\
        \overset{\text{stationarity}}&{=}
        \E\biggl[\avsum_{y\in3^n\Z^d\cap(z'+\cu_{c-2})}
        \left(
            |\eta(z'-z,c,y-z)|
            +\frac{|\rho_{L_1,c}(0,z'-z,y-z)|}{p\sqrt\cgamma}
        \right)^p\biggr]
        \leq D_{\max},
    \end{align*}
    where we used that $z\in3^n\Z^d$, so that $y\mapsto y-z$
    maps the summation set bijectively onto
    $3^n\Z^d\cap(z'-z+\cu_{c-2})$.
    Consequently, by convexity,
    \begin{align*}
        & \E\biggl[\avsum_{y\in3^n\Z^d\cap(z+\cu_{L_1-2})}
        \left(
        |\eta(z,L_1,y)|+\frac{|\rho_{M,L_1}(0,z,y)|}{p\sqrt\cgamma}
        \right)^p\biggr]\\
        &\quad\loverset{\eqref{e.cube.grid}}{\leq} \frac12\E\biggl[\avsum_{z',y}B^p\biggr]
        +\frac12\E\biggl[\avsum_{z',y}
        \left(
        |\eta(z',c,y)|+\frac{|\rho_{L_1,c}(z,z',y)|}{p\sqrt\cgamma}
        \right)^p\biggr]
        \overset{\eqref{e.slopes.convex}}{\leq} C\mathscr S_p(L')+\frac12D_{\max}.
    \end{align*}
    Taking the maximum over all pairs and $z$, we obtain
    \begin{equation}\label{e.slopes.contraction}
        D_{\max}\leq C\mathscr S_p(L')+\frac12D_{\max}
        \quad\Rightarrow\quad
        D_{\max}\leq C\mathscr S_p(L').
    \end{equation}

        For the first triple $(m,m-h,L')$, since
    $\mathbf P^{\rm fr}=I+\mathbf T_z$ and
    $Y=|\widetilde\rho|+|\beta_y|$, we obtain
    \begin{align*}
        & 2|a_y|+\frac{Y}{p\sqrt\cgamma}\\
        &\quad\loverset{\text{\eqref{e.slopes.top}, \eqref{e.slopes.identities}}}{\leq} 2(1+|\mathbf T_z|)(1+|T|)|\eta(z',L',y)| +
        \frac{
        (1+|\mathbf T_z|)|\rho_{m-h,L'}(z,z',y)|
        +|\Sigma||\eta(z',L',y)|+|\rho_y^d|
        }{p\sqrt\cgamma}\\
        &\quad\leq B+(1+|\mathbf T_z|)
        \left(
        |\eta(z',L',y)|
        +\frac{|\rho_{m-h,L'}(z,z',y)|}{p\sqrt\cgamma}
        \right).
    \end{align*}

        By \Cref{a.shells}(i) and \eqref{e.g.fresh.T.shells},
    $\mathbf T_z$ is independent of $\mathcal F_{\leq m-h}$.
    Consequently, by convexity and independence,
    \begin{align}
        & \E\biggl[\avsum_{z',y}
        \left(
        |a_y|+\frac{Y}{2p\sqrt\cgamma}
        \right)^p\biggr]\notag\\
        &\quad\leq \frac12\E\biggl[\avsum_{z',y}B^p\biggr]
        +\frac12\E[(1+|\mathbf T_z|)^p]
        \E\biggl[\avsum_{z',y}
        \left(
        |\eta(z',L',y)|
        +\frac{|\rho_{m-h,L'}(z,z',y)|}{p\sqrt\cgamma}
        \right)^p\biggr]\notag\\
        &\quad\loverset{\eqref{e.slopes.convex}}{\leq} C\mathscr S_p(L')
        +\frac12\E[(1+|\mathbf T_z|)^p]D_{\max}
        \overset{\text{\eqref{e.slopes.matrix.norm}, \eqref{e.slopes.binomial}, \eqref{e.slopes.contraction}}}{\leq} C\mathscr S_p(L'),
        \label{e.slopes.top.moment}
    \end{align}
    where we applied \eqref{e.slopes.binomial} to
    $|\mathbf T_z|$.

    Since $p\geq2$, by convexity of $f(x)=x^{\nicefrac{p}{2}}$ on $[0,\infty)$,
    we have $f(x)\geq f(x_0)+f'(x_0)(x-x_0)$.
    Using this with $x=|a_y|+Y/(2p\sqrt\cgamma)$
    and $x_0=|a_y|+Y$, together with $p\sqrt\cgamma\leq\nf{1}{8}$,
    we obtain
    \begin{align*}
        \left(|a_y|+\frac{Y}{2p\sqrt\cgamma}\right)^{\nicefrac{p}{2}}
        &\geq (|a_y|+Y)^{\nicefrac{p}{2}}
        +\frac p2\left(\frac{1}{2p\sqrt\cgamma}-1\right)
        Y(|a_y|+Y)^{\nicefrac{p}{2}-1}\\
        &\geq \frac{1-2p\sqrt\cgamma}{4\sqrt\cgamma}
        Y(|a_y|+Y)^{\nicefrac{p}{2}-1}
        \geq \frac{Y(|a_y|+Y)^{\nicefrac{p}{2}-1}}{8\sqrt\cgamma}.
    \end{align*}
    Consequently, squaring and averaging, we obtain
    \begin{equation}\label{e.slopes.quadratic}
        \E\biggl[\avsum_{z',y}(|a_y|+Y)^{p-2}Y^2\biggr]
        \leq 64\cgamma\E\biggl[\avsum_{z',y}
        \left(|a_y|+\frac{Y}{2p\sqrt\cgamma}\right)^p\biggr]
        \overset{\eqref{e.slopes.top.moment}}{\leq} C\cgamma\mathscr S_p(L').
    \end{equation}

        Moreover, by H\"older's inequality,
    \begin{align}
        \E\biggl[\avsum_{z',y}|a_y|^{p-1}|\rho_y^d|\biggr]
        \leq \E\biggl[\avsum_{z',y}|a_y|^p\biggr]^{1-\nicefrac{1}{p}}
        \E\biggl[\avsum_{z',y}|\rho_y^d|^p\biggr]^{\nicefrac{1}{p}}
        \overset{\text{\eqref{e.slopes.top.moment}, \eqref{e.slopes.weighted.remainder}}}&{\leq} C\mathscr S_p(L')^{1-\nicefrac{1}{p}}
        p\cgamma\mathscr S_p(L')^{\nicefrac{1}{p}}\notag\\
        &= Cp\cgamma\mathscr S_p(L').
        \label{e.slopes.linear.remainder}
    \end{align}
    Consequently, averaging over $z$, we obtain
    \[
        |R_2|
        \overset{\eqref{e.slopes.vector}}{\leq} p\E\biggl[\avsum_{z,z',y}|a_y|^{p-1}|\rho_y^d|\biggr]
        +p^2\E\biggl[\avsum_{z,z',y}(|a_y|+Y)^{p-2}Y^2\biggr]
        \overset{\text{\eqref{e.slopes.linear.remainder}, \eqref{e.slopes.quadratic}}}{\leq} Cp^2\cgamma\mathscr S_p(L').
    \]
    This proves \eqref{e.slopes.rows}.
\end{proof}

\subsection{Cancellation of the first variation}\label{s.mean}
It remains to compute the term~$M_1$. Here we cannot simply take absolute values: the matrix~$\Sigma$ is of order~$\sqrt\cgamma$, and this would give us an error of relative size~$p\sqrt\cgamma$ in each block, which may be larger than the growth of the
structure function that we want to detect. We begin by defining the numbers~$b_j$, which describe the mean slope of the solution in the central part of the cube.

\smallskip
For every $j$, define $b_j$ by
\begin{equation}\label{e.mean.scalar}
 \E\big[(\nabla u_j[\xi])_{\cu_{j-2}}\big]=(1+b_j)\xi ,
 \qquad |b_j|\le C\sqrt\cgamma .
\end{equation}
Indeed, by \Cref{a.shells}(iv) and \eqref{e.coordinate.change}
this linear map commutes with every signed permutation and is therefore scalar.
Use \eqref{e.obs.direct} for the cell average with $n=j-2$, $g=0$.

The next proposition identifies the term~$M_1$, up to an error of order~$p^2\cgamma$. The factor~$p(b_m-b_{m-h})$ may be larger than~$p^2\cgamma$, but it telescopes when we sum over the blocks.

\smallskip

The proof has four steps. We first remove the matrices~$I+\mathbf T_z$ and~$\mathbf P$, which reduces the problem to the expectation of~$\Sigma:H$, where~$H$ is the spatial average of the matrices~$|\eta|^{p-2}\eta\eta^t$. We then compute the mean of~$\Sigma$. In the third step, we
show that~$H$ is close to its mean, since it is an average over many cubes in which the environments are independent; if~$L'$ is too close to~$n$ for this, then we use the estimate for the first scales instead. In the last step, we put these together: the covariance of~$\Sigma^{\rm lin}$ and~$H$ vanishes by independence, and that of~$\Sigma-\Sigma^{\rm lin}$ and~$H$ is the
product of two small quantities.
\begin{proposition}[Signed first-order estimate]\label{p.band.row}
Under \eqref{e.local.range} and \eqref{e.max.history} through $k-1$,
for $k\geq3J$,
\begin{equation}\label{e.mean.row}
    \left|M_1-p(b_m-b_{m-h})\mathscr S_p(L')\right|
    \leq Cp^2\cgamma\mathscr S_p(L'),\qquad
    |b_m-b_{m-h}|\leq C\sqrt{\frac{\cgamma}{h}}.
\end{equation}
\end{proposition}

\begin{proof}
    \emph{Removing the fresh matrices.}
    Set $G(v)\coloneqq |v|^{p-2}vv^t$ and
    \[
        H_M(z)\coloneqq
        \avsum_{y\in3^n\Z^d\cap(z+\cu_{M-2})}
        G(\eta(z,M,y)).
    \]
    Since $\operatorname{Tr}(vv^t)=|v|^2$, we obtain
    \begin{align}
        \E[\operatorname{Tr}H_M(z)]
        =\E\biggl[\avsum_{y\in3^n\Z^d\cap(z+\cu_{M-2})}
        |\eta(z,M,y)|^p\biggr]
        \overset{\eqref{e.obs.moment}}{=}
        \mathscr S_p(M).
        \label{e.mean.trace}
    \end{align}

    Fix
    \[
        z\in3^{m-h-2}\Z^d\cap\cu_{m-2},
        \qquad
        z'\in3^{L'-2}\Z^d\cap(z+\cu_{m-h-2}).
    \]
    Recall that
    \[
        \mathbf P
        \overset{\eqref{e.slopes.top}}{=}
        \big(I+(\mathbf T_{z+\cu_{m-h},Jh})_{z'+\cu_{L'-2}}\big)
        \big(I+(\mathbf T_{\cu_m,h})_{z+\cu_{m-h-2}}\big).
    \]
    For $l\in\llbracket L'+1,m\rrbracket$, let
    $\mathbf P^{(l)}$ be $\mathbf P$ with
    $\mathbf j_l$ set to zero.
    For $m-h<l\leq m$, by \eqref{e.g.fresh.T.shells},
    $\mathbf P-\mathbf P^{(l)}
    =\big(I+(\mathbf T_{z+\cu_{m-h},Jh})_{z'+\cu_{L'-2}}\big)
    \shom_{m-h}^{-1}(V_{\cu_m}^{(l)})_{z+\cu_{m-h-2}}$.
    Thus, by \Cref{a.shells}(i), for every $1\leq q\leq4p$, we obtain
    \begin{align}
        \E[|\mathbf P-\mathbf P^{(l)}|^q]^{\nicefrac{1}{q}}
        &\leq \E\big[|I+(\mathbf T_{z+\cu_{m-h},Jh})_{z'+\cu_{L'-2}}|^q\big]^{\nicefrac{1}{q}}
        \shom_{m-h}^{-1}
        \E\big[|(V_{\cu_m}^{(l)})_{z+\cu_{m-h-2}}|^q\big]^{\nicefrac{1}{q}}\notag\\
        \overset{\text{\eqref{e.g.fresh.one.shell}, \eqref{e.slopes.matrix.norm}}}&{\leq} C\sqrt q\,\shom_{m-h}^{-1}3^{\cgamma l}
        \overset{\eqref{e.local.sigma}}{\leq} C\sqrt{q\cgamma}.
        \label{e.mean.remove.shell}
    \end{align}
    For $L'<l\leq m-h$, the same argument applies
    with the shell removed from the first factor of $\mathbf P$.

    For $Q\in\{I,\mathbf P\}$, the two values of $Q^t\eta(z',L',y)$
    are $\eta(z',L',y)$ and $a_y$, respectively.
    To remove a single shell, we also allow $Q=\mathbf P^{(l)}$.
    Let $\Theta$ be a random matrix common to all cells.
    Since
    \[
        \left\|D_v(|v|^{p-2}v)\right\|
        \leq(p-1)|v|^{p-2},
    \]
    we obtain
    \begin{align*}
        &\frac{1}{\mathscr S_p(L')}
        \bigg|\E\biggl[\avsum_{y\in3^n\Z^d\cap(z'+\cu_{L'-2})}
        \big(|a_y|^{p-2}a_y
        -|Q^t\eta(z',L',y)|^{p-2}Q^t\eta(z',L',y)\big)
        \cdot \Theta^t\eta(z',L',y)\biggr]\bigg|\\
        &\quad\leq
        \frac{p}{\mathscr S_p(L')}
        \E\biggl[\avsum_{y\in3^n\Z^d\cap(z'+\cu_{L'-2})}
        \big(|a_y|+|(\mathbf P-Q)^t\eta(z',L',y)|\big)^{p-2}\\
        &\qquad\qquad\qquad\times
        |(\mathbf P-Q)^t\eta(z',L',y)|\,|\Theta^t\eta(z',L',y)|\biggr]\\
        &\quad\loverset{\eqref{e.slopes.tilt}}{\leq}
        p\E\left[
            Z_{z',L'}
            (1+|\mathbf P-I|+|\mathbf P-Q|)^{p-2}
            |\mathbf P-Q|\,|\Theta|
        \right].
    \end{align*}

    Since $(\mathbf P,Q)$ is independent of $Z_{z',L'}$
    and $\E[Z_{z',L'}]=1$, by H\"older's inequality
    with exponents $3,6,2$, we obtain
    \begin{align*}
        &p\E\left[
            Z_{z',L'}
            (1+|\mathbf P-I|+|\mathbf P-Q|)^{p-2}
            |\mathbf P-Q|\,|\Theta|
        \right]\\
        &\quad\leq
        p\E\left[
            (1+|\mathbf P-I|+|\mathbf P-Q|)^{3(p-2)}
        \right]^{\nicefrac{1}{3}}
        \E[|\mathbf P-Q|^6]^{\nicefrac{1}{6}}
        \E[Z_{z',L'}|\Theta|^2]^{\nicefrac{1}{2}}\\
        &\quad\loverset{\text{\eqref{e.slopes.binomial}, \eqref{e.slopes.matrix.norm}, \eqref{e.mean.remove.shell}}}{\leq}
        Cp\E[|\mathbf P-Q|^6]^{\nicefrac{1}{6}}
        \E[Z_{z',L'}|\Theta|^2]^{\nicefrac{1}{2}},
    \end{align*}
    where we applied \eqref{e.slopes.binomial} to
    $|\mathbf P-I|+|\mathbf P-Q|$.

    Fix $l\in\llbracket L'+1,m\rrbracket$
    and take $\Theta=S_l$.
    Since $S_l$ is centred and depends only on
    $\mathbf j_l$, by \Cref{a.shells}(i),
    for $Q\in\{I,\mathbf P^{(l)}\}$,
    \begin{align*}
        &\E\left[
            |Q^t\eta(z',L',y)|^{p-2}Q^t\eta(z',L',y)
            \cdot S_l^t\eta(z',L',y)
        \right]\\
        &\quad=
        \E\left[
            |Q^t\eta(z',L',y)|^{p-2}Q^t\eta(z',L',y)
            \cdot\E[S_l]^t\eta(z',L',y)
        \right]=0.
    \end{align*}
    Consequently, taking $Q=\mathbf P^{(l)}$,
    we obtain
    \begin{align}
        & \frac{1}{\mathscr S_p(L')}
        \bigg|\E\biggl[\avsum_{y\in3^n\Z^d\cap(z'+\cu_{L'-2})}
        \big(|a_y|^{p-2}a_y
        -|\eta(z',L',y)|^{p-2}\eta(z',L',y)\big)
        \cdot S_l^t\eta(z',L',y)\biggr]\bigg|\notag\\
        &\quad\leq Cp\E[|\mathbf P-\mathbf P^{(l)}|^6]^{\nicefrac{1}{6}}
        \E[Z_{z',L'}|S_l|^2]^{\nicefrac{1}{2}}
        \overset{\text{\eqref{e.mean.remove.shell}, \eqref{e.slopes.tilt}}}{\leq} Cp\sqrt\cgamma\,\E[|S_l|^2]^{\nicefrac{1}{2}}.
        \label{e.mean.shell.term}
    \end{align}

        Similarly, taking $\Theta=\Sigma-\Sigma^{\rm lin}$
    and $Q=I$, we obtain
    \begin{align}
        & \frac{1}{\mathscr S_p(L')}
        \bigg|\E\biggl[\avsum_{y\in3^n\Z^d\cap(z'+\cu_{L'-2})}
        \big(|a_y|^{p-2}a_y
        -|\eta(z',L',y)|^{p-2}\eta(z',L',y)\big)
        \cdot(\Sigma-\Sigma^{\rm lin})^t\eta(z',L',y)\biggr]
        \bigg|\notag\\
        &\quad\leq Cp\E[|\mathbf P-I|^6]^{\nicefrac{1}{6}}
        \E[Z_{z',L'}|\Sigma-\Sigma^{\rm lin}|^2]^{\nicefrac{1}{2}}
        \overset{\text{\eqref{e.slopes.matrix.norm}, \eqref{e.slopes.cm}}}{\leq} Cp\sqrt{\cgamma h}\sqrt{\frac{\cgamma}{h}}
        = Cp\cgamma.
        \label{e.mean.slope.error}
    \end{align}

    Consequently, by the definitions of $M_1$ and
    $H_{L'}(z')$, averaging $y$ over
    $3^n\Z^d\cap(z'+\cu_{L'-2})$, we obtain
    \begin{align}
        &\frac{\bigl|
            M_1-p\avsum_{z,z'}\E[\Sigma:H_{L'}(z')]
        \bigr|}{\mathscr S_p(L')}
        \notag\\
        &\quad\loverset{\eqref{e.slopes.lin}}{\leq}
        \frac{p}{\mathscr S_p(L')}\avsum_{z,z'}\bigg(
            \sum_{l=L'+1}^m
            \bigg|\E\biggl[\avsum_y
            \big(|a_y|^{p-2}a_y-|\eta(z',L',y)|^{p-2}\eta(z',L',y)\big)
            \cdot S_l^t\eta(z',L',y)\biggr]\bigg|
        \notag\\
        &\qquad\qquad+
            \bigg|\E\biggl[\avsum_y
            \big(|a_y|^{p-2}a_y-|\eta(z',L',y)|^{p-2}\eta(z',L',y)\big)
            \cdot(\Sigma-\Sigma^{\rm lin})^t\eta(z',L',y)\biggr]\bigg|
        \bigg)
        \notag\\
        &\quad\loverset{\text{\eqref{e.mean.shell.term}, \eqref{e.mean.slope.error}}}{\leq}
        Cp^2\avsum_{z,z'}\biggl(
            \sqrt\cgamma
            \sum_{l=L'+1}^m\E[|S_l|^2]^{\nicefrac{1}{2}}
            +\cgamma
        \biggr)
        \overset{\eqref{e.slopes.lin}}{\leq}
        Cp^2\cgamma.
        \label{e.mean.slope.reduction}
    \end{align}

        \emph{The mean slope.}
    By \Cref{a.shells}(i)--(ii) and
    \eqref{e.g.fresh.T.shells}, $\mathbf T_z$ is centred
    and independent of $\mathbf a_{m-h}$.
    Consequently, by stationarity,
    \begin{align*}
        \E\left[(\nabla v_z[e])_{z+\cu_{m-h-2}}\right]
        \overset{\eqref{e.mean.scalar}}{=}
        (1+b_{m-h})\E[(I+\mathbf T_z)e]
        =(1+b_{m-h})e.
    \end{align*}
    Thus, for coordinate vectors $e,e'$,
    \begin{align*}
        (b_m-b_{m-h})e'\cdot e
        \overset{\eqref{e.mean.scalar}}&{=}
        \avsum_{z,z'}\E\left[
            e'\cdot
            (\nabla(u_m[e]-v_z[e]))_{z'+\cu_{L'-2}}
        \right]\\
        \overset{\text{\eqref{e.slopes.two.level}, \eqref{e.inc.vector}}}&{=}
        \avsum_{z,z'}\E\left[
            \eta_{L'-2,e'}(z',L',z')\cdot\Sigma e
            +e'\cdot(\nabla r[e])_{z'+\cu_{L'-2}}
        \right].
    \end{align*}

        Since $\mathbf T_{\cu_{L'},0}=0$, by stationarity,
    \[
        \E\left[
            |\eta_{L'-2,e'}(z',L',z')-e'|^2
        \right]^{\nicefrac{1}{2}}
        \overset{\eqref{e.obs.direct}}{\leq}
        C\sqrt\cgamma.
    \]
    Consequently, by Cauchy--Schwarz,
    \begin{align*}
        & \biggl|e'\cdot
        \biggl(\avsum_{z,z'}\E[\Sigma]
        -(b_m-b_{m-h})I\biggr)e\biggr|\\
        &\quad\leq \avsum_{z,z'}
        \E[|\eta_{L'-2,e'}(z',L',z')-e'|^2]^{\nicefrac{1}{2}}
        \E[|\Sigma|^2]^{\nicefrac{1}{2}} +
        \avsum_{z,z'}\E\left[
        |e'\cdot(\nabla r[e])_{z'+\cu_{L'-2}}|
        \right]\\
        &\quad\loverset{\text{\eqref{e.obs.direct}, \eqref{e.slopes.single.cell}, \eqref{e.slopes.cm}}}{\leq} C\sqrt\cgamma\sqrt\cgamma+Cp\cgamma
        \leq Cp\cgamma.
    \end{align*}
    Since $e,e'$ are arbitrary,
    \begin{equation}\label{e.mean.slope.average}
        \biggl|\avsum_{z,z'}\E[\Sigma]
        -(b_m-b_{m-h})I\biggr|
        \leq Cp\cgamma.
    \end{equation}

     Since $\E[\Sigma^{\rm lin}]=0$,
    \[
        |b_m-b_{m-h}|
        \overset{\eqref{e.mean.slope.average}}{\leq}
        Cp\cgamma+\avsum_{z,z'}\E[|\Sigma-\Sigma^{\rm lin}|]
        \overset{\text{\eqref{e.slopes.cm}, \eqref{e.local.range}}}{\leq}
        C\sqrt{\frac{\cgamma}{h}}.
    \]

        \emph{Fluctuations of the cell average.}
    Let $C_1=C_1(d,\cstar)\geq1$ be fixed below and set
    \[
        j\coloneqq
        \max\left\{n+2,L'-h\left\lceil
            C_1\left(1+\frac ph\right)
        \right\rceil\right\}.
    \]
    Then $j\in\{n+2,g_0,\ldots,g_{k-1-J}\}$ and
    \[
        h\leq L'-j\leq (C_1+1)(p+h)
        \overset{\eqref{e.order.gaps}}{\leq}
        \cgamma^{-\nicefrac{1}{2}},
    \]
    for sufficiently small $\cgamma$.

    Fix $z\in3^{j-2}\Z^d\cap\cu_{L'-2}$
    and $|\xi|=1$, and set
    \[
        V\coloneqq z+\cu_j,\qquad
        v\coloneqq F(V,\xi,0,\mathbf a_j).
    \]
    By \eqref{e.local.tl.equations} and \eqref{e.max.forcing},
    \[
        -\nabla\cdot\mathbf a_j\nabla(u_{L'}[\xi]-v)
        =\nabla\cdot\mathbf g'
        \qquad\text{in }V,
    \]
    where
    $\mathbf g'\coloneqq[\nabla\cdot(\mathbf k_{L'}-\mathbf k_j)]
    (u_{L'}[\xi]-(u_{L'}[\xi])_V)$.

        Since $\mathcal N_{\cu_{L'}}(u_{L'}[\xi],0)\leq\sqrt d$
    by \Cref{l.max.elementary}, we obtain
    \begin{align*}
        \mathcal N_V(u_{L'}[\xi]-v,\mathbf g')
        \overset{\eqref{e.max.drift}}{\leq}
        M(V,u_{L'}[\xi]-\ell_\xi)+M(V,v-\ell_\xi)
        +C\sqrt{p\cgamma}\,D_{\cu_{L'},V}.
    \end{align*}
    Consequently, by Minkowski's inequality,
    \begin{align}
        & \E[\mathcal N_V(u_{L'}[\xi]-v,\mathbf g')^{2p}]^{1/(2p)}\notag\\
        &\quad\leq \E[M(V,u_{L'}[\xi]-\ell_\xi)^{2p}]^{1/(2p)}
        +\E[M(V,v-\ell_\xi)^{2p}]^{1/(2p)}
        +C\sqrt{p\cgamma}\,
        \E[D_{\cu_{L'},V}^{2p}]^{1/(2p)}\notag\\
        &\quad\loverset{\text{\eqref{e.local.osc.defect}, \eqref{e.max.restriction}}}{\leq} C(1+L'-j)\sqrt{p\cgamma}
        +C\sqrt{p\cgamma}\,3^{C\sqrt\cgamma(L'-j)}
        \leq C(p+h)\sqrt{p\cgamma},
        \label{e.mean.cell.comparison}
    \end{align}
    since $L'-j\leq C(p+h)\leq\cgamma^{-\nicefrac{1}{2}}$.

        Averaging $y$ over $3^n\Z^d\cap(z+\cu_{j-2})$,
    we obtain
    \begin{align*}
        \E\biggl[\avsum_y
        |(\eta(0,L',y)-\eta(z,j,y))\cdot\xi|^p\biggr]^{\nicefrac{1}{p}}
        \overset{\eqref{e.inc.vector}}&{=} \E[T_V(u_{L'}[\xi]-v)]^{\nicefrac{1}{p}}
        \overset{\eqref{e.max.sup}}{\leq} \E[(R_V\mathcal N_V(u_{L'}[\xi]-v,\mathbf g'))^p]^{\nicefrac{1}{p}}\\
        \overset{\eqref{e.weighted.spatial}}&{\leq} C\mathscr S_p(j)^{\nicefrac{1}{p}}
        \E[\mathcal N_V(u_{L'}[\xi]-v,\mathbf g')^{2p}]^{1/(2p)}\\
        \overset{\text{\eqref{e.mean.cell.comparison}, \eqref{e.max.history}}}&{\leq} C(p+h)\sqrt{p\cgamma}\,
        \mathscr S_p(L')^{\nicefrac{1}{p}},
    \end{align*}
    applying \eqref{e.weighted.spatial} with
    $g_0=n+2$ and $k=0$ if $j=n+2$.
    Applying this to the coordinate vectors
    and averaging over $z$, we obtain
    \begin{equation}\label{e.mean.obs.comparison}
        \E\biggl[\avsum_{z,y}
        |\eta(0,L',y)-\eta(z,j,y)|^p\biggr]^{\nicefrac{1}{p}}
        \leq C(p+h)\sqrt{p\cgamma}\,
        \mathscr S_p(L')^{\nicefrac{1}{p}}.
    \end{equation}

        Since $|G(v)-G(w)|
        \leq p|v-w|\big(|v|^{p-1}+|w|^{p-1}\big)$,
    by H\"older's inequality, we obtain
    \begin{align}
        \E\biggl[\biggl|H_{L'}(0)-\avsum_z H_j(z)\biggr|\biggr]
        \overset{\eqref{e.cube.grid}}&{=}
        \E\biggl[\biggl|\avsum_{z,y}
        \big(G(\eta(0,L',y))-G(\eta(z,j,y))\big)\biggr|\biggr]
        \notag\\
        \overset{\eqref{e.obs.moment}}&{\leq}
        p\left(
            \mathscr S_p(L')^{1-\nicefrac{1}{p}}
            +\mathscr S_p(j)^{1-\nicefrac{1}{p}}
        \right)
        \E\biggl[\avsum_{z,y}
        |\eta(0,L',y)-\eta(z,j,y)|^p\biggr]^{\nicefrac{1}{p}}
        \notag\\
        \overset{\text{\eqref{e.max.history}, \eqref{e.mean.obs.comparison}}}&{\leq}
        Cp\mathscr S_p(L')^{1-\nicefrac{1}{p}}
        (p+h)\sqrt{p\cgamma}\,
        \mathscr S_p(L')^{\nicefrac{1}{p}}
        \notag\\
        &=
        Cp^{\nicefrac{3}{2}}(p+h)\sqrt\cgamma\,
        \mathscr S_p(L').
        \label{e.mean.matrix.comparison}
    \end{align}

        Suppose first that $j=n+2$.
    Since $3^n\Z^d\cap\cu_{j-2}=\{0\}$, we have
    $H_j(0)=G(\eta(0,j,0))$.
    Moreover, for every $1\leq q\leq4p$,
    \[
        \E[|\eta(0,j,0)-e'|^q]^{\nicefrac{1}{q}}
        \overset{\eqref{e.obs.direct}}{\leq}
        C\sqrt{q\cgamma}
        \overset{\eqref{e.local.range}}{\leq}
        \frac{C\sqrt q}{p}.
    \]
    Consequently, by Cauchy--Schwarz,
    \begin{align*}
        \E[|H_j(0)-G(e')|]
        &\leq p\E\left[
        |\eta(0,j,0)-e'|
        \big(|\eta(0,j,0)|^{p-1}+1\big)
        \right]\\
        &\leq 2p\E[|\eta(0,j,0)-e'|^2]^{\nicefrac{1}{2}}
        \E\left[
        (1+|\eta(0,j,0)-e'|)^{2(p-1)}
        \right]^{\nicefrac{1}{2}}
        \overset{\text{\eqref{e.obs.direct}, \eqref{e.slopes.binomial}}}{\leq} Cp\sqrt\cgamma,
    \end{align*}
    where we applied \eqref{e.slopes.binomial} to
    $|\eta(0,j,0)-e'|$.
    Thus, by stationarity,
    \begin{equation}\label{e.mean.fluctuation.base}
        \E\biggl[\biggl|\avsum_z(H_j(z)-\E[H_j(z)])\biggr|\biggr]
        \leq 2\E[|H_j(0)-G(e')|]
        \leq Cp\sqrt\cgamma.
    \end{equation}

        Suppose now that $j>n+2$.
    For $z,\tilde z\in3^{j-2}\Z^d\cap\cu_{L'-2}$
    with $|z-\tilde z|_\infty\geq(1+\sqrt d)3^j$,
    we have $\operatorname{dist}(z+\cu_j,\tilde z+\cu_j)
    \geq |z-\tilde z|_\infty-3^j\geq\sqrt d\,3^j$.
    Thus, by \Cref{l.meas}(a) and \Cref{l.obs},
    $H_j(z)$ and $H_j(\tilde z)$ are independent.
    Since $\#\{\tilde z\in3^{j-2}\Z^d\cap\cu_{L'-2}:
    |z-\tilde z|_\infty<(1+\sqrt d)3^j\}\leq C(d)$
    for every $z$, stationarity and Cauchy--Schwarz give
    \begin{align}
        \E\biggl[\biggl|\avsum_z(H_j(z)-\E[H_j(z)])\biggr|^2\biggr]
        &\leq
        C\avsum_{z,\tilde z}
        \indc_{\{|z-\tilde z|_\infty<(1+\sqrt d)3^j\}}
        \E[|H_j(0)|^2]
        \notag\\
        &\leq
        C3^{-d(L'-j)}\E[|H_j(0)|^2].
        \label{e.mean.variance}
    \end{align}

        Since $|G(v)|=|v|^p$, applying
    \Cref{l.max.elementary} to the coordinate vectors,
    we obtain
    \[
        |H_j(0)|
        \leq \avsum_{y\in3^n\Z^d\cap\cu_{j-2}}
        |\eta(0,j,y)|^p
        \overset{\eqref{e.max.elementary.means}}{\leq} C^p\sum_{i=1}^d
        T_{\cu_j}(u_j[e_i])
        \overset{\eqref{e.max.sup}}{\leq} C^p R_{\cu_j}^p.
    \]
    Consequently, by Cauchy--Schwarz,
    \begin{align}
        \E\biggl[\biggl|\avsum_z(H_j(z)-\E[H_j(z)])\biggr|\biggr]
        \overset{\eqref{e.mean.variance}}&{\leq} C3^{-d(L'-j)/2}\E[|H_j(0)|^2]^{\nicefrac{1}{2}}
        \leq C^p3^{-d(L'-j)/2}\E[R_{\cu_j}^{2p}]^{\nicefrac{1}{2}}\notag\\
        \overset{\text{\eqref{e.max.spatial}, \eqref{e.max.history}}}&{\leq} C^p3^{-d(L'-j)/2}\mathscr S_p(L')
        \leq 3^{-h}\mathscr S_p(L')
        \overset{\eqref{e.order.small}}{\leq} \sqrt\cgamma\,\mathscr S_p(L'),
        \label{e.mean.fluctuation.interior}
    \end{align}
    since $L'-j\geq C_1(p+h)$ for $j>n+2$.
    To ensure $C3^{-dC_1/2}\leq1$, it suffices to choose
    $C_1\geq\max\{1,(2/d)\log_3 C\}$.

        Since $\mathscr S_p(L')\geq\nf{1}{4}$ by
    \eqref{e.max.history}, in both cases,
    by stationarity and the triangle inequality,
    \begin{align*}
        \E[|H_{L'}(z')-\E[H_{L'}(z')]|]
        &= \E[|H_{L'}(0)-\E[H_{L'}(0)]|]\\
        &\leq 2\E\biggl[\biggl|H_{L'}(0)-\avsum_z H_j(z)\biggr|\biggr]
        +\E\biggl[\biggl|\avsum_z(H_j(z)-\E[H_j(z)])\biggr|\biggr]\\
        \overset{\text{\eqref{e.mean.matrix.comparison}, \eqref{e.mean.fluctuation.base}, \eqref{e.mean.fluctuation.interior}}}&{\leq} C\big(p^{\nicefrac{3}{2}}(p+h)+p\big)
        \sqrt\cgamma\,\mathscr S_p(L')
        \leq Cp^{\nicefrac{5}{2}}h\sqrt\cgamma\,\mathscr S_p(L').
    \end{align*}
    Moreover, since $H_{L'}(z')$ is positive semidefinite,
    \begin{align*}
        \E[|H_{L'}(z')-\E[H_{L'}(z')]|]
        \leq2\E[|H_{L'}(z')|]\leq2\E[\operatorname{Tr}H_{L'}(z')]
        \overset{\eqref{e.mean.trace}}{=}
        2\mathscr S_p(L').
    \end{align*}
    Combining both estimates, we obtain
    \begin{equation}\label{e.mean.cell.fluctuation}
        \E[|H_{L'}(z')-\E[H_{L'}(z')]|]
        \leq C(1\wedge p^{\nicefrac{5}{2}}h\sqrt\cgamma)
        \mathscr S_p(L').
    \end{equation}

        \emph{The signed average.}
    By \Cref{a.shells}(i), \Cref{l.obs} and
    \eqref{e.slopes.lin}, $\Sigma^{\rm lin}$ is
    independent of $H_{L'}(z')$.
    Moreover,
    \begin{align}
        |H_{L'}(z')-\E[H_{L'}(z')]|
        \overset{\eqref{e.mean.trace}}{\leq}
        \operatorname{Tr}H_{L'}(z')+\mathscr S_p(L')
        \overset{\eqref{e.slopes.tilt}}{=}
        (1+Z_{z',L'})\mathscr S_p(L').
        \label{e.mean.cell.weight}
    \end{align}
    Consequently, by Cauchy--Schwarz,
    \begin{align}
        & \left|\E\left[
        \Sigma:(H_{L'}(z')-\E[H_{L'}(z')])
        \right]\right|\notag\\
        &\quad= \left|\E\left[
        (\Sigma-\Sigma^{\rm lin}):
        (H_{L'}(z')-\E[H_{L'}(z')])
        \right]\right|\notag\\
        &\quad\leq C\E\left[
        |\Sigma-\Sigma^{\rm lin}|^2
        |H_{L'}(z')-\E[H_{L'}(z')]|
        \right]^{\nicefrac{1}{2}}
        \E\left[
        |H_{L'}(z')-\E[H_{L'}(z')]|
        \right]^{\nicefrac{1}{2}}\notag\\
        &\quad\loverset{\text{\eqref{e.mean.cell.weight}, \eqref{e.mean.cell.fluctuation}}}{\leq} C\E\left[
        (1+Z_{z',L'})|\Sigma-\Sigma^{\rm lin}|^2
        \right]^{\nicefrac{1}{2}}
        (1\wedge p^{\nicefrac{5}{2}}h\sqrt\cgamma)^{\nicefrac{1}{2}}
        \mathscr S_p(L')\notag\\
        &\quad\loverset{\eqref{e.slopes.cm}}{\leq} C\cgamma(p+h^4\sqrt p)
        (1\wedge p^{\nicefrac{5}{2}}h\sqrt\cgamma)^{\nicefrac{1}{2}}
        \mathscr S_p(L')
        \leq Cp\cgamma\mathscr S_p(L'),
        \label{e.mean.cell.covariance}
    \end{align}
    since $(1\wedge s)^{\nicefrac{1}{2}}\leq s^{\nicefrac{1}{5}}$ for $s\geq0$ and
    \[
        \frac{h^4}{\sqrt p}(1\wedge p^{\nicefrac{5}{2}}h\sqrt\cgamma)^{\nicefrac{1}{2}}
        \leq h^{21/5}\cgamma^{1/10}\longrightarrow0
        \qquad\text{as }\cgamma\to0.
    \]

    By stationarity, $\E[H_{L'}(z')]=\E[H_{L'}(0)]$.
    Using $|A:B|\leq |A|\operatorname{Tr}B$ for
    positive semidefinite $B$, we obtain
    \begin{align*}
        &\left|M_1-p(b_m-b_{m-h})\mathscr S_p(L')\right|\\
        &\quad\leq
        \biggl|M_1-p\avsum_{z,z'}\E[\Sigma:H_{L'}(z')]\biggr|+
        p\biggl|
            \avsum_{z,z'}\E[\Sigma:H_{L'}(z')]
            -(b_m-b_{m-h})\mathscr S_p(L')
        \biggr|\\
        &\quad\loverset{\eqref{e.mean.trace}}{\leq}
        \biggl|M_1-p\avsum_{z,z'}\E[\Sigma:H_{L'}(z')]\biggr|+
        p\avsum_{z,z'}
        \left|\E\left[
            \Sigma:(H_{L'}(z')-\E[H_{L'}(z')])
        \right]\right|\\
        &\qquad+
        p\biggl|
            \avsum_{z,z'}\E[\Sigma]-(b_m-b_{m-h})I
        \biggr|\mathscr S_p(L')\\
        &\quad\loverset{\text{\eqref{e.mean.slope.reduction}, \eqref{e.mean.cell.covariance}, \eqref{e.mean.slope.average}}}{\leq}
        Cp^2\cgamma\mathscr S_p(L').
    \end{align*}
    This proves \eqref{e.mean.row}.
\end{proof}

\section{Growth of the moments}\label{s.growth}
In this section we complete the proofs of the main results. The core of the argument is the following lemma, which gives the growth of the structure function for both observations. It is proved by induction on the scale, in steps of length~$h$. In
each step, we insert the estimates of \Cref{s.slopes} into the expansion~\eqref{e.mean.expansion}. These estimates are valid under the condition~\eqref{e.max.history}, which says that the structure function is almost increasing along the previous scales, and this
condition must be propagated as well. It follows from the growth which has already been proved, because the gain~$(\log3)A_d(p)\cgamma h$ in each block is larger than the error~$Cp^2\cgamma$.

\begin{lemma}[Growth for both observations]\label{l.inc.induction}
Fix $\lambda\ge0$ and assume \eqref{e.local.range} and $\varrho_{n+2}\le\lambda/h$.
For either observation in \eqref{e.inc.vector}, uniformly in the offset,
for every $m\ge n+2$ we have $0<\mathscr S_p(m)<\infty$ and
\begin{equation}\label{e.inc.induction.growth}
 \left|\log\mathscr S_p(m)-(\log3)A_d(p)\cgamma(m-n-2)\right|
 \le Cp\sqrt\cgamma+\frac Ch A_d(p)\cgamma(m-n-2).
\end{equation}
\end{lemma}
\begin{proof}
    Fix $g_0\in\llbracket n+2,n+h+1\rrbracket$
    and set $x_i\coloneqq\mathscr S_p(g_i)$.
    Since for every $i\in\llbracket0,3J-1\rrbracket$,
    \[
        0\leq g_i-n-2
        \overset{\eqref{e.max.ladder}}{\leq}
        h-1+(3J-1)h<3Jh,
    \]
    we obtain
    \begin{equation}\label{e.growth.base}
        \left|\log x_i
        -(\log3)A_d(p)\cgamma(g_i-n-2)\right|
        \overset{\eqref{e.g.startup.short.clock}}{\leq}
        Cp\sqrt\cgamma.
    \end{equation}
    This proves \eqref{e.inc.induction.growth}
    for $m\in\{g_0,\ldots,g_{3J-1}\}$.

    We prove by induction that, for every $k\geq3J$,
    \begin{equation}\label{e.growth.cmp}
        \left|
        \log\frac{x_k}{x_{k-1}}
        -(\log3)A_d(p)\cgamma h-p(b_{g_k}-b_{g_{k-1}})
        \right|
        \leq Cp^2\cgamma
    \end{equation}
    for a fixed sufficiently large $C$.

    Suppose \eqref{e.growth.cmp} holds through $k-1$.
    Since $p^2\leq2(d+2)A_d(p)$, we have
    $Cp^2\cgamma\leq\nf{1}{2}(\log3)A_d(p)\cgamma h$
    for sufficiently large $h$.
    Consequently, for $3J\leq j\leq k-1$,
    \[
        \frac12(\log3)A_d(p)\cgamma h
        \overset{\eqref{e.growth.cmp}}{\leq}
        \log\frac{x_j}{x_{j-1}}
        -p(b_{g_j}-b_{g_{j-1}})
        \leq\frac32(\log3)A_d(p)\cgamma h.
    \]

      For $1\leq j<3J$, since $g_j-g_{j-1}=h$,
    we obtain
    \begin{align}
        &\left|
        \log\frac{x_j}{x_{j-1}}
        -(\log3)A_d(p)\cgamma h-p(b_{g_j}-b_{g_{j-1}})
        \right|
        \notag\\
        &\leq
        \left|\log x_j
        -(\log3)A_d(p)\cgamma(g_j-n-2)\right|
        \notag\\
        &\quad+
        \left|\log x_{j-1}
        -(\log3)A_d(p)\cgamma(g_{j-1}-n-2)\right|
        +p|b_{g_j}-b_{g_{j-1}}|
        \notag\\
        \overset{\text{\eqref{e.growth.base}, \eqref{e.mean.scalar}}}&{\leq}
        Cp\sqrt\cgamma.
        \label{e.growth.base.step}
    \end{align}

    Consequently, for every $0\leq i\leq\ell<k$,
    since $J=J(d)$, we obtain
    \begin{align*}
        \left|
        \log\frac{x_\ell}{x_i}-(\ell-i)(\log3)A_d(p)\cgamma h
        \right|
        &\leq \sum_{j=i+1}^{\ell}
        \left|
        \log\frac{x_j}{x_{j-1}}
        -(\log3)A_d(p)\cgamma h-p(b_{g_j}-b_{g_{j-1}})
        \right|
        +p|b_{g_\ell}-b_{g_i}|\\
        \overset{\text{\eqref{e.growth.base.step}, \eqref{e.growth.cmp}, \eqref{e.mean.scalar}}}&{\leq} \underbrace{3JCp\sqrt\cgamma}_{j<3J}
        +\underbrace{\frac12(\ell-i)(\log3)A_d(p)\cgamma h}_{j\geq3J}
        +\underbrace{Cp\sqrt\cgamma}_{\text{endpoints}}\\
        &\leq Cp\sqrt\cgamma+\frac12(\ell-i)(\log3)A_d(p)\cgamma h.
    \end{align*}
    Thus,
    \begin{equation}\label{e.growth.past}
        \frac12(\ell-i)(\log3)A_d(p)\cgamma h-Cp\sqrt\cgamma
        \leq\log\frac{x_\ell}{x_i}
        \leq\frac32(\ell-i)(\log3)A_d(p)\cgamma h+Cp\sqrt\cgamma.
    \end{equation}

    Since $g_0\geq n+2$, we have
    \begin{align*}
        \log\frac{\mathscr S_p(n+2)}{x_0}
        \overset{\text{\eqref{e.g.startup.short.clock}, \eqref{e.growth.base}}}&{\leq}
        Cp\sqrt\cgamma
        -(\log3)A_d(p)\cgamma(g_0-n-2)
        \leq Cp\sqrt\cgamma.
    \end{align*}
    Consequently, for every $0\leq i\leq\ell<k$,
    \begin{align*}
        \max\{\mathscr S_p(n+2),x_i\}
        \leq\max\{e^{Cp\sqrt\cgamma}x_0,x_i\}
        \overset{\eqref{e.growth.past}}{\leq}
        e^{2Cp\sqrt\cgamma}x_\ell
        \overset{\eqref{e.local.range}}{\leq}
        2x_\ell<\infty,
    \end{align*}
    for sufficiently small $\cgamma$.
    Together with \eqref{e.inc.base.lower},
    this proves \eqref{e.max.history} through $k-1$.

    Set $m\coloneqq g_k$, so that $m-h=g_{k-1}$
    and $L'=m-(J+1)h=g_{k-1-J}$.
    Since $\varrho_{m-h}\leq\varrho_{n+2}\leq\lambda/h$,
    we apply \Cref{l.g.fresh.multiplier} with $g=h$
    and $U=z+\cu_{m-h-2}$ to the
    $\mathcal F_{\leq m-h}$-measurable vector
    $\eta(z,m-h,y)$. Thus,
    \begin{align}
        |\mathcal M-e^{(\log3)A_d(p)\cgamma h} x_{k-1}|
        \overset{\eqref{e.slopes.normalization}}&{\leq} \E\biggl[\avsum_{z,z',y}
        \left|
        \E[|\mathbf w_y|^p\mid\mathcal F_{\leq m-h}]
        -e^{(\log3)A_d(p)\cgamma h}|\eta(z,m-h,y)|^p
        \right|\biggr]\notag\\
        \overset{\eqref{e.g.fm.child}}&{\leq} Cp^2\cgamma
        \E\biggl[\avsum_{z,z',y}|\eta(z,m-h,y)|^p\biggr]
        \overset{\eqref{e.slopes.normalization}}{=} Cp^2\cgamma x_{k-1}.
        \label{e.growth.multiplier}
    \end{align}
    Moreover,
    \begin{equation}\label{e.growth.remainders}
        |M_1-p(b_m-b_{m-h})x_{k-1-J}|+|R_2|
        \overset{\text{\eqref{e.mean.row}, \eqref{e.slopes.rows}}}{\leq} Cp^2\cgamma x_{k-1-J}
        \overset{\eqref{e.max.history}}{\leq} Cp^2\cgamma x_{k-1}.
    \end{equation}

    Consequently,
    \begin{align}
        & \left|
        \frac{x_k}{x_{k-1}}-e^{(\log3)A_d(p)\cgamma h}
        -p(b_m-b_{m-h})\frac{x_{k-1-J}}{x_{k-1}}
        \right|\notag\\
        &\quad\loverset{\eqref{e.mean.expansion}}{\leq} \frac{
        |\mathcal M-e^{(\log3)A_d(p)\cgamma h} x_{k-1}|
        +|M_1-p(b_m-b_{m-h})x_{k-1-J}|+|R_2|
        }{x_{k-1}}
        \overset{\text{\eqref{e.growth.multiplier}, \eqref{e.growth.remainders}}}{\leq} Cp^2\cgamma.
        \label{e.growth.step.ratio}
    \end{align}

    Since $e^{(\log3)A_d(p)\cgamma h}\geq1$ and $|s-1|\leq2|\log s|$
    for $0<s\leq2$, we obtain
    \begin{align*}
        \left|
        \frac{x_k}{e^{(\log3)A_d(p)\cgamma h} x_{k-1}}-1-p(b_m-b_{m-h})
        \right|
        \overset{\eqref{e.growth.step.ratio}}&{\leq} Cp^2\cgamma+p|b_m-b_{m-h}|
        \left|\frac{x_{k-1-J}}{e^{(\log3)A_d(p)\cgamma h} x_{k-1}}-1\right|\\
        \overset{\text{\eqref{e.mean.row}, \eqref{e.max.history}}}&{\leq} Cp^2\cgamma+Cp\sqrt{\frac{\cgamma}{h}}
        \left|\log\frac{x_{k-1-J}}{x_{k-1}}-(\log3)A_d(p)\cgamma h\right|\\
        \overset{\eqref{e.growth.past}}&{\leq} Cp^2\cgamma+Cp\sqrt{\frac{\cgamma}{h}}
        \left((\log3)A_d(p)\cgamma h+p\sqrt\cgamma\right)
        \overset{\eqref{e.local.range}}{\leq} Cp^2\cgamma.
    \end{align*}
    Consequently,
    \begin{align*}
        \left|\frac{x_k}{e^{(\log3)A_d(p)\cgamma h} x_{k-1}}-1\right|
        \leq Cp^2\cgamma+p|b_m-b_{m-h}|
        \overset{\eqref{e.mean.scalar}}{\leq}
        Cp\sqrt\cgamma
        \overset{\eqref{e.local.range}}{\leq}\frac12,
    \end{align*}
    for sufficiently small $\cgamma$.
    Thus, using $|\log(1+s)-s|\leq Cs^2$
    for $|s|\leq\nf{1}{2}$,
    \begin{align*}
        & \left|
        \log\frac{x_k}{x_{k-1}}
        -(\log3)A_d(p)\cgamma h-p(b_m-b_{m-h})
        \right|\\
        &\quad\leq C\left|\frac{x_k}{e^{(\log3)A_d(p)\cgamma h} x_{k-1}}-1\right|^2
        +\left|
        \frac{x_k}{e^{(\log3)A_d(p)\cgamma h} x_{k-1}}-1-p(b_m-b_{m-h})
        \right|
        \leq Cp^2\cgamma.
    \end{align*}
    This proves \eqref{e.growth.cmp} and closes
    the induction, since only the bound
    $\nf{1}{2}(\log3)A_d(p)\cgamma h$
    on the induction error entered \eqref{e.growth.past}.

    Summing \eqref{e.growth.cmp}, with $k$ replaced by $j$, over
    $j\in\llbracket3J,k\rrbracket$, we obtain
    \begin{align*}
        \left|
            \log\frac{x_k}{x_{3J-1}}
            -(k-3J+1)(\log3)A_d(p)\cgamma h
        \right|
        &\leq p|b_{g_k}-b_{g_{3J-1}}|
        +C(k-3J+1)p^2\cgamma\\
        \overset{\eqref{e.mean.scalar}}&{\leq}
        Cp\sqrt\cgamma+C(k-3J+1)p^2\cgamma.
    \end{align*}
    Since $g_k-g_{3J-1}=(k-3J+1)h$
    and $p^2\leq2(d+2)A_d(p)$,
    \begin{align*}
        & \left|
        \log x_k-(\log3)A_d(p)\cgamma(g_k-n-2)
        \right|\\
        &\quad\leq \left|
        \log\frac{x_k}{x_{3J-1}}
        -(\log3)A_d(p)\cgamma(g_k-g_{3J-1})
        \right| +
        \left|
        \log x_{3J-1}
        -(\log3)A_d(p)\cgamma(g_{3J-1}-n-2)
        \right|\\
        &\quad\loverset{\eqref{e.growth.base}}{\leq} Cp\sqrt\cgamma+C(k-3J+1)p^2\cgamma
        \leq Cp\sqrt\cgamma
        +\frac Ch A_d(p)\cgamma(g_k-n-2).
    \end{align*}
    Varying $g_0\in\llbracket n+2,n+h+1\rrbracket$
    proves \eqref{e.inc.induction.growth}.
\end{proof}

\subsection{Cell averages}
We now deduce \Cref{t.in.growth}, which we restate here for the convenience of the reader. We just need to check that the constants can be chosen in the right order, and to compare the estimate of the previous lemma at the scales~$m$ and~$n+2$.

\pdfbookmark[2]{Uniform growth of cell moments}{target-growth}
\begin{theorem}[Uniform growth of cell moments]\label{t.fixed.p.growth}
Let $\mathscr S_p$ be as in \eqref{e.cell.definition} and fix $d\geq2$ and $0<\cstar\leq\nf{3}{2}$.
There exists $c=c(d,\cstar)\in(0,1]$ such that for every $\lambda\geq0$ there exist
$\cgamma_0\in(0,\nf{1}{4}]$ and $C\geq1$, depending only on $(d,\cstar,\lambda)$,
such that under \Cref{a.shells,a.rotation},
for $0<\cgamma\leq\cgamma_0$, real $2\leq p\leq c(\cgamma h)^{-\nf{1}{2}}$, $|e|=1$,
$e'\ne0$, $n\in\Z$, $\nu>0$ and $\varrho_{n+2}\leq \lambda/h$,
$0<\mathscr S_p(m)<\infty$ for all integers $m\geq n+2$ and
\begin{equation}\label{e.intro.growth}
 \left|\log\frac{\mathscr S_p(m)}{\mathscr S_p(n+2)}
 -(\log3)A_d(p)\cgamma(m-n-2)\right|
 \leq Cp\sqrt\cgamma+\frac Ch A_d(p)\cgamma(m-n-2).
\end{equation}
\end{theorem}
\begin{proof}
    Take $c=C_0^{-\nf{1}{2}}$ with $C_0=C_0(d,\cstar)$ as in \eqref{e.local.range}.
    This choice does not depend on $\lambda$. For $0<\cgamma\leq C_0^{-1}$,
    \eqref{e.local.range} holds for every $2\leq p\leq c(\cgamma h)^{-\nf{1}{2}}$.
    Given $\lambda$, take $\cgamma_0\leq C_0^{-1}$ sufficiently small and $C$ sufficiently
    large, depending only on $(d,\cstar,\lambda)$, so that \Cref{l.inc.induction} applies
    for $0<\cgamma\leq\cgamma_0$.
    For every $j\geq n+2$,
    \[
        \mathscr S_p(j)
        \overset{\text{\eqref{e.cell.identity}, \eqref{e.inc.vector}}}{=}
        \E\biggl[\avsum_{y\in3^n\Z^d\cap\cu_{j-2}}
        |\eta_{n,e'/|e'|}(0,j,y)|^p\biggr].
    \]
    Applying \eqref{e.inc.induction.growth} at $m$
    and $n+2$, we obtain
    \begin{align*}
        &\left|
        \log\frac{\mathscr S_p(m)}{\mathscr S_p(n+2)}
        -(\log3)A_d(p)\cgamma(m-n-2)
        \right|\\
        &\leq
        \left|\log\mathscr S_p(m)
        -(\log3)A_d(p)\cgamma(m-n-2)\right|
        +|\log\mathscr S_p(n+2)|\\
        \overset{\eqref{e.inc.induction.growth}}&{\leq}
        Cp\sqrt\cgamma
        +\frac Ch A_d(p)\cgamma(m-n-2).
    \end{align*}
    This proves \eqref{e.intro.growth}.
\end{proof}

\subsection{Anomalous scaling of the increments}\label{s.increments}
We next prove \Cref{t.in.increments}. The previous lemma gives the growth of the moments of the increments whose base points lie on a shifted copy of the lattice~$3^n\Z^d$, uniformly in the shift~$\upsilon$. We recover the integral over the base point by averaging
over~$\upsilon\in\cu_0$.

\smallskip

Let $|e|=|e'|=1$, $0<r\leq3^{m-5}$ and
$u_m^R\coloneqq F(R\cu_m,e,0,\mathbf a_m)$. Set
\begin{equation}\label{e.inc.structure}
    \mathscr D_p(m,r)\coloneqq
    \frac1{\kappa_{d,p}r^p}\E\biggl[\int_{O(d)}\fint_{R\cu_{m-2}}
    |u_m^R(x+rRe')-u_m^R(x)|^p\,dx\,d\mu_{\rm Haar}(R)\biggr].
\end{equation}
Put
\begin{equation}\label{e.inc.parameters}
    n\coloneqq\lceil\log_3 r\rceil+1.
\end{equation}
With this choice of~$n$ we have~$3^{n-2}<r\leq3^{n-1}$, as required in~\eqref{e.inc.vector}. We restate the theorem.
\begin{theorem}[Uniform growth of increments]\label{t.increments}%
\pdfbookmark[2]{Uniform growth of increments}{target-increments}%
Fix $d,\cstar,\lambda$ and take $c=c(d,\cstar)$ as in
\Cref{t.fixed.p.growth}. There exist $\cgamma_0\in(0,\nf{1}{4}]$ and
$C\geq1$, depending only on $(d,\cstar,\lambda)$, such that under
\Cref{a.shells,a.rotation} the following holds for
$0<\cgamma\leq\cgamma_0$ and real $2\leq p\leq c(\cgamma h)^{-\nf{1}{2}}$.
Let $m\in\Z$, $|e|=|e'|=1$, $0<r\leq3^{m-5}$ and
$\nu>0$ satisfy
\begin{equation}\label{e.inc.molecular}
 \nu^2\cgamma\leq(\lambda/h)\cstar r^{2\cgamma}.
\end{equation}
Then the quantity in \eqref{e.inc.structure} satisfies $0<\mathscr D_p(m,r)<\infty$ and
\begin{equation}\label{e.inc.theorem}
 \left|\log\mathscr D_p(m,r)-A_d(p)\cgamma\log\frac{3^m}r\right|
 \leq Cp\sqrt\cgamma+\frac Ch A_d(p)\cgamma\log\frac{3^m}r .
\end{equation}
If $m_0\leq m$ is an integer with $3^5\leq 3^{m_0}/r\leq3^6$, then
\begin{equation}\label{e.inc.theorem.ratio}
 \left|\log\frac{\mathscr D_p(m,r)}{\mathscr D_p(m_0,r)}
       -(\log3)A_d(p)\cgamma(m-m_0)\right|
 \leq Cp\sqrt\cgamma+\frac Ch(\log3)A_d(p)\cgamma(m-m_0).
\end{equation}
\end{theorem}
\begin{proof}

Take $\cgamma_0$ and $C$ as in the proof of \Cref{t.fixed.p.growth} and enlarge
    $C$ if necessary. By \eqref{e.inc.parameters},
    \begin{equation}\label{e.inc.scales}
        3^{n-2}<r\leq3^{n-1},\qquad
        27\leq\frac{3^{n+2}}r<81,\qquad
        n+2\leq m-2.
    \end{equation}
    Consequently,
    \begin{align*}
        \varrho_{n+2}
        =\frac{\nu^2\cgamma}{\cstar3^{2\cgamma(n+2)}}\overset{\eqref{e.inc.molecular}}{\leq}
        \frac{\lambda}{h}
        \left(\frac{r}{3^{n+2}}\right)^{2\cgamma}
        \overset{\eqref{e.inc.scales}}{\leq}
        \frac{\lambda}{h}.
    \end{align*}

    By \Cref{l.meas}(c) and \Cref{a.rotation},
    $u_m^R\circ R=F(\cu_m,R^te,0,R^t(\mathbf a_m\circ R)R)$ has the law of $u_m[R^te]$.
    Changing variables $x=R(y+3^n\upsilon)$
    on each cell and using Tonelli's theorem, which applies by \Cref{l.meas}(b),
    we obtain
    \begin{align}
        \mathscr D_p(m,r)
        \overset{\text{\eqref{e.inc.structure}, \eqref{e.cube.grid}}}&{=}
        \frac1{\kappa_{d,p}}
        \int_{\cu_0}
        \E\biggl[\avsum_{y\in3^n\Z^d\cap\cu_{m-2}}
        \int_{O(d)}
        \left|
            \eta_{n,e'}^{r,\upsilon}(0,m,y)
            \cdot R^te
        \right|^p
        \,d\mu_{\rm Haar}(R)\biggr]\,d\upsilon\notag\\
        \overset{\eqref{e.first.haar}}&{=}
        \int_{\cu_0}
        \E\biggl[\avsum_{y\in3^n\Z^d\cap\cu_{m-2}}
        |\eta_{n,e'}^{r,\upsilon}(0,m,y)|^p\biggr]
        \,d\upsilon.
        \label{e.inc.haar}
    \end{align}

Since $A_d(p)\cgamma\leq Cp^2\cgamma
    \leq Cp\sqrt\cgamma$, uniformly in $\upsilon\in\cu_0$,
    \begin{align*}
        & \biggl|
        \log\biggl(
        \E\biggl[\avsum_{y\in3^n\Z^d\cap\cu_{m-2}}
        |\eta_{n,e'}^{r,\upsilon}(0,m,y)|^p\biggr]
        \biggr)
        -A_d(p)\cgamma\log\frac{3^m}{r}
        \biggr|\\
        &\quad\loverset{\eqref{e.inc.induction.growth}}{\leq} Cp\sqrt\cgamma
        +\frac Ch A_d(p)\cgamma(m-n-2)
        +A_d(p)\cgamma\log\frac{3^{n+2}}r
        \overset{\eqref{e.inc.scales}}{\leq} Cp\sqrt\cgamma
        +\frac Ch A_d(p)\cgamma\log\frac{3^m}r.
    \end{align*}

    Exponentiating and integrating over $\upsilon\in\cu_0$,
    since $|\cu_0|=1$, we obtain
    \begin{align*}
        e^{-Cp\sqrt\cgamma}
        \left(\frac{3^m}{r}\right)^{(1-\nicefrac{C}{h})A_d(p)\cgamma}
        \overset{\eqref{e.inc.haar}}{\leq}
        \mathscr D_p(m,r)\leq
        e^{Cp\sqrt\cgamma}
        \left(\frac{3^m}{r}\right)^{(1+\nicefrac{C}{h})A_d(p)\cgamma}.
    \end{align*}
    Taking logarithms gives \eqref{e.inc.theorem}.

    Applying \eqref{e.inc.theorem} at $m$ and $m_0$
    and using the triangle inequality, we obtain
    \begin{align*}
        \left|
        \log\frac{\mathscr D_p(m,r)}{\mathscr D_p(m_0,r)}
        -(\log3)A_d(p)\cgamma(m-m_0)
        \right|
        &\leq Cp\sqrt\cgamma
        +\frac Ch A_d(p)\cgamma
        \left(
        (m-m_0)\log3+2\log\frac{3^{m_0}}r
        \right)\\
        &\leq Cp\sqrt\cgamma
        +\frac Ch(\log3)A_d(p)\cgamma(m-m_0),
    \end{align*}
    since $\log(3^{m_0}/r)\leq6\log3$ and
    $A_d(p)\cgamma\leq Cp\sqrt\cgamma$.
    This proves \eqref{e.inc.theorem.ratio}.
\end{proof}

\subsection{An almost-sure upper bound}\label{s.as.upper}
Finally, we prove \Cref{c.in.upper}. By \Cref{t.fixed.p.growth}, we know the growth of the expectation of the spatial averages. The almost sure upper bound is then a consequence of Markov's inequality and the Borel--Cantelli lemma, applied first to a countable
set of orders~$p$.

\smallskip
With $u_m^R\coloneqq F(R\cu_m,e,0,\mathbf a_m)$ set
\begin{align}
 S_{m,R}(p)&\coloneqq\frac1{\kappa_{d,p}|e'|^p}\avsum_{y\in3^n\Z^d\cap\cu_{m-2}}
 \left|e'\cdot\big(\nabla(u_m^R\circ R)\big)_{y+\cu_n}\right|^p,\notag\\
 S_m(p)&\coloneqq\int_{O(d)} S_{m,R}(p)\,d\mu_{\rm Haar}(R).
    \label{e.as.structure}
\end{align}

The following statement is identical to \Cref{c.in.upper}.
\begin{corollary}[Almost-sure upper bound]\label{c.as.upper}%
\pdfbookmark[2]{Almost-sure upper bound}{target-upper}%
Take the parameters and constants of \Cref{t.fixed.p.growth}.
Fix the law, $\cgamma,\nu,e,e'$ and $R_0\in O(d)$. Put $p_*\coloneqq c(\cgamma h)^{-\nf{1}{2}}$ and $\log0\coloneqq-\infty$.
Almost surely, simultaneously for $2\leq p\leq p_*$ and every
$n\in\Z$ with $\varrho_{n+2}\leq \lambda/h$, taking this $n$ in \eqref{e.as.structure},
\begin{equation}\label{e.as.upper}
 \limsup_{m\to\infty}\frac{\log_3\max\{S_m(p),S_{m,R_0}(p)\}}{m-n}
 \leq\cgamma A_d(p)\left(1+\frac C{h\log3}\right).
\end{equation}
\end{corollary}
\begin{proof}

We may assume $p_*\geq2$. By \eqref{e.cell.definition}, we have
    $\E[S_m(p)]=\mathscr S_p(m)$.
    Moreover, since $|R_0^te|=1$, by
    \Cref{a.rotation},
    \begin{align*}
        \E[S_{m,R_0}(p)]
        \overset{\eqref{e.coordinate.change}}&{=}
        \frac{1}{\kappa_{d,p}|e'|^p}
        \E\biggl[\avsum_{y\in3^n\Z^d\cap\cu_{m-2}}
        |\eta_{n,e'}(0,m,y)\cdot R_0^te|^p\biggr]\\
        &\leq
        \frac{1}{\kappa_{d,p}|e'|^p}
        \E\biggl[\avsum_{y\in3^n\Z^d\cap\cu_{m-2}}
        |\eta_{n,e'}(0,m,y)|^p\biggr]\overset{\eqref{e.cell.identity}}{=}
        \kappa_{d,p}^{-1}\mathscr S_p(m).
    \end{align*}

    Set $Z_m(p)\coloneqq\max\{S_m(p),S_{m,R_0}(p)\}$.
    Consequently,
    \begin{align}
        \E[Z_m(p)]
        \leq\E[S_m(p)]+\E[S_{m,R_0}(p)]\leq(1+\kappa_{d,p}^{-1})\mathscr S_p(m).
        \label{e.as.expectation}
    \end{align}
    For every $q\in([2,p_*]\cap\mathbb Q)\cup\{p_*\}$
    and every $n\in\Z$ with $\varrho_{n+2}\leq\lambda/h$,
    we obtain
    \[
        \sum_{m\geq n+2}
        \P\left[
        Z_m(q)>(m-n)^2\mathscr S_q(m)
        \right]
        \overset{\text{Markov}}{\leq} \sum_{m\geq n+2}
        \frac{\E[Z_m(q)]}
        {(m-n)^2\mathscr S_q(m)}
        \overset{\eqref{e.as.expectation}}{\leq} (1+\kappa_{d,q}^{-1})
        \sum_{\ell\geq2}\ell^{-2}
        < \infty.
    \]

    Thus, for each such $q,n$, the Borel--Cantelli lemma gives
    \[
        \P\biggl[
            \bigcup_{M\geq n+2}
            \bigcap_{m\geq M}
            \left\{Z_m(q)\leq(m-n)^2\mathscr S_q(m)\right\}
        \biggr]=1.
    \]
    By countable intersection, almost surely, simultaneously for every
    $q\in([2,p_*]\cap\mathbb Q)\cup\{p_*\}$ and every
    $n\in\Z$ with $\varrho_{n+2}\leq\lambda/h$, we have
    \[
        Z_m(q)\leq(m-n)^2\mathscr S_q(m)
    \]
    for sufficiently large $m$. Consequently, using the previous display,
    \[
        \limsup_{m\to\infty}
        \frac{\log_3 Z_m(q)}{m-n}
        \leq \limsup_{m\to\infty}
        \frac{\log\mathscr S_q(m)}{(m-n)\log3}
        \overset{\eqref{e.intro.growth}}{\leq} \cgamma A_d(q)
        \left(1+\frac{C}{h\log3}\right).
    \]

    On this event, let $2\leq p<p_*$ and
    $q\in(p,p_*]\cap\mathbb Q$.
    Since $t^p\leq1+t^q$ for every $t\geq0$, we obtain
    \begin{align*}
        Z_m(p)
        \overset{\eqref{e.as.structure}}{\leq}
        \frac{1+\kappa_{d,q}Z_m(q)}{\kappa_{d,p}}\leq\frac{2}{\kappa_{d,p}}
        \max\{1,Z_m(q)\}.
    \end{align*}
    Consequently, using the bound just proved for $q$,
    \begin{align*}
        \limsup_{m\to\infty}
        \frac{\log_3 Z_m(p)}{m-n}
        &\leq \max\left\{0,
        \limsup_{m\to\infty}
        \frac{\log_3 Z_m(q)}{m-n}
        \right\}\\
        &\leq \cgamma A_d(q)
        \left(1+\frac{C}{h\log3}\right) \xrightarrow[q\downarrow p]{}
        \cgamma A_d(p)
        \left(1+\frac{C}{h\log3}\right).
    \end{align*}
    This concludes the proof.
\end{proof}

\end{document}